\documentclass{article}
\usepackage{mathtools}
\usepackage{amsthm,amssymb}
\usepackage{graphicx}
\usepackage{tikz-cd}
\usetikzlibrary{nfold}
\usepackage{quiver}
\usepackage{physics}
\usepackage[colorlinks=true,linkcolor=blue,allcolors=blue]{hyperref}
\usepackage{subcaption}
\usepackage{xcolor}
\usepackage{svg}
\usepackage{authblk}
\usepackage{fullpage}
\usepackage[normalem]{ulem}
\numberwithin{equation}{section}
\usepackage[capitalize,nameinlink]{cleveref}
\usepackage[backend=biber, sorting=none]{biblatex}
\usepackage{thm-restate}
\DeclareMathOperator{\im}{im}
\DeclareMathOperator{\coker}{coker}
\DeclareMathOperator{\id}{id}
\DeclareMathOperator{\Hom}{Hom}
\DeclareMathOperator{\Rank}{rank}
\DeclareMathOperator{\Span}{span}
\DeclareMathOperator{\wt}{wt}
\newtheorem{theorem}{Theorem}
\newtheorem{lemma}{Lemma}
\newtheorem{corollary}{Corollary}

\newtheorem{definition}{Definition}
\newtheorem{proposition}{Proposition}

\title{Classification of quantum codes from symmetry and duality}
\author[1,2]{Alexander Essery}
\author[1]{Nikolas P. Breuckmann}
\affil[1]{School of Mathematics, University of Bristol, Fry Building, Woodland Road, Bristol BS8 1UG, United Kingdom}
\affil[2]{Quantum Engineering Centre for Doctoral Training, University of Bristol, Tyndall Avenue, Bristol BS8 1FD, United Kingdom}
\date{\today}
\begin{document}

\maketitle

\begin{abstract}
    Many families of quantum codes, such as the toric code, colour codes and bivariate bicycle codes, are symmetric under translations.
    A foundational result shows that translation-invariant quantum codes in 2D Euclidean space are equivalent to copies of the toric code.
    This and later results rest on the commutativity of the translation group.

    In this work we classify \emph{equivariant quantum codes}, the generalisation of translation-invariant codes beyond commutative (Abelian) symmetry groups, that satisfy  Poincar\'e duality.
   
    An equivariant code is determined, up to coarse-graining, ancillas and a constant-depth Clifford circuit, by its group of topological charges, and that group is finite exactly when every charge is mobile.
    Where earlier work established finiteness using the commutativity of the translation group, we establish it from a more abstract property of the symmetry group related to Poincar\'e duality, extending the classification beyond Euclidean translation groups.
    
    In particular, we show that equivariant CSS codes defined in~$D$-dimensional hyperbolic space, where translations do not commute, are equivalent to copies of homological codes under a constant-depth local Clifford circuit.
    This extends the classification of Li--Williamson~\cite{li} beyond Euclidean space and from qubits to prime-dimensional qudits. 
    Our proof is constructive and yields an explicit bound on the depth of the circuit.
    We also extend the 2D case to codes with metachecks, generalising the classification of Haah~\cite{haah} beyond Euclidean space for stabiliser codes.
    Furthermore, we upper bound the parameter scaling of equivariant stabiliser codes on hyperbolic surfaces, showing they scale at best like homological codes. 
    This is in contrast to constraining locality alone, which permits asymptotically good codes to be embedded into hyperbolic surfaces with constant spatial overhead~\cite{upcoming}. 
    The bound is therefore a consequence of symmetry rather than of the geometry.
\end{abstract}

\tableofcontents

\section{Introduction}

\subsection{Background}

Translation-invariant quantum codes have long been objects of significant interest.
A code whose stabiliser group is generated by finitely many generators per unit cell, repeated under the action of a translation group, admits a particularly concise description.
It is also what makes a code \emph{family} a single object, since a suitable tower of finite quotients of one infinite equivariant stabiliser group forms a tower of codes with growing distance, while having the same local structure.
Codes of this type, such as the toric code \cite{toric}, colour codes \cite{colour1,colour2,colour3}, bivariate bicycle codes \cite{bb}, and their generalisations \cite{bb2,bb3,bb5}, are some of the most competitive codes for physical implementation.
The infinite-volume limit of such a code is a lattice model with topological order, which ties the classification of codes to the classification of phases of matter.

In Euclidean space, this classification is now largely understood.
In~\cite{yoshida} Yoshida showed that stabiliser codes with translation and scale symmetries on 2D lattices have logical operators whose only possible geometric shapes are pairs of zero-dimensional and two-dimensional operators, as in a classical ferromagnet viewed as a CSS code with only~$Z$ or~$X$ checks, or pairs of one-dimensional operators, as in the toric code~\cite{kitaev}.
From this, Yoshida conjectured that all such codes can be reduced to non-interacting copies of toric codes and classical ferromagnets.
The main examples were `topological' codes: 
codes defined on infinite lattices without finitely supported logicals, which yield families of codes with increasing distance as finite-size instances.
In~\cite{bombin1, bombin2}, Bomb\'in and collaborators showed that topological qubit stabiliser codes with nonchiral charges on tori are locally equivalent to copies of the toric code, up to the addition of ancillas and a finite-index coarse-graining of the symmetry group, which we henceforth refer to as simply `coarse-graining'.
Without assuming translation invariance, Delfosse showed in~\cite{delfosse2} that 2D colour codes can be projected into one of three distinct homological codes.
In~\cite{kubica}, Kubica et al.\ demonstrated that the 2D topological colour code is equivalent to copies of homological codes up to a local Clifford circuit and ancillas, the first instance of equivalence beyond~$D = 2$, and the first realised through explicit stabiliser decomposition rather than by classifying charges through translation invariance.
At the same time, Bhagoji--Sarvepalli established local equivalence between a 2D colour code and two copies of a related surface code by mapping colour code charges to surface code charges and vice versa~\cite{bhagoji}.
In~\cite{haah}, Haah extended equivalence of topological surface codes to prime-dimensional qudits without a charge chirality assumption, and showed that the local equivalence can be realised by a constant-depth circuit.
Most recently, in~\cite{li} Li and Williamson demonstrated that~$\mathbb{Z}^D$ translation-invariant qubit CSS codes derived from length-$D$ chain complexes are locally equivalent to copies of homological codes on a cellulation with symmetry group~$\mathbb{Z}^D$, up to the addition of ancillas, coarse-graining, and a local Clifford circuit, although without any explicit guarantee that the circuit has constant depth.

Running through this programme is a core technical dependency: 
every argument above is carried out over a group algebra of~$\mathbb{Z}^D$, more precisely, over the Laurent polynomial ring~$\mathbb{F}_p[x_1^{\pm}, \dots, x_D^{\pm}]$, and the tools used, such as Gr\"obner bases, Hilbert's syzygy theorem, Quillen--Suslin, and the generator-by-generator enumeration of topological charges, are available only because that ring is commutative.
Equivariant codes on hyperbolic manifolds have accordingly evaded a similar treatment.

By the Gauss--Bonnet theorem, a closed orientable hyperbolic surface of genus~$g$ has area~$4\pi(g-1)$.
Its genus, and hence the number~$k=2g$ of logical qubits encoded by the associated homological code, therefore grows linearly with its area~\cite{hyperbolicBT}.
A Euclidean torus, by contrast, has genus~$1$ irrespective of its area, which is why the toric code encodes precisely two logical qubits at every system size.
Hyperbolic surfaces are thus a natural setting in which to look for geometrically local codes with constant encoding rate and growing distance, a combination ruled out in two-dimensional Euclidean geometry by the Bravyi--Poulin--Terhal bound \cite{bpt}.

The same geometry that makes hyperbolic surfaces attractive for quantum error correction also complicates the classification of translation-invariant codes.
In particular, the exponential volume growth of hyperbolic space forces its translation group to be non-Abelian:
a group acting properly and cocompactly by isometries on hyperbolic space inherits its exponential growth, whereas finitely generated Abelian groups have polynomial growth.

\begin{figure}[htb]
    \centering
    \includegraphics[width=0.8\linewidth]{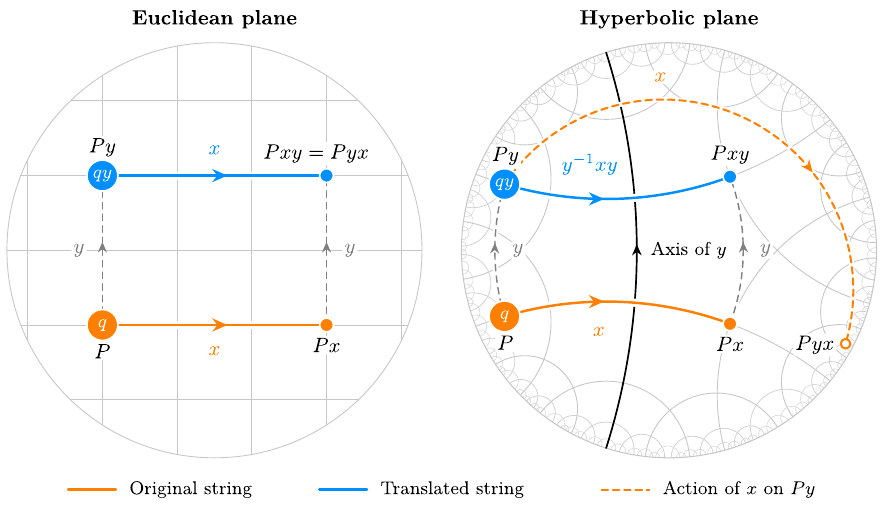}
    \caption{A string operator (orange) transports a charge~$q$ from~$P$ to~$Px$.
    Translating the entire string by~$y$ yields a string (blue) transporting the charge~$qy$ from~$Py$ to~$Pxy$.
    In Euclidean space (left), translations commute and the four points form a parallelogram.
    In particular, every vertical line is fixed under the translation~$y$.
    In hyperbolic space (right), a translation~$y$ only fixes a single geodesic (black).
    The translated string transports the charge by~$y^{-1}xy$.
    Naively applying~$x$ to~$Py$ (dashed orange) generally leads to a different point~$Pyx$.}
    \label{fig:charge-translation}
\end{figure}

To see how this affects the classification, consider a string operator transporting a charge~$q$ from a point~$P$ to its translate~$Px$, see \Cref{fig:charge-translation}.
Translating the entire string by~$y$ yields a string connecting~$Py$ to~$Pxy$.\footnote{There is a subtlety here. While \emph{transporting} a charge via a string operator necessarily preserves the charge, a \emph{translation} can permute charge types.
Identical-looking excitations at neighbouring sites need not carry the same topological charge and hence we can have~$q\neq qy$ in general, see~\Cref{fig:coarse}.}
On a Euclidean lattice,~$Pxy=Pyx$, so the translated string again transports the excitation by~$x$.
Geometrically, the four points form a parallelogram.
On a hyperbolic lattice, however, the two endpoints~$Pxy$ and~$Pyx$ need not coincide.
The translated string now transports the excitation by~$y^{-1}xy$.

Algebraically, this distinction is reflected in the annihilators of topological charges.
Suppose that a charge~$q$ is invariant under translation by~$x$, i.e.,
\[
    q(1-x)=0.
\]
If the translation group is Abelian, the same relation holds for every translate of~$q$, that is~$(qy)(1-x)=0$ for a translation~$y$.
However, in the non-Abelian case, we can only conclude in general that
\[
    (qy)(1-y^{-1}xy)=0.
\]
Thus, even though the code is translation-invariant, the group elements under which a charge is invariant may depend on its location.
This is what complicates the central step of the classification: 
proving that every charge has only finitely many distinct translates.

This is unfortunate, because hyperbolic manifolds are precisely the setting in which the classification becomes particularly interesting.
In 2D Euclidean space, every family of local codes satisfies
\begin{equation}
	kd^2 \le O(n),
	\label{eq:bpt}
\end{equation}
saturated by the toric code~\cite{bpt}; the geometry alone already constrains the achievable parameters and a classification theorem adds nothing to the parameter question.
Hyperbolic surfaces are different.
Delfosse showed in~\cite{delfosse} that homological codes and colour codes defined on cellulations of hyperbolic surfaces obey
\begin{equation}
	kd^2 \le O\!\left(n \log^2(k)\right),
	\label{eq:delfosse}
\end{equation}
with certain families realising~$[[n, \Theta(n), \Theta(\log n)]]$ \cite{hyperbolicBT}, so \Cref{eq:delfosse} is essentially tight for homological codes.
But \Cref{eq:delfosse} is a statement about homological codes, not about local codes in general, and no analogue of \Cref{eq:bpt} holds here: we show in~\cite{upcoming} that arbitrary qLDPC codes, in particular asymptotically good families with parameters~$[[n, \Theta(n), \Theta(n)]]$, can be locally embedded into closed hyperbolic surfaces with constant spatial overhead.
The entire asymptotic gap between~$\Theta(\log n)$ and~$\Theta(n)$ distance at constant rate is therefore available in principle.

This leaves open the following question.
Equivariance is the property one most wants a code family to have, and hyperbolic tilings are one of the few known routes to constant rate code families with geometric locality.
\emph{Is there an equivariant hyperbolic code in this gap?}
In this work we show that such codes do not exist: 
equivariant quantum codes which respect Poincar\'e duality are necessarily homological and, in particular, are subject to the same asymptotic parameter constraints.

\subsection{Overview}
We prove that equivariant CSS codes derived from length-$D$ exact sequences with the same symmetry and duality as~$D$-dimensional manifolds are equivalent to copies of~$D$-dimensional homological codes on cellulations of that manifold, up to coarse-graining, the addition of product-state ancillas, and a constant-depth local Clifford circuit (\Cref{thm:equiv}).
The equivalence is proved for the infinite codes and descends to all finite quotients compatible with the chosen coarse-graining (\Cref{sec:finite}), so it constrains the finite code families that are actually of interest.
In~$D = 2$ we prove a stronger statement (\Cref{thm:new_haah}), the exact analogue of Haah's classification in~\cite{haah} restricted to CSS codes but extended to hyperbolic surfaces, which requires exactness only at the middle terms of the primal and dual complexes and therefore permits codes with metachecks. These codes are homological in the strong sense of having an identical stabiliser group after a constant-depth Clifford circuit, and hence belong to the same topological phase as homological codes~\cite{bombin1}.

Relating non-CSS stabiliser codes to CSS codes by symplectic doubling~\cite{concat_double}, we further bound the parameters of topological stabiliser codes on hyperbolic surfaces (\Cref{thm:doubling}): any such family obeys
\begin{equation}
	k d^2 \le O\left( n \log^2(k)\right).
\end{equation}
Quantitatively, the consequence on a surface is that at constant rate~$k = \Theta(n)$, equivariance forces~$d = O(\log n)$, where mere locality in the same geometry permits~$d = \Theta(n)$.
The symmetry assumption therefore enforces an exponential decrease in distance.

We stress that this parameter constraint is specific to surfaces.
In higher dimensions the structural result still holds, but \Cref{eq:delfosse} does not, and hyperbolic manifolds are a known source of homological codes with better parameters~\cite{guth,4dhypBL,hayata,upcoming}.

Stated the other way around, equivariance is a strongly constraining property of local codes on hyperbolic surfaces, in contrast to the Euclidean case, in which it imposes no restriction on asymptotic scaling beyond those already imposed by geometric locality itself.

Beyond this, we demonstrate that topological non-CSS stabiliser codes on hyperbolic surfaces are also homological, in the relatively weaker sense that four copies of the code (or two copies for qubit codes) can be made equivalent to copies of a homological code under the same assumptions (\Cref{thm:full}). We show this by relating copies of a code to copies of its symplectic double, which are subject to the CSS classification described above, through a constant-depth Clifford circuit.

Finally, the equivalence runs backwards.
Reading the construction in reverse gives a procedure for building equivariant hyperbolic CSS codes with growing distance, roughly analogous to the construction of bivariate bicycle codes~\cite{bb}: 
one chooses a charge module, forms the homological code with coefficients in it, and strips contractible summands by an elimination procedure (\Cref{a:construction}).
We give an example of a weight-$8$ CSS code with design rate~$1/3$ and increasing distance on finite quotients, which was constructed using the procedure outlined in \Cref{a:construction}.

\subsection{Methods}
The programme of classifying equivariant codes reduces essentially to a few mathematical facts with a complementary physical interpretation, and we will remind the reader throughout the paper.
More precisely, the classification is based on three pieces of homological algebra.

The first is that an equivariant operator space is a \emph{free module}.
Over~$R = \mathbb{F}_p[\Gamma]$ for~$\Gamma$ a group, a finite-rank free module is nothing more than finitely many unit cells or templates repeated under~$\Gamma$, and an~$R$-valued matrix between two such modules is a check matrix whose entries record the finite pattern each template applies.
When~$\Gamma = \mathbb{Z}^2$ this is essentially the formalism employed by Haah \cite{haah2}.

The second is the notion of a \emph{resolution}.
Associating~$Z$ stabiliser generator labels,~$Z$ physical operators and virtual~$X$ excitations with consecutive terms~$F_{i+1} \to F_i \to F_{i-1}$ of a complex of free modules, the space of finitely supported~$Z$ logical representatives is~$\ker d_i / \im d_{i+1}$, so the requirement of topological order, that every finitely supported~$Z$ operator commuting with the stabilisers is itself a stabiliser, is equivalent to exactness at~$F_i$, the degree of physical operators on qudits.

A complex exact everywhere except at its final term~$F_0$ is a resolution of
\begin{equation}
	M := \coker d_1 = F_0 / \im d_1,
\end{equation}
the module of \emph{topological charges}: 
classes of excitations modulo those creatable by a finitely supported operator.
Such infinite complexes correspond to a trivial codespace by construction, and codes with logical qudits arise from them by reduction to finite quotients of~$\Gamma$, exactly as a finite toric code arises from the infinite one, by factoring out two non-parallel translations~\cite{hyperbolicBT}.

The third is \emph{the uniqueness of projective resolutions}, and it is the main tool we use.
Any two projective resolutions of isomorphic modules are chain homotopy equivalent, and chain homotopic maps agree on homology.
Since homology is the logical structure of the code, two equivariant codes resolving the same charge module have isomorphic logical groups.
The cellular chain complex underlying a homological code resolves the trivial module~$\mathbb{F}_p$. 
Consequently,~$m$ copies of a homological code resolve the trivial module~$\mathbb{F}_p^m$. 
Since any finite-dimensional charge module becomes trivial under a suitable coarse-graining, the classification question ``is this code secretly~$m$ copies of a homological code?'' reduces to the question ``is its charge module~$m$-dimensional as an~$\mathbb{F}_p$-vector space?''.

Physically, this is a statement about the mobility of excitations.
In the Euclidean case, if~$1 - x^L \in \im d_1$ for a generator~$x$, then a finitely supported operator transports an excitation by~$L$ sites, so the two ends of that string represent the same charge.
If this holds in every direction, every excitation can be transported to a representative inside one finite cell, and there are only finitely many charges.
Conversely, translating an excitation induces a well-defined action on its charge class, since translations preserve the set of excitations created by finitely supported operators. 
If~$M$ is finite-dimensional over~$\mathbb{F}_p$, it contains only finitely many charges. 
Hence, repeatedly transporting an excitation in any given direction must eventually return it to its original charge class. 
By definition, the difference between the original and transported excitations can therefore be created by a finitely supported operator. 
Concatenating translates of this operator yields a string operator transporting the charge arbitrarily far in that direction.
Finitely many charges, free mobility and string-like logical operators are therefore three descriptions of the same situation in Euclidean space.

On the other hand, immobile charges correspond to infinite-dimensional~$M$, since excitations at different locations must then represent distinct charges.
The canonical failure is the fractal liquid code~\cite{fractal2, fractal}, for which charges keep branching forever without ever producing a pure string, and every individual excitation represents its own charge class.
We will discuss this example in more detail in \Cref{sec:examples1b}.
Read in this light, our main theorem can be interpreted as follows: 
\emph{a complex whose length is at least the ambient dimension, and which is exact in both the primal and the dual direction, cannot host immobile charges.}
Known fracton codes evade the classification by a mismatch of exactly this kind: the fractal liquid code is defined on an exact sequence too short to be a cellulation of~$\mathbb{R}^2$ and Haah's code~\cite{cubic} with one term too few for~$\mathbb{R}^3$.

Non-commutativity destroys this picture, and identifying the resulting obstruction is the first contribution of this paper.
On~$\mathbb{Z}^D\cong\langle x_1,\ldots,x_D \mid [x_i,x_j]=e\rangle$ a pair of excitations separated by a generator~$x_i$ remain separated by~$x_i$ under every translation, so charges may be enumerated one generator at a time.
On a hyperbolic lattice,~$g a^L g^{-1} \ne a^L$, so ``separated by a generator'' is not an equivariant statement (see~\Cref{fig:charge-translation}). Therefore, knowing that one charge admits string transport says nothing about its translates.
We show that this is the main obstruction to generalising the methodology of~\cite{li}. 

This is \Cref{thm:main}, which we prove not for hyperbolic groups specifically but for any~${\mathbb{F}_p}$-Poincar\'e duality group of dimension~$D$, which, roughly speaking, is a group whose homology and cohomology are related as for a manifold.
We will denote the set of these groups by~$\operatorname{PD}_D^{p}$.
The relevance is that the fundamental group of any closed, connected, aspherical manifold is such a group, so hyperbolic manifolds and~$\mathbb{Z}^D$ are special cases.
Transporting charges is complicated in non-Euclidean spaces, so we instead find a global reason ensuring that~$M$ must be finite, as done in \cite{li}. 
Crucially, while previous approaches relied on properties of commutative algebra, we use Poincar\'e duality to extend the classification to non-commuting symmetries, relating functions on~$M$ to~$\Gamma$-invariant tensors.

\begin{figure}[htb]
    \centering
    \includegraphics[width=0.8\linewidth]{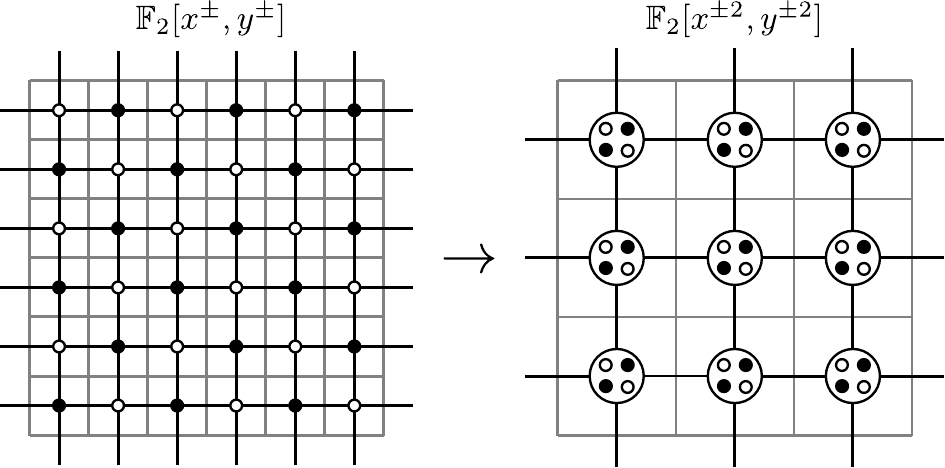}
    \caption{Illustration showing how the existence of a particular bounded rescaling of a lattice in Euclidean space can imply a bound on the number of charges. We consider the example of Wen's lattice model \cite{wen}. On the left hand side two charge classes are represented by black and white excitations at vertices. While the lattice itself is translation-invariant, translating an excitation while keeping the lattice fixed can change the class it represents. In particular, an excitation representing the white charge dragged one lattice site in any direction will represent the black charge and vice-versa. Conversely, an excitation translated two lattice sites in any direction will represent the same charge. Rescaling the lattice such that translations~$x^{\pm2}$ and~$y^{\pm2}$ are viewed as nearest neighbour translations gives us~$4$-dimensional subspace of excitations at each site, as shown on the right hand side. Crucially, under this rescaling the charge module~$M$ becomes translation-invariant under the reduced symmetry group illustrated on the right. Equivalently, every charge class must be represented by an excitation at a single rescaled lattice site. In particular, using the standard basis for the set of black and white charges~$\{b,w\}$ with~$M=\Span_{\mathbb{F}_2}\{b,w\}$, there exists a representation~$\rho: \mathbb{Z}^2 \to GL(M)$ such that for~$z\in \{x,y\}$ we have~$\rho(z)\left[\begin{smallmatrix}
        1 \\ 0
    \end{smallmatrix}\right]=\left[\begin{smallmatrix}
        0 \\ 1
    \end{smallmatrix}\right]$ and~$\rho(z)\left[\begin{smallmatrix}
        0 \\ 1
    \end{smallmatrix}\right]=\left[\begin{smallmatrix}
        1 \\ 0
    \end{smallmatrix}\right]$. It follows that~$\rho(z)=\left[\begin{smallmatrix}
        0 &1 \\ 1& 0
    \end{smallmatrix}\right]$ and~$M$ is not translation-invariant. However, under rescaling, we restrict to~$\rho(z^2)=\rho(z)^2=\left[\begin{smallmatrix}
        1 &0 \\ 0 & 1
    \end{smallmatrix}\right]$, in which case~$M$ becomes translation-invariant.}
    \label{fig:coarse}
\end{figure}

In Euclidean space, we can show there must be a finite number of charges by rescaling the lattice such that every charge has a representative at a single site. When this rescaled site contains a finite number of the original lattice sites there can only be finitely many charges. Equivalently, we wish to make the charge module~$M$ translation-invariant under a finite rescaling. An illustration of this is given in \Cref{fig:coarse}.
Hyperbolic space lacks a notion of rescaling a lattice, due to curvature fixing a geometric scale. Instead, we restrict to the kernel~$\Gamma_0$ of the finite-dimensional representation~$\Gamma \to GL(M)$, a finite-index subgroup acting trivially on charges, which decouples the homological code with coefficients in~$M$ into~$\dim_{\mathbb{F}_p} M$ independent copies.
This is exactly equivalent to the lattice rescaling described above in the Euclidean case. In particular, the charge module~$M$ may not be translation-invariant in general, however, if we can rescale the lattice (analogously, coarse-grain the symmetry group) to act trivially on~$M$, we force it to be translation-invariant, as illustrated in \Cref{fig:coarse}, and the result follows.
The remainder of the argument is the promotion of chain homotopy equivalence, which equates logical structures, first to a chain isomorphism, which equates stabiliser groups, and then to a circuit.
For the first step we use a corollary of Schanuel's lemma, obtaining the desired isomorphism as a product of shears and reflections (\Cref{lem:iso}); because a shear is literally a controlled-$X$ pattern, this construction compiles directly into a local Clifford circuit of constant depth (\Cref{thm:circuit}), which the non-constructive argument of~\cite{li} does not provide even in the Euclidean setting.\footnote{While writing this manuscript, an independent work~\cite[Appendix C]{he} appeared which obtains the Euclidean case of this last point by the same isomorphism and shear decomposition.}

To obtain \Cref{thm:new_haah}, the extension of Haah's classification to hyperbolic surfaces for CSS codes, we must demonstrate the stabiliser group can be obtained as the image of an injective stabiliser map taking stabiliser generator labels to physical qudit operators (the boundary map~$d_{i+1}:F_{i+1}\to F_i$ in the complex given above). Crucially, this must be a map between free modules and the chain complex may have a stabiliser map which is not injective as given.
Where~\cite{haah} appeals to Hilbert's syzygy theorem and Quillen--Suslin to find an injective map with the required image acting on a free module of stabiliser generator labels, we instead show the existence of such a map up to the addition of product-state ancillas using a known case of the Farrell--Jones conjecture~\cite{k-theory}.

\paragraph{A note on reading this paper.}
Much of the paper is devoted to background material and worked examples. 
The main argument is algebraic and requires no prior knowledge of hyperbolic geometry.
The main theorem and its proof occupy a single section and an appendix, and nothing downstream depends on the details of that proof.
The three ideas sketched above are developed from scratch in \Cref{sec:def}, and the intuition behind the classification is built up in \Cref{sec:examples1} entirely through Euclidean examples: a modified 2D repetition code that decouples into two copies of the standard one, and the fractal liquid code, which does not, requiring no hyperbolic geometry whatsoever.
\Cref{sec:hyp} then works two hyperbolic examples in full: hyperbolic colour codes, where our construction reproduces and unifies three previously separate accounts of unfolding, as a map between stabilisers~\cite{kubica}, as a map between charges~\cite{bhagoji}, and as concatenation with the~$[[4,2,2]]$ code~\cite{terhal}, and a code which is not transparently homological, for which we construct the equivalence explicitly.

\subsection{Main contributions}

We present an approach towards classifying equivariant codes, the generalisation of translation-invariant codes to potentially non-Abelian groups, via resolutions of free modules. 
While translation-invariant codes are also equivariant codes (see \Cref{sec:def}) we will often refer to~$\mathbb{Z}^D$-equivariant codes as translation-invariant for narrative consistency and differentiation.

We identify the main obstruction towards generalising the methodology of~\cite{li} to symmetries of non-Euclidean manifolds: 
proving that there can be only finitely many topological charges for the family of codes considered, even where the symmetry group is non-Abelian, which we resolve in \Cref{thm:main}.

Outside a quantum coding context, \Cref{thm:main} is a result about resolutions of modules over group algebras of Poincaré duality groups. A Poincaré duality group, which we will define in due course, is a group whose homology and cohomology are related as for a manifold, under Poincaré duality.

\begin{restatable}{theorem}{main}\label{thm:main}
    Let~$\Gamma\in \operatorname{PD}^p_D$ be an~${\mathbb{F}_p}$-Poincaré duality group of dimension~$D$ with~$R={\mathbb{F}_p}[\Gamma]$. Let~$M$ be a right~$R$-module with a resolution
    \begin{equation}
        0 \to F_\bullet  \to M\to 0
    \end{equation}
    for
    \begin{equation}
        F_\bullet =F_D\xrightarrow{d_D} F_{D-1}\xrightarrow{d_{D-1}}\cdots \xrightarrow{d_{2}} F_1 \xrightarrow{d_1} F_0
    \end{equation}
    where each~$F_i$ is a finitely generated projective right~$R$-module. Suppose the dual complex
    \begin{equation}
        F^\bullet=0\to F^0 \xrightarrow{d_1^\dagger} F^1 \to \cdots \to F^D
    \end{equation}
    over left~$R$-modules
    \begin{equation}
        F^i=\Hom_R(F_i,R)
    \end{equation}
    is exact everywhere except possibly at~$F^D$, with dual maps
    \begin{equation}
        d_i^\dagger:F^{i-1}\to F^i
    \end{equation}
    given by
    \begin{equation}
        d_i^\dagger(\varphi)=\varphi\circ d_i
    \end{equation}
    for all~$\varphi\in F^{i-1}$. Then, the dimension of~$M$ as an~$\mathbb{F}_p$-vector space is finite, i.e.,
    \begin{equation}
        \dim_{{\mathbb{F}_p}} M <\infty.
    \end{equation}
\end{restatable}

The relevance for our purposes comes from the fact that any fundamental group of a closed, connected, manifold with non-positive curvature is a Poincaré duality group. 

\begin{corollary}\label{cor:one}
    Let~$\Gamma=\pi_1(X)$ for a closed, connected, aspherical~$D$-manifold~$X$. For~$p$ a prime, any~$p$-dimensional qudit CSS code defined on a sequence of finite-rank free~$\mathbb{F}_p[\Gamma]$-modules satisfying the other assumptions of \Cref{thm:main} is logically equivalent under suitable coarse-graining~$\Gamma_0\lhd \Gamma$ to finitely many copies of the homological code defined on the cellular chain complex
    \begin{equation}
        C_D \xrightarrow{\partial_D}\cdots \xrightarrow{\partial_1} C_0
    \end{equation}
    associated with the cellulation of the universal cover~$\widetilde{X}$ with deck group~$\Gamma_0$.

    Furthermore, the same is true for finite quotients with respect to any~$\Gamma_i\lhd \Gamma_0$.
\end{corollary}

Quantum CSS codes defined on finite quotients of such complexes correspond to~$p$-dimensional qudit codes with constraints (i.e., stabiliser groups, metacheck groups, etc) being~$\Gamma$-invariant, with formal objects (i.e., operators, stabiliser generator labels, virtual excitations, etc) generated by a finite number of orbits under~$\Gamma$. These correspond to equivariant codes defined on cellulations with symmetry~$\Gamma$. Hence, where we say two codes are logically equivalent, we mean they are described by chain complexes with isomorphic homology at the degree of physical operators.

Since the objects of such a code are generated by~$\Gamma$-orbits for some infinite group~$\Gamma$, we are defining an infinite number of `stabiliser' generators on an infinite system of qudits. Furthermore, the exactness condition means that the sequences will have trivial (co)homology, meaning these `codes' will have no finitely supported logical operators. Hence, while we refer to these objects as codes, they will define a trivial codespace and are better understood in terms of an infinite,~$\Gamma$-invariant group of Pauli operators, which becomes a stabiliser group defining a non-trivial code on a finite number of qudits under reduction to a finite quotient. To make this distinction clear we will denote such an infinite `formal' stabiliser group~$\widetilde{\mathcal{S}}$, in analogy to the notation for the universal cover~$\widetilde{X}$. Where there exists a presentation of this group with CSS generators we call it a CSS group.

Analogously to~\cite{haah,li} we extend this logical equivalence to \emph{Hamiltonian equivalence} (see \Cref{def:equiv}), demonstrating that, under coarse-graining and the addition of product-state ancillas, a local Clifford circuit identifies the formal stabiliser groups of the two codes. We then explicitly demonstrate, as was shown in~\cite{haah} for the 2D Euclidean case, that there exists a constant-depth local Clifford circuit implementing this transformation.
\begin{restatable}{theorem}{depth}\label{thm:equiv}
    Let~$\Gamma=\pi_1(X)$ for a closed, connected, aspherical~$D$-manifold~$X$ with~$R={\mathbb{F}_p}[\Gamma]$ for~$p$ prime. Let~$F_\bullet$ be a resolution of an~$R$-module~$M$ by finite-rank free right~$R$-modules
    \begin{equation}
        F_\bullet = F_D \xrightarrow{d_D} \cdots \xrightarrow{d_1} F_0
    \end{equation}
    with dual complex
    \begin{equation}
        F^\bullet = 0 \to F^0 \xrightarrow{d_1^\dagger} \cdots \xrightarrow{d_D^\dagger} F^D 
    \end{equation}
    exact everywhere except possibly~$F^D$. Then the CSS code obtained from the chain complex
    \begin{equation}
        F_{i+1} \xrightarrow{d_{i+1}} F_i \xrightarrow{d_i} F_{i-1}
    \end{equation}
    for~$1\leq i <D$ has an identical formal stabiliser group to finitely many copies of a CSS code obtained from the cellular chain complex
    \begin{equation}
        C_{i+1} \to C_i \to C_{i-1}
    \end{equation}
    associated with the lift of some tiling of~$X$ to the universal cover~$\widetilde{X}$, up to coarse-graining of the symmetry group~$\Gamma_0\leq \Gamma$, the addition of product-state ancillas, and a constant-depth local Clifford circuit.

    Furthermore, the same statement is true for any finite quotients of these codes with respect to some~$\Gamma_i \lhd \Gamma_0$.
\end{restatable}

Significantly, every CSS code obtained from such a sequence~$C_\bullet$, or any finite quotient thereof, is a homological code.

We can also prove a stronger statement than \Cref{thm:equiv} for equivariant hyperbolic codes in~\mbox{$D=2$}, the exact analogue to Haah's equivalence result \Cref{thm:haah} from \cite{haah} restricted to CSS codes, but extended to hyperbolic surfaces.

\begin{restatable}{theorem}{haah}\label{thm:new_haah}
    Let~$\Gamma=\pi_1(X)$ for~$X$ a closed, connected, aspherical surface. For~$\widetilde{\mathcal{S}}$ an infinite CSS group, with generator action up to phase obtained by the translation of finitely many orbits of operators under~$\Gamma$, acting on~$q\geq 0$ free~$\Gamma$-orbits of qudits of prime dimension~$p$, suppose that
    \begin{enumerate}
        \item (Translation invariance) if~$P\in \widetilde{\mathcal{S}}$, then~$\omega P\gamma \in \widetilde{\mathcal{S}}$ for each~$\gamma\in \Gamma$, and
        \item (Topological order) if a finitely supported generalised Pauli operator~$P$ commutes with every operator of~$\widetilde{\mathcal{S}}$, then~$\omega P\in \widetilde{\mathcal{S}}$ for~$\omega \in \mathbb{C}$.
    \end{enumerate}
    Then, there exists a Clifford circuit of finite depth that maps~$\widetilde{\mathcal{S}}\oplus \widetilde{\mathcal{Z}}$ into a direct sum~$\widetilde{\mathcal{H}}^{\oplus n}\oplus \widetilde{\mathcal{Z}}^\prime$ for some~$n \geq 0$ where~$\widetilde{\mathcal{H}}$ is the formal stabiliser group for the infinite homological code defined on a tiling of~$\widetilde{X}$ lifted from~$X$ by~$\Gamma$, and~$\widetilde{\mathcal{Z}},\widetilde{\mathcal{Z}}^\prime$ are trivial formal stabiliser groups fixing product-state ancillas.
    
    Here the circuit is invariant with respect to the action of a subgroup $\Gamma_0\leq \Gamma$ of the full symmetry group with finite index.

    Furthermore, the same statement is true for any finite quotients of these codes with respect to some~$\Gamma_i \lhd \Gamma_0$.
\end{restatable}

Specifically, this allows us to drop the assumption that there are no metachecks, requiring exactness only at the middle terms of the primal and dual CSS chain complexes. We intentionally frame the equivalence statement as it is presented in \cite{haah} for comparison, although we note that this captures the same notion of equivalence guaranteed by \Cref{thm:equiv}, which we call \emph{strong Hamiltonian equivalence}. The choice of terminology and the relationship between these presentations is clarified at the end of \Cref{sec:haah}.

Furthermore, by relating non-CSS stabiliser codes to CSS codes by a process called symplectic doubling~\cite{concat_double, double}, we are able to bound the parameters of topological stabiliser codes on hyperbolic surfaces, the exact generalisation of the code family classified by Haah in \cite{haah} to hyperbolic space.

\begin{restatable}{theorem}{doubling}\label{thm:doubling}
    Let~$\Gamma=\pi_1(X)$ for~$X$ a closed, connected, aspherical surface. For~$\widetilde{\mathcal{S}}$ a formal stabiliser group, with generator action up to phase obtained by the translation of finitely many orbits of operators under~$\Gamma$, acting on~$q\geq 0$ free~$\Gamma$-orbits of~$q\geq 1$ qudits of prime dimension~$p$, suppose that
    \begin{enumerate}
        \item (Frustration free) if~$\omega I\in \widetilde{\mathcal{S}}$ for~$\omega\in \mathbb{C}$ then~$\omega=1$,
        \item (Translation invariance up to a phase) if~$P\in \widetilde{\mathcal{S}}$, then~$\omega P\gamma \in \widetilde{\mathcal{S}}$ for some~$p$-th root of unity~$\omega\in \mathbb{C}$ for each~$\gamma\in \Gamma$, and
        \item (Topological order) if a finitely supported generalised Pauli operator~$P$ commutes with every operator of~$\widetilde{\mathcal{S}}$, then~$\lambda P\in \widetilde{\mathcal{S}}$ for some~$\lambda \in \mathbb{C}$.
    \end{enumerate}
    Then there is a finite-index subgroup~$\Gamma_0 \leq \Gamma$ and a constant~$C$ independent of~$i$ such that, for every finite-index normal subgroup~$\Gamma_i\lhd \Gamma_0$, the associated quotient code with finite stabiliser group~$\mathcal{S}^{[i]}$ and parameters~$[[n_i,k_i,d_i]]$ satisfies
    \begin{equation}
        k_id_i^2\leq Cn_i\log^2(2k_i)
    \end{equation}
    whenever~$k_i\geq 1$.
\end{restatable}

While we are unable to establish equivalence between a single copy of such a code and copies of a related homological code, we demonstrate that equivalence for either two or four copies of such a code, depending on the dimension of qudits, through a constant-depth Clifford circuit mapping those copies to symplectic doubles, which are themselves equivalent to homological codes by \Cref{thm:new_haah}.

\begin{restatable}{theorem}{full}\label{thm:full}
    Let~$\Gamma=\pi_1(X)$ for~$X$ a closed, connected, aspherical surface. For~$\widetilde{\mathcal{S}}$ a formal stabiliser group, with generator action up to phase obtained by the translation of finitely many orbits of operators under~$\Gamma$, acting on~$q\geq 0$ free~$\Gamma$-orbits of qudits of prime dimension~$p$, suppose that
    \begin{enumerate}
        \item (Frustration free) if~$\omega I\in \widetilde{\mathcal{S}}$ for~$\omega\in \mathbb{C}$ then~$\omega=1$,
        \item (Translation invariance up to a phase) if~$P\in \widetilde{\mathcal{S}}$, then~$\omega P\gamma \in \widetilde{\mathcal{S}}$ for some~$p$-th root of unity~$\omega\in \mathbb{C}$ for each~$\gamma\in \Gamma$, and
        \item (Topological order) if a finitely supported generalised Pauli operator~$P$ commutes with every operator of~$\widetilde{\mathcal{S}}$, then~$\lambda P\in \widetilde{\mathcal{S}}$ for some~$\lambda \in \mathbb{C}$.
    \end{enumerate}
    Take~$w=4$ for~$p\equiv 3 \mod 4$ and~$w=2$ otherwise. Then there exists a Clifford circuit of finite depth that maps~$\widetilde{\mathcal{S}}^{\oplus w} \oplus \widetilde{\mathcal{Z}}$ into a direct sum~$ \widetilde{\mathcal{H}}^{\oplus n} \oplus \widetilde{Z}^\prime$ for some~$n\geq 0$ where~$\widetilde{\mathcal{H}}$ is the formal stabilizer group for the infinite homological code defined on a tiling of~$\widetilde{X}$ lifted from~$X$ by~$\Gamma$, and~$\widetilde{\mathcal{Z}},\widetilde{\mathcal{Z}}^\prime$ are trivial formal stabiliser groups fixing product-state ancillas.

    Here, if we only require stabilizer groups equal up to phase, the circuit can be chosen invariant with respect to the action of a subgroup $\Gamma_0\leq \Gamma$ of the full symmetry group with finite index.

    Furthermore, the same statement is true for any finite quotients of these codes with respect to some~$\Gamma_i \lhd \Gamma_0$.
\end{restatable}

Finally, in \Cref{a:construction} we demonstrate how one may construct families of equivariant hyperbolic codes with increasing distance using the principles developed in this paper. 
The example given in \Cref{sec:hyp2}, which we construct using this method, is, to the best of our knowledge, the first example of a family of equivariant codes with growing distance on hyperbolic surfaces beyond the usual homological and colour codes.

\subsection{Structure of the paper}
In \Cref{sec:def} we introduce key concepts which will be of fundamental importance to every section which follows.
In \Cref{sec:review} we review the classification of translation-invariant codes in Euclidean geometry via sequences of modules. 
In \Cref{sec:haah} we review the construction given in~\cite{haah}. 
In \Cref{sec:segue} we show how this may be understood in terms of resolutions of topological charge modules. 
In \Cref{sec:li} we review the construction given in~\cite{li}.

In \Cref{sec:examples1} we consider a number of translation-invariant classical codes to demonstrate their equivalence and when the classification fails. In \Cref{sec:examples1a} we compare the 2D Euclidean repetition code (i.e., the ferromagnetic Ising model) with a modified version and demonstrate the modified version is equivalent to two copies of the standard 2D repetition code up to adding ancillas and coarse-graining. In \Cref{sec:examples1b} we investigate the fractal liquid code of~\cite{fractal2, fractal} as a canonical example of a translation-invariant code which is inequivalent to copies of codes defined on cellular chain complexes. 
In \Cref{sec:examples1c} we develop the perspective of classifying equivariant codes as identifying the mobility of topological charges using these examples. 
In \Cref{sec:examples1d} we consider the 2D repetition code on a hyperbolic lattice and demonstrate how the intuition we develop for the Euclidean case fails.

In \Cref{sec:main} we classify equivariant hyperbolic CSS codes defined on exact sequences. In \Cref{sec:main_a} we prove Hamiltonian equivalence using a constant-depth circuit. In \Cref{sec:main_haah}, we extend the classification to codes on surfaces with metachecks. In \Cref{sec:main_obstruction} we discuss the obstruction to extending this result to non-CSS stabiliser codes. In \Cref{sec:finite} we demonstrate how the classification descends to finite instances. In \Cref{sec:parameters} we show how to obtain parameter constraints on equivariant non-CSS codes using symplectic doubling. In \Cref{sec:doubled_equiv} we show how to establish equivalence for copies of equivariant non-CSS codes using the same principles. In \Cref{sec:general} we extend the arguments used to more general symmetries, beyond fundamental groups of manifolds.

In \Cref{sec:hyp} we consider examples of equivariant hyperbolic codes. In \Cref{sec:hyp1} we explore the equivalence of hyperbolic colour codes to copies of homological codes. In \Cref{sec:hyp2} we work through an example of equivalence following the construction used in \Cref{sec:main}, explicitly demonstrating equivalence for a novel code which is not transparently `homological'.

In \Cref{a:construction} we describe a procedure for constructing equivariant hyperbolic CSS codes, roughly analogous to bivariate bicycle codes~\cite{bb}, with growing distance.

\section{Definitions}\label{sec:def}

A few concepts will be of central importance throughout this paper.

\begin{definition}[\textbf{Sequence}]
    A \emph{sequence}~$(F_\bullet,d_\bullet)$ is an indexed collection of modules~$F_i$ and homomorphisms~$d_i:F_i \to F_{i-1}$ called boundary maps or differentials. 
\end{definition}

A sequence~$(F_\bullet,d_\bullet)$ may be written as
\begin{equation}
    \cdots \to F_{i+1}\xrightarrow{d_{i+1}} F_i \xrightarrow{d_i} F_{i-1} \to \cdots
\end{equation}
and is often referred to as simply~$F_\bullet$ where the relevant maps are given as above. We call the index~$i$ the \emph{degree}.

\begin{definition}[\textbf{Chain complex}]
    A \emph{chain complex} is a sequence~$(F_\bullet,d_\bullet)$ satisfying~$d_id_{i+1}=0$ for all~$i$.
\end{definition}

Equivalently, a chain complex is a sequence satisfying~$\im d_{i+1}\subseteq \ker d_i$.

\begin{definition}[\textbf{Cochain complex}]
    Given a chain complex~$(F_\bullet,d_\bullet)$ of~$R$-modules the associated \emph{cochain complex}~$(F^\bullet, d_\bullet^\dagger)$ is the dual sequence given by
    \begin{equation}
        \cdots \to F^{i-1} \xrightarrow{d_i^\dagger} F^i \xrightarrow{d_{i+1}^\dagger} F^{i+1} \to \dots
    \end{equation}
    with
    \begin{equation}
        F^i:=\Hom_R(F_i,R)
    \end{equation}
    and coboundary maps~$d_{i}^\dagger:F^{i-1}\to F^{i}$ given by the dual maps~$d^\dagger_{i}(\varphi)=\varphi \circ d_i$ for all~$\varphi\in F^{i-1}$.
\end{definition}
A cochain complex can easily be seen to satisfy the associated condition~$d^\dagger_{i+1}d_i^\dagger=0$. The choice to denote cochain maps using adjoint notation will be justified later. Even where an~$R$-linear map~$\psi:A \to B$ is not a boundary map of a sequence, we will take~$\psi^\dagger$ to denote the map~$\psi^\dagger:\Hom_R(B, R) \to \Hom_R(A,R)$ satisfying~$\psi^\dagger(\varphi)=\varphi \circ \psi$.

CSS codes can be understood in terms of chain complexes of the form
\begin{equation}
    F_{2}\xrightarrow{d_{2}} F_1 \xrightarrow{d_1} F_{0}
\end{equation}
where we associate~$Z$ stabiliser generator labels with~$F_2$, generalised~$Z$ Paulis with~$F_1$, and virtual~$X$ excitations with~$F_0$. We stress that~$F_2$ is the space of \emph{labels} of stabiliser generators, not of the corresponding operators and that~$F_0$ is the space of \emph{virtual} excitations, since not every element of~$F_0$ is physical. For now, we will consider the~$F_i$ to be finite~$\mathbb{F}_p$-vector spaces (i.e.,~$\mathbb{F}_p$-modules). In this view, we associate a distinguished basis of~$F_1$ with single qudit~$Z$ operators. Elements of~$F_1$ then correspond to generalised~$Z$ operators, with coefficients giving the exponent of the qudit~$Z$ operator on the associated qudit. The maps~$d_2$ and~$d_1$ uniquely specify the stabiliser groups, with~$d_2$ taking~$Z$ stabiliser generator labels to the associated~$Z$ operators and~$d_1$ taking~$Z$ Pauli operators to the excitations they produce under~$X$ stabilisers. In particular, where the maps~$d_2$ and~$d_1$ are matrices,~$d_2$ and~$d_1^\dagger$ correspond to the stabiliser generator matrices~$H_Z$ and~$H_X$ respectively. The chain complex condition is satisfied if and only if the stabilisers commute since
\begin{equation}
    d_1d_2=0 \iff H_X^\top H_Z=0.
\end{equation}
The cochain complex associated with a CSS code inverts the role of~$Z$ and~$X$ w.r.t.\ the chain complex, i.e., we associate~$X$ stabiliser generator labels with~$F^0$, generalised~$X$ operators with~$F^1$, and virtual~$Z$ excitations with~$F^2$.

\begin{definition}[\textbf{Exact sequence}]
    A chain complex~$(F_\bullet,d_\bullet)$ is \emph{exact} or an \emph{exact sequence} where
    \begin{equation}
        \im d_{i+1} = \ker d_{i}
    \end{equation}
    for all~$i$.
\end{definition}
Equivalently, an exact sequence is a chain complex with trivial homology.

\begin{definition}[\textbf{Homology}]
    The \emph{homology} of a chain complex~$(F_\bullet,d_\bullet)$ is a set of Abelian groups,
    \begin{equation}
        H_i(F_\bullet):=\ker d_i/\im d_{i+1}.
    \end{equation}
\end{definition}
Homology measures the failure of a chain complex to be exact. We define cohomology analogously for cochain complexes.

\begin{definition}[\textbf{Cohomology}]
    The \emph{cohomology} of a cochain complex~$(F^\bullet,d^\dagger_\bullet)$ is a set of Abelian groups,
    \begin{equation}
        H^i(F^\bullet):=\ker d_{i+1}^\dagger/\im d_{i}^\dagger.
    \end{equation}
\end{definition}
Returning to the CSS picture, the middle homology and cohomology of the CSS code's chain and cochain complexes,~$H_1(F_\bullet)$ and~$H^1(F^\bullet)$ respectively, are groups of equivalence classes of~$Z/X$ Pauli operators which don't produce~$X/Z$ syndromes up to the action of~$Z/X$ stabilisers. Hence, their elements correspond to the~$Z/X$ logical operators of the code.

Beyond the standard vector space CSS picture, Haah showed that translation-invariant codes can be understood as sequences of finite-rank free modules~\cite{haah2}. Modules can be viewed as vector spaces equipped with a natural group action which lifts to~$\Gamma$-equivariant differentials commuting with the action of some group~$\Gamma$. We may see that this is exactly the right property to describe codes with translation-invariant stabiliser groups.

Consider a translation-invariant, finitely generated CSS code on~$p$-dimensional qudits  with~$q$ at each site of a lattice acted freely on by~$\Gamma$. We take qudits to be prime-dimensional in general.
Commuting qudit Pauli operators with trivial phase can be identified with an additive group where products become sums over~$\mathbb{F}_p$, with coefficients giving the exponent of the operator's action on the associated qudit.

Recalling the CSS chain complex
\begin{equation}
    F_2 \xrightarrow{d_2} F_1 \xrightarrow{d_1} F_0
\end{equation}
the space of finitely supported~$Z$ operators is given by
\begin{equation}
    F_1\cong R^{q},\quad R=\mathbb{F}_p[\Gamma]
\end{equation}
and the same for finitely supported~$X$ operators in~$F^1$.
Similarly,~$Z$ and~$X$ stabiliser generator labels are themselves generated by translations of finitely many labels, giving
\begin{equation}
    F_2\cong R^{f_Z},\quad F^0\cong R^{f_X}.
\end{equation}
For the stabiliser group to be translation-invariant we require
\begin{equation}
    d_2(x)\cdot r \implies \exists y\in F_2\quad\mathrm{s.t.}\quad d_2(x)\cdot r=d_2(y)
\end{equation}
for all~$x\in F_2$ and~$r\in R$, and the same for~$d_1^\dagger$ for all~$x\in F^0$. I.e., the images of~$d_2$ and~$d_1^\dagger$ must be~$R$-submodules of~$F_1$ and~$F^1$. Since these submodules are finitely generated under translation, we can choose the maps~$d_2$ and~$d_1^\dagger$ to be~$R$-linear such that
\begin{equation}
    d_2(x)\cdot r=d_2(x\cdot r).
\end{equation}
Such a map is \emph{equivariant} w.r.t.\ the group~$\Gamma$, motivating the terminology `equivariant codes' beyond the case of translation groups.
Finally, under~$F_i\cong F^i$ it follows that such equivariant codes admit a natural description by sequences of~$R$-modules of the form~$R^{f_i}$ for some~$f_i$, with~$R$-linear (i.e.,~$\Gamma$-equivariant) differentials. Modules of this form are called finite-rank free modules.

\begin{definition}[\textbf{Free modules}]
    A right~$R$-module~$M$ is \emph{free} if it has a basis~$B$ such that every~$m\in M$ has a unique expression
    \begin{equation}
        m=\sum_{b\in B}br_b,\quad r_b\in R
    \end{equation}
    with only finitely many nonzero coefficients. The same is true for a left~$R$-module with a left action.
\end{definition}

\begin{definition}[\textbf{Finitely generated modules}]
    A right~$R$-module~$M$ is \emph{finitely generated} if there are finitely many elements~$m_1,\ldots, m_s$ such that
    \begin{equation}
        M=m_1R+\cdots m_s R.
    \end{equation}
    The same is true for a left~$R$-module with a left action.
\end{definition}

\begin{proposition}
    A finitely generated free~$R$-module~$M$ satisfies
    \begin{equation}
        M\cong R^r
    \end{equation}
    for some finite~$r$.
\end{proposition}

\begin{definition}[\textbf{Finite-rank free modules}]
    A finitely generated free~$R$-module is called \emph{finite-rank free}.
\end{definition}

Where the terms of a sequence are finite-rank free~$R$-modules the boundary operators can be viewed as matrices over~$R$. This motivates the choice to denote the dual operators by~$d_i^\dagger$; where~$d_i$ is a matrix over~$R$, the dual map is given by the adjoint w.r.t.\ the involution
\begin{equation}
    r =\sum_{g\in \Gamma}a_gg \implies \overline{r}=\sum_{g\in \Gamma}a_gg^{-1}
\end{equation}
for~$r\in R$.

While we deal primarily with free modules, certain concepts are more naturally understood as properties of projective modules.

\begin{definition}[\textbf{Projective module}]
    Let~$R$ be a ring. An~$R$-module~$P$ is projective if and only if it is a direct summand of a free~$R$-module.
\end{definition}

\begin{proposition}
    Let~$R$ be a ring. Every free~$R$-module is a projective~$R$-module.
\end{proposition}

In fact, several of the main lemmas used are proven for projective modules. We state them in full generality, although they will almost always be applied to free modules.

We can also view non-CSS stabiliser codes as a chain complex of the form
\begin{equation}
    G \xrightarrow{\sigma}P \xrightarrow{\epsilon} E
\end{equation}
where we call~$G$ the module of generator labels,~$P$ the Pauli module and~$E$ the module of virtual excitations. The differential~$\sigma:G \to P$ takes stabiliser generator labels to the associated Pauli action, such that the module of stabilisers up to phase is given by~$\im \sigma$, and the differential~$\epsilon:=\sigma^\dagger \lambda$, with
\begin{equation}
    \lambda = \begin{bmatrix}
        0 & I \\
        -I & 0
    \end{bmatrix}
\end{equation}
the symplectic matrix, takes Pauli operators to the excitations they produce. This particular view originates in~\cite{haah2}; in \Cref{sec:haah} we motivate and derive this view and discuss its relationship to the CSS view introduced above.

A particularly useful variety of sequence is a resolution. When we define an equivariant code, we often demand exactness in the infinite limit, i.e., we ask that there is no homology. Physically, exactness at the degree associated with qudits ensures that every finitely supported operator commuting with stabilisers is itself a product of stabilisers. This corresponds to inaccessibility of quantum information by local operators, a requirement for topological order. 

We can think about this in terms of the qubit toric code. The toric code has string-like logical operators which correspond to non-contractible cycles and cocycles, i.e., homology and cohomology class representatives. Single qubit errors produce pairs of excitations which can propagate through the system and annihilate each other, creating a logical error. When the resulting cycle or cocycle is non-contractible it corresponds to a logical operator. If we define the same stabilisers on the infinite square~$\mathbb{Z}^2$ tiling we will have the exact same local behaviour. Crucially however, without periodic boundary conditions closed loops will always be contractible. Hence, the resulting code will have no finitely supported logical operators.

Reducing such a sequence over finite quotients of the translation group (i.e., imposing periodic boundary conditions) will yield families of codes with the same translation invariance and growing distance. 
For the toric code this is especially simple. Since no finitely supported logical operators can arise except from periodic boundaries, the distance of such a code corresponds exactly to the systole, the minimum length of any non-contractible cycle.

When a sequence
\begin{equation}
    F_\bullet = 0 \to F_D \to \cdots \to F_1 \xrightarrow{d_1} F_0
\end{equation}
is exact everywhere except possibly~$F_0$, by taking
\begin{equation}
    M:= \coker d_1 = F_0/\im d_1 = H_0(F_\bullet)
\end{equation}
we obtain an exact sequence
\begin{equation}
    F_\bullet \to M \to 0.
\end{equation}
We call~$F_\bullet$ a \emph{resolution} of~$M$.

\begin{definition}[\textbf{Resolutions}]
    Let~$R$ be a ring and~$M$ an~$R$-module. 
    A \emph{resolution of~$M$},
    \begin{equation}
        0\to F_D \xrightarrow{d_D} \cdots \xrightarrow{d_1} F_0 \xrightarrow{\varepsilon} M \to 0
    \end{equation}
    is an exact sequence of~$R$-modules consisting of a chain complex~$F_\bullet$ exact everywhere except~$F_0$, together with a surjective~$R$-linear map
    \begin{equation}
        \varepsilon:F_0\to M
    \end{equation}
    such that
    \begin{equation}
        \im d_1 = \ker \varepsilon.
    \end{equation}
    We call~$\varepsilon$ the augmentation map of the resolution. 
    A resolution is \emph{free} when every~$F_i$ is a free~$R$-module. 
    A resolution is \emph{finite} when every~$F_i$ is a finitely generated~$R$-module.
    A resolution is \emph{projective} when every~$F_i$ is a projective~$R$-module.
\end{definition}

The theory of resolutions is an extremely powerful tool in homological algebra due to the uniqueness of projective resolutions. Given a free~$R$-module~$M$, any free resolution of~$M$ is \emph{homotopy equivalent} to any other free resolution of~$M$. This means that sequences which resolve the same~$R$-module have isomorphic homologies. In fact, we can prove a stronger fact, that resolutions of isomorphic~$R$-modules are homotopy equivalent.

\begin{definition}[\textbf{Chain map}]
    Let~$R$ be a ring and~$(F_\bullet,d),(F_\bullet^\prime,d^\prime)$ sequences of~$R$-modules. A \emph{chain map}~\mbox{$\Phi:F_\bullet \to F_\bullet^\prime$} is a collection of~$R$-module homomorphisms
    \begin{equation}
        \Phi_i: F_i \to F_i^\prime
    \end{equation}
    such that
    \begin{equation}
        d_i^\prime \circ \Phi_i=\Phi_{i-1}\circ d_i.
    \end{equation}
\end{definition}

A chain map is a homomorphism of chain complexes, a collection of homomorphisms on terms which commute with their differential maps. In the context of CSS codes, a chain map is a map from one CSS code to another which takes stabilisers to stabilisers and operators which produce no syndrome to other operators which produce no syndrome.

\begin{definition}[\textbf{Chain homotopy}]
    Let~$R$ be a ring and~$(F_\bullet,d),(F_\bullet^\prime,d^\prime)$ sequences of~$R$-modules. Given two chain maps~$\Phi,\Psi:F_\bullet \to F_\bullet^\prime$, a \emph{chain homotopy}~$h$ from~$\Phi$ to~$\Psi$ is a collection of~$R$-module homomorphisms
    \begin{equation}
        h_i:F_i \to F_{i+1}^\prime
    \end{equation}
    such that
    \begin{equation}
        d_{i+1}^\prime \circ h_i+h_{i-1}\circ d_{i}=\Phi_i-\Psi_i.
    \end{equation}
    When chain maps~$\Phi$ and~$\Psi$ admit a chain homotopy we say they are \emph{chain homotopic} and write
    \begin{equation}
        \Phi\simeq \Psi.
    \end{equation}
\end{definition}

A chain homotopy, for our purposes, is a guarantee that two chain maps agree on homology. Specifically, consider any~$z\in \ker d_i$. It follows that
\begin{equation}
    d_i(z)=0
\end{equation}
so
\begin{equation}
    \Phi_i(z)-\Psi_i(z)=d_{i+1}^\prime (h_i(z))
\end{equation}
giving
\begin{equation}
    \Phi_i(z)-\Psi_i(z) \in \im d_{i+1}^\prime
\end{equation}
from which it follows that
\begin{equation}
    [\Phi_i(z)]=[\Psi_i(z)]\in H_{i}(F_\bullet^\prime).
\end{equation}
In the context of CSS codes a chain homotopy relates two maps which agree on operators up to~$Z$ stabilisers. In particular, the homotopy map takes an operator to the stabiliser by which the images of that operator under the chain maps will differ.

\begin{definition}[\textbf{Chain homotopy equivalent}]
    Let~$R$ be a ring and~$F_\bullet,F_\bullet^\prime$ sequences of~$R$-modules. Where there exist chain maps
    \begin{equation}
        \Phi:F_\bullet \to F_\bullet^\prime
    \end{equation}
    and
    \begin{equation}
        \Psi :F_\bullet^\prime \to F_\bullet
    \end{equation}
    such that
    \begin{equation}
        \Psi\Phi \simeq \operatorname{id}_{F_\bullet},\quad \Phi\Psi\simeq \operatorname{id}_{F_\bullet^\prime} 
    \end{equation}
    we say~$F_\bullet$ and~$F_\bullet^\prime$ are \emph{chain homotopy equivalent} and write
    \begin{equation}
        F_\bullet \simeq F_\bullet^\prime.
    \end{equation}
\end{definition}

Since chain homotopies agree on homology, chain homotopy equivalence implies an isomorphism of homologies. Specifically, we have that
\begin{equation}
    [\Psi_i(\Phi_i(z))]=[z]\in H_{i}(F_\bullet)
\end{equation}
for any~$z\in \ker d_i$ and
\begin{equation}
    [\Phi_i(\Psi_i(z^\prime))]=[z^\prime]\in H_i(F_\bullet^\prime)
\end{equation}
for any~$z^\prime \in \ker d^\prime_i$. Hence,~$\Phi$ and~$\Psi$ are mutually inverse vector space homomorphisms giving
\begin{equation}
    H_i(F_\bullet)\cong H_i(F_\bullet^\prime).
\end{equation}
Crucially, in the context of CSS codes this means that sequences which are chain homotopy equivalent will have isomorphic logical groups.

\begin{lemma}[\textbf{Uniqueness of Projective Resolutions (Lemma 1.7.4 and Theorem 1.7.5~\cite{brown})}]\label{lem:res}
    Let~$R$ be a ring and let~$M,N$ be~$R$-modules admitting projective resolutions
    \begin{equation}
        F_\bullet \xrightarrow{\varepsilon} M \to 0
    \end{equation}
    and
    \begin{equation}
        F_\bullet^\prime \xrightarrow{\varepsilon^\prime} N \to 0.
    \end{equation}
    For every~$R$-module homomorphism~$\varphi:M \to N$ there exists a chain map~$f:F_\bullet \to F_\bullet^\prime$ satisfying
    \begin{equation}
        \varepsilon^\prime f_0=\varphi \varepsilon
    \end{equation}
    which is unique up to chain homotopy. Furthermore, if~$M\cong N$ then~$F_\bullet$ and~$F_\bullet^\prime$ are chain homotopy equivalent.
\end{lemma}

This is essentially the vital ingredient of the arguments discussed in this paper.
Since two projective resolutions of the same module are chain homotopy equivalent, they have isomorphic homologies. Hence, codes defined on sequences of free modules resolving the same module are logically equivalent.

We now formally define Poincaré duality groups, groups whose group homology admit Poincaré duality.

\begin{definition}[\textbf{Group homology}]
    Let~$\Gamma$ be a group and~$R={\mathbb{F}_p}[\Gamma]$. Consider any projective resolution~$C_\bullet \to {\mathbb{F}_p} \to 0$ of~${\mathbb{F}_p}$ as a trivial~$R$-module. For any left~$R$-module~$V$, the group homology of~$\Gamma$ with coefficients in~$V$ is given by
    \begin{equation}
        H_i(\Gamma,V):=H_i(C_\bullet \otimes_R V).
    \end{equation}
    Similarly, group cohomology is given by
    \begin{equation}
        H^i(\Gamma,V):=H^i(\Hom_R(C_\bullet,V)).
    \end{equation}
\end{definition}

The fact we are able to choose any projective resolution follows from \Cref{lem:res}. Analogously to manifolds, Poincaré duality groups admit free resolutions of their orientation modules.

\begin{definition}[\textbf{\cite{davis}}]\label{def:poincaré}
    Let~$R=\mathbb{F}_p[\Gamma]$ for some group~$\Gamma$. Then~$\Gamma$ is an \emph{$\mathbb{F}_p$-Poincaré duality group of dimension~$D$}, i.e.,~$\Gamma\in \operatorname{PD}^p_D$ if
    \begin{enumerate}
        \item The trivial~$R$-module~$\mathbb{F}_p$ has a resolution by finitely generated projective~$R$-modules; and
        \item Its cohomology with coefficients in~$R$ satisfies
        \begin{equation}
            H^i(\Gamma;R)=\begin{cases}
            \mathbb{F}_p,& i=D,\\
            0,&i\neq D.
        \end{cases}
        \end{equation}
    \end{enumerate}
    We denote the~$\mathbb{Z}$-Poincaré duality groups of dimension~$D$ by~$\operatorname{PD}_D$.
\end{definition}

We can also define Poincaré duality groups directly in terms of the standard isomorphisms between homology and cohomology. This definition uses more algebraic topology than required for our purposes, so we simply take the existence of such isomorphisms.

\begin{proposition}[\textbf{Poincaré duality group~\cite{bieri, davis}}]\label{prop:poincaré}
    Let~$R=\mathbb{F}_p[\Gamma]$. If~$\Gamma$ is an \emph{$\mathbb{F}_p$-Poincaré duality group of dimension~$D$}, i.e.,~$\Gamma\in \operatorname{PD}^{p}_D$, then there exists an~$R$-module~$\mathcal{O}$ isomorphic to~$\mathbb{F}_p$ as an~$\mathbb{F}_p$-module, the orientation module for~$\Gamma$, and an isomorphism
    \begin{equation}
        H^i(\Gamma;N)\cong H_{D-i}(\Gamma;\mathcal{O}\otimes_{\mathbb{F}_p} N)
    \end{equation}
    natural in~$N$ for all~$R$-modules~$N$.
\end{proposition}

The connection between Poincaré duality groups and fundamental groups of closed, connected, aspherical manifolds is formalised as follows.

\begin{proposition}\label{prop:manifold}
    Let~$X$ be a closed, connected, aspherical~$D$-dimensional manifold with
    \begin{equation}
        \Gamma=\pi_1(X),\quad R={\mathbb{F}_p}[\Gamma].
    \end{equation}
    Then,~$\Gamma\in \operatorname{PD}^{p}_D$, i.e.,~$\Gamma$ is a~${\mathbb{F}_p}$-Poincaré duality group of dimension~$D$.
\end{proposition}
\begin{proof}
    See \Cref{a:manifold}.
\end{proof}

In fact, for~$D=2$, we know that every~$\Gamma\in \operatorname{PD}_2$ is the fundamental group of a closed aspherical surface~\cite{eckmann}.

Finally, a core concept which will be used throughout the paper is Schanuel's lemma.

\begin{lemma}[\textbf{Generalised Schanuel's Lemma~\cite[VIII.4.4]{brown}}]\label{lem:schanuel}
    Let
    \begin{equation}
        0 \to K \to P_{D-1} \to \cdots \to P_0 \to M \to 0
    \end{equation}
    and
    \begin{equation}
        0 \to K^\prime \to Q_{D-1} \to \cdots \to Q_{0} \to M \to 0
    \end{equation}
    be resolutions of some~$R$-module~$M$ with each~$P_i$ and~$Q_i$ projective~$R$-modules. Then
    \begin{equation}
        K \oplus Q_{D-1} \oplus P_{D-2} \oplus Q_{D-3} \oplus  \cdots \cong K^\prime \oplus P_{D-1} \oplus Q_{D-2} \oplus P_{D-3}\oplus \cdots
    \end{equation}
\end{lemma}

Schanuel's lemma is a powerful tool which allows us to induce isomorphisms between higher degrees of sequences resolving isomorphic modules, through the addition of terms lower down the sequence. This is exactly the mechanism we use to extend a chain homotopy equivalence to a chain isomorphism.

\section{Classification of translation-invariant Euclidean codes}\label{sec:review}

This work is motivated by the treatment of translation-invariant Euclidean codes in 2D by Haah in~\cite{haah} and the extension to arbitrary dimensions given in~\cite{li} by Li and Williamson.

While the methods of both~\cite{haah} and~\cite{li} can be understood through the theory of free resolutions, the treatment in~\cite{haah} draws on concepts and results from topological quantum field theory which may be less familiar to readers approaching quantum error correction through homological algebra.
Conversely,~\cite{li} deals exclusively with free resolutions of finite modules, providing a unified perspective which is still sufficiently powerful to classify translation-invariant CSS codes in any Euclidean dimension.
We will therefore use the formulation of Li and Williamson as our starting point, although we will first review Haah's result roughly as given.
We note that the proof of Hamiltonian equivalence in~\cite{li} is not constructive, and makes no claims about the depth of the Clifford circuit establishing equivalence, whereas an explicit constant depth scheme falls out of the constructive mapping demonstrated in~\cite{haah}.

\subsection{Equivalence of 2D frustration free commuting Pauli codes via charge isolation}\label{sec:haah}

In~\cite{haah} it was demonstrated that frustration free, translation-invariant, topologically ordered 2D Euclidean stabiliser codes on prime dimensional qudits are equivalent to a direct sum of toric codes and product-state ancillas, each fixed by a single-qudit stabiliser, up to a Clifford circuit of constant depth, i.e., independent of the size of the system.

\begin{theorem}[\textbf{Theorem 1.1~\cite{haah}}]\label{thm:haah}
    For~$\widetilde{\mathcal{S}}$ an Abelian group of finitely supported Pauli operators acting on an infinite two-dimensional square lattice~$\mathbb{Z}^2$ with~$q\geq 1$ qubits of prime dimension~$p$ at each lattice site suppose that
    \begin{enumerate}
        \item (Frustration free) if~$\omega I\in \widetilde{\mathcal{S}}$ for~$\omega\in \mathbb{C}$ then~$\omega=1$,
        \item (Translation invariance up to a phase) if~$P\in \widetilde{\mathcal{S}}$, then for every translate~$P^\prime$ of~$P$ we have~$\omega P^\prime\in \widetilde{\mathcal{S}}$ for some~$p$-th root of unity~$\omega\in \mathbb{C}$, and
        \item (Topological order) if a finitely supported generalised Pauli operator~$P$ commutes with every operator of~$\widetilde{\mathcal{S}}$, then~$\omega P\in \widetilde{\mathcal{S}}$ for some~$\omega\in \mathbb{C}$.
    \end{enumerate}
    Then, there exists a Clifford circuit of finite depth that maps~$\mathcal{S}$ into a direct sum~$\widetilde{\mathcal{T}}^{\oplus n}\oplus \widetilde{\mathcal{Z}}$ for some~$n \geq 0$ where~$\widetilde{\mathcal{T}}$ is the toric code stabiliser group, and~$\widetilde{\mathcal{Z}}$ is a trivial stabiliser group generated by~$Z$ on every qudit, fixing product-state ancillas.
    
    Here the circuit is translation-invariant up to phases with respect to a subgroup of the full translation group~$\mathbb{Z}^2$ with finite index.
\end{theorem}

Operationally, we have~$q$ qudits at each lattice site of~$\mathbb{Z}^2$. Frustration freeness means our stabilisers are uniquely determined by their action up to a phase, and therefore by some~$X^aZ^b$ for each qudit, with~$X$ and~$Z$ the generalised~$p$-dimensional Pauli operators with~$X^p=Z^p=I$ for some~$a,b\in \mathbb{F}_p$. This guarantees the existence of a ground state which produces no syndromes on any stabilisers. Then, translation invariance up to a phase corresponds to translation invariance of this unique representation of stabilisers. The topological order condition guarantees that there are no finitely supported operators which are not generated by stabilisers, which rules out stabiliser groups producing finite size logical operators, allowing us to find codes with increasing distance by taking finite quotients of the translation group.

For a finite code on~$n$ qudits, where we can ignore the phases of Pauli operators it is common to represent them by vectors~$(z,x)\in \mathbb{F}_p^{2n}$, which we will sometimes write as~$(z\mid x)$, which track the multiplicities of generalised~$Z$ and~$X$ actions on qudits. Multiplication of operators in this picture corresponds to addition of vectors and the commutation of two operators~$u=(u_z,u_x),v=(v_z,v_x)\in \mathbb{F}_p^{2n}$ is computed by the symplectic inner product
\begin{equation}
    \langle u,v \rangle =u_z^\top v_x-u_x^\top v_z \mod p
\end{equation}
which may be implemented via~$u^\top \lambda_nv$ with
\begin{equation}
    \lambda_{n}=\begin{bmatrix}
        0 & I_n\\
        -I_n &0
    \end{bmatrix}.
\end{equation}

Since we are considering infinite codes, we are unable to view even finitely supported operators as finite vectors over~$\mathbb{F}_p$. Instead, we can obtain a finite description via a `polynomial framework', in which we view the translation-invariant groups of Pauli operators modulo phase factors as modules over the translation group algebra
\begin{equation}
    R=\mathbb{F}_p[x^{\pm},y^{\pm}].
\end{equation}
Specifically, we can uniquely index any site of the lattice~$\mathbb{Z}^2$ by a corresponding element~$x^iy^j$, which can be viewed as the image of some basepoint~$e$ under the action of~$x^i$ and~$y^j$. Since we have~$q$ qudits at every site, we can describe any qudit in terms of a~$\mathbb{Z}^2$ action on one of~$q$ basis elements w.r.t.\ a basepoint. Extending this to Pauli operators, as in the finite case, the action of any~$Z^aX^b$ on a given qudit is encoded by some~$(a,b)\in \mathbb{F}_p^{2}$ which, extended to all~$q$ qudits at a given site gives
\begin{equation}
    (a_1,\ldots,a_q,b_1,\ldots,b_q)\in \mathbb{F}_p^{2q}.
\end{equation}
Using translation-invariance we may extend this description to any site via the~$\mathbb{Z}^2$ action. Finally, we can extend this action~$\mathbb{F}_p$-linearly to an~$R$-action to describe any finitely supported Pauli operator up to phase as an element of the~$R$-module
\begin{equation}
    P:=\bigoplus_{g\in \mathbb{Z}^2}\mathbb{F}_p^{2q}
    g\cong \left(\bigoplus_{g\in \mathbb{Z}^2}\mathbb{F}_pg\right)^{2q}=R^{2q}.
\end{equation}

Crucially, the additive group~$(P,+)$ underlying~$P$ is isomorphic to~$\mathcal{P}/\{e^{\frac{2\pi ij}{p}}I:j=0,\ldots,p-1\}$, the multiplicative group of generalised Paulis up to phases. As a result, the stabiliser group up to phases corresponds to an additive subgroup of~$P$ we call the \emph{stabiliser module}, denote by~$S$. Furthermore, since the stabiliser group is translation-invariant under~$\mathbb{Z}^2$ up to phases this vector space is an~$R$-submodule~$S\subseteq P$. Since~$R$ is Noetherian and~$P$ is finite-rank free over~$R$, any submodule of~$P$ is finitely generated, hence~$S$ is finitely generated. Essentially, we have shown that the stabiliser group can be generated up to phases by arbitrary translations of a finite number of canonical stabiliser `templates' under~$\mathbb{Z}^2$. We consider the example of the toric code.

The 2D toric code is defined on the lattice~$\mathbb{Z}^2$ with two qubits at each site, corresponding to the horizontal and vertical edges. Here the module of Pauli operators up to phases is the~$\mathbb{F}_p[\mathbb{Z}^2]$-module~$\mathbb{F}_p[\mathbb{Z}^2]^{\oplus 4}$. While we usually consider finite size toric codes, since they encode logical qudits, every such code is realised as the reduction of a canonical infinite toric code over taking some quotient of the translation group, i.e., on a lattice~$\mathbb{Z}_l\times \mathbb{Z}_m$. Regardless of the boundary conditions, all sizes of toric code are defined using the same two stabiliser templates\textemdash the `star' and `plaquette' stabilisers. The infinite toric code (henceforth simply `toric code') can easily be shown to satisfy the assumptions of \Cref{thm:haah}. In this view, any finitely supported stabiliser on the toric code can be viewed as some finite collection of translations of stars and plaquettes, despite the code being infinite. Furthermore, the stabiliser submodule is finitely generated by translations of one of two elements associated with the star template and the plaquette template.

Crucially, while the stabiliser submodule~$S$ is finitely generated, it is not necessarily free; there may be some combination of translations of stabiliser generators which has a trivial action. For instance, in the 3D toric code the product of plaquette stabilisers around a cube has a trivial action, hence we can produce the action of some plaquette stabiliser in the~$z$ plane by a linear combination of actions of plaquette generators in the~$x$ and~$y$ planes. So, the stabiliser generator's actions do not split into distinct submodules. If we instead consider templates as formal basis elements, with their actions given by the image of some map onto~$P$, the set of stabiliser generators under translation (as opposed to the space of stabiliser generator actions under translation) splits into~$R$-submodules template-wise. Analogously to how we showed that~$P\cong R^{2q}$ this gives us a finite-rank free module of stabiliser generator labels
\begin{equation}
    G\cong R^t,
\end{equation}
where~$t$ is the number of stabiliser generator labels per unit cell such that
\begin{equation}
    S=\im \sigma
\end{equation}
for some~$R$-module homomorphism
\begin{equation}
    \sigma:G \to P
\end{equation}
taking translates of stabiliser templates to generalised Paulis. The fact that~$\sigma$ is an~$R$-module homomorphism guarantees that
\begin{equation}
    \sigma(r\cdot x)=r\cdot \sigma(x)
\end{equation}
for any~$r\in R$, giving translation invariance and
\begin{equation}
    \sigma(x)+\sigma(y)=\sigma(x+y)
\end{equation}
giving closure under addition, as required.

Such a code will commute where
\begin{equation}
    \sigma^\dagger \lambda_q\sigma = 0 \mod p.
\end{equation}
To see why this should be the case, recall that in the finite case two operators~$u=(u_z,u_x)$ and~$v=(v_z,v_x)$ on~$n$ qudits commute where
\begin{equation}
    \langle u,v\rangle =u_z^\top v_x-u_x^\top v_z=0 \mod p
\end{equation}
which is realised where
\begin{equation}
    u^\top\lambda_nv=0\mod p.
\end{equation}
Since our stabilisers are translation-invariant, the analogous condition should hold for any translations of any two operators~$u,v\in S$. We define the involution
\begin{equation}
    \overline{x^iy^j}=y^{-j}x^{-i}
\end{equation}
and consider any~$u,v\in P$ given by
\begin{equation}
    u=\sum_{g\in \mathbb{Z}^2}u_gg,\quad v=\sum_{h\in \mathbb{Z}^2}v_h h
\end{equation}
for~$u_g,v_h\in \mathbb{F}_p^{2q}$ the symplectic vectors describing the action at a single site. The involution gives us that
\begin{equation}
    u^\dagger = \sum_{g\in \mathbb{Z}^2}u_g^\top g^{-1}
\end{equation}
so
\begin{equation}
    u^\dagger \lambda_q v=\left(\sum_{g\in \mathbb{Z}^2}u_g^\top g^{-1}\right)\lambda_q\left(\sum_{h\in \mathbb{Z}^2}v_h h\right)=\sum_{g,h\in \mathbb{Z}^2}(u_g^\top \lambda_qv_h)g^{-1}h .
\end{equation}
Crucially, since~$h=gf$ for some~$f\in \mathbb{Z}^2$ we have that
\begin{equation}
    [u^\dagger \lambda_q v]_f=\sum_{g\in \mathbb{Z}^2} u_g^\top \lambda_qv_{gf}
\end{equation}
but
\begin{equation}
    fu=\sum_{g\in \mathbb{Z}^2}u_gfg
\end{equation}
so the coefficient~$u_g$ is associated with the site~$fg$ under translation of~$u$ by~$f$. Hence, 
\begin{equation}
    \sum_{g\in \mathbb{Z}^2} u_g^\top \lambda_qv_{gf}=\langle fu,v\rangle.
\end{equation}
It follows that
\begin{equation}
    u^\dagger \lambda_q v = 0 \mod p \iff \langle fu,v\rangle = 0 \mod p,\quad \forall f\in \mathbb{Z}^2.  
\end{equation}
To ensure all stabilisers commute we therefore require
\begin{equation}
    u^\dagger \lambda_q v = 0 \mod p
\end{equation}
for each~$u,v\in S=\im \sigma$ which holds if and only if
\begin{equation}
    \sigma^\dagger \lambda_q \sigma = 0 \mod p.
\end{equation}

Returning to the toric code example, the 2D qudit toric code is a CSS code described by the chain complex
\begin{equation}
    C_2 \xrightarrow{d_2} C_1 \xrightarrow{d_1} C_0
\end{equation}
with
\begin{equation}
    C_2\cong C_0\cong R,\quad C_1\cong R^2
\end{equation}
and
\begin{equation}
    d_2=\begin{bmatrix}
        y-1\\
        1-x
    \end{bmatrix},\quad d_1=\begin{bmatrix}
        1-x &
        1-y
    \end{bmatrix}.
\end{equation}
The stabiliser checks have action generated by the maps~$d_2$ and~$d_1^\dagger$ from the syndrome spaces~$C_2$ and~$C^0$ respectively onto their respective physical operator spaces~$C_1$ and~$C^1$. Since the stabilisers have trivial phase we can represent this in the symplectic form described above by taking
\begin{equation}
    C_2\oplus C_0 \xrightarrow{\sigma} C_1 \oplus C_1
\end{equation}
with
\begin{equation}
    \sigma=d_2 \oplus d_1^\dagger.
\end{equation}
Then, the symplectic commutation condition~$\sigma^\dagger \lambda_q \sigma =0 \mod p$ reduces to
\begin{equation}
    \begin{bmatrix}
        d_2^\dagger & 0\\
        0 & d_1
    \end{bmatrix}\begin{bmatrix}
        0 & I \\
        -I & 0
    \end{bmatrix}\begin{bmatrix}
        d_2 & 0 \\
        0 & d_1^\dagger
    \end{bmatrix}=\begin{bmatrix}
        0 & (d_1 d_2)^\dagger\\
        -d_1 d_2 & 0
    \end{bmatrix} = 0 \implies d_1d_2=0,
\end{equation}
yielding the original CSS commutation condition.

In general, we also wish to consider the space of excitations. For the toric code the direct sum of chain and cochain complexes can be naively extended to include an excitation space under
\begin{equation}
    C_2 \oplus C^0 \xrightarrow{\sigma} C_1 \oplus C^1 \xrightarrow{d_1 \oplus d_2^\dagger} C_0 \oplus C^2.
\end{equation}
where the last map takes Pauli operators~$(z,x)$ to their associated~$X/Z$ check syndromes~$(d_1z,d_2^\dagger x)$.

At this point we encounter and highlight a conflict in convention. This presentation of the entire stabiliser generator label, Pauli operator, and virtual excitation structure of a CSS code, divided according to the natural separation into chain and cochain complexes, is natural for CSS codes, and is accordingly adopted in~\cite{li}. For non-CSS codes however, the natural view of excitations is as functionals on stabiliser generators, i.e., by taking
\begin{equation}
    G \xrightarrow{\sigma} P \xrightarrow{\epsilon} E
\end{equation}
with
\begin{equation}
    \epsilon:=\sigma^\dagger \lambda_q
\end{equation}
mapping~$P$ to the excitation module of a code, as in~\cite{haah}. Specifically, for any~$p\in P$
\begin{equation}
    \epsilon(p)=(s_1^\dagger \lambda_q p,\ldots,s_t^\dagger \lambda_qp)\in R^t
\end{equation}
for~$e_1,\ldots,e_t$ the chosen basis of~$G$ with~$\sigma(e_j)=s_j$. We already established above that
\begin{equation}
    [s_i^\dagger \lambda_q p]_g=\langle gs_i,p\rangle
\end{equation}
i.e., the coefficient of~$g$ gives the syndrome produced by~$gs_i$ on~$p$. Hence,~$\epsilon$ takes~$p\in P$ to the syndromes produced by each stabiliser under translation, such that excitations are paired with their associated stabiliser label.

The corresponding view for a CSS code would yield a symplectic stabiliser complex
\begin{equation}
    C_2 \oplus C^0 \xrightarrow{\sigma} C_1 \oplus C^1 \xrightarrow{\epsilon} C^2 \oplus C_0
\end{equation}
with
\begin{equation}
    \epsilon=\begin{bmatrix}
        0 & d_2^\dagger\\
        -d_1 & 0
    \end{bmatrix}.
\end{equation}
Contrastingly, in the CSS view given above, excitations are associated with the operators that produce them via the maps~$d_1$ and~$d_2^\dagger$ respectively, rather than the stabiliser that detects them, via the definition of~$\epsilon=\sigma^\dagger\lambda$.

We will take both views at various points throughout this paper. To avoid confusion we will refer to the chain complex describing a (possibly) non-CSS code guaranteed to commute by a symplectic inner product, i.e., of the form
\begin{equation}
    G \xrightarrow{\sigma} P \xrightarrow{\sigma^\dagger\lambda} E
\end{equation}
as a `symplectic chain complex'. Conversely, we refer to a chain complex of the form
\begin{equation}
    C_2 \oplus C^0 \xrightarrow{d_2 \oplus d_1^\dagger} C_1 \oplus C^1 \xrightarrow{d_1\oplus d_2^\dagger} C_0 \oplus C^2
\end{equation}
as a `stabiliser chain complex', since it explicitly describes the entire stabiliser structure of a CSS code. The stabiliser chain complex avoids requiring a symplectic inner product to guarantee commuting stabilisers as the matrix associated with~$\sigma$ for a CSS code will be block diagonal.

We have seen we can express any stabiliser code as a symplectic chain complex 
\begin{equation}
    G \xrightarrow{\sigma}P \xrightarrow{\epsilon} E.
\end{equation}
where~$G$ is the space of stabiliser generator labels,~$P$ the space of symplectic Pauli operators, and~$E$ the space of virtual excitations. The topological order condition gives us
\begin{equation}
    \ker \epsilon =\im \sigma,
\end{equation}
i.e., there are no finitely supported operators in~$P$ which commute with all stabilisers (i.e.,~$x\in \ker \epsilon$) which are not generated by stabilisers (i.e.,~$x\in \im \sigma$).
As highlighted above, every configuration of excitations corresponds to a subset of stabiliser generators.
In particular, every element of~$G$ corresponds to an excitation on which the associated stabiliser generators produce a syndrome. Conversely, every excitation producing a syndrome corresponds to the element of~$G$ labelling the stabiliser generators which are violated by the excitation. Hence, the set labelling these violations is isomorphic to the space of stabiliser generator labels,~$G$, such that
\begin{equation}
    E\cong G.
\end{equation}

We will now demonstrate that we may choose a set of operator actions producing the generators of~$\widetilde{\mathcal{S}}$ (up to phase) under translation, which correspond to a choice of~$\sigma$ such that the sequence
\begin{equation}
    0 \to G \xrightarrow{\sigma} P \xrightarrow{\epsilon} E \to M \to 0
\end{equation}
is exact, with
\begin{equation}
    M:=\coker \epsilon.
\end{equation}
We assume that~$\dim_{\mathbb{F}_p} M\neq 0$; this case is shown in~\cite{haah3} to be equivalent to a trivial code.

Exactness at~$E$ and~$M$ follows by construction. All that remains is to demonstrate exactness at~$G$, or equivalently,~$\ker \sigma=0$. This is given in~\cite[Lemma 7.1]{haah2} by a constructive version of Hilbert's syzygy theorem using a Gr\"obner basis. Essentially, we can show that exactness at~$P$ allows us to show that there is a choice of stabiliser generators such that~$S$ itself is free and~$\sigma:G \to P$ is injective, equivalent to saying the stabiliser generating set is independent and has no metachecks. The argument is beyond the immediate scope of this review, but we sketch a version in \Cref{a:haah}.

The charge module~$M=E/\im \epsilon$ corresponds to equivalence classes of virtual excitations up to those produced by finitely supported Pauli operators. A nonzero class in~$M$ is a nontrivial topological charge.

Since~$R$ is an integral domain, we can apply rank-nullity. This gives us that
\begin{equation}
    \Rank_R \im  \epsilon + \Rank_R \ker \epsilon = 2q
\end{equation}
but
\begin{equation}
    \im \sigma=\ker \epsilon
\end{equation}
so
\begin{equation}
    \Rank_R \im  \epsilon+\Rank_R \im  \sigma = 2q.
\end{equation}
But
\begin{equation}
    \Rank_R \im \epsilon=\Rank_R \im (\sigma^\dagger\lambda_q)=\Rank_R \im \sigma
\end{equation}
so
\begin{equation}
    \Rank_R \im  \sigma=q
\end{equation}
and since~$\ker \sigma = 0$ we have that
\begin{equation}
    \Rank_R \im \sigma = t
\end{equation}
giving
\begin{equation}
    t=q
\end{equation}
such that
\begin{equation}
    G\cong E \cong R^q,\quad P\cong R^{2q}.
\end{equation}
Furthermore, for such a choice of~$\sigma$ we can show that\footnote{See \cite[Proposition 1]{li} for instance.}
\begin{equation}
    m:=\dim_{\mathbb{F}_p}M<\infty
\end{equation}
from which it follows that~$M$ is a torsion module, meaning that for every~$[z]\in M$ there exists a nonzero~$r\in R$ such that~$[z]r=0$. To see how, note that a finite-dimensional~$M$ implies that the representation induced by the structure of~$M$ is given by
\begin{equation}
    \rho:\mathbb{Z}^2 \to GL(M)\cong GL_m(\mathbb{F}_p).
\end{equation}
Then, since~$GL_m(\mathbb{F}_p)$ has finite order there must exist some minimal positive integer~$L$ such that
\begin{equation}
    x^L[z]=y^L[z]=[z].
\end{equation}
In particular, this gives us that
\begin{equation}
    (x^L-1)M=(y^L-1)M=0 \implies (x^L-1,y^L-1)\subseteq \operatorname{ann}_R(M).
\end{equation}

Recall that in the case of the toric code
\begin{equation}
    G_t\xrightarrow{\sigma_t} P_t \xrightarrow{\epsilon_t} E_t
\end{equation}
we have that
\begin{equation}
    \sigma_t=\begin{bmatrix}
        0&y-1\\ 
        0&1-x\\
        x^{-1}-1 & 0 \\
        y^{-1}-1 & 0
    \end{bmatrix}
\end{equation}
so
\begin{equation}
    \epsilon_t=\sigma_t^\dagger \lambda_2= \begin{bmatrix}
        1-x&1-y & 0 & 0\\
        0 & 0 & y^{-1}-1&1-x^{-1}
    \end{bmatrix}
\end{equation}
and therefore we have that, for any topological charge of the toric code~$[z_t]\in \coker\epsilon$,
\begin{equation}
    (1-x)[z_t]= (1-y)[z_t]=0,
\end{equation}
since for any~$a,b\in R$ we have
\begin{equation}
    \epsilon_0\begin{bmatrix}
        a \\ 0 \\ 0 \\ -xb
    \end{bmatrix}=\begin{bmatrix}
        (1-x)a& (x^{-1}-1)xb
    \end{bmatrix}=(1-x)\begin{bmatrix}
        a & b
    \end{bmatrix}\in \im \epsilon_t
\end{equation}
and
\begin{equation}
    \epsilon_0\begin{bmatrix}
        0 \\ a \\ yb \\ 0
    \end{bmatrix}=\begin{bmatrix}
        (1-y)a& (y^{-1}-1)yb
    \end{bmatrix}=(1-y)\begin{bmatrix}
        a & b
    \end{bmatrix}\in \im \epsilon_t.
\end{equation}
Hence the maximal ideal~$\mathfrak{m}:=(x-1,y-1)$ generates the annihilator of the charge module of the toric code and, in particular,
\begin{equation}
    M_t:=\coker\epsilon_t\cong (R/\mathfrak{m})^2\cong \mathbb{F}_p^2.
\end{equation}

We have already demonstrated above that
\begin{equation}
    (x^L-1,y^L-1)\subseteq \operatorname{ann}_R(M)
\end{equation}
for some integer~$L$ in general. The crucial step from here is to restrict the translations we consider such that~$M$ also has annihilator given by the same maximal ideal~$\mathfrak{m}$. We call this procedure \emph{coarse-graining}.

\begin{definition}[\textbf{Coarse-graining}]
    Let~$\Gamma$ be a group and~$R={\mathbb{F}_p}[\Gamma]$. A \emph{coarse-graining} of~$\Gamma$ with respect to an~$R$-module~$M$ is any~$\Gamma_0\leq \Gamma$ with~$[\Gamma:\Gamma_0]<\infty$ such that
    \begin{equation}
        M^{\Gamma_0}= M
    \end{equation}
    i.e., any finite-index subgroup of~$\Gamma$ with trivial action on~$M$. We take~$R_0={\mathbb{F}_p}[\Gamma_0]$ and call this the coarse-graining of~$R$. We also call the process of picking such a~$\Gamma_0$ coarse-graining.
\end{definition}

We stress here that coarse-graining preserves the physical qudits and stabiliser group for a code defined on a chain complex. Restricting to~$\Gamma_0$ only changes how the operators, stabiliser generator labels and virtual excitations are grouped into~$\Gamma$-orbits. Essentially, we are enlarging a unit cell which recovers the original structure under a reduced group action.

In~\cite{haah}, coarse-graining is defined via~$\mathbb{F}_p$-linear ring homomorphisms~$\phi^{(L)}:R_0:=\mathbb{F}_p[x_0^{\pm},y_0^{\pm}] \to R$ with action
\begin{equation}
    x_0 \mapsto x^L,\quad y_0 \mapsto y^L
\end{equation}
with the domain viewed as the group algebra of a smaller translation group equivalent to enlarging the unit cell of the lattice to be~$L\times L$ of the original. 
In \Cref{fig:ising_coarse} and \Cref{fig:hyperbolic_coarse} we provide illustrations of how coarse-graining can decompose a lattice into orbits and reduce checks to single edges on those orbits, as in a homological code.
Since we can always find such a coarse-graining, we assume here w.l.o.g.\ that a sufficiently coarse-grained translation group was chosen initially. Then we have that~$M$ has annihilator given by the maximal ideal~$\mathfrak{m}:=(x-1,y-1)$ such that
\begin{equation}
    M\cong (R/\mathfrak{m})^{m}\cong \mathbb{F}_p^{m}.
\end{equation}

From here, Haah directly demonstrates the existence of local Clifford operations which transform the stabiliser group into decoupled copies of the toric code's stabiliser group, along with some trivial extra components. Specifically, since
\begin{equation}
    (x-1)[z]=0,\quad (y-1)[z]=0
\end{equation}
for every topological charge it follows that
\begin{equation}
    (x-1)z,(y-1)z\in \im \epsilon
\end{equation}
for any representative~$z\in E$ of a topological charge. Hence, there exists some~$p_x(z),p_y(z)\in P$ such that
\begin{equation}
    \epsilon(p_x(z))=(x-1)z,\quad \epsilon(p_y(z))=(y-1)z.
\end{equation}
Physically,~$(x-1)f,(y-1)f$ describe pairs of excitations between neighbouring coarse-grained lattice sites. Hence,~$p_x(z),p_y(z)$ correspond to Pauli operators which transport the charge~$z$ by a single coarse-grained lattice spacing. Haah calls these operators `movers' of~$z$. Haah uses these movers to demonstrate the existence of a nontrivial bosonic charge and furthermore, that one can choose movers for that charge which correspond to movers of a bosonic charge of the toric code under a Clifford circuit.

It is shown in~\cite[Corollary III.20]{haah3} that there exists a nontrivial~$z\notin \im \epsilon$ such that~$\theta(z) =0$, i.e.,~$z$ is a nontrivial boson, and furthermore, by~\cite[Lemma III.6]{haah} under sufficient coarse-graining we can find movers which can be mapped to movers of a toric code copy under a Clifford circuit.
The arguments are beyond the scope of this review but the idea is that, fixing a nontrivial boson~$z$, we can coarse-grain sufficiently such that its movers commute and furthermore, we can choose a basis of~$\sigma$ such that the associated charge~$[z]$ has a representative corresponding to the violation of a single stabiliser generator, with the associated row of~$\epsilon$ having all coefficients in~$\mathfrak{m}$.
Operationally, this means that the associated charge~$[z]$ is point-like, bosonic, and cannot be created by a finitely supported Pauli operator. Essentially, we have transformed the input code such that the charge module has a basis whose first representative has the same conservation and transport properties as the electric charge of a toric code.

Operationally, we have established the existence of a transformation
\begin{equation}
    p_x(z) \mapsto e_1
\end{equation}
and
\begin{equation}
    p_y(z) \mapsto e_2
\end{equation}
for~$e_1$ and~$e_2$ canonical basis vectors of~$P$ where, under this transformation, we find that
\begin{equation}
    \epsilon(e_1)=(x-1)z,\quad \epsilon(e_2)=(y-1)z,
\end{equation}
hence,
\begin{equation}
    \epsilon=\begin{bmatrix}
        x-1 & y-1 & *\\
        0 & 0 & *\\
        \vdots &\vdots &\vdots
    \end{bmatrix}.
\end{equation}

The remainder of the proof is not especially difficult, but quite involved. The idea is that, given a basis charge behaving like a toric code electric charge we can show a linear combination of other charges will behave like a toric code magnetic charge. However, unlike the `electric' charge this `magnetic' charge will not necessarily be represented by an excitation produced by a single stabiliser generator. Conversely, the magnetic charge will only be produced by a single orbit of Pauli operators, whereas the electric charge may be produced by orbits of Pauli operators on other qudits. The objective is to decouple these charges such that both are produced by a single submodule of stabiliser generators by operators on the same single qudit Pauli submodule. We do this via elementary row and symplectic column operations, which correspond to a change of basis for stabiliser generators and generalised controlled-X and Hadamard gates respectively.

In particular, considering
\begin{equation}
    v=\begin{bmatrix}
        y-1\\
        1-x\\
        0\\
        \vdots\\
        0
    \end{bmatrix}
\end{equation}
we have that
\begin{equation}
    \epsilon (v)=(x-1)(y-1)+(y-1)(1-x)=0
\end{equation}
so
\begin{equation}
    v\in \ker \epsilon
\end{equation}
and by the topological order condition it follows that
\begin{equation}
    v\in \im \sigma,
\end{equation}
so
\begin{equation}
    v=\sigma (a)
\end{equation}
for some finite support combination~$a\in G$. Hence,
\begin{equation}
    v=\lambda_q\epsilon^\dagger (a)\implies \epsilon^\dagger (a)=-\lambda_q v,
\end{equation}
so,
\begin{equation}
    r:=\begin{bmatrix}
        0&\cdots & 0 & y^{-1}-1 & 1-x^{-1} & 0 &\cdots & 0 
    \end{bmatrix}\in \operatorname{rowspan}_{R}(\epsilon)
\end{equation}
where the nonzero entries lie in columns~$q+1$ and~$q+2$, the symplectically conjugate coordinates to the first two columns. This fact also allows us to guarantee that~$m>1$ which, following an induction of this procedure guarantees that~$m$ is even. We augment~$\epsilon$ with this new redundant row to obtain
\begin{equation}
    \epsilon^\prime=\begin{bmatrix}
        x-1&y-1 &* &\cdots & * & u^\prime &v^\prime & *& \cdots & * \\
        0 & 0 & 0 &\cdots &0  & y^{-1}-1 &1-x^{-1} & 0 & \cdots & 0 \\
        \vdots &\vdots & * & \cdots & * &* & * & *&\cdots & *\\
        \vdots&\vdots& \vdots & \cdots&\vdots & \vdots & \vdots & \vdots &\cdots & \vdots\\
        0 & 0 &* & \cdots & *& *&*&*&\dots &*
    \end{bmatrix}
\end{equation}
for some unknown~$u^\prime,v^\prime$. Note that~$\coker\epsilon^\prime$ may no longer be a torsion module, although its torsion submodule remains unchanged, since the additional row is redundant. However, the first row of~$\epsilon^\prime$ still has entries in~$\mathfrak{m}$. So, we may eliminate all nonzero entries in the first row of~$\epsilon^\prime$ denoted~$*$ using elementary column operations, which can be implemented by conjugating the code Hamiltonian by generalised controlled-X and Hadamard gates. To see how, note that any~$f_j\in \mathfrak{m}$ in the~$j$-th column of~$\epsilon^\prime$ satisfies
\begin{equation}
    f_j=A_j(x-1)+B_j(y-1)
\end{equation}
for some~$A_j,B_j\in R$. Assume~$3\leq j\leq q$. Then, conjugating the code Hamiltonian by controlled~$X^{-c}$ gates for~$c\in \mathbb{F}_p$ from the~$1$-st qudit at each site~$g+(a,b)\in \mathbb{Z}^2$ to the~$j$-th qudit at site~$g\in \mathbb{Z}^2$ implements
\begin{equation}
    Z_{j,g}\mapsto Z_{j,g}Z^{c}_{1,g+(a,b)},\quad X_{1,g+(a,b)} \mapsto X_{1,g+(a,b)}X_{j,g}^{-c}
\end{equation}
which, in our symplectic representation, implements
\begin{equation}
    e_j \mapsto e_j+cx^ay^be_1,\quad e_{q+1}\mapsto e_{q+1} -cx^{-a}y^{-b}e_{q+j}.
\end{equation}
Similarly, for the second column we get
\begin{equation}
    e_j \mapsto e_j +cx^ay^be_2,\quad e_{q+2}\mapsto e_{q+2} -cx^{-a}y^{-b}e_{q+j}.
\end{equation}
Hence, conjugating by suitable controlled~$X$ operators we can eliminate all entries for~$3\leq j\leq q$ by subtracting contributions~$A_j(x-1)$ and~$B_j(y-1)$ from each column. Then, conjugating by generalised Hadamards for each such~$j$ we exchange~$e_j$ and~$e_{q+j}$ up to sign such that the first-row entries in columns~$q+3$ through~$2q$ are zero and then, by the same process, we may cancel all contributions in columns~$3$ through~$q$ to obtain
\begin{equation}
    \epsilon^{\prime\prime}=\begin{bmatrix}
        x-1&y-1 &0 &\cdots & 0 & u^{\prime\prime} &v^{\prime\prime} & 0& \cdots & 0 \\
        0 & 0 & 0 &\cdots &0  & y^{-1}-1 &1-x^{-1} & 0 & \cdots & 0 \\
        \vdots &\vdots & * & \cdots & * &* & * & *&\cdots & *\\
        \vdots&\vdots& \vdots & \cdots&\vdots & \vdots & \vdots & \vdots &\cdots & \vdots\\
        0 & 0 &* & \cdots & *& *&*&*&\dots &*
    \end{bmatrix}.
\end{equation}
Furthermore, we have that
\begin{equation}
    \epsilon\lambda_q\epsilon^\dagger= (\sigma^\dagger\lambda_q)\lambda_q(\sigma^\dagger\lambda_q)^\dagger=\sigma^\dagger\lambda_q\sigma=0
\end{equation}
and, since changes of basis and Clifford transformations preserve symplectic orthogonality, we have that
\begin{equation}
     \epsilon^{\prime\prime}\lambda_q\epsilon^{\prime\prime\dagger}=0,
\end{equation}
hence, for every~$A_j,B_j$ below~$y^{-1}-1$ and~$x^{-1}-1$ in the~$j$-th row and~$(q+1)$-st and~$(q+2)$-nd columns respectively we have
\begin{equation}
    (x-1)\overline{A}_j+(y-1)\overline{B}_j=0 \implies (x^{-1}-1)A_j + (y^{-1}-1)B_j = 0\implies (x^{-1}-1)A_j=(1-y^{-1})B_j.
\end{equation}
Then, since~$x^{-1}-1$ and~$y^{-1}-1$ are relatively prime in~$R$, there exists some~$r\in R$ such that
\begin{equation}
    \begin{bmatrix} A_j & B_j \end{bmatrix}
    =\begin{bmatrix}
        y^{-1}-1 & 1-x^{-1}
    \end{bmatrix}r.
\end{equation}
Hence, we may eliminate both entries by subtracting~$r$ times the second row from the~$j$-th row, corresponding to the redefinition of stabiliser generators given by
\begin{equation}
    S_j\mapsto S_j-S_2\overline{r}.
\end{equation}
Hence, we obtain
\begin{equation}
    \epsilon^{\prime\prime\prime}=\begin{bmatrix}
        x-1&y-1 &0 &\cdots & 0 & u^{\prime\prime} &v^{\prime\prime} & 0& \cdots & 0 \\
        0 & 0 & 0 &\cdots &0  & y^{-1}-1 &1-x^{-1} & 0 & \cdots & 0 \\
        \vdots &\vdots & * & \cdots & * &0 & 0 & *&\cdots & *\\
        \vdots&\vdots& \vdots & \cdots&\vdots & \vdots & \vdots & \vdots &\cdots & \vdots\\
        0 & 0 &* & \cdots & *& 0&0&*&\dots &*
    \end{bmatrix}.
\end{equation}

Finally, it is shown~\cite[Lemma III.7]{haah} that, under suitable redefinition of stabiliser generators and Clifford circuit, again using that~$\epsilon^{\prime\prime\prime}\lambda_q\epsilon^{\prime\prime\prime\dagger}=0$, we can implement
\begin{equation}
    u^{\prime\prime}\mapsto 0,\quad v^{\prime\prime}\mapsto 0
\end{equation}
obtaining
\begin{equation}
    \epsilon^{\prime\prime\prime\prime}=\begin{bmatrix}
        x-1&y-1 &0 &\cdots & 0 & 0 &0 & 0& \cdots & 0 \\
        0 & 0 & 0 &\cdots &0  & y^{-1}-1 &1-x^{-1} & 0 & \cdots & 0 \\
        \vdots &\vdots & * & \cdots & * &0 & 0 & *&\cdots & *\\
        \vdots&\vdots& \vdots & \cdots&\vdots & \vdots & \vdots & \vdots &\cdots & \vdots\\
        0 & 0 &* & \cdots & *& 0&0&*&\dots &*
    \end{bmatrix}
\end{equation}
which clearly has~$\epsilon_t$ as a direct summand. Then, the complement of~$\epsilon_t$ in~$\epsilon^{\prime\prime\prime\prime}$ corresponds to a code which satisfies the initial assumptions. Taking
\begin{equation}
    \epsilon_0^{\prime\prime\prime\prime}:=\epsilon^{\prime\prime\prime\prime}
\end{equation}
as a base case we iteratively extract the toric code excitation matrix
\begin{equation}
    \epsilon_t
\end{equation}
as a decoupled operator onto a~$2$-dimensional subspace, i.e.,
\begin{equation}
    \epsilon_{i}^{\prime\prime\prime\prime} = \epsilon_t \oplus \epsilon_{i+1}: P_t\oplus P_{i+1} \to E_t\oplus E_{i+1}.
\end{equation}
Each toric code summand we split off removes two charge dimensions. After~$\frac{m}{2}$ iterations of this procedure, the remaining cokernel has zero torsion submodule, i.e., no nontrivial charges, hence we have arrived at the trivial~$m=0$ case, which as noted above, is equivalent to a trivial code by~\cite{haah3}. Hence, we have demonstrated that, after coarse-graining and adding ancillas, there exists a symplectic transformation~$T$, corresponding to a translation-invariant finite-depth Clifford circuit, which identifies the stabilizer module~$S$ with copies of the stabilizer modules associated with copies of the toric code and product-state ancillas. Hence, the stabilizer groups are identified up to phases. Any discrepancy in phases can be rectified with a single layer of Pauli gates (see \Cref{lem:phase}).

We note that the conclusion of \Cref{thm:haah}, namely that a code's stabiliser group is equivalent to copies of the toric code stabiliser group and trivial ancillas under a finite-depth Clifford circuit, can be understood in terms of Hamiltonian equivalence.

\begin{definition}[\textbf{Hamiltonian equivalence~\cite{haah2}}]\label{def:equiv}
    We say two codes are \emph{Hamiltonian equivalent} if they have identical stabiliser modules under some combination of coarse-graining, tensoring ancillas and symplectic unitary transformations.
    When the symplectic transformation can be implemented by a finite-depth local Clifford circuit we say two codes are \emph{strongly Hamiltonian equivalent}
\end{definition}

Hamiltonian equivalence is motivated by~\cite[Prop 2.1]{haah2}, which establishes that two quantum codes with identical stabiliser modules have unitarily equivalent Hamiltonian ground spaces.

\begin{definition}[\textbf{Symplectic transformation}]
    A symplectic transformation~$T$ is an automorphism of the Pauli module induced by a unitary operator on the system of qudits such that
    \begin{equation}
        T^\dagger \lambda T=\lambda
    \end{equation}
    where~$\lambda$ is the symplectic matrix.
\end{definition}

Effectively, a symplectic transformation is a transformation which preserves the commutation relations of symplectic Pauli operators.

We differentiate between weak and strong Hamiltonian equivalence for a few reasons. While~\cite{haah2} requires a finite combination of symplectic transformations,~\cite{li} makes no such requirement. Where two codes are strongly Hamiltonian equivalent they belong to the same topological phase~\cite{bombin1}, since they are equivalent up to a constant-depth local unitary circuit. When two codes are constant-depth Hamiltonian equivalent we will also show they are locally Hamiltonian equivalent in every case. Furthermore, the unitary implementing the symplectic transformation will always be Clifford since it is a transformation between stabiliser (i.e., Pauli) Hamiltonians.

The exact relationship to the presentation of \Cref{thm:new_haah} is as follows. We have already seen that the stabiliser group is isomorphic to the stabiliser module as an additive group. Since our symplectic transformation is a transformation between finite-rank free~$R$-modules for some ring~$R$, it must be local, since each term of the associated matrix has a bounded number of terms. The trivial stabiliser group~$\widetilde{\mathcal{Z}}$ corresponds to the addition of finitely many product-state ancillas~$\ket{0}$, fixed by~$Z$ stabilisers, which preserve the symplectic inner product, with associated stabiliser complex of the form
\begin{equation}
    R \xrightarrow{\left[\begin{smallmatrix}
        1 \\ 0
    \end{smallmatrix}\right]} R^2 \xrightarrow{\left[\begin{smallmatrix}
        0 & 1
    \end{smallmatrix}\right]} R.
\end{equation}
We note that product-state ancillas~$\ket{+}$, stabilised by~$X$ stabilisers, with associated stabiliser complex
\begin{equation}
    R \xrightarrow{\left[\begin{smallmatrix}
        0 \\ 1
    \end{smallmatrix}\right]} R^2 \xrightarrow{\left[\begin{smallmatrix}
        1 & 0
    \end{smallmatrix}\right]} R
\end{equation}
may be present in the `trivial code' remaining at the end of the construction, these can be changed to~$\ket{+}$ under conjugation by generalised Hadamard gates, justifying Haah's consideration of a trivial~$Z$ stabiliser group.

Hence, \Cref{thm:haah} is equivalent to the claim that the class of codes considered are strongly Hamiltonian equivalent to finitely many copies of the toric code.

\subsection{Translation-invariant codes as resolutions of finite modules}\label{sec:segue}

Before we review~\cite{li} we demonstrate how the view of translation-invariant codes as free resolutions of finite modules fits into the presentation above. There were three main steps to the argument. First, to guarantee the topological order condition, we required that the term~$P$ of the sequence
\begin{equation}
    P_\bullet = G \xrightarrow{\sigma} P \xrightarrow{\epsilon} E,
\end{equation}
with which we associate the space of physical operators, satisfied
\begin{equation}
    \ker \epsilon=\im \sigma,
\end{equation}
or equivalently,
\begin{equation}
    H_1(P_\bullet)=0.
\end{equation}
We guaranteed that
\begin{equation}
    M:=\coker\epsilon
\end{equation}
had finite dimension, giving us a bounded number of topological charges. Furthermore, we chose~$\sigma$ injective by Lemma 7.1 of~\cite{haah2}.

Hence, up to isomorphism, we constructed an exact sequence of finite-rank free~$R$-modules
\begin{equation}
    0 \to G \xrightarrow{\sigma} P \xrightarrow{\epsilon} E \to M \to 0
\end{equation}
i.e., provided it satisfies the topological order condition, the symplectic chain complex defining our code is a resolution of~$M$ by free~$R$-modules.

Recall, in \Cref{sec:def} we highlighted the uniqueness of projective resolutions as an essential ingredient in comparing codes. To demonstrate the power of this tool, we will apply it to the formalism developed in~\cite{haah}. We have shown that
\begin{equation}
    0\to G \xrightarrow{\sigma} P \xrightarrow{\epsilon} E
\end{equation}
is a resolution of~$M$ by~$R$-modules. Since the coarse-grained ring~$R_0$ is a submodule of~$R$ it is also a resolution of~$\mathbb{F}_p^m$ by~$R_0$-modules, where we note that
\begin{equation}
    M_0:=\operatorname{Res}_{R_0}^R M \cong \mathbb{F}_p^m.
\end{equation}
Now consider the sequence of~$R_0$-modules
\begin{equation}
    T_\bullet :=0\to G_t \xrightarrow{\sigma_t} P_t \xrightarrow{\epsilon_t} E_t
\end{equation}
describing the toric code, for which we saw earlier that
\begin{equation}
    M_t:=\coker \epsilon_t \cong \mathbb{F}_p^2
\end{equation}
as an~$R_0$-module. Now, consider taking
\begin{equation}
    (T_\bullet \to \mathbb{F}_p^2\to 0)^{\oplus \frac{m}{2}}
\end{equation}
as a sequence of~$R_0$-modules. Since direct sums preserve exactness it follows that~$T_\bullet^{\oplus \frac{m}{2}}$ is a resolution of~$(\mathbb{F}_q^2) ^{\oplus \frac{m}{2}}\cong \mathbb{F}_q^m$ by free~$R_0$-modules. Hence, we know that the code described by~$P_\bullet$ has isomorphic homology to~$\frac{m}{2}$ copies of the toric code by the uniqueness of resolutions.

Hence, even within the topological charge formalism adopted in~\cite{haah}, the logical equivalence of translation-invariant codes to copies of homological codes follows immediately by the uniqueness of resolutions from the fact that they have isomorphic topological charge modules.

\subsection{\texorpdfstring{Equivalence of translation-invariant CSS codes in~$\mathbb{R}^D$ via resolutions of finite modules}{Equivalence of translation-invariant CSS codes in R^D via resolutions of finite modules}}\label{sec:li}

In~\cite{li} an analogous result is demonstrated for~$D$-dimensional translation-invariant qubit CSS codes. The authors demonstrate that, for any CSS complex obtained from a length~$D$ chain complex of finite-rank free~$R$-modules resolving a module~$M$, with a dual sequence which is exact at degrees~$<D$, the code will be Hamiltonian equivalent to finitely many copies of a homological code on~$\mathbb{Z}^D$.

While Hamiltonian equivalence was defined in the context of the stabiliser module of a non-CSS code, the definition extends immediately even to the non-symplectic CSS code stabiliser complex~$F_\bullet \oplus F^\bullet$, since the stabiliser generator label modules, the operator modules, and their associated map agree with the symplectic chain complex (recall, the distinction was in the ordering of the virtual excitation modules). In particular, for a CSS code defined on a chain complex of modules
\begin{equation}
F_{i+1} \to F_i \to F_{i-1}
\end{equation}
with associated cochain complex of modules
\begin{equation}
    F^{i-1} \to F^i \to F^{i+1}
\end{equation}
the module of stabiliser generator labels is given by
\begin{equation}
    F_{i+1}\oplus F^{i-1}.
\end{equation}
We will motivate the objects considered and review the methodology employed in~\cite{li} to obtain this result.

Consider the~$D$-dimensional lattice~$\mathbb{Z}^D$ with~$q$ qubits at each site. Since we are working with CSS codes we may omit the phase considerations from \Cref{sec:haah}. A code defined on this lattice is frustration free automatically, and translation-invariant if all translations of stabilisers are themselves stabilisers. Its associated chain complex is a sequence of finite-rank free~$R$-modules with
\begin{equation}
    R=\mathbb{F}_2[x_1^\pm,\ldots,x^\pm_D]\cong \mathbb{F}_2[\mathbb{Z}^D],
\end{equation}
i.e., let
\begin{equation}
    F_{i+1}\xrightarrow{d_{i+1}} F_{i}\xrightarrow{d_i} F_{i-1}
\end{equation}
be a sequence of finite-rank free~$R$-modules such that~$d_{i+1}$ and~$d_i$ are finite matrices over~$R$ and~$d_i\circ d_{i+1}=0$. Where we associate the spaces of~$Z$ checks with~$F_{i+1}$, qubits with~$F_i$, and~$X$ checks with~$F_{i-1}$, this sequence defines a translation-invariant code, since~$R$ valued matrices are~$R$-linear. A finitely supported~$Z$ operator~$z\in F_{i}$ has no~$X$ syndrome where
\begin{equation}
    d_{i}z=0
\end{equation}
and is a product of~$Z$ stabilisers where
\begin{equation}
    z\in \im d_{i+1}.
\end{equation}
Hence, the space of finite support~$Z$ logical representatives on the infinite universal cover is given by
\begin{equation}
    \ker d_{i}/\im d_{i+1}
\end{equation}
and the exactness condition
\begin{equation}
    \ker d_i=\im d_{i+1}
\end{equation}
means there are no~$Z$ logicals with finite support. It may be the case that the~$Z$ checks themselves satisfy local relations which lie in~$\ker d_{i+1}$, which we may describe by the introduction of a further finite-rank free module~$F_{i+2}$ and a map~$d_{i+2}:F_{i+2}\to F_{i+1}$. In the other direction, it may be the case that~$Z$ excitations, or boundaries of~$Z$ operators, satisfy local relations which lie in~$\ker d_{i-1}$. We may describe these by introducing a further finite-rank free module~$F_{i-2}$ and a map~$d_{i-1}:F_{i-1}\to F_{i-2}$.

More generally, we may extend this sequence of free modules and~$R$-linear maps in both directions to form a sequence
\begin{equation}
    F_\bullet := 0\to F_{D}\xrightarrow{d_{D}} F_{D-1} \xrightarrow{d_{D-1}}\cdots \xrightarrow{d_2} F_1 \xrightarrow{d_1} F_0.
\end{equation}
We assume that this sequence is exact everywhere except possibly at~$F_0$. This means that if we place a CSS complex at any length~$2$ segment of nonzero modules it will have no finitely supported~$Z$ logical operators. This means that for a family of finite quotients with growing injectivity radius the~$Z$ distance will grow at least proportionally with that radius.

Considering the~$X$ basis, we may similarly define a chain complex in the dual picture, in which the space of~$Z$ excitations becomes the space of~$X$ operator labels (i.e., syndromes) and so on. Specifically, the~$R$-linear dual of any~$F_i$ is given by
\begin{equation}
    F^i=\textnormal{Hom}_R(F_i,R)
\end{equation}
which is itself a finite-rank free~$R$-module via
\begin{equation}
    (\varphi\cdot r)(x)=\varphi(x)\cdot r
\end{equation}
for~$r\in R,x\in F_i,\varphi\in F^i$. Note that we take the primal sequence to be over right~$R$-modules, such that the dual sequence is over left~$R$-modules. This continues the right module convention we adopted in the previous section, which becomes especially relevant when we subsequently move to non-commutative rings. The dual of the~$R$-linear map~$d_i$ is given by
\begin{equation}
    \begin{split}
        d_i^\dagger:F^{i-1}&\to F^i\\
        \varphi&\mapsto \varphi\circ d_i
    \end{split}
\end{equation}
which clearly satisfies
\begin{equation}
    d_{i+1}^\dagger\circ d_i^\dagger(\varphi)=d_{i+1}^\dagger(\varphi\circ d_i)=\varphi\circ d_i\circ d_{i+1}=0
\end{equation}
for all~$\varphi\in F^{i-1}$. Furthermore,
\begin{equation}
    d_i^\dagger(\varphi\cdot r)(x)=(\varphi\cdot r)(d_i(x))=\varphi(d_i(x))\cdot r=(d_i^\dagger(\varphi))(x)\cdot r
\end{equation}
for all~$\varphi \in F^{i-1},r\in R,x\in F_i$ and so~$d_i^\dagger$ is an~$R$-linear map. Hence, we have obtained an~$R$-equivariant sequence of~$R$-modules
\begin{equation}
    F^\bullet = 0\to F^0\xrightarrow{d_1^\dagger}F^1\xrightarrow{d_2^\dagger}\cdots \xrightarrow{d_{D-1}^\dagger}F^{D-1}\xrightarrow{d_D^\dagger} F^D
\end{equation}
which we further assume to be exact everywhere except possibly at~$F^D$, meaning the same is true for~$X$ as is for~$Z$ and any choice of length~$2$ CSS complex will have growing~$X$ distance within the same family of quotients.

Now, returning to the primal sequence, recall that it is exact everywhere except possibly at~$F_0$. Taking
\begin{equation}
    M:=\coker d_1 =F_0/\im d_1
\end{equation}
we obtain an exact sequence of~$R$-modules given by
\begin{equation}
    F_\bullet \to M\to 0.
\end{equation}
I.e., we have that~$F_\bullet$ is a resolution of~$M$ by finite-rank free~$R$-modules.

In Haah's formalism we referred to the cokernel of the excitation map, which was also the module being resolved by the chain complex describing the code, as the topological charge module. In this view, where we place~$Z$ operators at degree~$1$ of~$F_\bullet$ this extends identically to viewing~$M$ as the space of~$Z$ charges (sometimes also called electric charges). Similarly, the module being resolved by the cochain complex~$F^\bullet$ would correspond to the space of~$X$ charges (sometimes called magnetic vortices). However, since we now allow defining codes with operators above degree~$1$ on such sequences,~$M$ will not necessarily correspond to equivalence classes of virtual excitations of such a code, in the sense of being equivalence classes of point-like stabiliser violations. This failure of notation is a symptom of moving from an object which describes a single code, allowing a natural association of mathematical objects with physical phenomena, to an object from which~$D-1$ different codes could be defined. Despite this, we continue to refer to~$M$ as the charge module, and its elements as charges, referring to the point-like excitation classes of the code defined with operators at degree~$1$ on the same complex. For a CSS code defined on~$F_\bullet$, the module~$M$ is properly the space of superselection classes of point-like excitations.

We have the following.

\begin{proposition}[\textbf{Proposition 1~\cite{li}}]
    Let~$F_\bullet$ be a length-$D$ complex of finite-rank free~$R$-modules resolving~$M$. If~$F^\bullet$ is exact at degrees~$<D$ then
    \begin{equation}
        m:=\dim_{\mathbb{F}_2} M < \infty.
    \end{equation}
\end{proposition}
This result is the generalisation from the~$D=2$ case in \Cref{sec:haah} which guaranteed that~$M$ was a torsion module under coarse-graining. Equivalently, this tells us that the topological (meta)charges described by~$M$ fall into finitely many superselection sectors, which we can show that under coarse-graining to be freely mobile.

\begin{proposition}[\textbf{Lemma 7.3~\cite{haah2}}]
    Let~$M$ be a nontrivial finite-dimensional module. Then there exists~$L\geq 1$ such that
    \begin{equation}
        \operatorname{ann}_{R_0}(M)=(1-x_1^L,\ldots,1-x_D^L)
    \end{equation}
    for
    \begin{equation}
        R_0=\mathbb{F}_2[x_1^{\pm L},\ldots,x_D^{\pm L}]\subseteq R
    \end{equation}
\end{proposition}
This is exactly the coarse-graining methodology employed in \Cref{sec:haah}, which follows by the same result.

Recall that in the 2D case, having an annihilator consisting of sums of the identity with any generator allowed us to show that the topological (meta)charge module is isomorphic to finitely many copies of~$\mathbb{F}_2$ as an~$R_0$-module. Indeed, the same holds true here.

\begin{lemma}[\textbf{Lemma 1~\cite{li}}]
    Let~$M_0$ be the restriction of scalars of~$M_0$ to~$R_0$ and~$\widehat{F}_\bullet$ the complex obtained by taking the restriction of scalars of each~$F_i$. Then~$\widehat{F}_\bullet \to M_0\to 0$ is a free resolution of~$M_0$ by~$R_0$-modules. Moreover
    \begin{equation}
        M_0\cong (R_0/\mathfrak{m})^{\oplus m}
    \end{equation}
    where~$\mathfrak{m}=(1+x_1^L,\ldots,1+x_D^L)$.
\end{lemma}

Then, we consider the cellular chain complex
\begin{equation}
    C_\bullet(\widetilde{X}) = C_D(\widetilde{X}) \xrightarrow{\partial_D} C_{D-1}(\widetilde{X}) \xrightarrow{\partial_{D-1}} \cdots \xrightarrow{\partial_2} C_1(\widetilde{X}) \xrightarrow{\partial_1} C_0(\widetilde{X})
\end{equation}
associated with the lattice~$\mathbb{Z}^D$, obtained by lifting the fundamental domain of the~$D$-dimensional torus~$X$, the~$D$-dimensional hypercube, by~$\pi_1(X)=\mathbb{Z}^D$. Since~$\mathbb{R}^D$ is contractible it follows that
\begin{equation}
    0 \to C_\bullet(\widetilde{X}) \to \mathbb{F}_2 \to 0
\end{equation}
is a resolution of~$\mathbb{F}_2$ by finite-rank free~$R_0$-modules, since~$\mathbb{F}_2[\pi_1(X)]=R\supseteq R_0$.

Then, taking the~$m$-fold direct sum of~$C_\bullet$, we have that
\begin{equation}
    0\to C_\bullet(\widetilde{X})^{\oplus m} \to \mathbb{F}_2^{\oplus m}\to 0
\end{equation}
is a free resolution of~$\mathbb{F}_2^m$ by~$R_0$-modules so, by the uniqueness of projective resolutions,
\begin{equation}
    H_i(F_\bullet)\cong H_i(\widehat{F}_\bullet)\cong H_i(C_\bullet(\widetilde{X})^{\oplus m})\cong H_i(C_\bullet(\widetilde{X}))^{\oplus m}
\end{equation}
and any CSS code defined on~$F_\bullet$ has isomorphic homology to~$m$ copies of the homological code on~$C_\bullet(\widetilde{X})$.

Having established the equivalence of homologies, we can further establish an isomorphism
\begin{equation}
    F^\prime_\bullet :=F_\bullet\oplus E_\bullet \cong C_\bullet(\widetilde{X})^{\oplus m} \oplus E_\bullet^\prime=: C^\prime_\bullet
\end{equation}
for~$E_\bullet,E_\bullet^\prime$ sums of complexes of the form
\begin{equation}
    0 \to R^n \xrightarrow{\id} R^n \to 0
\end{equation}
which we call contractible (since they have no homology). The existence of these~$E_\bullet,E_\bullet^\prime$ and the corresponding isomorphisms
\begin{equation}
    f_i:F_i^\prime \cong C_i^\prime
\end{equation}
are established in~\cite{li} using category theory; we omit a summary in favour of the constructive proof we establish via \Cref{lem:iso}. There also exist dual isomorphisms
\begin{equation}
    f_i^\dagger: C^{\prime i}\cong F^{\prime i}.
\end{equation}
Then, these chain isomorphisms automatically extend to a symplectic isomorphism between the qubit and stabiliser modules by
\[\begin{tikzcd}[column sep=large]
	{F_{i+1}^\prime\oplus F^{\prime i-1}} & {F_{i}^\prime\oplus F^{\prime i}} & {F_{i-1}^\prime\oplus F^{\prime i+1}} \\
	{C_{i+1}^\prime\oplus C^{\prime i-1}} & {C_{i}^\prime\oplus C^{\prime i}} & {C_{i-1}^\prime\oplus C^{\prime i+1}}
	\arrow["{d_{i+1} \oplus d_{i}^\dagger}", from=1-1, to=1-2]
	\arrow["{f_{i+1}\oplus (f_{i-1}^{-1})^\dagger}"', from=1-1, to=2-1]
	\arrow["{d_{i} \oplus d_{i+1}^\dagger}", from=1-2, to=1-3]
	\arrow["{f_{i}\oplus (f_{i}^{-1})^\dagger}"', from=1-2, to=2-2]
	\arrow["{f_{i-1}\oplus (f_{i+1}^{-1})^\dagger}"', from=1-3, to=2-3]
	\arrow["{\partial_{i+1} \oplus \partial_i^\dagger}", from=2-1, to=2-2]
	\arrow["{\partial_{i} \oplus \partial_i{i+1}^\dagger}", from=2-2, to=2-3]
\end{tikzcd}\]
and hence these complexes describe equivalent Hamiltonians. Here and throughout, where we consider the direct sum between a module and its dual, we regard the dual of a right~$R$-module, which is usually a left~$R$-module, as a right~$R$-module via the involution on~$R$, i.e.,
\begin{equation}
    (\varphi \cdot r)(z)=\overline{r}\varphi(z).
\end{equation}
Finally, since all summands added were of the form
\begin{equation}
    0 \to R^n \xrightarrow{\id} R^n \to 0,
\end{equation}
which each decompose into~$n$ copies of
\begin{equation}
    0 \to R \xrightarrow{\id} R \to 0,
\end{equation}
the additional sequence
\begin{equation}
    E_{i+1} \oplus E^{i-1} \to E_{i} \oplus E^i \to E_{i-1} \oplus E^{i+1}
\end{equation}
can be decomposed into summands
\begin{equation}
    R \xrightarrow{\left[\begin{smallmatrix}
        1 \\ 0
    \end{smallmatrix}\right]} R^2 \xrightarrow{\left[\begin{smallmatrix}
        0 & 1
    \end{smallmatrix}\right]} R,\quad R \xrightarrow{\left[\begin{smallmatrix}
        0 \\ 1
    \end{smallmatrix}\right]} R^2 \xrightarrow{\left[\begin{smallmatrix}
        1 & 0
    \end{smallmatrix}\right]} R,
\end{equation}
$R \to 0 \to 0$ and~$0 \to 0 \to R$. The first two types correspond to tensoring ancillas and therefore their removal preserves Hamiltonian equivalence. The last two have no effect on the stabiliser module and can also be removed. The same argument holds for the summands
\begin{equation}
    E^\prime_{i+1} \oplus E^{\prime i-1} \to E_{i} \oplus E^{\prime i} \to E_{i-1} \oplus E^{\prime i+1}
\end{equation}
and the result follows.

\section{Case studies on translation-invariant Euclidean codes}\label{sec:examples1}
In order to develop our intuition for when this equivalence is true and how it fails we will consider some examples of translation-invariant Euclidean codes. Classical linear codes serve as an especially useful example in this case since there is a one-to-one correspondence between the~$X$ excitations of a CSS code and the bitflips (henceforth also `excitations') of a classical code defined on the same complex. Analogously, we refer to the space of bitflips up to parity checks (i.e., `excitations' up to `operators') as `charges' of such a code.

\subsection{\texorpdfstring{Equivalence of classical translation-invariant codes in~$\mathbb{R}^2$}{Equivalence of classical translation-invariant codes in R^2}}\label{sec:examples1a}

First, we introduce the 2D repetition code on~$\mathbb{Z}^2$, given by the ferromagnetic 2D Ising model, as the classical analogue to the toric code. Despite being classical, we refer to such a code as `homological', since it is defined on the same chain complex as the toric code, with bits at degree~$0$ of the cellular chain complex
\begin{equation}
    R \xrightarrow{\left[\begin{smallmatrix}
        1+y \\ 1+x
    \end{smallmatrix}\right]}R^2 \xrightarrow{[\begin{smallmatrix}
        1+x &1+y
    \end{smallmatrix}]} R
\end{equation}
of the tiling of~$\mathbb{R}^2$ by~$\mathbb{Z}^2$. We obviously have
\begin{equation}
    \ker \begin{bmatrix}
        1+y\\
        1+x
    \end{bmatrix}=0
\end{equation}
since
\begin{equation}
    \begin{bmatrix}
        1+y\\
        1+x
    \end{bmatrix}v=\begin{bmatrix}
        (1+y)v\\
        (1+x)v
    \end{bmatrix}=0 \implies (1+y)v=0
\end{equation}
and~$R$ has no zero divisors. Since the sequence is the cellular chain complex of a connected contractible space it must resolve~$\mathbb{F}_2$, giving the resolution
\begin{equation}
    0 \to R \xrightarrow{\left[\begin{smallmatrix}
        1+y \\ 1+x
    \end{smallmatrix}\right]}R^2 \xrightarrow{[\begin{smallmatrix}
        1+x &1+y
    \end{smallmatrix}]} R \to \mathbb{F}_2 \to 0.
\end{equation}

While the results of~\cite{li} discussed above are presented in terms of quantum CSS codes, the notion of Hamiltonian equivalence should apply to any other sequence
\begin{equation}
    F_2 \xrightarrow{d_2} F_1 \xrightarrow{d_1} F_0 
\end{equation}
of finite-rank free~$R$-modules exact everywhere except possibly~$F_0$ with dual sequence exact below degree~$2$, such that a classical code defined on
\begin{equation}
    F_1 \xrightarrow{d_1} F_0
\end{equation}
will be equivalent to copies of the 2D Ising model under an invertible transformation of the parity check matrix.

\begin{figure}
    \centering
    \includegraphics[width=0.5\linewidth]{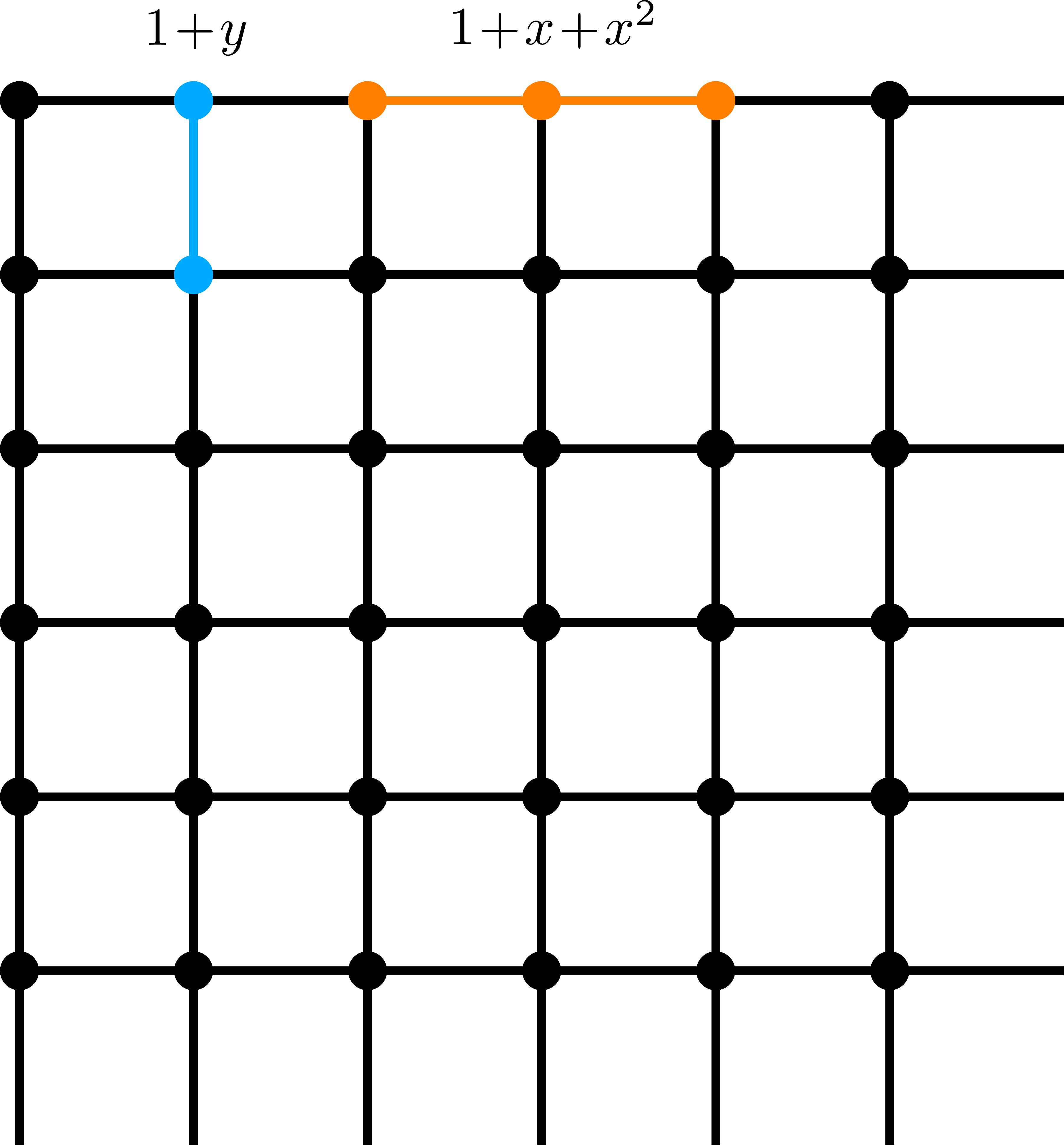}
    \caption{Illustration of the parity checks of the modified 2D repetition code.}
    \label{fig:ising1}
\end{figure}

We will now demonstrate how a modified 2D repetition code, given by
\begin{equation}
    0 \to R \xrightarrow{\left[\begin{smallmatrix}
        1+y \\ 1+x+x^2
    \end{smallmatrix}\right]}R^2 \xrightarrow{[\begin{smallmatrix}
        1+x+x^2 &1+y
    \end{smallmatrix}]} R \to M \to 0
\end{equation}
with bits associated with degree~$0$, can be decoupled into copies of the standard repetition code introduced above and orbits of ancillas, under coarse-graining and a suitable change of coordinates. The parity checks of this code are illustrated in \Cref{fig:ising1}.
We can verify exactness as follows. Clearly
\begin{equation}
    \ker \begin{bmatrix}
        1+y \\ 1+x+x^2
    \end{bmatrix}=0
\end{equation}
by the same zero divisors argument as above. We need only demonstrate
\begin{equation}
    \im  \begin{bmatrix}
        1+y \\ 1+x+x^2
    \end{bmatrix}=\ker \begin{bmatrix}
        1+x+x^2 & 1+y
    \end{bmatrix}.
\end{equation}
Since
\begin{equation}
    \begin{bmatrix}
        1+x+x^2& 1+y
    \end{bmatrix}\begin{bmatrix}
        1+y \\
        1+x+x^2\\
    \end{bmatrix}=0
\end{equation}
we have
\begin{equation}
    \im \begin{bmatrix}
         1+y\\ 1+x+x^2
    \end{bmatrix}\subseteq \ker \begin{bmatrix}
        1+x+x^2 & 1+y
    \end{bmatrix}.
\end{equation}
Suppose~$\left[\begin{smallmatrix}
    a \\ b
\end{smallmatrix}\right]\in \ker\left[\begin{smallmatrix}
    1+x+x^2 & 1+y
\end{smallmatrix}\right]$. Then~$(1+x+x^2)a+(1+y)b=0$. We reduce modulo~$1+y$. Since~$R/(1+y)\cong \mathbb{F}_2[x^\pm]$ has no zero divisors it follows that
\begin{equation}
    (1+x+x^2)a\equiv 0 \mod (1+y)\implies a\equiv0 \mod (1+y).
\end{equation}
Hence~$a=(1+y)c$ for some~$c\in R$. Hence~$(1+y)((1+x+x^2)c+b)=0$.
But~$R$ has no zero divisors, so,
\begin{equation}
    (1+x+x^2)c+b=0 \implies (1+x+x^2)c=b
\end{equation}
giving
\begin{equation}
    \begin{bmatrix}
        a\\b
    \end{bmatrix}=\begin{bmatrix}
        (1+y)c\\
        (1+x+x^2)c
    \end{bmatrix}=\begin{bmatrix}
        1+y\\
        1+x+x^2
    \end{bmatrix}c\implies \begin{bmatrix}
        a\\b
    \end{bmatrix}\in \im \begin{bmatrix}
        1+y\\
        1+x+x^2
    \end{bmatrix},
\end{equation}
from which it follows that
\begin{equation}
    \im  \begin{bmatrix}
        1+y \\ 1+x+x^2
    \end{bmatrix}=\ker \begin{bmatrix}
        1+x+x^2 & 1+y
    \end{bmatrix},
\end{equation}
as required. Finally, we take
\begin{equation}
    M=R/(1+x+x^2,1+y)\cong \mathbb{F}_2[x^\pm]/(1+x+x^2)
\end{equation}
and since
\begin{equation}
    1+x+x^2=0 \implies x^3=1
\end{equation}
and
\begin{equation}
    1+x+x^2=0 \implies x^2=1+x
\end{equation}
it follows that
\begin{equation}
    M=\mathbb{F}_2[x^\pm]/(1+x+x^2)\cong \{a+bx:a,b\in \mathbb{F}_2\}\cong \mathbb{F}_2^2
\end{equation}
as an~$\mathbb{F}_2$-vector space.

\begin{figure}
    \centering
    \includegraphics[width=0.95\linewidth]{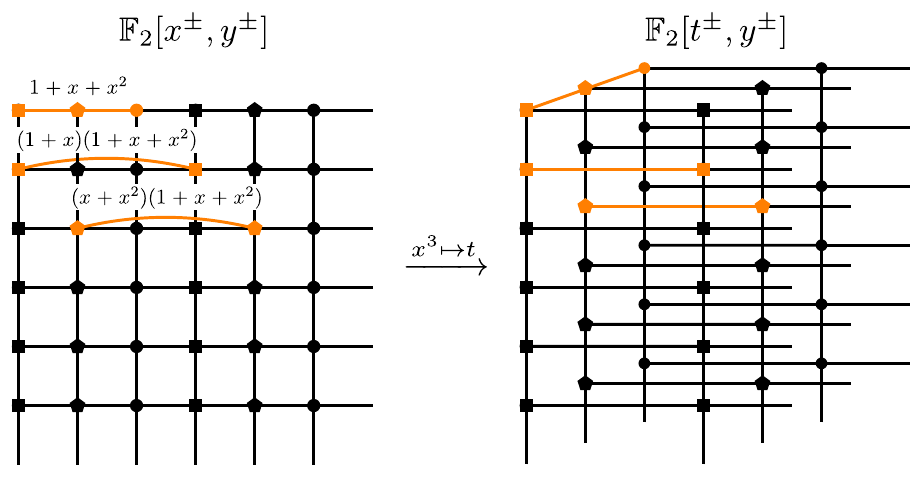}
    \caption{Illustration of how, under coarse-graining and a suitable change of coordinates, the modified repetition code decomposes into three orbits of bits, with the square and pentagonal orbits corresponding to copies of the standard 2D repetition code, which are concatenated into the~$[3,2,2]$ code using the ancillary circular orbit. Since vertical checks are unchanged they are omitted for clarity.}
    \label{fig:ising_coarse}
\end{figure}

Since we have seen that~$x^3$ acts trivially on~$M$, we may choose~$t=x^3$ for our coarse-graining. This corresponds to a coarse-grained ring~$R_0=\mathbb{F}_2[t^\pm,y^\pm]$ with
\begin{equation}
    R=R_0\oplus xR_0\oplus x^2R_0,
\end{equation}
so every horizontal check is an~$R_0$-linear combination of
\begin{equation}
    1+x+x^2,\quad x(1+x+x^2),\quad x^2(1+x+x^2).
\end{equation}
While this does not obviously decompose into copies, consider the invertible change of basis for horizontal generators given by
\begin{equation}
    \begin{bmatrix}
        1 \\1+x\\x+x^2
    \end{bmatrix}=\begin{bmatrix}
        1&0&0\\1&1&0\\0&1&1
    \end{bmatrix}\begin{bmatrix}
        1 \\ x \\ x^2
    \end{bmatrix}
\end{equation}
which corresponds to a new~$R_0$ basis of the horizontal check submodule module~$R$,
\begin{equation}
    R=R_0\oplus (1+x)R_0\oplus (x+x^2)R_0
\end{equation}
which gives
\begin{equation}
    \{1+x+x^2,(1+x)(1+x+x^2),(x+x^2)(1+x+x^2)\}
\end{equation}
as a generating set for the horizontal check actions over~$R_0$. Crucially we have that
\begin{equation}
    (1+x)(1+x+x^2)=1+t,\quad (x+x^2)(1+x+x^2)=x(1+t).
\end{equation}
Under this coordinate change, the coarse-graining decomposes the code into two orbits corresponding to copies of the usual~$(1+t,1+y)$ 2D repetition code over $\mathbb{F}_2[t^{\pm}
,y^\pm]$, coupled with an orbit of ancillas, with associated check generators
\begin{equation}
    \{1+y,1+t,x(1+y),x(1+t),1+x+x^2\}
\end{equation}
where we note that~$x^2(1+y)$ is generated by this set. Indeed, this corresponds to a new~$R_0$ basis of the bit module~$R$,
\begin{equation}
    R=R_0 \oplus xR_0 \oplus (1+x+x^2)R_0,
\end{equation}
with associated check matrix
\begin{equation}
    d^\prime_1 = \left[\begin{array}{ccc|ccc}
        1+t & 0 & 0 & 1+y & 0 & 0\\
        0 & 1+t & 0 & 0 & 1+y & 0\\
        0 & 0 &1 & 0 & 0 &1+y
    \end{array}\right].
\end{equation}
In particular, the code decouples into two copies of the standard~$1+t,1+y$ repetition code with bases~$1$ and~$x$, which are concatenated with an orbit of ancillas with basis~$x^2$ by the~$[3,2,2]$ code with parity check~$111$, with associated generator~$1+x+x^2$, as illustrated in \Cref{fig:ising_coarse}.

Hence, we have illustrated how one may demonstrate that a code defined on an exact sequence which is not transparently equivalent to a `homological' code may nevertheless be decomposed into finitely many copies of that code coupled with ancillas, under coarse-graining and a change of coordinates.

\subsection{\texorpdfstring{Inequivalence of classical translation-invariant fractal codes in~$\mathbb{R}^2$}{Inequivalence of classical translation-invariant fractal codes in R^2}}\label{sec:examples1b}

Conversely, consider binary codes based on Sierpinski carpets~\cite{fractal2,fractal}, sometimes called Newman--Moore or binary fractal liquid codes.
These codes evade the classification of~\cite{li}, as they are defined on a shorter exact sequence than that of cellulations with same symmetry group. While we could in principle lengthen the exact sequence via addition of a contractible complex, this would violate exactness of the dual sequence at degree~$1$.
Similarly, Haah's code, despite being~$\mathbb{Z}^3$-equivariant, is defined on an exact sequence with~$4$ terms, whereas the exact sequence associated with the symmetry group (describing the tiling of~$\mathbb{R}^3$ by cubes) has~$5$ terms, corresponding to a sequence of cubes, squares, edges and vertices resolving the parity module~$\mathbb{F}_p$.
We will demonstrate that the chain complex associated with the binary fractal liquid code resolves a charge module with infinite dimension, and that extending the sequence to be exact at the desired length will force the dual to be non-exact.

\begin{figure}
\centering
    \begin{subfigure}{.5\textwidth}
        \includegraphics[width=0.9\linewidth]{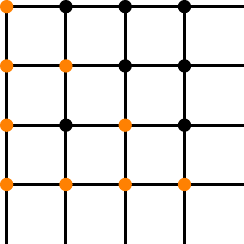}
        \caption{}
        \label{fig:sierpinski}
    \end{subfigure}%
    \begin{subfigure}{.5\textwidth}
        \includegraphics[width=0.9\linewidth]{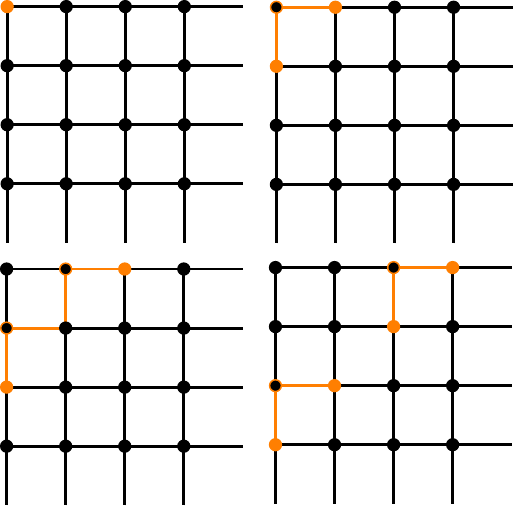}
        \caption{}
        \label{fig:fractal}
    \end{subfigure}
    \caption{(a) Illustration of a codeword in the binary fractal liquid code. Note the repeating Sierpinski carpet fractal structure. (b) Demonstration of the transport of~$1\in F_0$ under successive applications of~$1+x^{-1}+y$.}
\end{figure}

Finite examples of binary fractal liquid codes are defined on~$\{0,\ldots,L-1\}\times \mathbb{Z}_{2L}$ with local constraints of the form
\begin{equation}
    (x,y)+(x,y+1)+(x-1,y)=0.
\end{equation}
over~$\mathbb{F}_2[x^\pm,y^\pm]$.
A codeword of this code in the standard basis is given in \Cref{fig:sierpinski}.

In the infinite limit, we may view these codes as living on the~$\mathbb{Z}^2$ lattice, given by the sequence
\begin{equation}
    R\xrightarrow{1+x^{-1}+y}R
\end{equation}
for~$R=\mathbb{F}_2[x^{\pm},y^{\pm}]$. We can see that this sequence is exact at degree~$1$, i.e.,~$\ker(1+x^{-1}+y)=0$, as~$R$ has no zero divisors. Indeed, we can see that
\begin{equation}
    \dim M=\infty
\end{equation}
for
\begin{equation}
    M=R/\im(1+x^{-1}+y)=R/(1+x^{-1}+y)
\end{equation}
as
\begin{equation}
    R/(1+x^{-1}+y)\cong \mathbb{F}_2[x^{\pm},(1+x^{-1})^{\pm}].
\end{equation}
Then, since~$\mathbb{F}_2[x^{\pm},(1+x^{-1})^{\pm}]$ contains~$\mathbb{F}_2[x]$ as a subring, it follows that $M$ has infinite dimension as an $\mathbb{F}_2$-vector space.

Indeed, we can see that extending the chain complex will lead to a failure of exactness in the dual complex. In particular, extending the sequence to degree~$2$ with a contractible complex
\begin{equation}
    0 \to R \xrightarrow{\id} R \to 0
\end{equation}
we obtain
\begin{equation}
    R \xrightarrow{\left[\begin{smallmatrix}
        1 \\ 0
    \end{smallmatrix}\right]} R^2 \xrightarrow{\left[\begin{smallmatrix}
        0 & 1+x^{-1}+y
    \end{smallmatrix}\right]}R
\end{equation}
with dual
\begin{equation}
    R \xrightarrow{\left[\begin{smallmatrix}
        0 \\ 1+x+y^{-1}
    \end{smallmatrix}\right]} R^2 \xrightarrow{\left[\begin{smallmatrix}
        1 & 0
    \end{smallmatrix}\right]} R.
\end{equation}
Then,~$\ker \left[\begin{smallmatrix}1 & 0\end{smallmatrix}\right]=0 \oplus R$ whereas~$\im \left[\begin{smallmatrix}0 \\ 1+x+y^{-1}\end{smallmatrix}\right]=0 \oplus (1+x+y^{-1})R$. These are only equal if there exists some~$u \in R$ such that
\begin{equation}
    (1+x+y^{-1})u=1,
\end{equation}
but if we suppose that the lowest and greatest powers of~$x$ in~$u$ are~$a$ and~$b$ we will have that~$(1+x+y^{-1})u$ has lowest and greatest powers~$a$ and~$b+1$. Since~$a<b+1$,~$(1+x+y^{-1})u\neq 1$.

Hence, we have seen an example of a translation-invariant code which is not equivalent to copies of a `homological' code and demonstrated both that the associated sequence resolves an infinite-dimensional module, and the obstruction to extending the chain complex to an exact sequence of the desired length.

\subsection{\texorpdfstring{Transportation and enumeration of topological charges in~$\mathbb{R}^D$}{Transportation and enumeration of topological charges in R^D}}\label{sec:examples1c}

Having now seen examples of translation-invariant codes which are equivalent and inequivalent to copies of `homological' codes, we compare these examples to develop an intuition for why the conditions of \Cref{thm:main} are necessary to prove the charge module~$M$ is finite-dimensional, and how the dimension of~$M$ is related to the transport of excitations.

The modified repetition code and the fractal code extended to degree~$2$ are both defined on sequences of the same modules. The distinction between them lies in the structure of their parity checks. In particular, we will show that the modified repetition code has excitations which can be transported by string-like operators.

In the modified 2D repetition code, we had parity checks of the form
\begin{equation}
    1+x+x^2,\quad 1+y.
\end{equation}
We wish to determine whether we can combine these checks to create a `string-like' parity check of the form
\begin{equation}
    1+g^L
\end{equation}
for~$g\in \Gamma$, i.e., if~$1+g^L\in \im d_1$. If we can, it follows that excitations of the code can be transported by applying a string-like operator.
Since~$R$ is commutative we can consider each direction independently.~$1+y$ already satisfies the criteria and for~$1+x+x^2$ we have that
\begin{equation}
    (1+x+x^2)(1+x)=1+x^3.
\end{equation}
Since we can transport excitations by applying a string-like operator, the fact that
\begin{equation}
    M:=\coker d_1
\end{equation}
means that pairs of excitations connected by such a string-like operator represent the same charge. In particular, for any~$f \in \im d_1$,
\begin{equation}
    [f]=0\in M.
\end{equation}
So, when
\begin{equation}
    f=u(1+r)
\end{equation}
for some~$u\in F_0$ and~$r\in R$ it follows that
\begin{equation}
    [u](1+r)=0 \implies [u]=[u]r.
\end{equation}
So, for the modified repetition code we have that
\begin{equation}
    M:=\Span_{\mathbb{F}_2}\{[1]x^i:0\leq i< 3\}
\end{equation}
for $[1]$ a reference charge, where we used that $[u]y=[u]$ for any $u\in F_0$ since $1+y\in \im d_1$, giving
\begin{equation}
    \dim_{\mathbb{F}_2}M\leq 3.
\end{equation}
More generally, where~$F_0\cong R^r$ such that
\begin{equation}
    F_0=z_1R+z_2R+\cdots +z_rR
\end{equation}
and the group possibly has~$D>2$, we instead require
\begin{equation}
    z_i(1+x_j^{L})\in \im d_1,\quad \forall i,j.
\end{equation}
for some~$L$ giving
\begin{equation}
    M:=\Span_{\mathbb{F}_2}\{[z_i]x_1^{a_1}x_2^{a_2}\cdots x_D^{a_D} \mid 0\leq a_j< L_j,\,1\leq i\leq r\}
\end{equation}
where~$L_j$ is the least integer such that
\begin{equation}
    F_0(1+x_j^{L_j})\subseteq \im d_1.
\end{equation}
If we can transport excitations by coarse-grained string-like operators in every direction, then we can move any excitation to a representative in a finite-sized region (i.e., an~$L_1 \times \cdots \times L_D$ hypercube), which we can think of as a fundamental domain of the coarse-graining. Then, every charge (i.e., every excitation up to excitations produced by operators) has a representative in that finite region, giving a finite number of charges.

Conversely, where we know
\begin{equation}
    \dim_{\mathbb{F}_2}M < \infty
\end{equation}
it follows that the action of any~$g\in \Gamma$ on~$M$ must have finite order, so we have that
\begin{equation}
    M(1+g^{L_g})=0 \implies F_0(1+g^{L_g}) \subseteq \im d_1
\end{equation}
for some~$L_g$.

Instead, consider the fractal code. While we have already proven the fractal code has an infinite-dimensional charge module $M$, we may also show that the charge module of the fractal code has infinite dimension only using the fact that the code doesn't have string-like parity checks. Suppose there was some~$r\in R$ such that
\begin{equation}\label{eq:fractal}
    (1+x^{-1}+y)r=1+x^L
\end{equation}
for some~$L$. For any~$r$ the LHS will have two elements with different powers in~$y$, whereas the RHS has no~$y$ contributions, a contradiction. 
Then, by the symmetry of~$x^{-1}$ and~$y$ in the generator, the same is true for~$y$ as
\begin{equation}
    (1+x^{-1}+y)r=1+y^{-L} \implies (1+x^{-1}+y)ry^{L}=1+y^{L}.
\end{equation}
Hence, we cannot confine a representative of each charge to a finite region and~$M$ cannot be finite-dimensional as a $\mathbb{F}_2$-vector space. In particular, there is no element which acts trivially on $M$, so it admits no finite-dimensional representation over $\mathbb{F}_2$.

The failure of this code to satisfy \Cref{eq:fractal} is equivalent to the fact that excitations of the code do not admit transport by string-like operators. 
Indeed, considering \Cref{fig:fractal}, we can clearly see that successive applications of~$1+x^{-1}+y$ to the excitation~$1\in F_0$ results in a fractal branching pattern with
\begin{equation}
    (1+x^{-1}+y)^{2^n}=1+x^{-2^n}+y^{2^n}
\end{equation}
by the Frobenius identity.
Hence, we obtain the sole charge relation
\begin{equation}
    [x^ay^b]=[x^{a-1}y^b]+[x^ay^{b+1}]
\end{equation}
and every individual excitation represents a distinct charge.

While the symmetry of the generator for this code allowed us to rule out any string-like transport from a single case, this will not always be true. In fact, it may be the case that~$M$ has infinite dimension but we still have string-like transport of excitations in certain directions. For instance, consider the chain complex associated with the 2D toric code,
\begin{equation}
    R \xrightarrow{\left[\begin{smallmatrix}
        1+y \\ 1+x
    \end{smallmatrix}\right]}R^2 \xrightarrow{[\begin{smallmatrix}
        1+x &1+y
    \end{smallmatrix}]} R
\end{equation}
for~$R=\mathbb{F}_2[x^\pm,y^\pm]$. Clearly, being the cellular chain complex associated with the tiling of~$\mathbb{R}^2$ by squares, this sequence resolves~$\mathbb{F}_2$ as an~$R$-module. Suppose we instead consider the same sequence for~\mbox{$R=\mathbb{F}_2[x^\pm,y^\pm,z^\pm]$}, corresponding to an infinite number of stacks of the 2D toric code. While each copy of the toric code in the~$xy$ plane will have string-like transport of excitations, we still have an infinite number of independent charge classes
\begin{equation}
    [1],[z],[z^2],\ldots
\end{equation}
corresponding to the decoupled copies of the code.
Essentially, not enough constraints are imposed to guarantee string-like transport of excitations in every direction.

\subsection{Obstructions to classifying equivariant hyperbolic codes}\label{sec:examples1d}
So far, we have seen that the commutative property of~$\mathbb{F}_2[x_1^\pm,\ldots,x_D^\pm]$ offers a clear intuition for classifying topological charges by the transport of excitations. In particular, there is a one-to-one correspondence between finite-dimensionality of a charge module and the string-like transportation of excitations in every direction, which is determined uniquely by the string-like transport of excitations by generators of the symmetry group. We will demonstrate how moving to a non-Abelian hyperbolic symmetry group will create issues for the approaches explored above.

Consider the 2D repetition code defined on the tiling generated by
\begin{equation}
    G_{6,4}^+=\langle \rho,\sigma \mid \rho^6=\sigma^4=(\rho\sigma)^2=e\rangle.
\end{equation}
This already presents a few obstructions. For one, the group is not commutative. Another more easily resolved issue is that the group doesn't have a free action on cells of the tiling, so the cellular chain complex is not a sequence of finite-rank free~$G_{6,4}^+$-modules by default.

The elements are associated with triangles of the canonical triangulation of~$\{6,4\}$ w.r.t.\ vertices at midpoints of faces. The generator~$\rho$ corresponds to rotations w.r.t.\ faces,~$\sigma$ corresponds to rotations w.r.t.\ vertices, and~$\rho\sigma$ corresponds to reflection across edges. Hence, we can associate faces, edges and vertices of the tiling with cosets via
\begin{equation}
    \mathcal{F}:=G_{6,4}^+/\langle \rho \rangle,\quad \mathcal{E}:=G_{6,4}^+/\langle \rho\sigma \rangle,\quad \mathcal{V}:=G_{6,4}^+/\langle \sigma \rangle.
\end{equation}
The homological code is then defined on the cellular complex
\begin{equation}
    \mathbb{F}_2[\mathcal{F}]\xrightarrow{\partial_2} \mathbb{F}_2[\mathcal{E}] \xrightarrow{\partial_1}\mathbb{F}_2[\mathcal{V}]
\end{equation}
where~$\partial_i$ is the cellular boundary map from~$i$-cells to~$(i-1)$-cells.

To resolve the issue of freeness, we restrict to a torsion-free subgroup of~$G_{6,4}^+$. Consider
\begin{equation}
    \varphi:G_{6,4}^+\to C_3 \rtimes D_8:=\langle a,r,s \mid a^3=r^4=s^2=1,\,srs^{-1}=r^{-1},\,rar^{-1}=a^{-1},\,sas^{-1}=a\rangle
\end{equation}
with
\begin{equation}
    \varphi(\rho)=as,\quad \varphi(\sigma)=r.
\end{equation}
These satisfy
\begin{equation}
    |\varphi(\rho)|=6,\quad |\varphi(\rho\sigma)|=2,\quad |\varphi(\sigma)|=4
\end{equation}
and generate~$C_3 \rtimes D_8$, so~$\varphi$ is surjective and
\begin{equation}
    \Gamma =\ker \varphi,\quad [G_{6,4}^+:\Gamma]=24
\end{equation}
is torsion-free and normal. It follows that, where~$R=\mathbb{F}_2[\Gamma]$, the homological code is given by
\begin{equation}
    R^4 \xrightarrow{\partial_2} R^{12}\xrightarrow{\partial_2} R^6
\end{equation}
as a sequence of finite-rank free right~$R$-modules with right~$\Gamma$-action given by
\begin{equation}
    x\cdot g=g^{-1}x.
\end{equation}

Since this sequence describes a cellulation of a contractible surface ($\mathbb{H}^2$), we know we have an exact sequence
\begin{equation}
    0 \to R^4 \to R^{12} \to R^6 \to \mathbb{F}_2 \to 0,
\end{equation}
so by construction we have that
\begin{equation}
    M:=\coker \partial_1 =\mathbb{F}_2
\end{equation}
is finite-dimensional.

Suppose instead that we wish to upper bound the dimension of~$M$ from the maps themselves, as was possible in the Euclidean case. We know that~$\Gamma$ is the fundamental group of the genus~$2$ surface,\footnote{For a demonstration of how we can prove this see \Cref{a:construction}.} so
\begin{equation}
    \Gamma = \langle a_1,b_1,a_2,b_2 \mid a_1b_1a_1^{-1}b_1^{-1}a_2b_2a_2^{-1}b_2^{-1}=e\rangle.
\end{equation}
Suppose for the sake of demonstration that we could prove
\begin{equation}
    [z](1+a_i^{L_i})=0 \in M \implies [z]=[z]a_i^{L_i}
\end{equation}
for some~$[z]\in R^6$, and the same for each~$b_j$. Then, for any~$g\in \Gamma$ we have
\begin{equation}
    [z](1+a_1^{L_1})\cdot g=0 \implies [zg](1+ g^{-1}a_1^{L_1}g)=0,
\end{equation}
whereas
\begin{equation}
    [zg](1+a_1^{L_1})=0\implies [z](1+ga_1^{L_1}g^{-1})\cdot g=0.
\end{equation}
Crucially, demonstrating that an element of~$R$ annihilates a topological charge doesn't guarantee it can annihilate translations of that charge. The fact that an excitation is transported by a string-like operator associated with a particular group element does not obviously imply that translations of that excitation are transported by any translation of the operator. This is essentially the main complication introduced by hyperbolic geometry and non-commutative rings in general. Since a pair of excitations separated by~\mbox{$1+x$} at one location on~$\mathbb{Z}^D$ will have all translates separated by~$1+x$, we can easily determine that any excitations related by translation in the~$x$ direction represent the same topological charge. Furthermore, since all translations on~$\mathbb{Z}^D$ commute, we can understand all equivalence classes of excitations generator-wise. Conversely, translating a pair of excitations on a hyperbolic lattice by the same action may result in them no longer having the same separation, so there is no guarantee that translations of excitations represent the same topological charge. Accordingly, we are no longer able to guarantee that there are a finite number of charges by considering generators separately.

\begin{figure}
    \centering
    \includegraphics[width=0.9\linewidth]{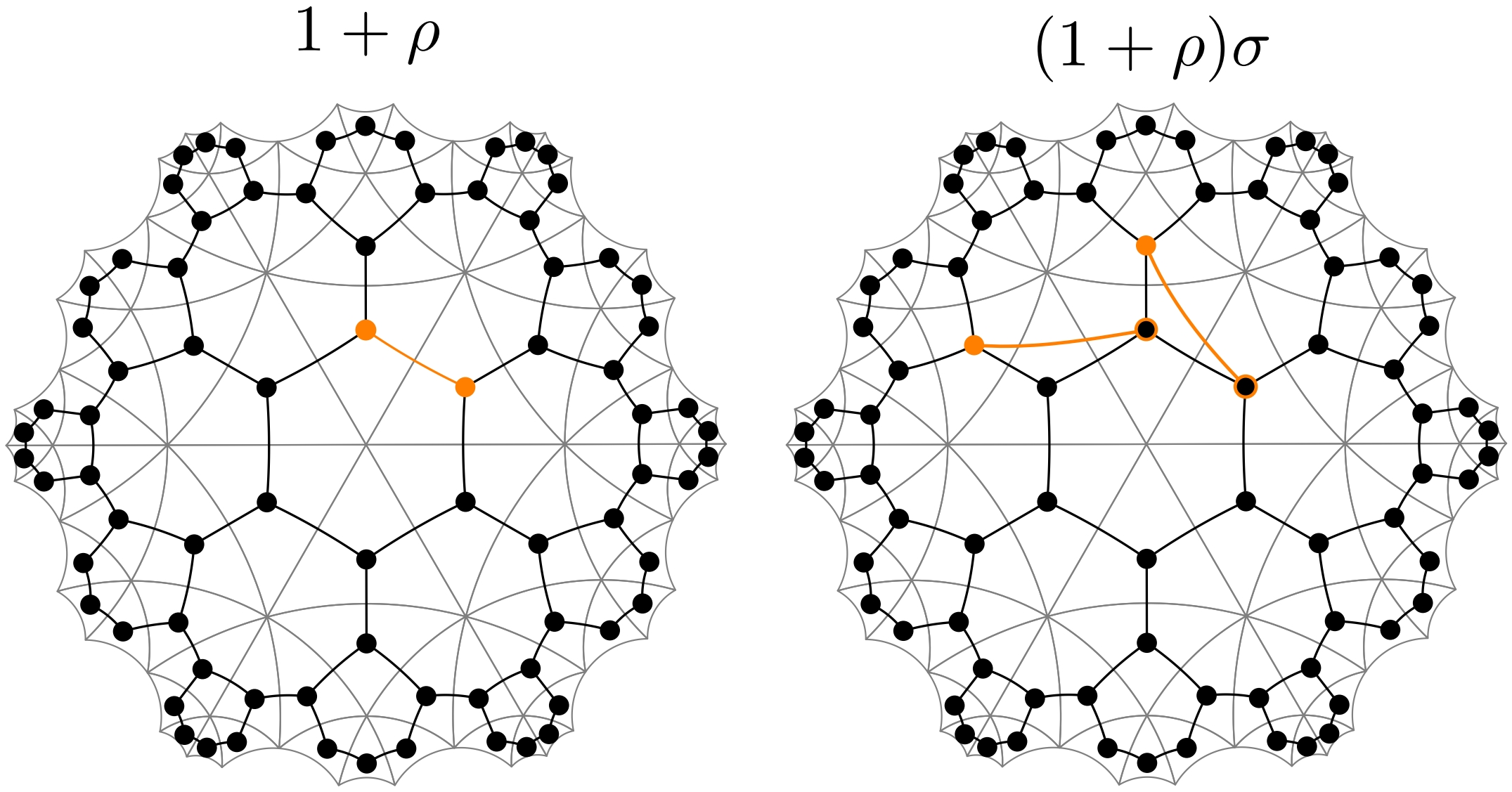}
    \caption{Illustration of non-commutativity of~$G_{r,s}^+$ leading to a pair of excitations related by the generator~$\rho$ having a nontrivial relation under translation by~$\sigma$.}
    \label{fig:hyperbolic}
\end{figure}

This is difficult to illustrate pictorially for the standard hyperbolic homological code, but the point can be made considering the action of~$G_{r,s}^+$ on itself. In \Cref{fig:hyperbolic} we can see that a pair of `excitations' related by a group generator have translates which are not related by the same generator.

Given the similarities between homological codes in all spaces, we might expect that a similar intuition could exist in the hyperbolic case. Despite this, we have seen that the intuition developed above for the Euclidean case fails to obviously generalise. Indeed, whilst the methods used to assert finite-dimensionality of~$M$ in~\cite{haah,li} are not as straightforward as the arguments used above, they too fail to generalise.

\section{Classification of equivariant CSS codes}\label{sec:main}
In this section, we begin by extending the main result of~\cite{li} to CSS codes defined on sequences of finite-rank free~$R$-modules where~$R=\mathbb{F}_p[\Gamma]$ with~$\Gamma=\pi_1(X)$ for~$X$ a closed, connected, aspherical manifold and~$p$ prime. The key to extending the result lies in \Cref{thm:main}, which allows us to guarantee that the sequence on which our code is defined resolves an $R$-module~$M$ which is finite-dimensional as an~$\mathbb{F}_2$-vector space without appealing to the commutativity of~$R$. In addition to this, we explicitly describe how the trivial infinite codes classified by this scheme are reduced to finite size instances, and how the classification descends.

We clarify here that, while \Cref{thm:main} is proven for projective sequences equivariant w.r.t.\ Poincar\'e duality groups, we only classify free sequences equivariant w.r.t.\ fundamental groups of manifolds.
We restrict to free modules since projective modules lack the same interpretation as being generated by free orbits under the group action. More practically, codes defined on such sequences may not be qLDPC as a result.
The restriction to fundamental groups follows as we wish to compare a code to finitely many copies of some canonical `homological' code, which must itself correspond to a resolution of~$\mathbb{F}_p$ by finite-rank free~$R$-modules. For manifold groups such a resolution always exists, being given by a cellular chain complex associated with a tiling of the universal cover of the manifold. However,~$\Gamma\in \operatorname{PD}_D^p$ is only guaranteed to have a finite-length, finitely generated \emph{projective} equivariant chain complex resolving~$\mathbb{F}_p$.

First, since we consider sequences of right~$R$-modules, we define the right action
\begin{equation}
    x\cdot g = g^{-1}x
\end{equation}
such that the right action corresponds to deck transformations on the universal cover. When we refer to an operation as local or having bounded range we take this to refer to the path metric on the universal cover~$\widetilde{X}$.

Let
\begin{equation}
    F_{i+1}\xrightarrow{d_{i+1}} F_{i}\xrightarrow{d_i} F_{i-1}
\end{equation}
be a sequence of finite-rank free right~$R$-modules such that~$d_{i+1}$ and~$d_i$ are finite matrices over~$R$ and
\begin{equation}
    d_i\circ d_{i+1}=0.
\end{equation}
For a reference cell~$x_0$, elements~$g\in R$ represent the cells~$g^{-1}x_0$. Where we associate the spaces of~$Z$ stabiliser generator labels with~$F_{i+1}$, generalised~$Z$ operators with~$F_i$, and virtual~$X$ excitations with~$F_{i-1}$, this sequence defines a~$\Gamma$-equivariant code. A finitely supported~$Z$ operator~$z\in F_{i}$ produces no~$X$ syndrome where
\begin{equation}
    d_{i}z=0
\end{equation}
and is a~$Z$ stabiliser where
\begin{equation}
    z\in \im d_{i+1}.
\end{equation}
Hence, the space of finite support~$Z$ logical representatives on the infinite universal cover is given by
\begin{equation}
    \ker d_{i}/\im d_{i+1}
\end{equation}
and the exactness condition
\begin{equation}
    \ker d_i=\im d_{i+1}
\end{equation}
means there are no~$Z$ logical operators with finite support. It may be the case that the~$Z$ stabiliser generators themselves satisfy local relations which lie in~$\ker d_{i+1}$, which we may capture by introducing a further free module~$F_{i+2}$ and a map~$d_{i+2}:F_{i+2}\to F_{i+1}$. In the other direction, it may be the case that virtual~$X$ excitations satisfy local relations which lie in~$\ker d_{i-1}$. We may capture these by introducing a further free module~$F_{i-2}$ and a map~$d_{i-1}:F_{i-1}\to F_{i-2}$.

We may extend this sequence of free modules and~$R$-linear maps in both directions to form a sequence
\begin{equation}
    F_\bullet := 0\to F_{D}\xrightarrow{d_{D}} F_{D-1} \xrightarrow{d_{D-1}}\cdots \xrightarrow{d_2} F_1 \xrightarrow{d_1} F_0.
\end{equation}
As in~\cite{li} we assume that this sequence is exact everywhere except possibly at~$F_0$.

Considering the~$X$ basis, we may similarly define a cochain complex in the dual picture; of course, the space of virtual~$Z$ excitations is exactly the space of~$X$ stabiliser generator labels and so on. Specifically, the~$R$-linear dual of any~$F_i$ is given by
\begin{equation}
    F^i=\textnormal{Hom}_R(F_i,R)
\end{equation}
which is itself a finite-rank free left~$R$-module via
\begin{equation}
    (r\cdot \varphi)(x)=r\cdot \varphi(x)
\end{equation}
for~$r\in R,x\in F_i,\varphi\in F^i$. The dual of the~$R$-linear map~$d_i$ is given by
\begin{equation}
    \begin{split}
        d_i^\dagger:F^{i-1}&\to F^i\\
        \varphi&\mapsto \varphi\circ d_i
    \end{split}
\end{equation}
which clearly satisfies
\begin{equation}
    d_{i+1}^\dagger\circ d_i^\dagger(\varphi)=d_{i+1}^\dagger(\varphi\circ d_i)=\varphi\circ d_i\circ d_{i+1}=0
\end{equation}
for all~$\varphi\in F^{i-1}$. Furthermore,
\begin{equation}
    d_i^\dagger(r\cdot \varphi)(x)=(r\cdot \varphi)(d_i(x))=r\cdot \varphi(d_i(x))=(r\cdot d_i^\dagger(\varphi))(x)
\end{equation}
for all~$\varphi \in F^{i-1},r\in R,x\in F_i$ and so~$d_i^\dagger$ is a left~$R$-linear map. Hence, we have obtained an~$R$-equivariant sequence of left~$R$-modules
\begin{equation}
    F^\bullet = 0\to F^0\xrightarrow{d_1^\dagger}F^1\xrightarrow{d_2^\dagger}\cdots \xrightarrow{d_{D-1}^\dagger}F^{D-1}\xrightarrow{d_D^\dagger} F^D
\end{equation}
which we further assume to be exact everywhere except possibly at~$F^D$, meaning the same is true for~$X$ as is for~$Z$ and any choice of length~$2$ CSS complex will have growing distance in a tower of finite quotients.

We can easily see that stabiliser generators will be local as follows. Boundary maps between finite-rank free~$R$-modules are~$R$ valued matrices, with entries being finite sums of elements in~$\Gamma$ with coefficients in~${\mathbb{F}_p}$. Noting that~$\Hom_R(R^{f_i},R)\cong R^{f_i}$, for a given (co)chain complex the interaction range of a stabiliser generator is upper bounded by the maximum word length of a group element with nonzero coefficient in the matrices~$d_{i+1}$ and~$d_i^\dagger$. Since~$\Gamma$ is the fundamental group of a manifold this descends to the path length associated with the word under the associated deck action on the universal cover.

Returning to the primal chain complex, recall that it is exact everywhere, except possibly at~$F_0$. Hence, suppose we take
\begin{equation}
    M:=F_0/\im d_1.
\end{equation}
Then, we obtain a free resolution of~$M$ by right~$R$-modules given by
\begin{equation}
    F_\bullet \to M\to 0.
\end{equation}
Where we associate~$Z$ Pauli operators with degree~$1$,~$F_0$ is the space of (virtual) configurations of violated~$X$ checks. Then, the quotient~$M=F_0/\im d_1$ is the space of equivalence classes of (virtual) violated~$X$ checks up to excitations created by physical~$Z$ operators. Crucially, this means that understanding the structure of~$M$ will allow us to categorise the types of topological charges which may exist in such a code.

We have shown that any~$\Gamma$-equivariant code over a sequence of right~$\mathbb{F}_p[\Gamma]$-modules arises as a finite-rank free resolution of~$M$ for some right~$\mathbb{F}_p[\Gamma]$-module~$M$. Since the homology of such a sequence determines the logical structure of any CSS code defined on it, the uniqueness of projective resolutions (\Cref{lem:res}) means any sequence resolving the same module~$M$ will have an isomorphic logical structure.

In particular, consider a sequence associated with some cellulation of~$X$ lifted to its universal cover,~$\widetilde{X}$, given by
\begin{equation}
    C_\bullet:= 0\to C_D\xrightarrow{\partial_D} C_{D-1} \xrightarrow{\partial_{D-1}} \cdots \xrightarrow{\partial_2} C_1 \xrightarrow{\partial_1} C_0
\end{equation}
where here
\begin{equation}
    C_i:=C_i(\widetilde{X};\mathbb{F}_p)
\end{equation}
denotes the space of~$i$-cells and~$\partial_i$ is the cellular boundary map~$\partial_i:C_i\to C_{i-1}$.

Since~$X$ is closed, its cellulation is finite, and~$\widetilde{X}$ is a regular covering of~$X$ with deck group~$\Gamma$. Hence, each~$C_i$ is a finite-rank free right~$R$-module, with~$R$-basis given by a choice of representative from each~$\Gamma$-orbit of~$i$-cells. Furthermore, since~$X$ is aspherical,~$\widetilde{X}$ is contractible. Hence, the sequence is exact everywhere except at~$C_0$, where we have~$H_0(C_\bullet)=\mathbb{F}_p$, since~$\widetilde{X}$ is connected. Hence,
\begin{equation}
    C_\bullet \xrightarrow{\varepsilon} \mathbb{F}_p\to 0
\end{equation}
is exact everywhere for
\begin{equation}
    \varepsilon:C_0\to \mathbb{F}_p
\end{equation}
the augmentation map taking vertices to~$1$, with~$\mathbb{F}_p$ the trivial right~$R$-module such that~$\varepsilon$ is an~$R$-module homomorphism. To see how, note that
\begin{equation}
    \varepsilon\circ \partial_1=0
\end{equation}
since the boundary of an oriented edge is the difference of its final and intial vertex, and hence~$\varepsilon$ induces the map
\begin{equation}
    \overline{\varepsilon}:C_0/\im \partial_1=H_0(C_\bullet) \to \mathbb{F}_p,
\end{equation}
which is clearly an isomorphism, giving
\begin{equation}
    \ker \varepsilon = \im \partial_1
\end{equation}
as required.

It follows that the lift of any cellulation of a closed, connected, aspherical~$D$-dimensional manifold is a finite-rank free resolution of~$\mathbb{F}_p$ as an~$R$-module. Fixing such a chain complex~$C_\bullet$, we will sometimes refer to it as the `homological code', since a CSS code defined on any three-term subcomplex will be a homological code on the associated cellulation.

At this point we diverge slightly from the construction in~\cite{li} to gain an alternative interpretation of coarse-graining which may be more natural for the non-Abelian case. We use the following.

\begin{lemma}\label{lem:free_reso_tensor}
    For a group~$\Gamma$ with~$R={\mathbb{F}_p}[\Gamma]$, let~$C_\bullet\to {\mathbb{F}_p}\to 0$ be a projective resolution of the trivial right~$R$-module~${\mathbb{F}_p}$. For any~$R$-module~$M$, there exists a choice of action such that the complex
    \begin{equation}
        C_\bullet \otimes_{{\mathbb{F}_p}} M
    \end{equation}
    is a projective resolution of~$M$.

    Furthermore, where~$C_\bullet$ is a free resolution, so is~$C_\bullet \otimes_{{\mathbb{F}_p}} M$.
\end{lemma}
\begin{proof}
    See \Cref{a:lem:free_reso_tensor}.
\end{proof}

Recall that in~\cite{li} coarse-graining is presented as a means to ensure that topological charges are preserved by generators of the symmetry group. Then, taking~$\dim_{\mathbb{F}_p} M$ copies of the homological code with that same coarse-graining we can establish chain homotopy equivalence by \Cref{lem:res}. Instead, we take the tensor product~$C_\bullet \otimes_{\mathbb{F}_p} M$, which is chain homotopy equivalent to~$F_\bullet$ by~$\mathbb{F}_p \otimes_{\mathbb{F}_p} M\cong M$, \Cref{lem:free_reso_tensor} and \Cref{lem:res}.

Thus, we find that~$F_\bullet$ is chain homotopy equivalent to~$C_\bullet$ with coefficients in~$M$. Where~$\Gamma$ is the fundamental group of a manifold, this corresponds to assigning coefficients in~$M$ to cells of the associated tiling. Under the full action of~$R$ this need not split into distinct copies of~$C_\bullet$, since we may have non-trivial twisting on the~$M$ factor. Specifically, consider some~$x\in \mathbb{Z}^D$ such that
\begin{equation}
    m_1x=m_2
\end{equation}
for~$m_1,m_2\in M$. Then, for any~$c\in C_i$ we have that
\begin{equation}
    (c\otimes m_1)\cdot x=cx\otimes m_2,
\end{equation}
hence, translation by~$x$ has changed the coefficient in~$M$, analogous to taking us into a different copy of the homological code. Our objective is then to coarse-grain such that translations preserve the coefficient in~$M$, effectively decoupling~$C_\bullet \otimes_{\mathbb{F}_p} M$ into distinct copies.

In the Euclidean case, coarse-graining referred to rescaling the integer lattice, such that the new restricted group of symmetries has a trivial action on the coefficient in~$M$. While hyperbolic space lacks the same notion of scale-invariance, this is equivalent to restricting the symmetry group to a normal subgroup with a trivial action on~$M$. 
Analogously, we wish to consider restricting ourselves to a group of symmetries~$\Gamma_0\leq \Gamma$ which have a trivial action on~$M$. Then, under the coarse-grained subgroup~$\Gamma_0$, any code defined on~$F_\bullet$ will have isomorphic logical group to~$\dim_{\mathbb{F}_p} M$ decoupled copies of the analogous homological code on~$C_\bullet$, i.e., we will have
\begin{equation}
    (C_\bullet \otimes_{\mathbb{F}_p} M)\big|_{\mathbb{F}_p[\Gamma_0]}\cong \bigoplus_a C_\bullet \big|_{\mathbb{F}_p[\Gamma_0]}
\end{equation}
for some~$\mathbb{F}_p$-basis~$\{m_a\}_a$ of~$M$.

We may guarantee the existence of such a~$\Gamma_0$ where
\begin{equation}
    m:=\dim_{\mathbb{F}_p} M <\infty.
\end{equation}
Then, it follows that there exists a representation
\begin{equation}
    \rho: \Gamma \to GL(M)\cong GL_{m}(\mathbb{F}_p).
\end{equation}
Taking
\begin{equation}
    \Gamma_0:=\ker \rho
\end{equation}
we have that every~$\gamma\in \Gamma_0$ has a trivial action on~$M$, so
\begin{equation}
    M\big|_{\mathbb{F}_p[\Gamma_0]}\cong \mathbb{F}_p^{ m}
\end{equation}
giving
\begin{equation}
    (C_\bullet \otimes_{\mathbb{F}_p} M)\big|_{\mathbb{F}_p[\Gamma_0]}\cong \left(C_\bullet \big|_{\mathbb{F}_p[\Gamma_0]}\right)^{ \oplus m}
\end{equation}
as required.

We may guarantee that~$\dim_{\mathbb{F}_p} M <\infty$ by the following.

\main*
\begin{proof}
    See \Cref{a:thm:main}.
\end{proof}

The idea behind the proof is to establish an isomorphism
\begin{equation}
    \Hom_R(M,V)\cong (U \otimes_{\mathbb{F}_p} V)^\Gamma.
\end{equation}
natural in~$V$, where~$U= \mathcal{O}^\lor\otimes_{\mathbb{F}_p}\coker d_D^\dagger$ for~$\mathcal{O}^\lor$ the~$\mathbb{F}_p$-dual of the orientation module of~$X$. Then, taking~$V=M$, the identity map~$\id_M$ corresponds to an invariant tensor
\begin{equation}
    t=\sum_{j=1}^n u_j \otimes m_j \in (U \otimes_{\mathbb{F}_p} M)^\Gamma
\end{equation}
Using that the~$u_j$ are linearly independent and~$t$ is fixed by~$\Gamma$, we can see that
\begin{equation}
    W:=\Span_{{\mathbb{F}_p}}\{m_1,\ldots,m_n\},
\end{equation}
the~$\mathbb{F}_p$-span of charge classes~$\{m_j\}_j$, is closed under translation and is therefore an~$R$-submodule of~$M$. Using naturality of the isomorphism we can show that the quotient map~$M \to M/W$ vanishes, hence~$M=W$ and~$M$ is finite-dimensional.

The intuition for this is that~$\id_M$ corresponds to a globally consistent assignment of excitations to charge classes on the cell complex described by~$F_\bullet$. This, via Poincar\'e duality, corresponds to assigning a~$\Gamma$-invariant finite tensor with charge class components to vertices of a cellulation of~$X$. Crucially, the charge class components of that tensor span a submodule of~$M$ which is finite-dimensional as an $\mathbb{F}_p$-vector space. So, to assign each excitation to its associated charge class is to assign a set of charge classes spanning a finite-dimensional space to the canonical object~$X$, whose symmetry group generates the infinite code from a finite set of representatives. 

While the machinery employed to prove it here is more complicated than the interpretation given in \Cref{sec:examples1c}, the intuition is the same. The non-commutativity of~$R$ obstructs a demonstration that every charge can be transported to a finite region, but by demonstrating that a finite-dimensional span of charge classes is fixed by~$\Gamma$, we can show that it spans~$M$.

Returning to the picture above recall that, by construction, each term of~$F_\bullet$ is a finite-rank free~$R$-module, i.e., has the form
\begin{equation}
    F_i\cong R^{f_i}
\end{equation}
for some finite~$f_i$. Now, let
\begin{equation}
    r_0:=[\Gamma:\Gamma_0]
\end{equation}
and take~$R_0:=\mathbb{F}_p[\Gamma_0]$. Clearly~$R$ is a finite-rank free~$R_0$-module of rank~$r_0$ and it follows immediately that each~$F_i$ is a finite-rank free~$R_0$-module by
\begin{equation}
    R\cong R_0^{r_0}
\end{equation}
giving
\begin{equation}
    F_i\cong R^{f_i}\cong R_0^{r_0f_i}.
\end{equation}
For clarity, we will use a subscript~$0$ to indicate an~$R_0$-module where we could also view the object as an~$R$-module. I.e.,
\begin{equation}
    F_{i,0}:=F_i\big|_{R_0}=\operatorname{Res}_{R_0}^R F_i.
\end{equation}
Notably, duality is compatible with coarse-graining, so the coarse-graining of the dual module is the dual of the coarse-grained module.

We find that
\begin{equation}
    M_0\cong \mathbb{F}_p^{m}
\end{equation}
as an~$R_0$-module, and the restricted sequence gives a finite free resolution of~$\mathbb{F}_p^{m}$ over~$R_0$,
\begin{equation}
    F_{\bullet,0} := 0 \to R_0^{r_0f_D}\to R_0^{r_0f_{D-1}}\to \cdots \to R_0^{r_0f_1} \to R_0^{r_0f_0}.
\end{equation}
Then, take
\begin{equation}
    C_{\bullet,0}:=C_{\bullet}\big|_{R_0}.
\end{equation}
Since~$\Gamma_0$ has finite index in~$\Gamma$,~$R$ is finite-rank free as a right~$R_0$-module. Hence, restricting to~$\Gamma_0$ preserves finite-rank freeness and the chain complex~$C_\bullet$ is a finite-rank free resolution of~$\mathbb{F}_p$ as the trivial~$R_0$-module. The quotient
\begin{equation}
    X_0:=\widetilde{X}/\Gamma_0
\end{equation}
is a finite cover of~$X$. Its universal cover is still~$\widetilde{X}$, this time with deck group~$\Gamma_0$, and the cellular chain complex of the cover, now with a~$\Gamma_0$ action, is~$C_{\bullet,0}$. Taking~$m$ copies of this sequence we obtain a finite-rank free resolution
\begin{equation}
    C_{\bullet,0}^{\oplus m} \to \mathbb{F}_p^m\to 0.
\end{equation}
Hence via
\begin{equation}
    M_0\cong \mathbb{F}_p^{m}
\end{equation}
we have by \Cref{lem:res} that
\begin{equation}
    F_{\bullet,0} \simeq C_{\bullet,0}^{\oplus m},
\end{equation}
i.e., the resolutions are chain homotopy equivalent.

Hence we have demonstrated that sequences satisfying the assumptions of \Cref{thm:main} are chain homotopy equivalent to copies of a free resolution of~$\mathbb{F}_p$, which for~$\Gamma$ the fundamental group of a manifold~$X$, may be taken to be the homological code associated with a cellulated regular cover of~$X$ up to coarse-graining of the symmetry group.

We consider infinite codes with no finitely supported logical operators because families of codes with growing distance are obtained taking quotients of these codes by finite-index normal subgroups
\begin{equation}
    \Gamma_i\lhd \Gamma_0.
\end{equation}
By reducing the infinite~$\Gamma$ symmetry to some finite quotient symmetry in this manner, we obtain finite instances of codes, analogously to obtaining a finite toric code from the infinite case by restricting from~$\mathbb{Z}^2$ to some~$\mathbb{Z}_l\times \mathbb{Z}_m$. So far, we have only established a logical isomorphism between codes with trivial logical groups; the practically significant consequence is that this isomorphism descends to finite quotients.
In particular, let
\begin{equation}
    X_i:=\widetilde{X}/\Gamma_i
\end{equation}
with quotient map
\begin{equation}
    \pi_i:\Gamma_0\to \Gamma_0/\Gamma_i.
\end{equation}
We will explicitly construct a finite quotient of such a code and demonstrate how the isomorphism descends. In \Cref{sec:finite} we will demonstrate that Hamiltonian equivalence similarly descends.

We first consider the case of taking quotients w.r.t.~$\Gamma_0$. At each degree~$j$ we identify elements of~$F_{j,0}$ related by~$\Gamma_0$,
\begin{equation}
    F_j^{[0]}:=F_{j,0}/\Span_{\mathbb{F}_p}\{xg-x:x\in F_{j,0},\,g\in \Gamma_0\}\cong F_{j,0}\otimes_{R_0} \mathbb{F}_p.
\end{equation}
Since~$F_{j,0}\cong R_0^{r_0f_j}$ this gives
\begin{equation}
    F_j^{[0]} \cong \mathbb{F}_p^{r_0f_j}.
\end{equation}
The boundary maps descend to this quotient by~$R_0$-linearity, giving a finite-dimensional chain complex~$F
_{\bullet}^{[0]}$. We apply the same quotienting operation to the homological complex~$C_\bullet$, identifying elements related by~$\Gamma_0$, to obtain
\begin{equation}
    C_j^{[0]}:=C_{j,0}/\Span_{\mathbb{F}_p}\{xg-x:x\in C_{j,0},\,g\in \Gamma_0\}\cong C_{j,0} \otimes_{R_0} \mathbb{F}_p.
\end{equation}
Where~$\Gamma$ is the fundamental group of some manifold~$X$ this corresponds both to taking the quotient of the cellulation of~$\widetilde{X}$ w.r.t.\ $\Gamma_0$, and to lifting the cellulation of~$X$ to~$X_0$ according to the covering map~$\pi:X_0 \to X$.
In the terminology of~\cite{BreuckmannEberhardt2021}, taking coinvariants in this way corresponds to taking the balanced product with the trivial module~$\mathbb{F}_p$.
Since the chain maps and homotopies establishing equivalence as~$R_0$-modules are also~$R_0$-linear they descend to these quotients and we find that
\begin{equation}
    F_\bullet^{[0]} \simeq C_\bullet^{[0]\oplus m}
\end{equation}
giving
\begin{equation}
    H_i(F_\bullet^{[0]}) \cong H_i(C_\bullet^{[0]\oplus m}) \cong H_i(C_\bullet^{[0]})^{\oplus m},
\end{equation}
i.e., the finite quotient code with~$\Gamma_0$-equivariance has the same logical structure as~$m$ copies of the homological code defined on~$C_{\bullet}$.

More generally, for each finite-index normal subgroup~$\Gamma_i \lhd \Gamma_0$, we obtain a finite code with symmetry group~$\Gamma_0/\Gamma_i$. This is equivalent to choosing a finite regular cover~$X_i \to X_0$. We let
\begin{equation}
    r_i:=[\Gamma:\Gamma_i]
\end{equation}
for~$i\geq 1$. Every matrix over~$R_0$ and the chain maps establishing homotopy equivalence descend to this quotient since they are~$R_0$-linear maps. Let
\begin{equation}
    G_i:=\Gamma_0/\Gamma_i,\quad R_i=\mathbb{F}_p[G_i].
\end{equation}
We have
\begin{equation}
    |G_i|=[\Gamma_0:\Gamma_i]=\frac{r_i}{r_0}
\end{equation}
which is the degree of the cover~$X_i \to X_0$ with deck group~$G_i$. The quotient homomorphism
\begin{equation}
    \pi_i:\Gamma_0\to G_i
\end{equation}
extends linearly to a ring homomorphism
\begin{equation}
    \pi_i:R_0\to R_i,\quad \sum_{g\in \Gamma_0}a_gg\mapsto \sum_{g\in \Gamma_0} a_g\pi_i(g).
\end{equation}
This homomorphism allows us to construct a finite CSS complex with~$G_i$ symmetry, with each of the boundary maps over~$R_0$ being replaced by its image under~$\pi_i$, identifying qudits and checks related by~$\Gamma_i$ whilst preserving distinct translations corresponding to elements of~$G_i$.

Since
\begin{equation}
    F_{j,0}\cong R_0^{r_0f_j}
\end{equation}
the resulting modules are
\begin{equation}
    F_j^{[i]}:=F_{j,0}\otimes_{R_0} R_i \cong R_i^{r_0f_j}
\end{equation}
giving a sequence
\begin{equation}
    F_\bullet^{[i]}:= 0 \to R_i^{r_0f_D}\to R_i^{r_0f_{D-1}}\to\cdots \to R_i^{r_0f_1}\to R_i^{r_0f_0}
\end{equation}
which defines a CSS code at the~$j$-th level with~$n_j^{(i)}=|G_i|r_0f_j=r_if_j$ physical qudits. Similarly, we quotient the homological complex by~$\Gamma_i$ via
\begin{equation}
    C_\bullet^{[i]} :=C_{\bullet,0}\otimes_{R_0}R_i,
\end{equation}
corresponding to taking the cellular complex of~$X_i=\widetilde{X}/\Gamma_i$.

Furthermore, it is easy to verify that, under this quotient, the sequence defines a chain complex and, furthermore, that it preserves the chain maps and homotopies establishing
\begin{equation}
    F_{\bullet,0} \simeq C_{\bullet,0}^{\oplus m}.
\end{equation}
Hence, we obtain
\begin{equation}
    F_\bullet^{[i]}\simeq C_\bullet^{[i]\oplus m}
\end{equation}
giving
\begin{equation}
    H_j(F_\bullet^{[i]})\cong H_j(C_\bullet^{[i]})^{\oplus m}
\end{equation}
and the logical equivalence descends to finite quotients.

\subsection{Equivalence of equivariant CSS codes}\label{sec:main_a}

Returning to the coarse-grained infinite case, we will demonstrate that one can establish Hamiltonian equivalence using a constant-depth Clifford circuit. In this section we take everything as an~$R_0=\mathbb{F}_p[\Gamma_0]$-module and therefore omit the subscript~$0$ for brevity. Consider
\begin{equation}
    F_\bullet,\quad C_\bullet^{\oplus m}
\end{equation}
finite-rank free~$R_0$-resolutions of the same module~$M\cong \mathbb{F}_p^m$, as above.

We wish to show that there exist finite sums~$E_\bullet,E_\bullet^\prime$ of complexes
\begin{equation}
    0\to R_0^n \xrightarrow{\id} R_0^n \to 0
\end{equation}
such that
\begin{equation}
    F_\bullet\oplus E_\bullet \cong C_{\bullet}^{\oplus m} \oplus E_\bullet^\prime.
\end{equation}
Crucially, since any such~$E_\bullet,E_\bullet^\prime$ has no homology, adding to it a resolution can change the rank of adjacent modules without affecting the module being resolved. Then, since the complexes we have obtained are still finite-rank free resolutions of the same~$R_0$-module, we can apply the same quotienting methodology as before to obtain finite quotients with the same conclusion. We construct an isomorphism which may be viewed as a corollary to Schanuel's lemma. Giving the isomorphism as a product of simple shears and reflections will allow us to later bound the circuit depth required to implement the operation.

\begin{lemma}[\textbf{Lemma 10.109.1 \cite{stacks}}]\label{lem:iso}
    Let~$p:A\to N$ and~$q:B\to N$ be surjective homomorphisms of right~$R_0$-modules, with both~$A$ and~$B$ projective. Then, there exist lifts~$u:A \to B$ and~$v:B \to A$ satisfying~$qu=p$ and~$pv=q$ such that the two shears
    \begin{equation}
        U=\begin{bmatrix}
            \id_A & 0 \\
            u & \id_B
        \end{bmatrix},\quad V=\begin{bmatrix}
            \id_A & -v \\
            0 & \id_B
        \end{bmatrix}
    \end{equation}
    composed with the reordering~$\tau(a,b)=(b,a)$ define an isomorphism~$\Phi=\tau UV$ from~$A\oplus B$ to~$B \oplus A$ satisfying
    \begin{equation}
        (q,0)\circ \Phi=(p,0).
    \end{equation}
\end{lemma}

In particular, since~$A,B$ are projective modules the existence of such~$u,v$ follows by definition. Then we have the following.

\begin{proposition}[\textbf{Prop. 8.1 \cite{brown}}]
    For~$A,B$ and~$N$ all modules,~$A$ is projective if and only if for every surjection~$q:B \to N$ and every map~$p:A \to N$ there is a map~$u:A \to B$ such that~$p=qu$.
\end{proposition}

Both~$U$ and~$V$ are invertible, with inverses obtained by negating off-diagonal entries, so~$UV$ is an automorphism of~$A\oplus B$. Then, for~$(a,b)\in A \oplus B$,
\begin{equation}
    (0,q)\Psi(x,y)=q(y+u(x-vy))=q(y)+p(x)-pv(y)=p(x)=(p,0)
\end{equation}
as required.

Then, where~$\tau:A \oplus B \to B \oplus A$ swaps summands we have that the isomorphism
\begin{equation}
    \Phi:=\tau \circ \Psi
\end{equation}
satisfies
\begin{equation}
    (q,0)\circ \Phi=(p,0).
\end{equation}
Composition with~$\tau$ is simply a book-keeping device which will allow us to keep the original summands on the LHS for both chain complexes.

To see the relationship to Schanuel's lemma, consider the exact sequences
\begin{equation}
    0 \to \ker p \to A \to N \to 0
\end{equation}
and
\begin{equation}
    0 \to \ker q \to B \to N \to 0
\end{equation}
giving~$\ker p \oplus B \cong \ker q \oplus A$. Crucially, this isomorphism may be established through construction of the commutative diagram
\[\begin{tikzcd}
	0 & {\ker p \oplus B} & {A \oplus B} & N & 0 \\
	0 & {\ker q\oplus A} & {B \oplus A} & N & 0
	\arrow[from=1-1, to=1-2]
	\arrow[from=1-2, to=1-3]
	\arrow[from=1-2, to=2-2]
	\arrow[from=1-3, to=1-4]
	\arrow[from=1-3, to=2-3]
	\arrow[from=1-4, to=1-5]
	\arrow[equals, nfold, from=1-4, to=2-4]
	\arrow[from=2-1, to=2-2]
	\arrow[from=2-2, to=2-3]
	\arrow[from=2-3, to=2-4]
	\arrow[from=2-4, to=2-5]
\end{tikzcd}\]
whose vertical arrows are isomorphisms. While Schanuel's lemma states the leftmost arrow as its consequence, we use the second arrow.

We cannot overstate the importance of this diagram; the commutative diagram constructed above describes a chain isomorphism between the two resolutions. The proof of the generalised Schanuel's lemma for~$D>2$ proceeds by induction using the~$D=2$ case on short exact sequences of the type above, and in doing, constructs exactly the chain isomorphism we require as a by-product. The following construction is therefore essentially a proof of \Cref{lem:schanuel} using the explicit isomorphism derived above.

We have two free resolutions of~$\mathbb{F}_p^m$,
\begin{equation}
    0\to \cdots \to F_{i+1} \xrightarrow{d_{i+1}} F_i \xrightarrow{d_i} F_{i-1} \xrightarrow{d_{i-1}} \cdots \xrightarrow{\varepsilon_F} \mathbb{F}_p^m \to 0
\end{equation}
and
\begin{equation}
    0\to \cdots \to C_{i+1}^{\oplus m} \xrightarrow{\partial_{i+1}} C_i^{\oplus m} \xrightarrow{\partial_i} C_{i-1}^{\oplus m} \xrightarrow{\partial_{i-1}}\cdots \xrightarrow{\varepsilon_C} \mathbb{F}_p^m \to 0.
\end{equation}
We apply \Cref{lem:iso} with~$\varepsilon_F:F_0\to M$ and~$\varepsilon_C:C_0^{\oplus m} \to M$ serving as~$p$ and~$q$ respectively to obtain an isomorphism
\begin{equation}
    \Phi_0: F_0\oplus C_0^{\oplus m} \to C_0^{\oplus m} \oplus F_0
\end{equation}
satisfying
\begin{equation}
    (\varepsilon_C,0)\circ \Phi_0=(\varepsilon_F,0).
\end{equation}
Then, we add
\begin{equation}
    0 \to C_0^{\oplus m} \xrightarrow{\id} C_0^{\oplus m} \to 0
\end{equation}
to degrees~$1$ and~$0$ of~$F_\bullet$ and
\begin{equation}
    0 \to F_0 \xrightarrow{\id} F_0 \to 0
\end{equation}
to degrees~$1$ and~$0$ of~$C_\bullet^{\oplus m}$, obtaining the commuting diagram
\[\begin{tikzcd}[column sep=large]
	\cdots & {F_1 \oplus C_0^{\oplus m}} & {F_0 \oplus C_0^{\oplus m}} & M & 0 \\
	\cdots & {C_1^{\oplus m} \oplus F_0} & {C_0^{\oplus m} \oplus F_0} & M & 0
	\arrow[from=1-1, to=1-2]
	\arrow["{d_1 \oplus \id_{C_0^{\oplus m}}}", from=1-2, to=1-3]
	\arrow["{\varepsilon_F \oplus 0}", from=1-3, to=1-4]
	\arrow["{\Phi_0}", from=1-3, to=2-3]
	\arrow[from=1-4, to=1-5]
	\arrow[equals, nfold, from=1-4, to=2-4]
	\arrow[from=2-1, to=2-2]
	\arrow["{\partial_1 \oplus \id_{F_0}}", from=2-2, to=2-3]
	\arrow["{\varepsilon_C \oplus 0}", from=2-3, to=2-4]
	\arrow[from=2-4, to=2-5]\mathrlap{.}
\end{tikzcd}\]
Hence, we have that
\begin{equation}
    \Phi_0(\ker(\varepsilon_F,0))=\ker(\varepsilon_C,0).
\end{equation}
Since the sequences are exact, we have that the boundary maps
\begin{equation}
    d_1 \oplus \id_{C_0^{\oplus m}}\quad\textnormal{and}\quad \partial_1 \oplus \id_{F_0}
\end{equation}
are surjections onto the augmentations' kernels. We take
\begin{equation}
    p_1:=\Phi_0\circ (d_1 \oplus \id_{C_0^{\oplus m}}):F_1\oplus C_0^{\oplus m}\to \ker(\varepsilon_C,0)
\end{equation}
and
\begin{equation}
    q_1:=\partial_1 \oplus \id_{F_0}:C_1^{\oplus m}\oplus F_0\to \ker(\varepsilon_C,0)
\end{equation}
with~$F_1\oplus C_0^{\oplus m}$ and~$C_1^{\oplus m}\oplus F_0$ clearly both finite-rank free~$R_0$-modules. Hence, we obtain two resolutions of~$\ker(\varepsilon_C \oplus 0)$ given by
\begin{equation}
    0 \to \cdots \to F_{2} \to F_1 \oplus C_0^{\oplus m} \xrightarrow{p_1} \ker(\varepsilon_C \oplus 0) \to 0
\end{equation}
and
\begin{equation}
    0 \to \cdots \to C_{2}^{\oplus m} \to C_1^{\oplus m} \oplus F_0 \xrightarrow{q_1} \ker(\varepsilon_C \oplus 0) \to 0\mathrlap{.}
\end{equation}
Using the same strategy as before, we add the contractible complexes
\begin{equation}
    0 \to C_1^{\oplus m} \oplus F_0\xrightarrow{\id} C_1^{\oplus m}\oplus F_0 \to 0
\end{equation}
and
\begin{equation}
    0 \to F_1 \oplus C_0^{\oplus m} \xrightarrow{\id} F_1 \oplus C_0^{\oplus m} \to 0\mathrlap{,}
\end{equation}
obtaining the commuting diagram
\[\begin{tikzcd}
	\cdots & {F_2\oplus C_1^{\oplus m} \oplus F_0} & {F_1 \oplus C_0^{\oplus m} \oplus C_1^{\oplus m} \oplus F_0} & {\ker(\varepsilon_C \oplus 0)} & 0 \\
	\cdots & {C_2^{\oplus m} \oplus F_1 \oplus C_0^{\oplus m}} & {C_1^{\oplus m} \oplus F_0 \oplus F_1 \oplus C_0^{\oplus m}} & {\ker(\varepsilon_C \oplus 0)} & 0
	\arrow[from=1-1, to=1-2]
	\arrow[from=1-2, to=1-3]
	\arrow["{p_1}", from=1-3, to=1-4]
	\arrow["{\Phi_1}", from=1-3, to=2-3]
	\arrow[from=1-4, to=1-5]
	\arrow[equals, nfold, from=1-4, to=2-4]
	\arrow[from=2-1, to=2-2]
	\arrow[from=2-2, to=2-3]
	\arrow["{q_1}", from=2-3, to=2-4]
	\arrow[from=2-4, to=2-5]
\end{tikzcd}\]
which can be augmented to obtain
\[\begin{tikzcd}
	\cdots & {F_2\oplus C_1^{\oplus m} \oplus F_0} & {F_1 \oplus C_0^{\oplus m} \oplus C_1^{\oplus m} \oplus F_0} & F_0 \oplus C_0^{\oplus m} & M & 0 \\
	\cdots & {C_2^{\oplus m} \oplus F_1 \oplus C_0^{\oplus m}} & {C_1^{\oplus m} \oplus F_0 \oplus F_1 \oplus C_0^{\oplus m}} & C_0^{\oplus m} \oplus F_0 & M & 0
	\arrow[from=1-1, to=1-2]
	\arrow[from=1-2, to=1-3]
	\arrow[from=1-3, to=1-4]
	\arrow["{\Phi_1}", from=1-3, to=2-3]
	\arrow["{\varepsilon_F \oplus 0}", from=1-4, to=1-5]
    \arrow["{\Phi_0}", from=1-4, to=2-4]
	\arrow[equals, nfold, from=1-5, to=2-5]
	\arrow[from=2-1, to=2-2]
	\arrow[from=2-2, to=2-3]
	\arrow[from=2-3, to=2-4]
	\arrow["{\varepsilon_C \oplus 0}", from=2-4, to=2-5]
    \arrow[from=1-5, to=1-6]
	\arrow[from=2-5, to=2-6]\mathrlap{.}
\end{tikzcd}\]
We iterate this procedure. At step~$i<D$ we add the contractible complexes
\begin{equation}
    0 \to C_i^{\oplus m}\oplus F_{i-1} \oplus C_{i-2}^{\oplus m} \oplus \cdots  \xrightarrow{\id} C_i^{\oplus m}\oplus F_{i-1} \oplus C_{i-2}^{\oplus m} \oplus \cdots \to 0
\end{equation}
and
\begin{equation}
    0 \to F_i \oplus C_{i-1}^{\oplus m} \oplus F_{i-2}\oplus \cdots  \xrightarrow{\id} F_i \oplus C_{i-1}^{\oplus m} \oplus F_{i-2}\oplus \cdots  \to 0
\end{equation}
at degrees~$i+1$ and~$i$ using an isomorphism~$\Phi_i$ as given by \Cref{lem:iso}. Following step~$D-1$ we have two exact resolutions, call them~$\widehat{F}_\bullet$ and~$\widehat{C}_\bullet$, with degree~$D$ differentials
\begin{equation}
    \hat{d}_D:\widehat{F}_D \to \ker(\hat{d}_{D-1}),\quad \hat{\partial}_D:\widehat{C}_D \to \ker(\hat{\partial}_{D-1})
\end{equation}
being isomorphisms. To see how, note that, by exactness at degree~$D-1$, both maps are surjective. Furthermore, exactness at degree~$D$ along with no term at degree~$D+1$ gives injectivity. Then, because~$\Phi_{D-1}$ commutes with the degree~$D-1$ differentials it restricts to an isomorphism
\begin{equation}
    \Phi_{D-1}:\ker \hat{d}_{D-1} \cong \ker \hat{\partial}_{D-1}.
\end{equation}
Then, we may take
\begin{equation}
    \Phi_D:=\hat{\partial}_D^{-1}\circ \Phi_{D-1} \circ \hat{d}_D
\end{equation}
with inverse taken on
\begin{equation}
    \ker\hat{\partial}_{D-1}.
\end{equation}
Significantly, the map~$\Phi_D$ is exactly the isomorphism guaranteed to exist by \Cref{lem:schanuel}, i.e., we have proven generalised Schanuel's lemma. For our purposes, this map is an~$R_0$-module isomorphism and satisfies
\begin{equation}
    \hat{\partial}_D\circ\Phi_D=\Phi_{D-1}\circ \hat{d}_D,
\end{equation}
so commutes with the differentials of the resolution. Hence, we have constructed isomorphisms in every degree which commute with all differentials, i.e., a chain isomorphism, establishing that
\begin{equation}
    F_\bullet \oplus E_\bullet \cong C_\bullet^{\oplus m} \oplus E_\bullet^\prime 
\end{equation}
as a complex of right~$R_0$-modules for~$E_\bullet,E_\bullet^\prime$ direct sums of elementary complexes
\begin{equation}
    0\to R_0^n \xrightarrow{\id} R_0^n \to 0,
\end{equation}
as required.

We can demonstrate that the maps induce a transformation between the~$X$ and~$Z$ stabilisers of the two codes. Take
\begin{equation}
    \widehat{F}^i:=\Hom_{R_0}(\widehat{F}_i,R_0).
\end{equation}
Where we associate Pauli operators with degree~$i$ we can define a Pauli module
\begin{equation}
    P_i(\widehat{F})=\widehat{F}_i\oplus \widehat{F}^i
\end{equation}
with elements~$(z,x)$ corresponding to the Pauli operator~$Z(z)X(x)$ up to phase, i.e., the symplectic space of Pauli operators. The associated stabiliser module is given by
\begin{equation}
    S_i(\widehat{F})=\im \hat{d}_{i+1} \oplus \im \hat{d}_i^\dagger \subseteq P_i(\widehat{F}).
\end{equation}
We obtain a natural map
\begin{equation}
\begin{split}
    \widehat{F}^i \oplus \widehat{F}_i&\to R_0\\
    (x,z)&\mapsto x(z)
\end{split}
\end{equation}
which we can easily verify computes the overlap of~$x$ and~$z$ (i.e., the commutation of~$X(x)$ and~$Z(z)$) as the coefficient of the identity element. Accordingly, for
\begin{equation}
    \tau:R_0 \to \mathbb{F}_p,\quad \tau\left(\sum_{g\in \Gamma_0}a_gg\right)=a_e
\end{equation}
we take
\begin{equation}
    \langle x,z\rangle=\tau(x(z))
\end{equation}
and define the symplectic form
\begin{equation}
\begin{split}
    \omega :  P_i(\widehat{F}) &\to \mathbb{F}_p\\
    ((z,x),(z^\prime,x^\prime))&\mapsto \langle x^\prime,z\rangle- \langle x ,z^\prime\rangle 
\end{split}
\end{equation}
which satisfies
\begin{equation}
    \omega(v,w)=\tau\left(v^\dagger \begin{bmatrix}
        0 &I\\
        -I& 0
    \end{bmatrix}w\right).
\end{equation}

Then, the chain isomorphisms
\begin{equation}
    \Phi_i :\widehat{F}_i \cong \widehat{C}_i
\end{equation}
admit natural maps
\begin{equation}
    (\Phi_i^{-1})^{\dagger}:\widehat{F}^i \cong \widehat{C}^i
\end{equation}
which together induce maps between Pauli modules
\begin{equation}
    T_i:P_i(\widehat{F}) \to P_i(\widehat{C})
\end{equation}
given by
\begin{equation}
    T_i(z,x)=(\Phi_i(z),(\Phi_i^{-1})^{\dagger}x)
\end{equation}
which preserves the symplectic inner product, i.e., preserves commutation, since
\begin{equation}
    (\Phi_i^{-1})^{\dagger}(x)(\Phi_i(z))=x(\Phi_i^{-1}\circ \Phi_i(z))= x(z)
\end{equation}
where, recall, the superscript~$\dagger$ denotes the functional induced by~$R$-duality.

Then, considering the action of~$T_i$ on~$S_i(\widehat{F})$ we find
\begin{equation}
\begin{split}
    T_i(S_i(\widehat{F}))&=\Phi(\im \hat{d}_{i+1})\oplus (\Phi_i^{-1})^{\dagger}(\im \hat{d}_i^\dagger)\\
    &=\im \hat{\partial}_{i+1}\oplus \im(\hat{\partial}_i^\dagger)\\
    &=S_i(\widehat{C}).
\end{split}
\end{equation}
Hence,~$T_i$ is an isomorphism which preserves the commutation relations of arbitrary Pauli operators and maps the stabiliser group of the first code onto the stabiliser group of the second code.

Finally, as in \Cref{sec:li}, we have that the additional summands in the symplectic sequence
\begin{equation}
    \widehat{F}^{i+1} \oplus \widehat{F}_{i-1} \to P_i(\widehat{F}) \to \widehat{F}_{i-1} \oplus \widehat{F}^{i+1},
\end{equation}
given by
\begin{equation}
    E_{i+1} \oplus E^{i-1} \to E_{i} \oplus E^i \to E_{i-1} \oplus E^{i+1},
\end{equation}
can be decomposed into summands
\begin{equation}
    R \xrightarrow{\left[\begin{smallmatrix}
        1 \\ 0
    \end{smallmatrix}\right]} R^2 \xrightarrow{\left[\begin{smallmatrix}
        0 & 1
    \end{smallmatrix}\right]} R,\quad R \xrightarrow{\left[\begin{smallmatrix}
        0 \\ 1
    \end{smallmatrix}\right]} R^2 \xrightarrow{\left[\begin{smallmatrix}
        1 & 0
    \end{smallmatrix}\right]} R,
\end{equation}
$R \to 0 \to 0$ and~$0 \to 0 \to R$. The first two types correspond to tensoring ancillas and, therefore, their removal preserves Hamiltonian equivalence. The last two have no effect on the stabiliser module and can also be removed. The same argument holds for the summands
\begin{equation}
    E^\prime_{i+1} \oplus E^{\prime i-1} \to E^\prime_{i} \oplus E^{\prime i} \to E^\prime_{i-1} \oplus E^{\prime i+1}.
\end{equation}

In fact, we can make an even stronger claim:~$T_i$ may be implemented by a constant depth Clifford circuit.

\begin{theorem}\label{thm:circuit}
    Let~$R_0=\mathbb{F}_p[\Gamma_0]$ and let~$\Phi_i$ be a chain isomorphism constructed via application of \Cref{lem:iso}. Suppose physical qudits occupy degree~$1\leq i < D$. Then the symplectic transformation
    \begin{equation}
        T_i=\begin{bmatrix}\Phi_i & 0\\
        0 & (\Phi_i^{-1})^\dagger\end{bmatrix}
    \end{equation}
    can be implemented using a constant depth local Clifford circuit.
\end{theorem}
\begin{proof}
    See \Cref{a:thm:circuit}.
\end{proof}

The requirement~$1\leq i<D$ is natural since the code with qudits at degree~$D$ will have no~$Z$ stabilisers. Hence, we have the following.

\begin{corollary}\label{cor:strong}
    Let~$\Gamma=\pi_1(X)$ for a closed, connected, aspherical~$D$-manifold~$X$ with~$R={\mathbb{F}_p}[\Gamma]$ for~$p$ prime. Let~$F_\bullet$ be a resolution of an~$R$-module~$M$ by finite-rank free right~$R$-modules
    \begin{equation}
        F_\bullet = F_D \xrightarrow{d_D} \cdots \xrightarrow{d_1} F_0
    \end{equation}
    with dual complex
    \begin{equation}
        F^\bullet = 0 \to F^0 \xrightarrow{d_1^\dagger} \cdots \xrightarrow{d_D^\dagger} F^D 
    \end{equation}
    exact everywhere except possibly~$F^D$. Then the CSS code obtained from the chain complex
    \begin{equation}
        F_{i+1} \xrightarrow{d_{i+1}} F_i \xrightarrow{d_i} F_{i-1}
    \end{equation}
    for~$1\leq i <D$ has an identical formal stabiliser group to finitely many copies of a CSS code obtained from the cellular chain complex
    \begin{equation}
        C_{i+1} \to C_i \to C_{i-1}
    \end{equation}
    associated with the lift of some tiling of~$X$ to the universal cover~$\widetilde{X}$, up to coarse-graining of the symmetry group~$\Gamma_0\leq \Gamma$, the addition of product-state ancillas, and a constant-depth local Clifford circuit.
\end{corollary}

\subsection{Equivalence of finite instances of equivariant codes}\label{sec:finite}

So far we have established Hamiltonian equivalence for families of equivariant CSS codes without finitely supported logical operators, as well as sketching how logical equivalence descends to finite quotients. In this section, we explicitly demonstrate that Hamiltonian equivalence also descends to finite quotients, on the more general class of equivariant stabiliser codes.

\begin{definition}[\textbf{Quotient codes}]
    Fix some group~$\Gamma$ and let~$R=\mathbb{F}_p[\Gamma]$. Let~$\widetilde{\mathcal{S}}$ be a formal stabiliser group on~$p$-dimensional qudits with associated symplectic stabiliser complex a sequence of~$R$-modules
    \begin{equation}
        G \xrightarrow{\sigma} P \xrightarrow{\epsilon} E.
    \end{equation}
    Consider any~$\Gamma_i \lhd \Gamma$ with
    \begin{equation}
        [\Gamma:\Gamma_i]<\infty
    \end{equation}
    and take~$R_i=\mathbb{F}_p[\Gamma/\Gamma_i]$. The \emph{quotient code} of~$\widetilde{\mathcal{S}}$ with respect to~$\Gamma_i$, is defined by the stabiliser group~$\mathcal{S}^{[i]}$ with symplectic stabiliser complex
    \begin{equation}
        G^{[i]} \xrightarrow{\sigma^{[i]}} P^{[i]} \xrightarrow{\epsilon^{[i]}} E^{[i]}
    \end{equation}
    a sequence of~$R_i$-modules, where for an~$R$-module~$V$ and an~$R$-linear homomorphism~$\varphi:V \to U$ we have
    \begin{equation}
        \begin{split}
            V^{[i]}:=V \otimes_{R} R_i,\quad \varphi^{[i]}:V^{[i]} &\to U^{[i]}, \\
            v \otimes r &\mapsto \varphi(v)\otimes r.
        \end{split}
    \end{equation}
\end{definition}

We note that this construction reduces the stabiliser modules, which only specify the stabilisers up to phase, however, for a stabiliser module corresponding to a frustration-free stabiliser group we may always choose phases such that the quotient code is also frustration free, which we do implicitly.
Also, the definition given for the reduction of homomorphisms is analogous, where the modules are finite-rank free, to reducing the associated matrices element-wise under the quotient ring homomorphism
\begin{equation}
    \pi_i:R \to R_i
\end{equation}
as was done in \Cref{sec:main}.

The following theorem, which establishes the descent of Hamiltonian equivalence to finite quotients, is essentially a bookkeeping exercise which demonstrates that the quotient of a code augmented with ancillas is equivalent to augmenting the quotient of that code with ancillas.

\begin{lemma}\label{lem:finite}
    Let~$\widetilde{\mathcal{S}}_A$ and~$\widetilde{\mathcal{S}}_B$ be CSS groups defined on chain complexes of finite-rank free modules over~$R=\mathbb{F}_p[\Gamma]$. Consider any~$\Gamma_i \lhd \Gamma$ with
    \begin{equation}
        [\Gamma:\Gamma_i]<\infty
    \end{equation}
    and take~$R_i=\mathbb{F}_p[\Gamma/\Gamma_i]$.
    Suppose that the associated infinite codes are Hamiltonian equivalent under the trivial coarse-graining~$\Gamma$\footnote{We may always take the original symmetry group considered to be the required coarse-graining group without loss of generality.}, the addition of finitely many free~$\Gamma$-orbits of ancilla qudits,\footnote{If the ancillas are not generated freely the augmented codes will not have~$\Gamma$-invariant stabiliser groups. If there are infinitely many orbits of ancillas the quotient codes will not be finite.} and the symplectic transformation
    \begin{equation}
        T: \widehat{P}_A \cong \widehat{P}_B
    \end{equation}
    established by \Cref{thm:circuit}, where~$\widehat{P}$ denotes the direct sum of~$P$ with ancilla qudit modules. 
    Then, the codes defined by the quotient stabiliser groups~$\mathcal{S}_A^{[i]}$ and~$\mathcal{S}_B^{[i]}$ are Hamiltonian equivalent.

    Furthermore, if the infinite codes are strongly Hamiltonian equivalent, so are their associated quotient codes.
\end{lemma}
\begin{proof}
    See \Cref{a:finite}.
\end{proof}

With the descent of strong Hamiltonian equivalence to finite quotients demonstrated above, \Cref{thm:equiv}, the generalisation of \Cref{cor:strong} to finite quotients, follows immediately.

\depth*

\subsection{\texorpdfstring{Classification of equivariant CSS codes with metachecks on~$\mathbb{H}^2$}{Classification of equivariant CSS codes with metachecks on H^2}}\label{sec:main_haah}

We also obtain the exact analogue of the main result of~\cite{haah} for hyperbolic surfaces, although only for CSS codes.

\haah*

We first highlight a few differences from the statement of \Cref{thm:haah}. Firstly, we don't consider phase, since we work with CSS codes.

Secondly, Haah does not assume that the stabiliser group is obtained by the translation of finitely many orbits of operators under~$\Gamma$ (up to phase, for non-CSS codes), or equivalently, that the stabiliser module is finitely generated, since this follows from the fact that~$R$ is Noetherian, meaning the Pauli module, of which the stabiliser module will be a submodule, is finitely generated. Then, since the frustration free infinite group~$\widetilde{\mathcal{S}}$ is this module viewed an additive group up to phase, the result follows.

Notably, the requirement that the stabiliser module is finitely generated is equivalent to assuming a uniform bound on the interaction range of the set of generators. In particular, suppose each generator of~$\widetilde{\mathcal{S}}$ is supported on a set of qudits of diameter at most~$L$. For any qudit in that support, translate it to a representative of its orbit. The equivalent translate of that generator is then supported in the radius~$L$ ball around that representative. Since there are finitely many qudit orbit representatives, each of those balls contains finitely many qudits. 
Furthermore, each qudit has finitely many single qudit Pauli operators. It follows that only finitely many patterns of generators are possible up to phase, and these generate the stabiliser module. Conversely, if the stabiliser module is finitely generated then we can choose a finite-rank free stabiliser generator label module and the stabiliser map producing the stabiliser module as its image is a matrix over~$R$ with finitely supported entries.

Thirdly, Haah refers to the group~$\widetilde{\mathcal{S}}$ acting on sites of a lattice, with finitely many qudits at each site, whereas we refer to~$\widetilde{\mathcal{S}}$ acting on finitely many free orbits of qudits. Finitely many qudits at the sites of a lattice corresponds to the same number of free orbits under the action of the group relating the lattice sites. We adopt the more general view above since it makes no assumption about the specific embedding of the qudit orbits beyond the inter-orbit symmetry required for the theorem, allowing for more general embeddings w.r.t.\ the symmetry of a lattice.

We first treat the case of the torus and Klein bottle, with~$\Gamma\cong \mathbb{Z}^2$ and~$\Gamma \cong \langle a,b|aba^{-1}=b^{-1}\rangle$ respectively. The case of the torus is covered by \Cref{thm:haah} where use the fact noted above, that Haah's assumption of qudits living at lattice sites is represented in the algebra by the strictly weaker condition, that they are generated by finitely many free orbits. The case of the Klein bottle is also covered by \Cref{thm:haah} where we note that the orientation preserving subgroup of~$\Gamma$ is the torus double cover~$\langle a^2,b\rangle \cong \mathbb{Z}^2$. So, under coarse-graining by an index~$2$ normal subgroup the assumptions of \Cref{thm:haah} are satisfied. This idea, that codes with symmetry groups which virtually satisfy the assumptions of \Cref{thm:haah} admit the same classification, is developed and extended to \Cref{thm:main} and its corollaries in \Cref{sec:general}.

Having resolved the cases where~$X$ has no curvature, we consider the case of negatively curved~$X$. The construction will differ in a few ways from that of~\cite{haah}. As mentioned previously, we consider CSS codes, so will treat the primal and dual complexes separately; we will demonstrate the obstruction to obtaining the result for non-CSS codes. Since we are unable to apply the polynomial formalism to non-Abelian group algebras we will use the formalism developed above. We already showed in \Cref{sec:segue} how to understand Haah's formalism through the language of this work and~\cite{li}. Indeed, we can easily verify that the only material obstruction to applying our \Cref{thm:equiv} to codes with metachecks  (i.e., without exactness at stabiliser modules) as considered in~\cite{haah} is the proof that we can choose~$\sigma$ injective with a finite-rank free domain of generator labels. In the Euclidean case, this was demonstrated using Hilbert's syzygy theorem, Gr\"obner bases and Quillen--Suslin; all results and methodologies that apply only to the polynomial rings describing Abelian group algebras. We will demonstrate that we may always find such a~$\sigma$, up to the addition of finitely many ancillas.

We again let~$R=\mathbb{F}_p[\Gamma]$ for~$p$ prime. Such a code is described by the chain complex
\begin{equation}
    F_\bullet = F_2 \xrightarrow{d_2} F_1 \xrightarrow{d_1}F_0
\end{equation}
and the cochain complex
\begin{equation}
    F^\bullet = F^0 \xrightarrow{d_1^\dagger} F^1 \xrightarrow{d_2^\dagger}F^2
\end{equation}
with
\begin{equation}
    \ker d_1 = \im d_2,\quad \ker d_2^\dagger=\im d_1^\dagger
\end{equation}
and
\begin{equation}
    F_i \cong F^i,\quad  F_1 \cong R^{qr}
\end{equation}
for some~$r$, where we used the fact that every excitation is associated with the syndrome produced by a stabiliser, and
\begin{equation}
    F_2\cong R^{t_Z},\quad F^0\cong R^{t_X}
\end{equation}
for some~$t_X,t_Z$ giving the number of independent orbits of stabiliser generator labels. Crucially, we have a stabiliser module
\begin{equation}
    S= \im d_2 \oplus \im d_1^\dagger
\end{equation}
such that
\begin{equation}
    \mathcal{S}=\langle Z(z),X(x):z\in \im d_2,\,\,x\in \im d_1^\dagger \rangle.
\end{equation}

We currently do not have that either sequence is exact everywhere except possibly at its endpoint, however, taking
\begin{equation}
    S_Z:=\im d_2=\ker d_1,\quad S_X:=\im d_1^\dagger = \ker d_2^\dagger
\end{equation}
with inclusions
\begin{equation}
    \iota:S_Z \to F_1,\quad \jmath:S_X \to F^1
\end{equation}
we have exact sequences
\begin{equation}
    0 \to S_Z \xrightarrow{\iota} F_1 \xrightarrow{d_1} F_0 \to \coker d_1 \to 0
\end{equation}
and
\begin{equation}
    0 \to S_X \xrightarrow{\jmath} F^1 \xrightarrow{d_2^\dagger} F^2 \to \coker d_2^\dagger \to 0\mathrlap{.}
\end{equation}
We will demonstrate that~$S_Z$ and~$S_X$ are projective, which will allow us to make the sequences free up to the addition of contractible complexes. We demonstrate projectivity for~$S_Z$; an analogous argument holds for~$S_X$.

Consider the cellular chain complex associated with any tiling of~$\widetilde{X}$ lifted from~$X$ with deck group~$\Gamma$ and coefficients in~$\mathbb{F}_p$:
\begin{equation}
    C_\bullet =0\to C_2 \to C_1 \to C_0 \to \mathbb{F}_p\to 0.
\end{equation}
This is a resolution of~$\mathbb{F}_p$ by finite-rank free~$R$-modules. Hence,~$C_\bullet \otimes_{\mathbb{F}_p} M$ is a resolution of
\begin{equation}
    \mathbb{F}_p\otimes_{\mathbb{F}_p} M = M
\end{equation}
by free~$R$-modules.

By \Cref{lem:schanuel} it follows that
\begin{equation}
    S_Z \oplus (C_1\otimes_{\mathbb{F}_p} M) \oplus F_0 \cong (C_2\otimes_{\mathbb{F}_p} M) \oplus F_1 \oplus (C_0\otimes_{\mathbb{F}_p} M).
\end{equation}
Since~$(C_2\otimes_{\mathbb{F}_p} M),(C_1\otimes_{\mathbb{F}_p} M)$ and~$F_1$ are all free, they are all projective, so
\begin{equation}
    (C_2\otimes_{\mathbb{F}_p} M) \oplus F_1 \oplus (C_0\otimes_{\mathbb{F}_p} M)
\end{equation}
is projective. It follows that~$S_Z$ is projective. Furthermore~$S_Z$ is finitely generated, since it is the image of the stabiliser map on a finite-rank free~$R$-module~$F_2$. An analogous argument holds for~$S_X$.

We consider the reduced resolution
\begin{equation}
    0 \to S_Z \xrightarrow{\iota} F_1 \xrightarrow{\jmath^\dagger} \Hom_R(S_X,R) \to \coker \jmath^\dagger \to 0
\end{equation}
with dual sequence
\begin{equation}
    0 \to S_X \xrightarrow{\jmath} F^1 \xrightarrow{\iota^\dagger} \Hom_R(S_Z,R).
\end{equation}
Clearly we have~$S=\im \iota \oplus \im \jmath$ and~$\ker \iota = \ker \jmath = 0$ by construction. Furthermore, we have seen that all terms are finitely generated projective. All that remains to apply \Cref{thm:main} is to show that
\begin{equation}
    \ker \jmath^\dagger = \im \iota,\quad \ker \iota^\dagger = \im \jmath.
\end{equation}
We may see that this follows from
\begin{equation}
    \ker d_1 = \im d_2,\quad \ker d_2^\dagger = \im d_1^\dagger
\end{equation}
as follows. Since~$S_Z=\im d_2$,~$d_2$ factors as
\begin{equation}
    F_2 \xrightarrow{\pi} S_Z \xrightarrow{\iota} F_1
\end{equation}
for~$\pi$ the surjective restriction of~$d_2$. Thus~$d_2=\iota \circ \pi$. Similarly, we have
\begin{equation}
    F^0 \xrightarrow{\tau } S_X \xrightarrow{\jmath} F^1
\end{equation}
with~$d_1^\dagger=\jmath \circ \tau$. Under duality we find
\begin{equation}
    d_2^\dagger = \pi^\dagger \circ \iota^\dagger,\quad d_1=\tau^\dagger \circ \jmath^\dagger
\end{equation}
giving factorisations
\begin{equation}
    F^1 \xrightarrow{\iota^\dagger} \Hom_R(S_Z,R) \xrightarrow{\pi^\dagger} F^2
\end{equation}
and
\begin{equation}
    F_1 \xrightarrow{\jmath^\dagger} \Hom_R(S_X,R) \xrightarrow{\tau^\dagger} F_0.
\end{equation}
Then, since~$\pi$ and~$\tau$ are surjective,~$\pi^\dagger$ and~$\tau^\dagger$ are injective. Hence,
\begin{equation}
    \begin{split}
        \ker \jmath^\dagger &= \ker (\tau^\dagger \circ \jmath^\dagger)\\
        &=\ker d_1\\
        &=\im d_2\\
        &=\im \iota
    \end{split}
\end{equation}
and similarly,
\begin{equation}
    \begin{split}
        \ker \iota^\dagger &=\ker(\pi^\dagger \circ \iota^\dagger)\\
        &=\ker d_2^\dagger\\
        &=\im d_1^\dagger\\
        &=\im \jmath.
    \end{split}
\end{equation}

Hence it follows by \Cref{thm:main} that~$\dim_{\mathbb{F}_p}\coker \jmath^\dagger<\infty$. While we can bound the dimension of the charge module, we have only obtained sequences of projective modules which, as noted above, lack the same interpretation as describing equivariant quantum codes as is available for sequences of free modules.
We will show that the projective modules chosen above are stably-free as a special case of the Farrell--Jones conjecture using some algebraic~$K$-theory. This will allow us to obtain a sequence of free modules describing the same code as the input sequence, up to the addition of product-state ancillas.

\begin{definition}[\textbf{Stably free}]
    Let~$R$ be a ring. A module~$M$ is \emph{stably-free} if
    \begin{equation}
        M \oplus R^a \cong F 
    \end{equation}
    for some finite~$a$ such that~$F$ is free. If~$M$ is finitely generated then
    \begin{equation}
        M \oplus R^a \cong R^{a+b}
    \end{equation}
    for some finite~$b$ we call the rank of~$M$.
\end{definition}

\begin{theorem}[\textbf{\cite{k-theory}}]\label{thm:k-theory}
    Let~$\Gamma=\pi_1(X)$ for~$X$ a connected, closed, negatively curved surface. Let~$R=\mathbb{F}_p[\Gamma]$ for~$p$ prime. Then any finitely generated projective~$R$-module~$K$ is stably-free.
\end{theorem}
\begin{proof}
    We first define the zeroth~$K$-group. Let~$\mathcal{P}(R)$ be the set of isomorphism classes for finitely generated projective right~$R$-modules. For any~$[P],[Q]\in \mathcal{P}(R)$ we define
    \begin{equation}
        [P]+[Q]=[P \oplus Q],\quad [P]+[0]= [P]
    \end{equation}
    such that~$\mathcal{P}(R)$ is a commutative monoid. We wish to extend this monoid to an Abelian group, but we currently lack inverses. To resolve this, we consider pairs~$(P,Q)$ representing formal differences~$[P]-[Q]$. Define the equivalence relation
    \begin{equation}
        (P,Q)\sim (P^\prime,Q^\prime )
    \end{equation}
    if and only if there exists a finitely generated projective~$R$-module~$T$ such that
    \begin{equation}
        P \oplus Q^\prime \oplus T \cong  P^\prime \oplus Q \oplus T.
    \end{equation}
    Then, let
    \begin{equation}
        K_0(R):=(\mathcal{P}(R)\times \mathcal{P}(R))/\sim .
    \end{equation}
    We denote the equivalence class of~$(P,Q)$ by~$[P,Q]$, representing the formal difference~$[P]-[Q]$, and define
    \begin{equation}
        [P,Q]+[P^\prime,Q^\prime]=[P\oplus P^\prime, Q\oplus Q^\prime].
    \end{equation}
    We have an identity by
    \begin{equation}
        [P,Q]+[0,0]=[P,Q]
    \end{equation}
    and inverse by
    \begin{equation}
        [P,Q] +[ Q,P]=[P\oplus Q,Q\oplus P]=[0]
    \end{equation}
    so~$K_0(R)$ is an Abelian group. In fact, a projective module~$P$ determines an element of~$K_0(R)$ by
    \begin{equation}
        [P]:=[P,0]
    \end{equation}
    turning the formal difference defined above into a group operation in~$K_0(R)$. To see how, note that
    \begin{equation}
        [P,Q] +[ Q,P] = 0 \implies [P,Q]=-[Q,P]
    \end{equation}
    so
    \begin{equation}
        [P,Q]=[P\oplus 0, 0\oplus Q]=[P,0]+[0,Q]=[P,0]-[Q,0]=[P]-[Q].
    \end{equation}
    This gives us that
    \begin{equation}
        [R^n]=n[R].
    \end{equation}

    Now, by~\cite[Theorems 0.1 and 0.2]{k-theory}, we have that the `change of rings map' induced by the ring inclusion
    \begin{equation}
        i:\mathbb{F}_p \hookrightarrow \mathbb{F}_p[\Gamma]
    \end{equation}
    is a bijection, i.e.,
    \begin{equation}
        K_0(i):K_0(\mathbb{F}_p)\cong K_0(\mathbb{F}_p[\Gamma])
    \end{equation}
    under
    \begin{equation}
        [V ,W] \leftrightarrow [V\otimes_{\mathbb{F}_p} R, W\otimes_{\mathbb{F}_p} R].
    \end{equation}
    In particular, we have that~$K_0(\mathbb{F}_p)\cong \mathbb{Z}$ which induces
    \begin{equation}
        [\mathbb{F}_p] \leftrightarrow 1
    \end{equation}
    so we find
    \begin{equation}
        K_0(i)^* :\mathbb{Z} \cong K_0(\mathbb{F}_p[\Gamma])
    \end{equation}
    under
    \begin{equation}
        n \leftrightarrow n[\mathbb{F}_p]=[\mathbb{F}_p^n,0]\leftrightarrow  [\mathbb{F}_p^n\otimes_{\mathbb{F}_p} R, 0]=n[R]
    \end{equation}
    such that
    \begin{equation}
        K_0(i)^*(n)=n[R]
    \end{equation}
    for all~$n\in \mathbb{Z}$. Then, since~$K_0(i)^*$ is surjective, for any~$[K]\in K_0(R)$ there exists some~$n\in \mathbb{Z}$ such that
    \begin{equation}
        [K]=K_0(i)^*(n)=n[R].
    \end{equation}
    Then, writing~$n=b-a$ for~$a,b\geq 0$ we find~$[K]=n[R]=(b-a)[R]$ giving
    \begin{equation}
        [K]+[R^a]=[R^b] \implies [K\oplus R^a] =[ R^b].
    \end{equation}
    it follows that there exists some finitely generated projective~$R$-module~$T$ such that
    \begin{equation}
        K \oplus R^a \oplus T \cong R^b\oplus T,
    \end{equation}
    but for any such~$T$ there exists some~$T^\prime$ such that~$T \oplus T^\prime \cong R^c$ for some~$c\in \mathbb{N}$ so
    \begin{equation}
        K \oplus R^{a+c} \cong R^{b+c},
    \end{equation}
    and the result follows.
\end{proof}

Hence~$S_Z$ (and by analogous argument~$S_X$) are stably-free. It follows that there must exist some~$a$ such that
\begin{equation}
    S_Z \oplus R^a\cong R^{a+b}
\end{equation}
for some~$b$, and similarly, some~$\alpha$ such that
\begin{equation}
    S_X \oplus R^\alpha \cong R^{\alpha+\beta}
\end{equation}
for some~$\beta$. Let~$\gamma=\max\{a,\alpha\}$. We add the contractible complex
\begin{equation}
    0 \to R^\gamma\xrightarrow{\operatorname{id}_\gamma} R^{\gamma} \to 0
\end{equation}
at degrees~$2$ and~$1$ of the sequence
\begin{equation}
    0 \to S_Z \xrightarrow{\iota} F_1 \xrightarrow{\jmath^\dagger} \Hom_R(S_X,R)
\end{equation}
to obtain a resolution
\begin{equation}
    0 \to S_Z \oplus R^\gamma \xrightarrow{\iota \oplus \id_\gamma} F_1 \oplus R^\gamma \xrightarrow{\jmath^\dagger \oplus 0} \Hom_R(S_X,R) \to \coker\jmath^\dagger \to 0
\end{equation}
where we used that~$\coker\jmath^\dagger \cong \coker(\jmath^\dagger \oplus 0)$.

Notably, using that~$R^\gamma \cong \Hom_R(R^\gamma,R)$ we also have that
\begin{equation}
    S_X \oplus \Hom_R(R^\gamma,R) \cong R^{\beta}
\end{equation}
for some~$\beta$, hence,
\begin{equation}
    \Hom_R(S_X,R) \oplus R^\gamma
\end{equation}
is a finite-rank free~$R$-module, so adding \begin{equation}
    0 \to R^\gamma\xrightarrow{\operatorname{id}_\gamma} R^\gamma \to 0
\end{equation}
at degrees~$1$ and~$0$ of the sequence we obtain a resolution
\begin{equation}
    0 \to S_Z \oplus R^\gamma \xrightarrow{\iota \oplus \id_\gamma} F_1 \oplus R^{2\gamma} \xrightarrow{\jmath^\dagger \oplus 0 \oplus \id_\gamma } \Hom_R(S_X,R) \oplus R^\gamma \to \coker\jmath^\dagger \to 0
\end{equation}
of~$\coker \jmath^\dagger$ by finite-rank free~$R$-modules, where we used that~$\coker (\jmath^\dagger \oplus 0 \oplus \id_\gamma)\cong \coker \jmath^\dagger$.

Crucially, contractibility is preserved by duality, so taking the dual of this sequence will also yield an exact sequence of finite-rank free~$R$-modules. Furthermore, by construction, the stabiliser modules described by these sequences are identical to those associated with the input sequence up to the addition of contractible complexes which decompose into summands
\begin{equation}
    R \xrightarrow{\left[\begin{smallmatrix}
        1 \\ 0
    \end{smallmatrix}\right]} R^2 \xrightarrow{\left[\begin{smallmatrix}
        0 & 1
    \end{smallmatrix}\right]} R,\quad R \xrightarrow{\left[\begin{smallmatrix}
        0 \\ 1
    \end{smallmatrix}\right]} R^2 \xrightarrow{\left[\begin{smallmatrix}
        1 & 0
    \end{smallmatrix}\right]} R
\end{equation}
under the isomorphism~$R\cong \Hom_R(R,R)$. Since direct summands of this type preserve Hamiltonian equivalence it follows by an analogous argument to \Cref{sec:main_a} that the input codes are Hamiltonian equivalent to~$\dim_{\mathbb{F}_p}\coker \jmath^\dagger$ copies of the associated homological code~$C_\bullet$ under a constant-depth circuit. The result for the infinite case follows, where we recall that ancillas stabilised by~$X$ operators can be viewed as stabilised by~$Z$ operators under conjugation by generalised Hadamards.

Finally, the equivalence descends to finite quotients following \Cref{lem:finite}, as required.

\subsubsection{Obstruction to classifying non-CSS stabiliser codes}\label{sec:main_obstruction}

We briefly discuss the obstruction to extending this result to non-CSS stabiliser codes. Taking the input complex to be some
\begin{equation}
    G \to P \to E
\end{equation}
with~$G,P,E$ finite-rank free~$R$-modules as in~\cite{haah}, we may just as easily apply the same argument as for the primal sequence, obtaining some self-dual sequence
\begin{equation}
    0\to S_Z \to P \to \Hom_R(S_Z,R),
\end{equation}
describing the same code, exact everywhere except possibly~$\Hom_R(S_Z,R)$, for which we can demonstrate that~$S_Z\oplus R^a \cong R^{a+b}$ for some~$a,b$. Taking the direct sum with a contractible complex of the form
\begin{equation}
    0 \to R^a \xrightarrow{\id_a} R^a \to 0
\end{equation}
will break the self-duality, but a sequence of the form
\begin{equation}
    0 \to R^a \xrightarrow{\id_a\oplus 0_a} R^{2a} \xrightarrow{0_a \oplus \id_a} R^a \to  0
\end{equation}
as taken above will work.

From here everything will go through up to the point where we establish the chain isomorphism
\begin{equation}
    \Phi:\widehat{F}_\bullet \cong \widehat{C}_\bullet
\end{equation}
from our `primal' sequence augmented with ancillas,~$\widehat{F}_\bullet$, to the sequence associated with augmented copies of a homological code,~$\widehat{C}_\bullet$. The issue here is that our `primal' sequence describes the entire code through the symplectic representation defined in \Cref{sec:haah}. As a result, we can't guarantee that the isomorphism preserves the symplectic structure of the complexes. In particular, we require that for any~$u,v\in \widehat{F}_i$,
\begin{equation}
    \langle \Phi_1 u,\Phi_1v\rangle =\langle u,v \rangle.
\end{equation}
This was avoided in the CSS case since we defined the chain map~$\Phi$ on the primal CSS complex and introduced the symplectic isomorphism between the entire code, viewed as the direct sum of the chain and cochain complexes~$F_\bullet \oplus F^\bullet$, via the map
\begin{equation}
    T_i=\begin{bmatrix}
        \Phi_i &0\\
        0 & (\Phi_i^{-1})^\dagger
    \end{bmatrix}
\end{equation}
which preserves the symplectic structure by construction.

\subsection{\texorpdfstring{Parameter constraints on equivariant non-CSS codes with metachecks on~$\mathbb{H}^2$ via symplectic doubling}{Parameter constraints on equivariant non-CSS codes with metachecks on H^2 via symplectic doubling}}\label{sec:parameters}

Using the equivalence demonstrated above, we can bound the possible parameters of equivariant codes on hyperbolic manifolds.

It was shown in~\cite{delfosse} that homological and colour qubit codes defined on cellulations of surfaces are subject to the parameter tradeoff
\begin{equation}\label{eq:tradeoff}
    kd^2\leq Cn\log^2(k)
\end{equation}
for~$C$ some constant which depends only on the check weight of the code, with certain families having parameter scaling
\begin{equation}
    [[n,\Theta(n),\Theta(\log(n))]].
\end{equation}
Beyond this, it was previously unknown if more general families of equivariant codes defined on hyperbolic surfaces could exceed this scaling.
While the optimal scaling of homological codes and more general local codes are known to agree on Euclidean surfaces~\cite{bpt}, on hyperbolic surfaces it is demonstrated in~\cite{upcoming} that asymptotically good families of codes with parameter scaling~$[[n,\Theta(n),\Theta(n)]]$ can be embedded with constant spatial overhead, i.e., into closed surfaces of area~$\Theta(n)$, such the minimum distance between qudits is bounded below and the maximum interaction range of stabiliser generators is bounded above.

Using the Hamiltonian equivalence established above, we are able to extend the parameter tradeoffs for homological hyperbolic codes to obtain parameter tradeoffs for equivariant codes on hyperbolic surfaces. In particular, while we are unable to directly establish Hamiltonian equivalence for non-CSS codes on hyperbolic surfaces we are still able to upper bound their parameters.

\doubling*

We show this via a process we call \emph{symplectic doubling}~\cite{concat_double, Breuckmann2011, double}.

\begin{definition}[\textbf{Symplectic double}]
    Consider a quantum stabiliser code with (formal) stabilizer group~$\mathcal{S}$, with associated stabiliser chain complex
    \begin{equation}
        G \xrightarrow{\sigma} P \xrightarrow{\epsilon} E
    \end{equation}
    such that~$P$ is associated with symplectic Pauli operators,~$G$ with stabiliser generators, and~$E$ with excitations. The \emph{symplectic double} of this code, with (formal) stabilizer group~$\mathcal{D}(\mathcal{S})$, is a CSS code whose~$Z$ and~$X$ stabiliser modules are interchanged by the symplectic permutation~$\lambda$, with primal chain complex
    \begin{equation}
        G \xrightarrow{\sigma} P \xrightarrow{\epsilon} E
    \end{equation}
    such that~$P$ is associated with~physical $Z$ operators,~$G$ with~$Z$ stabiliser generator labels, and~$E$ with~virtual $X$ excitations.
\end{definition}

Essentially, the symplectic double of a stabiliser code is obtained by treating the symplectic stabiliser complex as the primal complex of a CSS code. Crucially, this transformation preserves the parameters of codes up to constant factors.

\begin{proposition}[\textbf{Theorem 1~\cite{double_qudit}}]
    The symplectic double of an~$[[n,k,d]]$ stabiliser code has parameters~$[[2n,2k,d^\prime]]$ for~$d^\prime \in [d,2d]$.
\end{proposition}

While we are primarily interested in the parameters of the doubled code, we note that symplectic doubling has a strong connection to colour codes, in that a colour code is obtained by concatenating symplectic double of a homological code with the~$[[4,2,2]]$ code under a symplectic pairing of qudits~\cite{terhal,Breuckmann2011,concat_double}. 
We will explore this relationship further via a specific example of a hyperbolic colour code in \Cref{sec:hyp1}.

The strategy to prove the parameter tradeoff asserted above is as follows.
For such a family we have proven in \Cref{thm:new_haah} that, where the code is CSS, it is strongly Hamiltonian equivalent to copies of homological codes on a cellulation of an associated hyperbolic surface.
Beyond this, we saw that the only obstruction to extending the same equivalence to non-CSS codes was choosing a chain isomorphism which respects the symplectic inner product, which follows by construction in the CSS case, since we establish the chain isomorphism between the primal sequences only, and extend it to a symplectic chain isomorphism on the entire symplectic complex.
Hence, taking the symplectic double of such a non-CSS code, we obtain a CSS code with parameters related by constants which satisfies all the assumptions of \Cref{thm:new_haah}.
Then, all that remains is to demonstrate that the parameters of a code are related by constants to the parameters of any Hamiltonian equivalent code; in our case, this will be a homological code which has parameters constrained by \Cref{eq:tradeoff}.

Let~$G \xrightarrow{\sigma} P \xrightarrow{\epsilon} E$ be the stabiliser complex over~$R=\mathbb{F}_p[\Gamma]$ of the code with associated formal stabiliser group~$\widetilde{\mathcal{S}}$ with~$\epsilon:=\sigma^\dagger \lambda$. By the topological order assumption we have that~$\im \sigma = \ker \epsilon$. Then, let~$\mathcal{D}(\widetilde{\mathcal{S}})$ denote the formal stabiliser group of the symplectic double of that code. The associated code has CSS chain complex
\begin{equation}
    G \xrightarrow{\sigma} P \xrightarrow{\epsilon} E
\end{equation}
and CSS cochain complex
\begin{equation}
    \Hom_R(E,R) \xrightarrow{\epsilon^\dagger} \Hom_R(P,R) \xrightarrow{\sigma^\dagger} \Hom_R(G,R).
\end{equation}
Since~$\epsilon=\sigma^\dagger \lambda$ it follows that
\begin{equation}
    \im \epsilon^\dagger = \lambda^\dagger \im \sigma = \lambda^\dagger \ker \epsilon = \lambda^\dagger\lambda^{-1}\ker \sigma^\dagger =\ker \sigma^\dagger
\end{equation}
where we used that~$\lambda^\dagger=-\lambda$. Hence, the code is topologically ordered. Furthermore, since~$\sigma$ and~$\epsilon^\dagger$ are~$\Gamma$-equivariant, and~$G,P,E$ and their duals are free~$R$-modules,~$\mathcal{D}(\widetilde{\mathcal{S}})$ is~$\Gamma$-invariant.
Hence, the doubled code satisfies the assumptions of \Cref{thm:new_haah} and is strongly Hamiltonian equivalent to finitely many copies of some homological code defined on some cellulation of~$\mathbb{H}^2$. In particular, we fix a coarse-graining~$\Gamma_i$ and take~$\Gamma_0$ to be its intersection with the orientation preserving subgroup of~$\Gamma$. We do this to ensure associated quotient codes will always be defined on orientable surfaces, allowing us to extend Delfosse's parameter tradeoff beyond qubits. We also fix the associated product-state ancillas, the symplectic stabiliser isomorphism~$T$ over~$R_0=\mathbb{F}_p[\Gamma_0]$ and the comparison homological codes formal stabiliser group,~$\widetilde{\mathcal{H}}$. Let the number of copies be given by $m$, i.e.,
\begin{equation}
    \mathcal{D}(\widetilde{\mathcal{S}})\sim \widetilde{\mathcal{H}}^{\oplus m}
\end{equation}
for~$m\geq 0$.
For each~$\Gamma_i\lhd \Gamma_0$ we have by \Cref{lem:finite} that the associated quotient codes are strongly Hamiltonian equivalent over~$R_i=\mathbb{F}_p[\Gamma_0/\Gamma_i]$ with
\begin{equation}
    \mathcal{D}(\mathcal{S}^{[i]})\sim \left(\mathcal{H}^{[i]}\right)^{\oplus m}.
\end{equation}
Notably, since the quotient map commutes with taking adjoints, the symplectic double of a quotient code w.r.t.~$\Gamma_i$ is the quotient code w.r.t.~$\Gamma_i$ of the symplectic double.

We will now demonstrate that strong Hamiltonian equivalence preserves parameters of finite codes up to constant factors. Let~$[[n^\mathcal{H}_i,k^\mathcal{H}_i,d^\mathcal{H}_i]]$ denote the parameters of the code with stabiliser group~$\mathcal{H}^{[i]}$, the quotient of~$\widetilde{\mathcal{H}}$ w.r.t.\ $\Gamma_i$, and let~$q_0$ and~$r_0$ denote the number of qudit orbits of the original code and the homological code respectively under~$R_0$, before adding ancillas. Then~$n_i=q_0[\Gamma_0:\Gamma_i]$ and~$n^\mathcal{H}_i=r_0[\Gamma_0:\Gamma_i]$ giving
\begin{equation}
    n^\mathcal{H}_i=\frac{r_0}{q_0}n_i.
\end{equation}
Adding ancillas preserves the number of logical qudits so we have
\begin{equation}
    mk^\mathcal{H}_i=2k_i
\end{equation}
by Hamiltonian equivalence.
Assume that~$k_i\geq 1$. Then~$m\geq 1$ and~$k^{\mathcal{H}}_i\geq 1$. Since~$T$ is an~$R_0$-linear homomorphism between finite-rank free~$R_0$-modules, it is a finite matrix over finitely supported elements of~$R_0$. Hence, the support of the image of any single qudit Pauli under~$T$ or~$T^{-1}$ is upper bounded by some constant~$B$ independent of~$i$. Passing to~$\Gamma_0/\Gamma_i$ cannot increase the support of any entry of~$T$ or~$T^{-1}$ so~$B$ also bounds the support of the image of any single qudit Pauli in the quotient. Let~$d_i^\prime$ be the distance of the doubled quotient code. Since product-state ancillas preserve distance it follows that
\begin{equation}
    d_i^\prime  \leq Bd^\mathcal{H}_i,\quad d^\mathcal{H}_i \leq Bd_i^\prime.
\end{equation}
Then, since~$d_i^\prime \in [d_i,2d_i]$ it follows that
\begin{equation}
    d^\mathcal{H}_i\in \left[\frac{d_i}{B},2Bd_i\right].
\end{equation}

We now justify the extension of the parameter tradeoff to qudit codes. Let~$d^\mathcal{H}_{i,2}$ denote the distance of the homological comparison code taken over~$\mathbb{F}_2$. Consider the shortest homology class representative. This cycle decomposes into simple cycles, one of which must be homologically non-trivial. Hence, cutting the surface along this cycle leaves a connected surface, and an arc joining the two copies of a point on the cut will correspond to a closed curve intersecting that cycle once.
Since we chose~$\Gamma_0$ to be orientation preserving, we may orient both curves. Their intersection number will be~$\pm 1$ which is non-zero mod~$p$. Hence, the chosen cycle must also be a homology class representative over~$\mathbb{F}_p$. The same argument holds in the dual picture using cocycles and cohomology. It follows that~$ d^{\mathcal{H}}_i\leq  d^{\mathcal{H}}_{i,2}$.
Finally, since the number of physical qudits and logical dimension is fixed by the chosen tiling and the genus of the associated surface we have that~$n^{\mathcal{H}}_{i,2}=n^{\mathcal{H}}_i$ and~$k^{\mathcal{H}}_{i,2}=k^{\mathcal{H}}_i$.

Then, since
\begin{equation}
    k^{\mathcal{H}}_{i,2} (d^{\mathcal{H}}_{i,2})^2\leq C^\prime n^{\mathcal{H}}_{i,2}\log^2(k^{\mathcal{H}}_{i,2})
\end{equation}
by \cite{delfosse}, it follows that
\begin{equation}
    k^{\mathcal{H}}_{i} (d^{\mathcal{H}}_{i})^2\leq C^\prime n^{\mathcal{H}}_{i}\log^2(k^{\mathcal{H}}_{i})
\end{equation}
for~$C^\prime$ depending only on the maximum stabiliser generator weight. Since~$\widetilde{\mathcal{H}}$ is independent of~$i$ and stabiliser weight cannot be increased under taking quotients it follows that
\begin{equation}
    \frac{2k_i}{m}\frac{d_i^2}{B^2}\leq C^\prime \frac{r_0}{q_0}n_i\log^2\left(\frac{2k_i}{m}\right)\leq C^\prime \frac{r_0}{q_0}n_i\log^2(2k_i)
\end{equation}
where~$C^\prime$ and $m$ are independent of~$i$.
Finally, since~$\Gamma_0$ and the infinite codes are independent of~$i$,~$r_0,q_0$ are upper bounded by a constant. It follows that
\begin{equation}
    k_id_i^2\leq Cn_i\log^2(2k_i).
\end{equation}
for some constant~$C=\frac{mB^2C^\prime r_0}{2q_0}$ independent of~$i$ where~$k_i\geq 1$, as required.

\subsection{\texorpdfstring{Equivalence of equivariant non-CSS codes with metachecks on~$\mathbb{H}^2$ via symplectic doubling}{Equivalence of equivariant non-CSS codes with metachecks on H^2 via symplectic doubling}}\label{sec:doubled_equiv}
While the symplectic doubling procedure described above does not satisfy strong Hamiltonian equivalence, since it doubles the number of logical qudits on finite quotients, we can obtain a symplectic double using a copy of a code and its \emph{conjugate}.

\begin{definition}[\textbf{Conjugate code}]
    The \emph{conjugate} code associated with a (formal) stabiliser group~$\mathcal{S}$ is the code with associated group
    \begin{equation}
        \overline{\mathcal{S}}:=\{\overline{\omega}Z(-z)X(x):\omega Z(z)X(x)\in \mathcal{S}\}.
    \end{equation}
\end{definition}

This construction is motivated by the following. If we wish to construct a symplectic double from two copies of a code, the map must preserve commutation relations. In particular, if we naively attempted the map~$(u,0)\mapsto (u\mid 0)$ we would have that any~$v\in P$ anticommuting with~$u$ would correspond to an operator~$(v,0)$ anticommuting with~$(u,0)$, but mapping to~$(v|0)$ which commutes with~$(u\mid 0)$, since both are~$Z$ operators of the doubled code. Instead, consider a map like~$(u,u)\mapsto (u\mid 0)$. Over~$\mathbb{F}_2$ this solves our issue, since any anticommutation within the first copy of the code will be cancelled by the anticommutation within the second copy. In particular, the commutation relation between~$(u,u)$ and~$(v,v)$ is given by
\begin{equation}
    \omega((u,u),(v,v))=2\omega(u,v)=0.
\end{equation}
In~$\mathbb{F}_p$ more generally, this will not be true. However, we can solve this issue using conjugation. In particular, conjugation acts on the symplectic representation of generalised Pauli operators by
\begin{equation}
    J:(z\mid x)\mapsto (-z\mid x),
\end{equation}
so the map~$(u,Ju)\mapsto (u\mid 0)$ will preserve commutation analogously to the~$\mathbb{F}_2$ case over odd prime fields, since the commutation relation of~$(u,Ju)$ and~$(v,Jv)$ is given by
\begin{equation}
    \omega((u,Ju),(v,Jv))=\omega(u,v)+\omega(Ju,Jv)=\omega(u,v)-\omega(u,v)=0.
\end{equation}

Conjugation preserves commutativity and frustration freeness, however, for odd~$p$, conjugation reverses the symplectic form, so cannot be implemented on arbitrary Pauli operators by a Clifford circuit, although it is always possible for qubit codes.

\begin{proposition}
    Let~$\Gamma=\pi_1(X)$ for~$X$ a closed, connected, aspherical surface. For~$\widetilde{\mathcal{S}}$ a formal stabiliser group, with generator action up to phase obtained by the translation of finitely many orbits of operators under~$\Gamma$, acting on~$q\geq 0$ free~$\Gamma$-orbits of qubits, suppose that
    \begin{enumerate}
        \item (Frustration free) if~$\omega I\in \widetilde{\mathcal{S}}$ for~$\omega\in \mathbb{C}$ then~$\omega=1$,
        \item (Translation invariance up to a phase) if~$P\in \widetilde{\mathcal{S}}$, then~$\omega P\gamma \in \widetilde{\mathcal{S}}$ for some~$p$-th root of unity~$\omega\in \mathbb{C}$ for each~$\gamma\in \Gamma$, and
        \item (Topological order) if a finitely supported generalised Pauli operator~$P$ commutes with every operator of~$\widetilde{\mathcal{S}}$, then~$\lambda P\in \widetilde{\mathcal{S}}$ for some~$\lambda \in \mathbb{C}$.
    \end{enumerate}
    Then
    \begin{equation}
        U\mathcal{S}U^\dagger =\overline{\mathcal{S}}
    \end{equation}
    for~$U$ a depth-one circuit of single qubit Pauli operators.
\end{proposition}

This follows since over qubits we have that~$Z(-z)=Z(z)$, so
\begin{equation}
    \overline{\mathcal{S}}=\{\overline{\omega} Z(z)X(x):\omega Z(z)X(x)\in \mathcal{S}\}
\end{equation}
and stabilisers are equivalent up to phase. Then, we use the following.

\begin{lemma}\label{lem:phase}
    Let~$\mathcal{S}$ and~$\mathcal{S}^\prime$ be frustration free (formal) stabiliser groups on the same collection of qudits of prime dimension~$p$, which coincide up to phase, i.e.,
    \begin{equation}
        P \in \mathcal{S} \iff \omega P\in \mathcal{S}^\prime
    \end{equation}
    for~$\omega\in \mathbb{C}$. Then,
    \begin{equation}
        U \mathcal{S} U^\dagger = \mathcal{S}^\prime
    \end{equation}
    for~$U$ a depth-one circuit of single-qudit Pauli operators.
\end{lemma}
\begin{proof}
    For each~$P\in \mathcal{S}$ there exists a unique~$f(P)\in \mathbb{F}_p$ such that
    \begin{equation}
        \zeta^{f(P)}P\in  \mathcal{S}^\prime
    \end{equation}
    for~$\zeta = e^{2\pi i/p}$.

    Since~$\mathcal{S}^\prime$ is closed under multiplication we have that
    \begin{equation}
        \zeta^{f(P)+f(Q)}PQ\in \mathcal{S}^\prime
    \end{equation}
    for all~$P,Q\in\mathcal{S}$ such that
    \begin{equation}
        f(PQ)=f(P)+f(Q).
    \end{equation}
    Under the group isomorphism~$\mathcal{S}\cong S$ with~$S$ the stabiliser module viewed as an additive group,~$f$ defines an~$\mathbb{F}_p$-linear functional. We extend this functional to~$\widetilde{f}:P\to \mathbb{F}_p$. Applying the single-qudit Pauli operator
    \begin{equation}
        Q_i=X_i^{-\widetilde{f}(Z_i)}Z_i^{\widetilde{f}(X_i)}
    \end{equation}
    to each qudit~$i$ implements
    \begin{equation}
        Q_iZ_iQ_i^\dagger =\zeta^{\widetilde{f}(Z_i)}Z_i,\quad Q_iX_iQ_i^\dagger = \zeta^{\widetilde{f}(X_i)}X_i.
    \end{equation}
    By linearity of~$\widetilde{f}$ the resulting depth-one circuit~$U$ will satisfy
    \begin{equation}
        UPU^\dagger=\zeta^{f(P)}P
    \end{equation}
    on every~$P\in \mathcal{S}$ as required.
\end{proof}

While a single copy of a qudit code can't be conjugated by a Clifford circuit in general, where~$p\equiv 1\mod 4$ we may choose~$a\in \mathbb{F}_p$ such that~$a^2=-1$. Then, the single-qudit Clifford operator~$U_a\ket{y}=\ket{ay}$ for~$y\in \mathbb{F}_p$ induces
\begin{equation}
    (z\mid x)\mapsto (a^{-1}z|ax)=aJ(z\mid x).
\end{equation}
Then, since~$aJS=JS$, transversal application of~$U_a$ maps the code to its conjugate up to phases, which may be corrected by \Cref{lem:phase}.

For arbitrary odd primes, we can instead obtain two conjugate copies from two copies of the original code.

\begin{proposition}\label{prop:conj}
    Let~$\Gamma=\pi_1(X)$ for~$X$ a closed, connected, aspherical surface. For~$\widetilde{\mathcal{S}}$ a formal stabiliser group, with generator action up to phase obtained by the translation of finitely many orbits of operators under~$\Gamma$, acting on~$q\geq 0$ free~$\Gamma$-orbits of qudits of prime dimension~$p$, suppose that
    \begin{enumerate}
        \item (Frustration free) if~$\omega I\in \widetilde{\mathcal{S}}$ for~$\omega\in \mathbb{C}$ then~$\omega=1$,
        \item (Translation invariance up to a phase) if~$P\in \widetilde{\mathcal{S}}$, then~$\omega P\gamma \in \widetilde{\mathcal{S}}$ for some~$p$-th root of unity~$\omega\in \mathbb{C}$ for each~$\gamma\in \Gamma$, and
        \item (Topological order) if a finitely supported generalised Pauli operator~$P$ commutes with every operator of~$\widetilde{\mathcal{S}}$, then~$\lambda P\in \widetilde{\mathcal{S}}$ for some~$\lambda \in \mathbb{C}$.
    \end{enumerate}
    Then
    \begin{equation}
        U\mathcal({S\oplus \mathcal{S}})U^\dagger =\overline{\mathcal{S}} \oplus \overline{\mathcal{S}}
    \end{equation}
    for~$U$ a transversal Clifford circuit of depth at most four.
\end{proposition}
\begin{proof}
    Let~$S$ denote the stabiliser module associated with~$\mathcal{S}$, i.e., the additive group of Pauli action up to phase. Conjugation acts on the symplectic representation of generalised Pauli operators by
    \begin{equation}
        J:(z\mid x)\mapsto (-z\mid x),
    \end{equation}
    so the stabiliser module associated with~$\overline{\mathcal{S}}$ is~$JS$.

    Where~$p=2$ we are done by the argument above. Suppose~$p$ is odd. For every odd prime~$p$ there exist~$a,b\in \mathbb{F}_p$ such that~$a^2+b^2=-1$ \cite[Theorem 6.2]{prime}. Assume w.l.o.g.\ that~$a\neq 0$. Consider~$U_K$, the unitary operator satisfying
    \begin{equation}
        U_K\ket{y}=\ket{Ky},\quad y\in \mathbb{F}_p^2
    \end{equation}
    for
    \begin{equation}
        K=\begin{bmatrix}
            a & b\\
            -b & a
        \end{bmatrix}.
    \end{equation}
    We have~$K^{-\top}=-K$ since~$K^\top K=-I$, hence, we find
    \begin{equation}
        U_KX(x)U_K^\dagger\ket{y}=U_K\ket{K^{-1}y+x}=\ket{y+Kx}=X(Kx)\ket{y}
    \end{equation}
    and
    \begin{equation}
        U_KZ(z)U_K^\dagger\ket{y}=U_KZ(z)\ket{K^{-1}y}=\zeta^{z^\top K^{-1}y}\ket{y}=Z(K^{-\top}z)\ket{y}=Z(-Kz)\ket{y}
    \end{equation}
    for~$\zeta=e^{2\pi i/p}$. It follows that~$U_K$ is Clifford.
    
    Applying~$U_K$ transversally between the two copies of a code induces
    \begin{equation}
        (u,v)\mapsto (J(au+bv),J(av-bu)).
    \end{equation}
    Crucially, this induces a bijective mapping between~$S\oplus S$ and~$JS \oplus JS$. To see how, consider that, if~$u,v\in S$ then~$au+bv,av-bu\in S$ by closure under addition. Hence, the image of this map is in~$JS\oplus JS$. Conversely, for any~$s\in S$ we can obtain~$(Js,0)$ as the image of~$(-as,-bs)\in S \oplus S$ and~$(0,Js)$ as the image of~$(bs,-as)\in S\oplus S$. Hence, the resulting stabiliser group agrees with~$\overline{\mathcal{S}} \oplus \overline{\mathcal{S}}$ up to phases, which may be corrected via \Cref{lem:phase}.

    Finally, to see the upper bound on the circuit depth, consider factoring~$K$ as
    \begin{equation}
        K=\begin{bmatrix}
            1 & 0\\
            -b/a & 1
        \end{bmatrix}\begin{bmatrix}
            a & 0\\
            0 & -1/a
        \end{bmatrix}\begin{bmatrix}
            1 & b/a\\
            0 & 1
        \end{bmatrix},
    \end{equation}
    corresponding to two layers of pairwise controlled operations between copies and a single layer of site-wise single qudit operations.
\end{proof}

Having guaranteed that we can obtain a code's conjugate given sufficiently many copies, we prove that, where~$p$ is odd, one can obtain the symplectic double of that code from a copy of the original and its conjugate via a constant-depth Clifford circuit.

\begin{proposition}\label{prop:qudit_doubling}
    Let~$\Gamma=\pi_1(X)$ for~$X$ a closed, connected, aspherical surface. For~$\widetilde{\mathcal{S}}$ a formal stabiliser group, with generator action up to phase obtained by the translation of finitely many orbits of operators under~$\Gamma$, acting on~$q\geq 0$ free~$\Gamma$-orbits of qudits of odd prime dimension~$p\neq 2$, suppose that
    \begin{enumerate}
        \item (Frustration free) if~$\omega I\in \widetilde{\mathcal{S}}$ for~$\omega\in \mathbb{C}$ then~$\omega=1$,
        \item (Translation invariance up to a phase) if~$P\in \widetilde{\mathcal{S}}$, then~$\omega P\gamma \in \widetilde{\mathcal{S}}$ for some~$p$-th root of unity~$\omega\in \mathbb{C}$ for each~$\gamma\in \Gamma$, and
        \item (Topological order) if a finitely supported generalised Pauli operator~$P$ commutes with every operator of~$\widetilde{\mathcal{S}}$, then~$\lambda P\in \widetilde{\mathcal{S}}$ for some~$\lambda \in \mathbb{C}$.
    \end{enumerate}
    Then
    \begin{equation}
        U\mathcal({S\oplus \overline{\mathcal{S}}})U^\dagger =\mathcal{D}(\mathcal{S})
    \end{equation}
    for~$U$ a transversal Clifford circuit of depth at most three.
\end{proposition}
\begin{proof}
    Let~$S$ denote the stabiliser module associated with~$\mathcal{S}$, i.e., the additive group of Pauli action up to phase. Conjugation acts on the symplectic representation of generalised Pauli operators by
    \begin{equation}
        J:(z\mid x)\mapsto (-z\mid x),
    \end{equation}
    so the stabiliser module associated with~$\overline{\mathcal{S}}$ is~$JS$.

    Recall that the stabiliser module associated with the symplectic double,~$\mathcal{D}(\mathcal{S})$, is given by
    \begin{equation}
        \mathcal{D}(S)=\{(u,\lambda v):u,v\in S\}
    \end{equation}
    where
    \begin{equation}
        \lambda = \begin{bmatrix}
            0 & I\\
            -I & 0
        \end{bmatrix}.
    \end{equation}
    Our objective is a Clifford circuit which maps elements of the form~$(u,Ju)$ to~$Z$ operators of the double. Recall, the motivation for using a conjugate copy is that for any two~$u,v\in P$ we have
    \begin{equation}
        \omega(u,v)+\omega(Ju,Jv)=0,
    \end{equation}
    so any pair~$(u,Ju)$ and~$(v,Jv)$ will commute, appropriately for a pair of operators being mapped to commuting~$Z$ operators. For any operator~$(c,Jd)$ we can decompose the action into a symmetric and anti-symmetric component via
    \begin{equation}
        (c,Jd)=\left(\frac{c+d}{2},J\frac{c+d}{2}\right)+\left(\frac{c-d}{2},-J\frac{c-d}{2}\right)
    \end{equation}
    so we consider a transformation implementing
    \begin{equation}
        (u,Ju) \mapsto (u\mid 0),\quad \left(\frac{v}{2},-J\frac{v}{2}\right)\mapsto (0\mid \lambda v)
    \end{equation}
    giving
    \begin{equation}
        (c,Jd)\mapsto \left(\left.\frac{c+d}{2}\right|\lambda(c-d)\right).
    \end{equation}
    Since~$S$ is closed under~$\mathbb{F}_p$ and the operation
    \begin{equation}
        (c,d)\mapsto \left(\left.\frac{c+d}{2}\right|c-d\right)
    \end{equation}
    is invertible, this establishes a bijection between~$S\oplus JS$ and~$\mathcal{D}(S)$.

    To see the transformation can be implemented by a Clifford circuit, consider the unitary operator satisfying
    \begin{equation}
        U_L\ket{y}=\ket{Ly},\quad y\in \mathbb{F}_p^2
    \end{equation}
    for
    \begin{equation}
        L=\begin{bmatrix}
            1 & -1\\
            1/2&1/2
        \end{bmatrix}.
    \end{equation}
    By the same argument as for the matrix~$U_K$ above,~$U_L$ is Clifford, satisfying
    \begin{equation}
        U_LX(x)U_L^\dagger =X(Lx),\quad U_L Z(z)U_L^\dagger = Z(L^{-\top}z)
    \end{equation}
    and, in particular, transversal application of~$U_L$ between the standard and conjugated copy implements
    \begin{equation}
        Z(z,-z)\mapsto Z(z,0),\quad X(x,x)\mapsto X(0,x),\quad Z(z/2,z/2)\mapsto Z(0,z),\quad X(x/2,-x/2)\mapsto X(x,0).
    \end{equation}
    Following this with a transversal application of generalised Hadamard operators on the second copy we obtain
    \begin{equation}
        Z(z,-z)\mapsto Z(z,0),\quad X(x,x)\mapsto Z(0,x),\quad Z(z/2,z/2)\mapsto X(0,-z),\quad X(x/2,-x/2)\mapsto X(x,0),
    \end{equation}
    which is exactly the required transformation. Hence, the image of~$\mathcal{S} \oplus \overline{\mathcal{S}}$ under this circuit will agree with~$\mathcal{D}(\mathcal{S})$ up to phases. Then, by \Cref{lem:phase} there is a depth-one single qudit Pauli circuit correcting the phase difference.

    To upper bound the depth of the circuit, consider the factorisation
    \begin{equation}
        L=\begin{bmatrix}
            1 & 0\\
            1/2 & 1
        \end{bmatrix}\begin{bmatrix}
            1 & -1 \\
            0 & 1
        \end{bmatrix},
    \end{equation}
    corresponding to two layers of transversal controlled operations. The layer of generalised Hadamards may be absorbed into the phase correction layer, and we obtain a depth-three transversal Clifford circuit~$U$ satisfying
    \begin{equation}
        U(\mathcal{S}\oplus \overline{\mathcal{S}})U^\dagger = \mathcal{D}(\mathcal{S}),
    \end{equation}
    as required.
\end{proof}

Crucially, even though qubit codes can be conjugated more economically, a qubit code and its conjugate cannot be mapped into the symplectic double using the circuit given above, since division by~$2$ is not defined over~$\mathbb{F}_2$. It turns out however that we may provide an alternative mapping for this case, using a significantly more involved construction.

\begin{proposition}\label{prop:qubit_circuit}
    Let~$\Gamma=\pi_1(X)$ for~$X$ a closed, connected, aspherical surface. For~$\widetilde{\mathcal{S}}$ a formal stabiliser group, with generator action up to phase obtained by the translation of finitely many orbits of operators under~$\Gamma$, acting on~$q\geq 0$ free~$\Gamma$-orbits of qubits, suppose that
    \begin{enumerate}
        \item (Frustration free) if~$\omega I\in \widetilde{\mathcal{S}}$ for~$\omega\in \mathbb{C}$ then~$\omega=1$,
        \item (Translation invariance up to a phase) if~$P\in \widetilde{\mathcal{S}}$, then~$\omega P\gamma \in \widetilde{\mathcal{S}}$ for some~$p$-th root of unity~$\omega\in \mathbb{C}$ for each~$\gamma\in \Gamma$, and
        \item (Topological order) if a finitely supported generalised Pauli operator~$P$ commutes with every operator of~$\widetilde{\mathcal{S}}$, then~$\lambda P\in \widetilde{\mathcal{S}}$ for some~$\lambda \in \mathbb{C}$.
    \end{enumerate}
    Then
    \begin{equation}
        U(\mathcal{S}\oplus \mathcal{S})U^\dagger =\mathcal{D}(\mathcal{S})
    \end{equation}
    for~$U$ local Clifford circuit of constant depth.
\end{proposition}
\begin{proof}
    See \Cref{a:qubit_circuit}
\end{proof}

Taking these results together, we obtain the following.

\full*

For~$p\equiv 3 \mod 4$ we take four copies of the code and conjugate two of the copies using \Cref{prop:conj}. Then, pairing conjugate and non-conjugate copies, we apply \Cref{prop:qudit_doubling} in parallel, obtaining two copies of the symplectic double. For~$p\equiv 1 \mod 4$ we take two copies of the code and conjugate one copy using the map described above and then apply \Cref{prop:qudit_doubling}. For~$p=2$ we instead take two copies and obtain the symplectic double by \Cref{prop:qubit_circuit}. The result follows in both cases by application of \Cref{thm:new_haah} to symplectic doubles, and by \Cref{lem:finite} for finite quotients.

\subsection{Equivalence of equivariant codes with more general symmetries}\label{sec:general}

Above we demonstrated the Hamiltonian equivalence of certain~$\Gamma$-equivariant codes to copies of homological codes where~$\Gamma$ is a Poincar\'e duality group. However, many commonly considered symmetries of hyperbolic surfaces fall outside of this category of groups. For instance, in the vast majority of cases, hyperbolic surfaces are obtained by considering torsion-free finite-index subgroups of the orientation preserving Coxeter groups, which describe symmetries of regular tilings of~$\mathbb{H}^2$. In such cases it is also common to associate physical operators with cells of such a tiling, which we have seen above are represented by cosets, and do not admit a free action under the group.

We can easily see that such sequences are still covered by \Cref{thm:main}, and therefore also \Cref{thm:equiv,thm:new_haah,thm:doubling,thm:full} as follows.

\begin{proposition}\label{prop:general}
    Suppose a group~$G$ is \emph{virtually Poincar\'e dual}, i.e., there exists a subgroup
    \begin{equation}
        \Gamma \leq G,\quad [G:\Gamma]<\infty,\quad \Gamma\in \operatorname{PD}_D^{p}
    \end{equation}
    for some~$D$, and let~$K_1,\ldots,K_r\leq G$ be finite subgroups. Suppose that~$\Gamma \cap gK_jg^{-1}=\{1\}$ for every~$g\in G$ for each~$j$. Then any~$\mathbb{F}_p[G]$-module~$F$ with
    \begin{equation}
        F=\bigoplus_{j}\mathbb{F}_p[G/K_{j}],\quad |K_{j}|<\infty,
    \end{equation}
    i.e., any~$\mathbb{F}_p[G]$ module which is generated by finitely many~$G$-orbits with each basis label having a finite stabiliser, is a finite-rank free~$\mathbb{F}_p[\Gamma]$-module.
\end{proposition}
\begin{proof}
    Since~$\Gamma \cap gK_jg^{-1}=\{1\}$,~$\Gamma$ acts freely on each coset space~$G/K_{j}$, giving
    \begin{equation}
        \operatorname{Res}_\Gamma^G\mathbb{F}_p[G/K_{j}] \cong \mathbb{F}_p[\Gamma]^{\frac{[G:\Gamma]}{|K_{j}|}}
    \end{equation}
    giving
    \begin{equation}
        \operatorname{Res}_\Gamma^G F \cong \mathbb{F}_p[\Gamma]^{\sum_{j} \frac{[G:\Gamma]}{|K_{j}|}}.
    \end{equation}
\end{proof}

\section{Case studies on equivariant hyperbolic codes}\label{sec:hyp}

Having established Hamiltonian equivalence between equivariant hyperbolic codes and copies of homological codes, we consider some examples. 

\subsection{Hyperbolic colour code}\label{sec:hyp1}
The relationship between colour codes and homological codes is a relatively transparent example of the equivalence we prove exists more generally above. While their local equivalence is known~\cite{kubica,bhagoji,terhal}, the perspectives given are relatively disparate, focusing on mapping between stabilisers, charges and concatenating homological codes respectively. In this first example we will apply our newfound understanding to describe the relationship between colour codes and homological codes, unifying these three perspectives as interpretations of Hamiltonian equivalence. This example serves the dual purpose of illustrating a canonical example of homological code equivalence for hyperbolic codes. Our analysis in this section will be informed by the existing understanding available in the literature, so as to provide the clearest picture of the relationship; we will demonstrate the generic mapping established above to a previously unknown code in the next section.

Given any regular tiling~$\{r,s\}$ of~$\mathbb{H}^2$, there is a natural way to construct a colour code via the Wythoff construction~\cite{VuillotBreuckmann2022,HiggottBreuckmann2024}.
The symmetry group of~$\{r,s\}$ is given by
\begin{equation}
    G_{r,s}^+=\langle \rho,\sigma \mid \rho^r=\sigma^s=(\rho\sigma)^2=e\rangle,
\end{equation}
the orientation preserving Coxeter group, where faces are stabilised by~$\langle \rho \rangle$, edges are stabilised by~$\langle \rho\sigma \rangle$ and vertices are stabilised by~$\langle \sigma \rangle$. This group is the even-word subgroup of the standard Coxeter group,
\begin{equation}
    G_{r,s}=\langle a,b,c \mid a^2=b^2=c^2=(ab)^r=(bc)^s=(ac)^2=e\rangle
\end{equation}
also called the~$(r,s,2)$ triangle group. This group describes the symmetry of a refinement of~$\{r,s\}$ into right triangles, where we place a vertex at the centre of every face and the midpoint of every edge and join vertices according to the face-edge and face-vertex incidence relations of the original regular tiling. We can easily see these vertices split into three~$G_{r,s}$-orbits as follows. They were stabilised by~$\langle \rho \rangle$,~$\langle \rho\sigma \rangle$ and~$\langle \sigma \rangle$ in~$G^+_{r,s}$. Since,~$\rho = ab$ and~$\sigma=bc$, these extend to stabilisers~$\langle a,b \rangle$,~$\langle a,c \rangle$ and~$\langle b,c \rangle$ in~$G_{r,s}$ in the full group and split into distinct orbits associated with coset spaces via
\begin{equation}
    G_{r,s}/\langle a,b \rangle,\quad G_{r,s}/\langle a,c \rangle,\quad  G_{r,s}/\langle b,c \rangle.
\end{equation}
Furthermore, by their association with faces, edges and vertices of~$\{r,s\}$ we know these vertices are three-colourable. Indeed, since the new refined tiling is a triangulation, all the faces are also triangles. Hence, our triangulation satisfies the conditions for defining a colour code from~\cite{colour}, with qubits on faces of the triangulation (which are in correspondence with group elements) and checks on vertices of the triangulation. In particular, we take
\begin{equation}
    \mathcal{F} = G_{r,s}/\langle a,b \rangle,\quad \mathcal{E} = G_{r,s}/\langle a,c \rangle,\quad \mathcal{V}=G_{r,s}/\langle b,c \rangle
\end{equation}
to denote the sets of faces, edges and vertices respectively as left~$G_{r,s}$-sets, and let
\begin{equation}
    \mathcal{W}=\mathcal{F}\sqcup \mathcal{E}\sqcup \mathcal{V}.
\end{equation}
Similarly, we will let
\begin{equation}
    \mathcal{T}
\end{equation}
denote the set of elements of~$G_{r,s}$, corresponding to triangles of the fundamental triangulation and take
\begin{equation}
    R= \mathbb{F}_2[\mathcal{T}].
\end{equation}

We denote finitely supported elements of~$\mathbb{F}_2[\mathcal{W}]$ by
\begin{equation}
    \sum_{f\in \mathcal{F}} a_ff+\sum_{e\in \mathcal{E}}a_ee+\sum_{v\in \mathcal{V}}a_vv
\end{equation}
and finitely supported elements of~$\mathbb{F}_2[\mathcal{T}]$ by
\begin{equation}
    \sum_{(f,e,v)\in \mathcal{T}}x_{f,e,v}(f,e,v)
\end{equation}
where we use the fact that every element of~$\mathcal{T}$ is indexed by an incident triple~$(f,e,v)\in \mathcal{T}$.

\begin{figure}
    \centering
    \includegraphics[width=\linewidth]{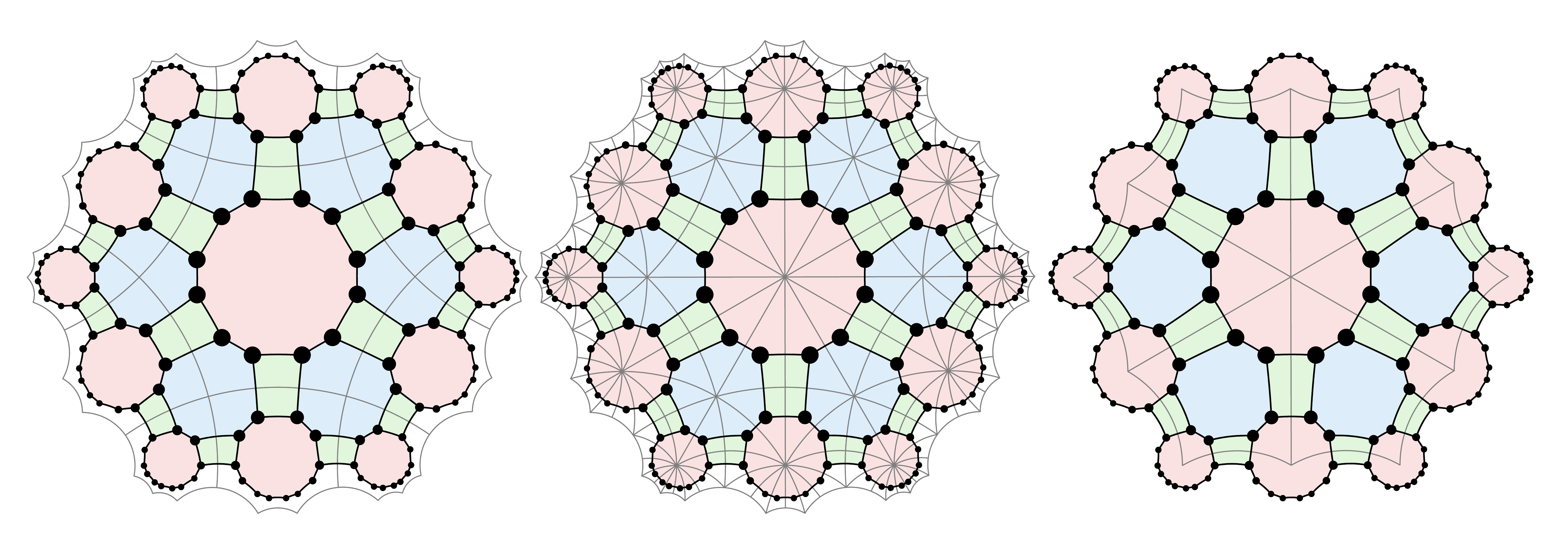}
    \caption{Illustration of the colour code defined on the triangulation of the~$\{6,4\}$ tiling. Red stabilisers correspond to faces, green to edges and blue to vertices. On the left, the primal~$\{6,4\}$ tiling is overlaid. On the right, the dual~$\{4,6\}$ tiling is overlaid. In the centre, the triangulation is overlaid.}
    \label{fig:colour}
\end{figure}

Following the definition of a colour code, we can define a~$G_{r,s}$-equivariant quantum code by taking the sequence
\begin{equation}
    \mathbb{F}_2[\mathcal{W}]\xrightarrow{d_2} \mathbb{F}_2[\mathcal{T}] \xrightarrow{d_1} \mathbb{F}_2[\mathcal{W}]
\end{equation}
of left~$R$-modules with
\begin{equation}
\begin{split}
    d_1(x)_f &= \sum_{e\in \partial_2 f}\sum_{v\in \partial_1 e} x_{f,e,v}\\
    d_1(x)_e&=\sum_{f\in \partial_2^\dagger e}\sum_{v\in \partial_1 e}x_{f,e,v}\\
    d_1(x)_v&=\sum_{e\in \partial_1^\dagger v}\sum_{f\in \partial_2^\dagger e}x_{f,e,v}
\end{split}
\end{equation}
and
\begin{equation}
    d_2\left(\sum_F a_FF+\sum_Ea_EE+\sum_Va_VV\right)_{f,e,v}=a_f+a_e+a_v.
\end{equation}
for any finitely supported~$x\in \mathbb{F}_2[\mathcal{T}]$. An illustration of this code for~$\{6,4\}$ is given in \Cref{fig:colour}.

While we are in principle able to derive the exactness of the sequence
\begin{equation}
    0 \to \mathbb{F}_2[\mathcal{W}]\xrightarrow{d_2} \mathbb{F}_2[\mathcal{T}] \xrightarrow{d_1} \mathbb{F}_2[\mathcal{W}]
\end{equation}
everywhere, except possibly degree~$0$, via the exactness of the sequence
\begin{equation}
    0 \to \mathbb{F}_2[\mathcal{F}] \xrightarrow{\partial_2} \mathbb{F}_2[\mathcal{E}]\xrightarrow{\partial_1} \mathbb{F}_2[\mathcal{V}] \to \mathbb{F}_2 \to 0
\end{equation}
corresponding to the cellular chain complex of the infinite~$\{r,s\}$ tiling, we can leverage the understanding developed in~\cite{kubica,bhagoji,terhal} to directly obtain a Clifford circuit realising Hamiltonian equivalence.

Noting that
\begin{equation}
    \mathbb{F}_2[\mathcal{T}]\cong \mathbb{F}_2[\mathcal{E}]^4,
\end{equation}
under a suitable change of coordinates, this sequence splits into
\begin{equation}
    \begin{split}
        \mathbb{F}_2[\mathcal{F}] \xrightarrow{\partial_2}\, &\mathbb{F}_2[\mathcal{E}] \xrightarrow{\partial_1} \mathbb{F}_2[\mathcal{V}]\\
        &\quad\oplus\\
        &\mathbb{F}_2[\mathcal{E}] \xrightarrow{\id} \mathbb{F}_2[\mathcal{E}]\\
        \mathbb{F}_2[\mathcal{W}] \xrightarrow{\hat{d}_2}\mathbb{F}_2[\mathcal{E}]^{\oplus 4} \xrightarrow{\hat{d}_1} \mathbb{F}_2[\mathcal{W}]\quad=\quad\quad\quad\quad\quad&\quad\oplus\\
        \mathbb{F}_2[\mathcal{E}] \xrightarrow{\id}\, &\mathbb{F}_2[\mathcal{E}]\\
        &\quad\oplus\\
        \mathbb{F}_2[\mathcal{V}] \xrightarrow{\partial_1^\dagger}\, &\mathbb{F}_2[\mathcal{E}] \xrightarrow{\partial_2^\dagger} \mathbb{F}_2[\mathcal{F}]
    \end{split}
\end{equation}
i.e., into two sequences with the same terms as the primal and dual homological codes on~$\{r,s\}$, and two contractible sequences from edges to edges of the~$\{r,s\}$ tiling.

This picture agrees nicely with the understanding of colour codes established in~\cite{terhal}, as a primal and dual surface code concatenated by the~$[[4,2,2]]$ code. In particular, this exemplifies one half of the role of contractible complexes in establishing Hamiltonian equivalence. The~$[[4,2,2]]$ code has stabiliser generators
\begin{equation}
    ZZZZ\quad \mathrm{and}\quad XXXX,
\end{equation}
which we can view as being implemented by the contractible complexes. These checks correspond to the edge checks of the colour codes, which implement~$ZZZZ$ and~$XXXX$ on qubits incident to an edge of~$\{r,s\}$. Under a suitable change of coordinates (i.e., chain isomorphism) these checks are transformed into trivial degrees of freedom, providing the complementary view of contractible complexes as adding the necessary degrees of freedom to extend a code embedding to an isomorphism.

We fix an ordering of the images of~$\partial_1$ and~$\partial_2^\dagger$ such that
\begin{equation}
    \partial_1(e)=v_0(e)+v_1(e)
\end{equation}
and
\begin{equation}
    \partial_2^\dagger(e)=f_0(e)+f_1(e).
\end{equation}
Then, we can take
\begin{equation}
    x_e^{ij}:=x_{f_i(e),e,v_j(e)}.
\end{equation}
This gives us
\begin{equation}
    (d_1(x))_e=x_e^{00}+x_e^{01}+x_e^{10}+x_e^{11}.
\end{equation}
We want to design a coordinate which associates the~$ZZZZ$ check from the~$[[4,2,2]]$ code with the~$Z$ operator stabilizing a product-state ancilla. The obvious choice is therefore
\begin{equation}
    \mathfrak{Z}_e(x):=(d_1(x))_e
\end{equation}
with
\begin{equation}
    \mathfrak{Z}(x)=\sum_{e\in \mathcal{E}}\mathfrak{Z}_e(x)e.
\end{equation}

Conversely, we want a coordinate which associates the~$XXXX$ check from the~$[[4,2,2]]$ code with the~$Z$ operator detected by the~$X$ operator stabilizing a product-state ancilla. This should correspond to an operator detected by~$XXXX$. It is sufficient to choose a canonical representative in~$\mathcal{T}$ for each edge, say
\begin{equation}
    \mathfrak{X}_e(x)=x_e^{00}.
\end{equation}

Then, for the homological codes, we want to find coordinates which are in one-to-one correspondence with the primal and dual edges associated with an edge of~$\{r,s\}$. For the primal case, the coordinates
\begin{equation}
    x_e^{00}+x_e^{01}\quad \operatorname{and}\quad x_e^{10}+x_e^{11}
\end{equation}
are both invariant w.r.t.\ the choice of vertex coordinate. I.e., w.r.t.\ an edge~$e$ they parametrise an undirected edge of~$\{r,s\}$. We take
\begin{equation}
    p_e(x)=x_e^{00}+x_e^{01}
\end{equation}
with
\begin{equation}
    p(x)=\sum_{e\in \mathcal{E}}p_e(x)e.
\end{equation}
Similarly, for the dual case we have
\begin{equation}
    x_e^{00}+x_e^{10}\quad \operatorname{and}\quad x_e^{01}+x_e^{11}
\end{equation}
both invariant w.r.t.\ the choice of face coordinate and take
\begin{equation}
    q_e(x)=x_e^{00}+x_e^{10}
\end{equation}
with
\begin{equation}
    q(x)=\sum_{e\in \mathcal{E}}q_e(x)e.
\end{equation}

\begin{figure}
    \centering
    \includegraphics[width=\linewidth]{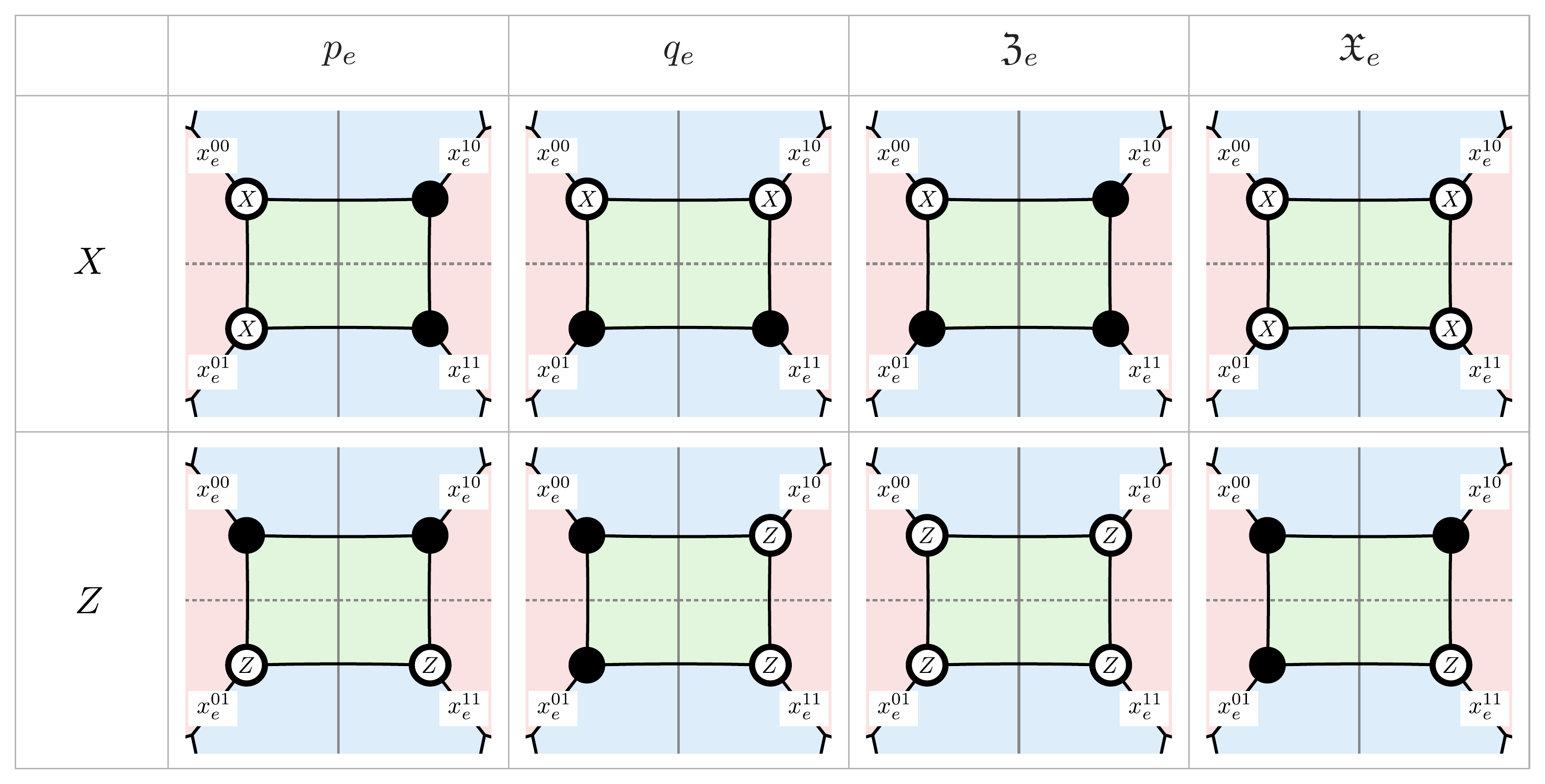}
    \caption{Illustration of~$X$ and~$Z$ operator action on the coordinates~$p_e,q_e,\mathfrak{Z}_e$ and~$\mathfrak{X}_e$.}
    \label{fig:coordinate_table}
\end{figure}

These formulae define an invertible change of coordinates
\begin{equation}
    \begin{bmatrix}
        p_e\\
        \mathfrak{X}_e\\
        \mathfrak{Z}_e\\
        q_e
    \end{bmatrix}=\begin{bmatrix}
        1 & 1& 0 & 0\\
        1 & 0 & 0 & 0\\
        1 & 1 & 1 & 1 \\
        1 & 0 & 1 & 0
    \end{bmatrix}\begin{bmatrix}
        x_e^{00}\\
        x_e^{01}\\
        x_e^{10}\\
        x_e^{11}
    \end{bmatrix}
\end{equation}
via
\begin{equation}
    (\Phi_1^{-1})^\dagger_e=\begin{bmatrix}
        1 & 1& 0 & 0\\
        1 & 0 & 0 & 0\\
        1 & 1 & 1 & 1 \\
        1 & 0 & 1 & 0
    \end{bmatrix}
\end{equation}
corresponding to the~$X$ row of \Cref{fig:coordinate_table}. Similarly, we have
\begin{equation}
    (\Phi_1)_e=\begin{bmatrix}
        0 & 1& 0 & 1\\
        1 & 1 & 1 & 1 \\
        0 & 0 & 0 & 1\\
        0 & 0 & 1 & 1
    \end{bmatrix}
\end{equation}
associated with the~$Z$ row of \Cref{fig:coordinate_table} with associated symplectic map
\begin{equation}
    (T_1)_e=\begin{bmatrix}
        (\Phi_1)_e & 0\\
        0 & (\Phi_1^{-1})_e^\dagger
    \end{bmatrix}.
\end{equation}
The fact that we define~$(\Phi_1^{-1})^\dagger$ first is a consequence of the fact that we are associating the primal edge coordinate~$p_e$ with the primal homological code, which corresponds to~$X$ operators.

\begin{figure}
    \centering
    \includegraphics[width=\linewidth]{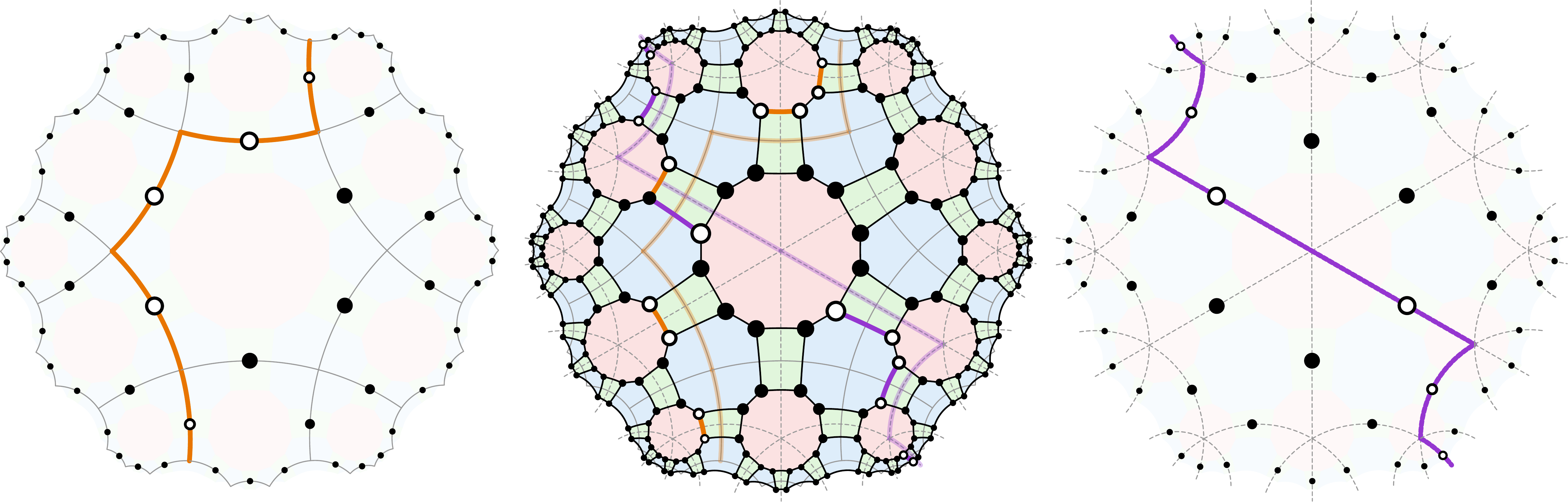}
    \caption{An illustration of how a local segment of an infinitely supported excitation-free~$X$ operator of the~$\{6,4\}$ colour code corresponds to a pair of primal and dual~$X$ operators of the homological code on~$\{6,4\}$. On the left, a primal~$X$ string operator is shown in orange. On the right a dual~$X$ string operator is shown in purple. In the centre, the corresponding~$X$ operator of the colour code is shown with the homological operators superimposed. Note how, under the change of coordinates established above, the colour code operator decomposes into operators associated with the edges of the primal and dual tiling, given in orange and purple respectively.}
    \label{fig:logical}
\end{figure}

Extending this to every coordinate via
\begin{equation}
    \Phi_1=\bigoplus_{e\in \mathcal{E}} (\Phi_1)_e
\end{equation}
and defining the symplectic transformation
\begin{equation}
    T_1=\begin{bmatrix}
    \Phi_1& 0 \\
    0 & (\Phi_1^{-1})^{\dagger}
    \end{bmatrix}=\bigoplus_{e\in \mathcal{E}}(T_1)_e
\end{equation}
we may interpolate between finitely supported colour code and `decoded' homological code operators via
\begin{equation}
    \begin{bmatrix}
        z_{\mathrm{decoded}}\\
        x_{\mathrm{decoded}}
    \end{bmatrix}=T_1\begin{bmatrix}
        z_{\mathrm{colour}}\\
        x_{\mathrm{colour}}
    \end{bmatrix}.
\end{equation}
In \Cref{fig:logical} we represent how a colour code operator decouples to homological operators under this transformation. In the infinite picture above these operators may be thought of as finite subsets of larger operators which produce no excitations within the displayed region. Analogously, these operators would correspond to logical operators under suitable boundary conditions and excitation-free continuations.

The action of~$d_2$ under this coordinate change is as follows. Recall that for each~$(f,e,v)\in \mathcal{T}$ we have coefficients in~$d_2(a_ff+a_ee+a_vv)$ given by
\begin{equation}
\begin{split}
    d_2(a_ff+a_ee+a_vv)_e^{00}&=a_{f_0(e)}+a_e+a_{v_0(e)},\\
    d_2(a_ff+a_ee+a_vv)_e^{01}&=a_{f_0(e)}+a_e+a_{v_1(e)},\\
    d_2(a_ff+a_ee+a_vv)_e^{10}&=a_{f_1(e)}+a_e+a_{v_0(e)},\\
    d_2(a_ff+a_ee+a_vv)_e^{11}&=a_{f_1(e)}+a_e+a_{v_1(e)}.
\end{split}
\end{equation}
Applying~$(\Phi_1)_e$ we obtain the~$Z$ coordinates
\begin{equation}
(\Phi_1d_2(a_ff+a_ee+a_vv))_e=\begin{bmatrix}
    a_{f_0}(e)+a_{f_1}(e)\\
    0\\
    a_{f_1}(e)+a_e+a_{v_1}(e)\\
    a_{v_0}(e)+a_{v_1}(e)
\end{bmatrix}.
\end{equation}
The RHS of the first and last equations are~$(\partial_2f)_e$ and~$(\partial_1^\dagger v)_e$ respectively, and the coefficient~$a_e$ occurs only in the~$\mathfrak{Z}_e$ component, so it may be chosen independently on each each. It follows that
\begin{equation}
    \im (\Phi_1d_2)=\im \partial_2 \oplus \{0\} \oplus \mathbb{F}_2[\mathcal{E}] \oplus \im \partial_1^\dagger
\end{equation}
as required. An analogous argument follows for~$X$ checks under self-duality. 

Reviewing what we have shown, under a suitable change of coordinates we can make the constraints enforcing the concatenation of homological codes trivial, decoupling them, and turning those constraints into trivial product-state ancillas stabilised to the states~$\ket{+}$ and~$\ket{0}$ respectively.
In particular, we have demonstrated an isomorphism between a hyperbolic colour code and two copies of a homological code which may be viewed both in terms of a map between stabilisers, as in~\cite{kubica}, and a map between the associated topological charges, as in~\cite{bhagoji}. Furthermore, we have seen how concatenating homological codes with the~$[[4,2,2]]$ code can be interpreted via the addition of contractible complexes and a change of coordinates.

\subsection{General hyperbolic equivariant code}\label{sec:hyp2}
We now present an example by which we explicitly demonstrate the Hamiltonian equivalence established above for an equivariant hyperbolic code which is not a priori known to be equivalent to homological codes. We will first work through the equivalence construction at a high level, as presented in \Cref{sec:main}, providing commentary on the details of each step. Then, we will explicitly construct the required maps and provide commentary on the role of each step of the construction to develop an intuition for how the proven equivalence emerges.

\begin{figure}
    \begin{subfigure}{0.5\textwidth}
        \centering
        \includegraphics[width=0.9\linewidth]{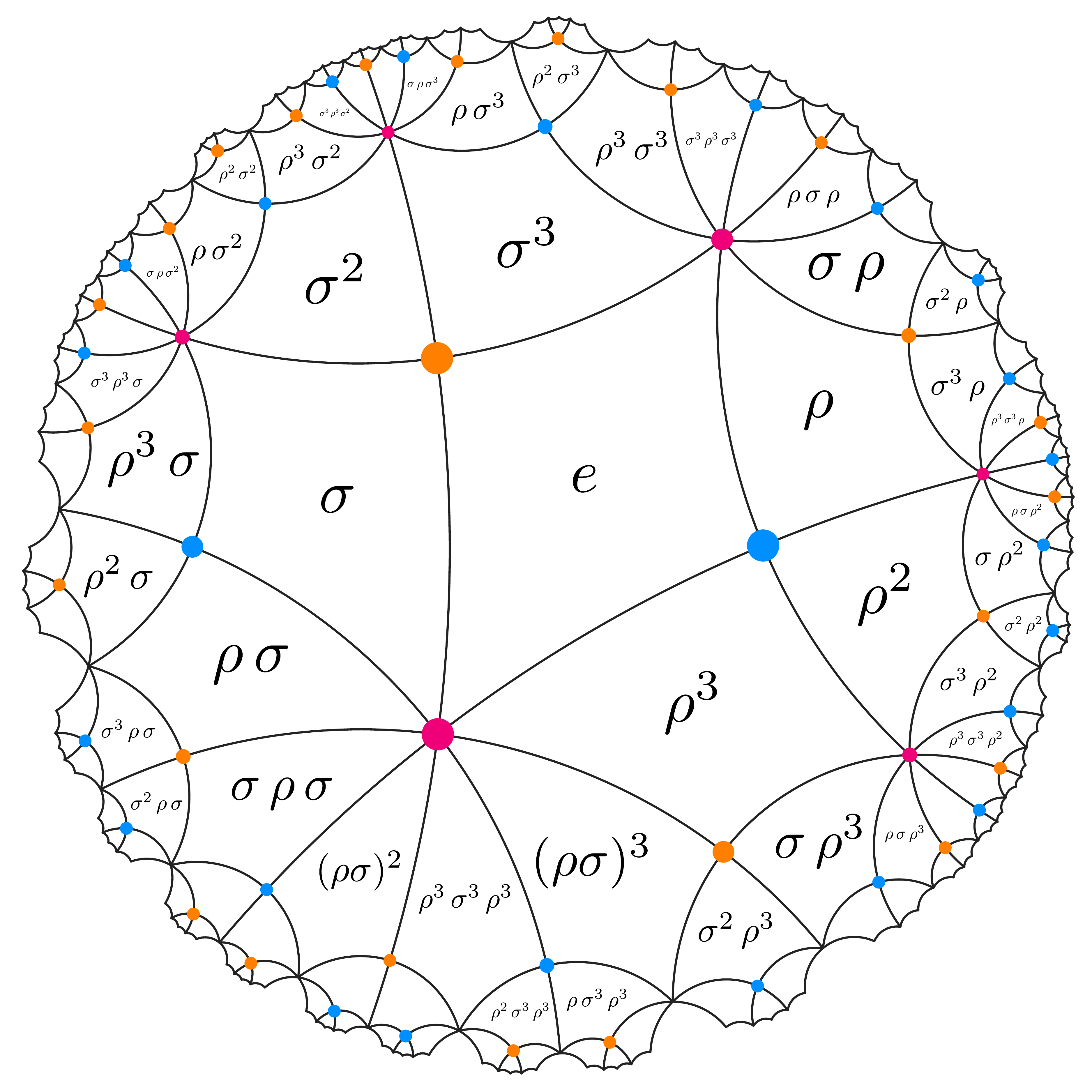}
        \caption{}
        \label{labels:a}
    \end{subfigure}%
    \begin{subfigure}{0.5\textwidth}
        \centering
        \includegraphics[width=0.9\linewidth]{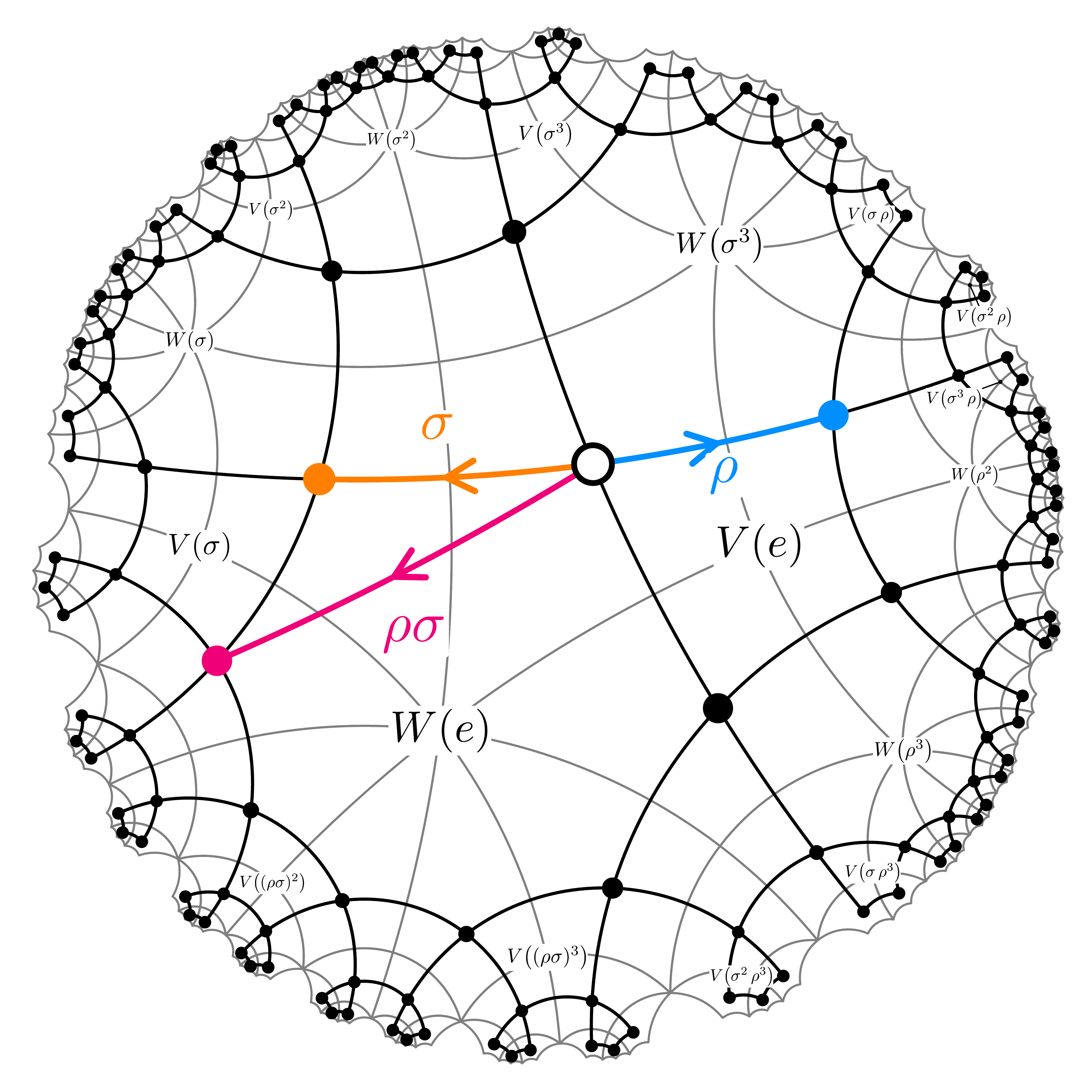}
        \caption{}
        \label{labels:b}
    \end{subfigure}

    \caption{Illustration of the tiling associated with the orientation preserving triangle group~$(4,4,4)$, denoted~$G$, and the action of~$G$ on the tiling. In (a) we label tiles w.r.t.\ the action of~$G$ on the tile~$e$. In particular, the labels give $g$ describing the action $e\cdot g = g^{-1}e$. The blue, orange and red vertices correspond to orbits of the base vertices stabilised by~$\rho,\sigma$ and~$\rho\sigma$ respectively. In (b) we illustrate the action of~$G$ on the basepoint associated with~$e$ in the dual picture, on a graph with vertices associated with elements of~$G$. Vertices stabilised by~$\rho$, denoted~$V(g)$ w.r.t.\ the action of~$g\in G$ on the vertex~$V_i(e)$ and vertices stabilised by~$\rho\sigma$, denoted~$W(g)$ w.r.t.\ the action of~$g\in G$ on the vertex~$W(e)$ are labelled.}
    \label{fig:labels}
\end{figure}

We consider an exact sequence of right~$R$-modules for
\begin{equation}
    R=\mathbb{F}_2[G]
\end{equation}
with
\begin{equation}
    G = \langle \rho,\sigma \mid \rho^4=\sigma^4=(\rho\sigma)^4=e\rangle
\end{equation}
given by
\begin{equation}
    0\to R \xrightarrow{d_2} R^3 \xrightarrow{d_1} R \xrightarrow{\varepsilon} M \to 0  
\end{equation}
for the~$F_i$ some finite-rank free right~$R$-modules and~$M$ a~$4$-dimensional right~$R$-module, with a dual sequence which is also exact. The group used here, the orientation preserving~$(4,4,4)$ triangle group, describes a semi-regular tiling of~$\mathbb{H}^2$ as illustrated in \Cref{fig:labels}. We describe in \Cref{a:construction} how one may obtain such a sequence.

The module of~$Z$ stabilizer generator labels and the module of virtual~$X$ excitations, which is isomorphic to the module of~$X$ stabilizer generator labels, have rank~$1$ as~$R$-modules, whereas the module of physical operators, which corresponds to the set of physical qubits, has rank~$3$. Hence, on any finite quotient the number of independent stabilizer generators will be at most~$2/3$ the number of physical qubits. It follows that any such family of codes has design rate~$1/3$.

\begin{figure}
    \begin{subfigure}{.5\textwidth}
      \centering
      \includegraphics[width=.9\linewidth]{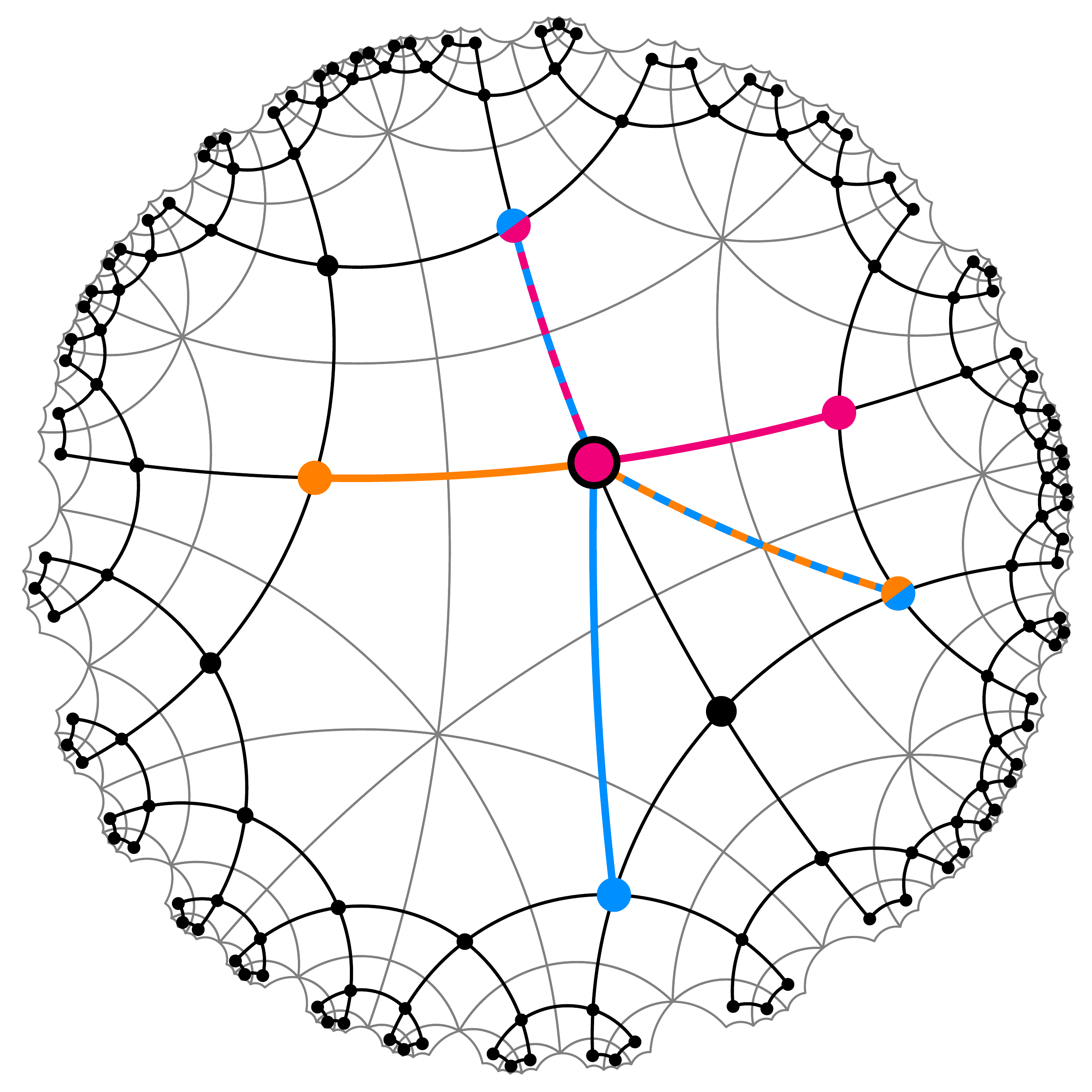}
      \caption{}
      \label{hyperbolic_boundary:a}
    \end{subfigure}%
    \begin{subfigure}{.5\textwidth}
      \centering
      \includegraphics[width=.9\linewidth]{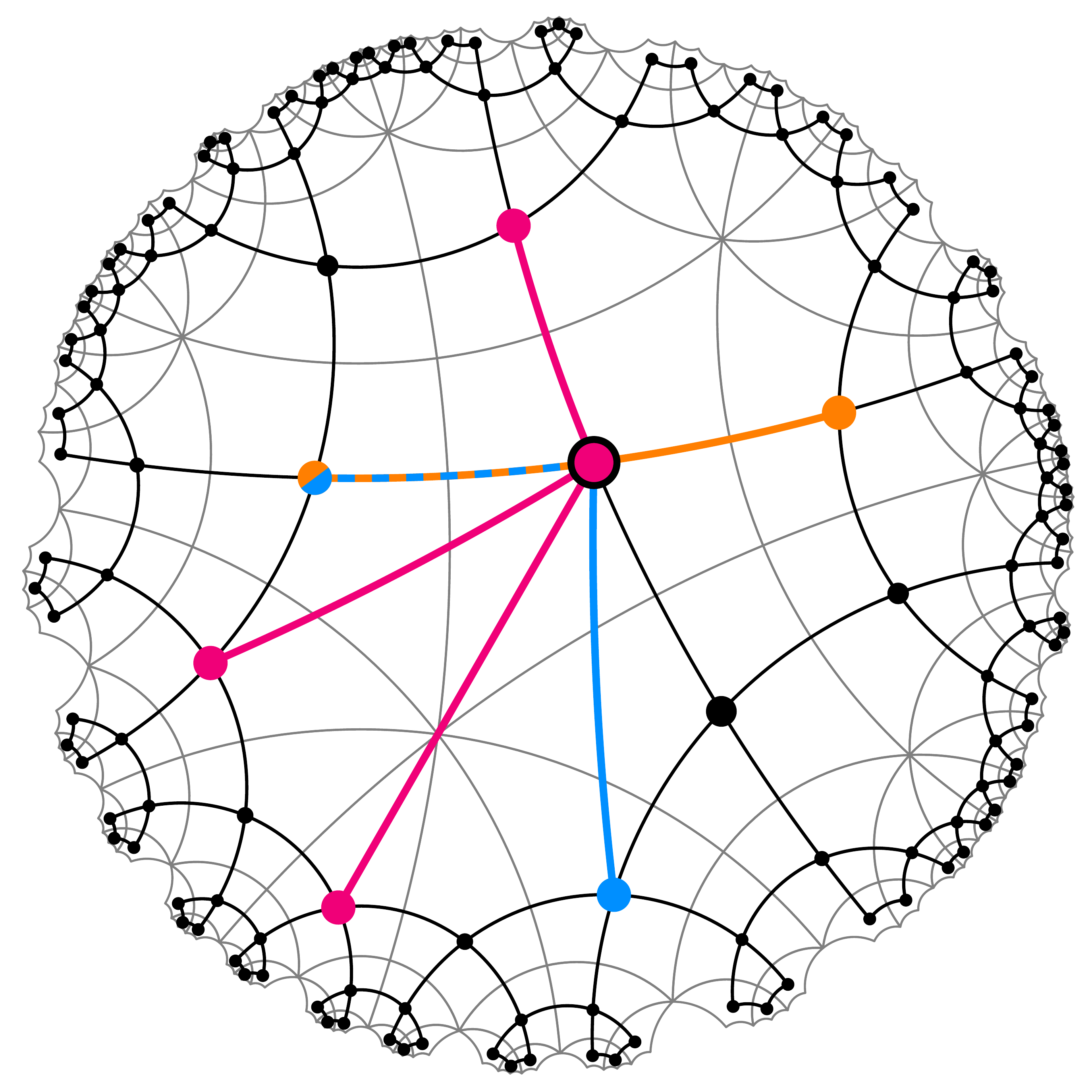}
      \caption{}
      \label{hyperbolic_boundary:b}
    \end{subfigure}
    \caption{Illustration of the action of (a)~$d_2$ and (b)~$d_1$ w.r.t.\ the outlined basepoint. Orange, blue and red are used to differentiate the free summands~$R$ of~$R^3$ associated with its distinguished basis.}
  \label{fig:hyperbolic_boundary}
\end{figure}

One example of such a code is given by
\begin{equation}
    \mathcal{R}(\rho) = \begin{bmatrix}
            1 & 1 & 0 & 0\\
            0 & 1 & 1 & 0\\
            0 & 0 & 1 & 1\\
            0 & 0 & 0 & 1
    \end{bmatrix},\quad
    \mathcal{R}(\sigma) = \begin{bmatrix}
            1 & 1 & 0 & 0\\
            0 & 0 & 0 & 1\\
            0 & 1 & 0 & 0\\
            0 & 1 & 1 & 1
    \end{bmatrix}
\end{equation}
with
\begin{equation}
    d_1=\begin{bmatrix}
        \rho+\sigma & (\rho\sigma)^{3}+\sigma &1+\rho\sigma+(\rho\sigma)^2+\sigma^3
    \end{bmatrix}
\end{equation}
and
\begin{equation}
    d_2=\begin{bmatrix}
            \rho^2+\sigma\\
            \rho^2+(\rho\sigma)^3+\sigma^3\\
            1+\rho+\sigma^3
    \end{bmatrix}
\end{equation}
where we omit the~$\mathcal{R}(\cdot)$ denoting elements are right regular representations for brevity. An illustration of the action of~$d_1$ and~$d_2$ w.r.t.\ the basepoint used in \Cref{fig:labels} is given in \Cref{fig:hyperbolic_boundary}.

It is straightforward to verify numerically that the sequence
\begin{equation}
    \widehat{F}_\bullet = 0\to R\xrightarrow{d_2} R^3 \xrightarrow{d_1} R \xrightarrow{\varepsilon} M \to 0
\end{equation}
is exact everywhere except possibly~$R^3$ with
\begin{equation}
    \begin{split}
        \varepsilon:R &\to M\\
        \varepsilon(f) &= f + d_1 (R^3)
    \end{split}
\end{equation}
and furthermore that
\begin{equation}
    d_1\circ d_2= 0,\quad \varepsilon \circ d_1 = 0.
\end{equation}
While it is difficult to verify exactness at~$R^3$, our method of construction guarantees exactness everywhere and for the dual of this sequence.

\subsubsection{Derivation of equivalence}

Consider the semi-regular tiling illustrated in \Cref{fig:labels}. We can determine the structure of the associated cellular chain complex as follows. Clearly faces are associated with~$R$. Furthermore, we can see that the faces form a connected graph with edges of the graph associated with edges of the tiling. Each edge joins vertices of distinct types, so an element of~$G$ stabilising an edge must fix both endpoints, hence~$G$ acts freely on edges. So, by the handshake lemma, the space of edges is~$R^2$. Finally, vertices correspond to elements fixed by~$\rho,\sigma$ and~$\rho\sigma$, i.e.,
\begin{equation}
    \mathbb{F}_2[G/\langle \rho\rangle] \oplus \mathbb{F}_2[G/\langle \sigma\rangle]\oplus \mathbb{F}_2[G/\langle \rho\sigma\rangle].
\end{equation}
Hence, the sequence is given by
\begin{equation}
    C_\bullet =R \to R^2\to \mathbb{F}_2[G/\langle \rho\rangle] \oplus \mathbb{F}_2[G/\langle \sigma\rangle]\oplus \mathbb{F}_2[G/\langle \rho\sigma\rangle]
\end{equation}
with
\begin{equation}
    0 \to C_\bullet \to \mathbb{F}_2 \to 0.
\end{equation}

Notably,~$C_\bullet$ is not a sequence of finite-rank free~$R$-modules. This is because~$G$ has torsion and therefore doesn't act freely on vertices. Equivalently,~$G$ is not the fundamental group of a closed, connected, aspherical manifold. To find a subgroup which is such a fundamental group, we need to eliminate that torsion. A convenient choice is to take the kernel of the representation~$\mathcal{R}$ given above. Since it preserves the order of~$\rho, \sigma$ and~$\rho\sigma$, any torsion in~$G$ descends to the image under~$\mathcal{R}$. Hence, if we take
\begin{equation}
    \Gamma=\ker \mathcal{R}
\end{equation}
we know that~$\Gamma$ must be torsion-free. Since~$G\leq \operatorname{Isom}(\mathbb{H}^2)$ it follows that~$\Gamma$ is a torsion free group of isometries on~$\mathbb{H}^2$ and so~$X=\mathbb{H}^2/\Gamma$ is a manifold. It follows that~$\Gamma=\pi_1(X)$. Furthermore, the kernel of a representation acting on~$M$ will have a trivial action on~$M$. Hence, we have established the required coarse-graining at the same time, with
\begin{equation}
    [G:\Gamma]=168.
\end{equation}
We take~$S=\mathbb{F}_2[\Gamma]$. Then we find that, as~$S$-modules, we have
\begin{equation}
    F_\bullet = S^{168} \xrightarrow{d_2} S^{504} \xrightarrow{d_1}S^{168}
\end{equation}
with
\begin{equation}
    0 \to F_\bullet \to \mathbb{F}_2^4 \to 0
\end{equation}
and
\begin{equation}
    C_\bullet = S^{168} \xrightarrow{\partial_2} S^{336} \xrightarrow{\partial_1} S^{126}.
\end{equation}
where we used the order of the subgroups stabilizing vertices to obtain the rank of the degree~$0$ module, corresponding to cellulation of a genus~$22$ surface with
\begin{equation}
    0 \to C_\bullet \otimes_{\mathbb{F}_2} M \to \mathbb{F}_2^4 \to 0.
\end{equation}
The coarse-graining which guarantees a trivial action on~$M$ is used only to guarantee that that~$H_i(C_\bullet \otimes_{\mathbb{F}_2} M)$ splits into copies of~$H_i(C_\bullet)$.

By \Cref{lem:iso}, there exists an~$S$-linear isomorphism
\begin{equation}
    \Phi_0:F_0 \oplus C_0^{\oplus 4} \to C_0^{\oplus 4} \oplus F_0 
\end{equation}
such that
\begin{equation}
    \eta(\pi_{C_0}(\Phi_0(x,y)))=\varepsilon(x).
\end{equation}
Explicitly, we want to take
\begin{equation}
    u_0:F_0 \to C_0^{\oplus 4}
\end{equation}
satisfying
\begin{equation}
    \eta\circ u_0=\varepsilon
\end{equation}
and
\begin{equation}
    v_0:C_0^{\oplus 4} \to F_0
\end{equation}
satisfying
\begin{equation}
    \varepsilon\circ v_0 = \eta,
\end{equation}
and then take
\begin{equation}
    \Phi_0=\begin{bmatrix}
        u_0 & 1+u_0\circ v_0\\
        1&v_0
    \end{bmatrix}.
\end{equation}
We comment here on the motivation for constructing the map in this way. We need to determine a chain isomorphism between complexes which are Hamiltonian equivalent to our input code and our chosen homological code. In fact, the mapping from one code to the other is already obtained at degree~$0$ by~$u_0$ and~$v_0$. Indeed, while we will go on to construct~$u_1$ and~$v_1$ which we will combine to obtain~$\Phi_1$ from~$F_1\oplus E$ to~$C_1 \oplus E^\prime$, the maps~$u_1,v_1$ themselves can be viewed as extensions of maps from~$F_1$ to~$C_1$. The reason we add the ancillary complexes is simply to guarantee an invertible map between the sequences.

We add the contractible complex
\begin{equation}
    0 \to C_0^{\oplus 4} \xrightarrow{\id} C_0^{\oplus 4} \to 0
\end{equation}
to degrees~$1$ and~$0$ of~$F_\bullet$ to obtain
\begin{equation}
    F_\bullet^{(0)}=F_2 \xrightarrow{d_2 \oplus 0} F_1\oplus C_0^{\oplus 4}\xrightarrow{d_1 \oplus \id} F_0 \oplus C_0^{\oplus 4}
\end{equation}
and add 
\begin{equation}
    0 \to F_0 \xrightarrow{\id} F_0 \to 0
\end{equation}
to degrees~$1$ and~$0$ of~$C_\bullet^4$ to obtain
\begin{equation}
    (C_\bullet^{\oplus 4})^{(0)}=C_2^{\oplus 4} \xrightarrow{\partial_2 \oplus 0}C_1^{\oplus 4}\oplus F_0\xrightarrow{\partial_1 \oplus \id} C_0^{\oplus 4} \oplus F_0
\end{equation}
giving
\[\begin{tikzcd}[column sep=2.25em]
	0 & {F_2} & {F_1\oplus C_0^{\oplus 4}} & {F_0 \oplus C_0^{\oplus 4}} & {\mathbb{F}_2^4} & 0 \\
	0 & {C_2^{\oplus 4}} & {C_1^{\oplus 4}\oplus F_0} & {C_0^{\oplus 4} \oplus F_0} & {\mathbb{F}_2^4} & 0
	\arrow[from=1-1, to=1-2]
	\arrow["{d_2 \oplus 0}", from=1-2, to=1-3]
	\arrow["{d_1\oplus \id}", from=1-3, to=1-4]
	\arrow["{\varepsilon \oplus 0}", from=1-4, to=1-5]
	\arrow["{\Phi_0}", from=1-4, to=2-4]
	\arrow[from=1-5, to=1-6]
	\arrow["{\id}", from=1-5, to=2-5]
	\arrow[from=2-1, to=2-2]
	\arrow["{\partial_2 \oplus 0}", from=2-2, to=2-3]
	\arrow["{\partial_1 \oplus \id}", from=2-3, to=2-4]
	\arrow["{\eta \oplus 0}", from=2-4, to=2-5]
	\arrow[from=2-5, to=2-6]\mathrlap{.}
\end{tikzcd}\]

In turn, this gives us two new exact sequences
\begin{equation}
    0 \to F_2 \xrightarrow{d_2 \oplus 0} F_1\oplus C_0^{\oplus 4} \xrightarrow{\varepsilon_1} \ker(\eta\oplus 0)\to 0
\end{equation}
and
\begin{equation}
    0 \to C_2^{\oplus 4} \xrightarrow{\partial_2 \oplus 0}C_1^{\oplus 4}\oplus F_0\xrightarrow{\eta_1} \ker(\eta \oplus 0) \to 0
\end{equation}
with
\begin{equation}
    \varepsilon_1:=\Phi_0\circ(d_1 \oplus \id)
\end{equation}
and
\begin{equation}
    \eta_1:=\partial_1 \oplus \id.
\end{equation}
We then repeat the procedure, taking
\begin{equation}
    u_1:F_1\oplus C_0^{\oplus 4} \to C_1^{\oplus 4} \oplus F_0
\end{equation}
such that
\begin{equation}
    \eta_1 \circ u_1=\varepsilon_1
\end{equation}
and
\begin{equation}
    v_1:C_1^{\oplus 4} \oplus F_0\to F_1\oplus C_0^{\oplus 4}
\end{equation}
such that
\begin{equation}
    \varepsilon_1 \circ v_1 =\eta_1
\end{equation}
and
\begin{equation}
    \Phi_1=\begin{bmatrix}
        u_1 & 1+u_1\circ v_1\\
        1 & v_1
    \end{bmatrix}.
\end{equation}
Then, we add the contractible complex
\begin{equation}
    0 \to C_1^{\oplus 4}\oplus F_0 \xrightarrow{\id \oplus \id} C_1^{\oplus 4} \oplus F_0 \to 0
\end{equation}
to degrees~$2$ and~$1$ of~$F_\bullet^{(0)}$ to obtain
\begin{equation}
    \widehat{F}_\bullet=F_2 \oplus C_1^{\oplus 4}\oplus F_0 \xrightarrow{\hat{d}_2} F_1 \oplus C_0^{\oplus 4} \oplus C_1^{\oplus 4} \oplus F_0 \xrightarrow{\hat{d}_1} F_0 \oplus C_0^{\oplus 4}
\end{equation}
and add
\begin{equation}
    0 \to F_1\oplus C_0^{\oplus 4} \xrightarrow{\id \oplus \id} F_1 \oplus C_0^{\oplus 4} \to 0
\end{equation}
to degrees~$2$ and~$1$ of~$(C_\bullet^{\oplus 4})^{(0)}$ to obtain
\begin{equation}
    \widehat{C}_\bullet^{\oplus 4}=C_2^{\oplus 4} \oplus F_1\oplus C_0^{\oplus 4} \xrightarrow{\hat{\partial}_2} C_1^{\oplus 4} \oplus F_0 \oplus F_1\oplus C_0^{\oplus 4} \xrightarrow{\hat{\partial}_1} C_0^{\oplus 4}\oplus F_0.
\end{equation}
Then, taking
\begin{equation}
    \Phi_2:=\hat{\partial}_2^{-1} \circ \Phi_{1} \circ \hat{d}_2
\end{equation}
with the inverse taken on
\begin{equation}
    \ker \hat{\partial}_1
\end{equation}
we obtain
\[\begin{tikzcd}[column sep=scriptsize]
	0 & {F_2 \oplus C_1^{\oplus 4}\oplus F_0} & {F_1\oplus C_0^{\oplus 4} \oplus C_1^{\oplus 4} \oplus F_0} & {F_0 \oplus C_0^{\oplus 4}} & {\mathbb{F}_2^4} & 0 \\
	0 & {C_2^{\oplus 4} \oplus F_1 \oplus C_0^{\oplus 4}} & {C_1^{\oplus 4}\oplus F_0 \oplus F_1\oplus C_0^{\oplus 4}} & {C_0^{\oplus 4} \oplus F_0} & {\mathbb{F}_2^4} & 0
	\arrow[from=1-1, to=1-2]
	\arrow["{\hat{d}_2}", from=1-2, to=1-3]
	\arrow["{\Phi_2}", from=1-2, to=2-2]
	\arrow["{\hat{d}_1}", from=1-3, to=1-4]
	\arrow["{\Phi_1}", from=1-3, to=2-3]
	\arrow["{\varepsilon\oplus 0}", from=1-4, to=1-5]
	\arrow["{\Phi_0}", from=1-4, to=2-4]
	\arrow[from=1-5, to=1-6]
	\arrow["{\id}", from=1-5, to=2-5]
	\arrow[from=2-1, to=2-2]
	\arrow["{\hat{\partial}_2}", from=2-2, to=2-3]
	\arrow["{\hat{\partial}_1}", from=2-3, to=2-4]
	\arrow["{\eta \oplus 0}", from=2-4, to=2-5]
	\arrow[from=2-5, to=2-6]
\end{tikzcd}\]
as required.

\subsubsection{Analysis}

Having established the equivalence abstractly, we investigate the mapping more closely. Before we begin, we reiterate that the choice to view our sequences as sequences of~$S$-modules has no effect on the codes themselves and merely facilitates the direct application of \Cref{thm:main}. In this section, we return to considering the full action of~$G$, which will be more easily illustrated diagrammatically. An illustration of the tiling considered and a subset of group actions on a reference point are given in \Cref{fig:labels}. Later on we will illustrate coarse-graining through consideration of a subgroup of a more manageable index which acts trivially on a specific element of~$M$. The choice of representation of~$\rho$ fixes a basis of~$M$ by
\begin{equation}
    M=\Span_{R}\{m_0,m_1,m_2,m_3\}
\end{equation}
with
\begin{equation}
    m_i=v\mathcal{R}(\rho^i).
\end{equation}
for
\begin{equation}
    v:=\begin{bmatrix}
        1 & 0 & 0 & 0
    \end{bmatrix}.
\end{equation}

\begin{figure}
    \centering
    \includegraphics[width=\linewidth]{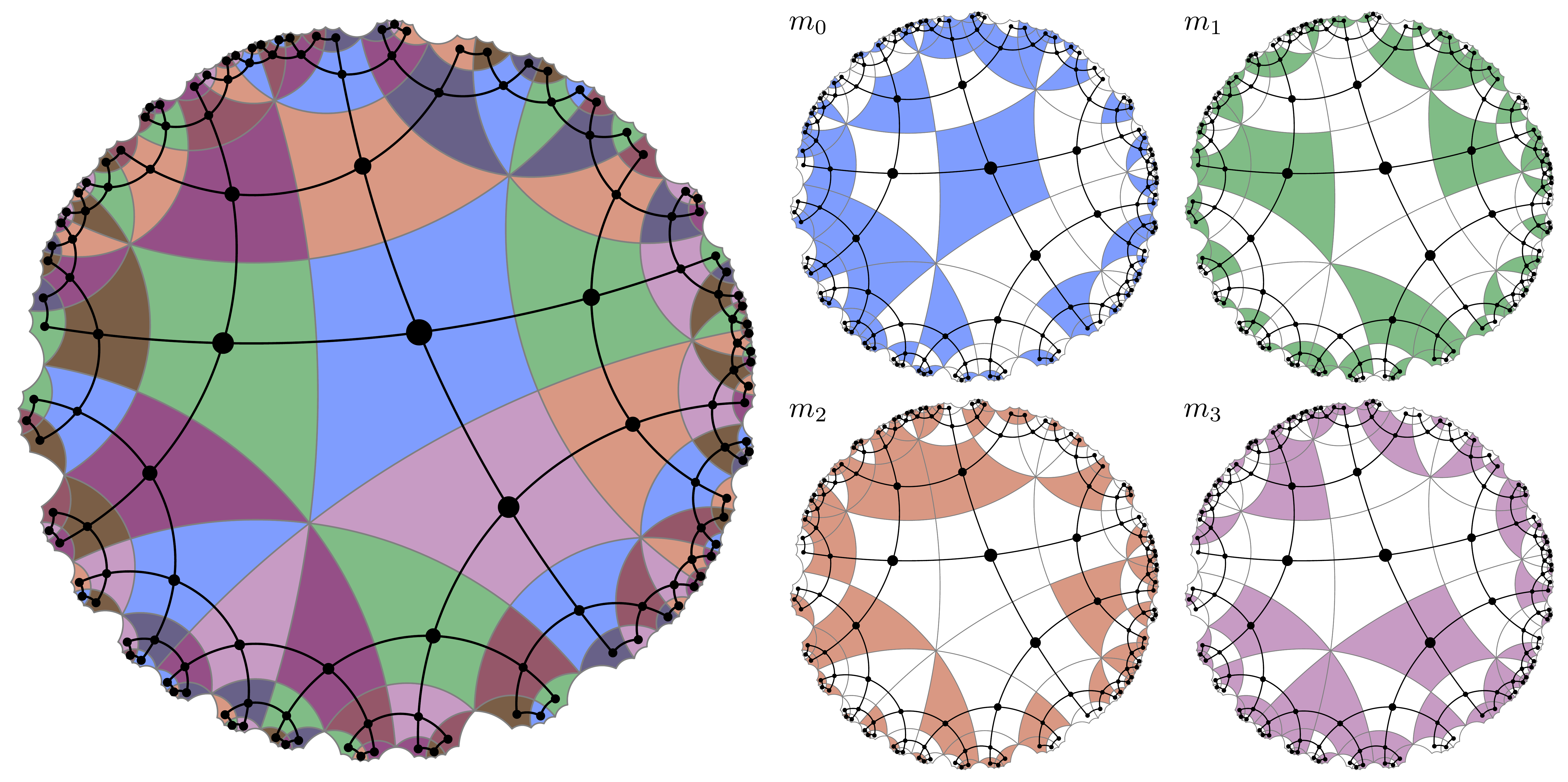}
    \caption{Illustration of a basis of four topological charges, corresponding to four copies of the homological code, via the splitting of~$M$ into copies of~$R$ under the representation chosen above. On the left, colours, other than the blue, green, orange and purple associated with~$m_0,m_1,m_2$ and~$m_3$ as on the right, are mixtures of those colours corresponding to elements of~$M$ which are sums of the distinguished basis elements over~$\mathbb{F}_2$.}
    \label{fig:charge_decomp} 
\end{figure}

This gives us the map~$\varepsilon$ which associates any element~$g\in G$ with copies of homological codes by
\begin{equation}
    \varepsilon(g):=vR(g)=\sum_{j=0}^3 a_j(g)m_j
\end{equation}
for~$a_i\in \mathbb{F}_2$ as in \Cref{fig:charge_decomp}. We will construct the map~$u_0$ from excitations of the input code to excitations of the homological code~$C_\bullet$ with coefficients in~$M$. There is a canonical definition of~$\eta$ which takes any vertex in layer~$j$ to~$m_j$. Then, we need some
\begin{equation}
    u_0:F_0 \to C_0
\end{equation}
such that
\begin{equation}
    \eta(u_0(g))=\varepsilon(g).
\end{equation}
Denote the~$\rho$ type vertex associated with a face~$g$ by
\begin{equation}
    V(g)=g^{-1}\langle \rho\rangle,
\end{equation}
and the~$\rho\sigma$ type vertex associated with an edge~$g$ by
\begin{equation}
    W(g)=g^{-1}\langle \rho\sigma\rangle,
\end{equation}
where, recall, we have right action given by~$x\cdot g=g^{-1}x$, and let~$V_j(g)$ denote this vertex in layer~$j$. For a face~$g$ with
\begin{equation}
    \varepsilon(g)=\sum_{j=0}^3 a_j(g)m_j
\end{equation}
we take
\begin{equation}
    u_0(g)=\sum_{j=0}^3 a_j(g)V_j(g).
\end{equation}
This satisfies
\begin{equation}
    \eta(u_0(g))=\sum_{j=0}^3 a_j(g)\eta(V_j(g))=\sum_{j=0}^3 a_j(g)m_j=\varepsilon(g)
\end{equation}
as required.

Now, we consider the image of the generators of~$d_1$ under~$u_0$. Recall that the aim is to establish a mapping such that operators in~$F_1$ produce pairs of vertex excitations in~$C_\bullet$, which will represent the same topological charge by definition. Then, under coarse-graining, any such pair of charge representatives should also represent the same charge under arbitrary coarse-graining. The relation between these two vertices will correspond to a `direction' of charge transport corresponding to an orbit of edges on the coarse-grained lattice.

\begin{figure}
    \centering
    \includegraphics[width=\linewidth]{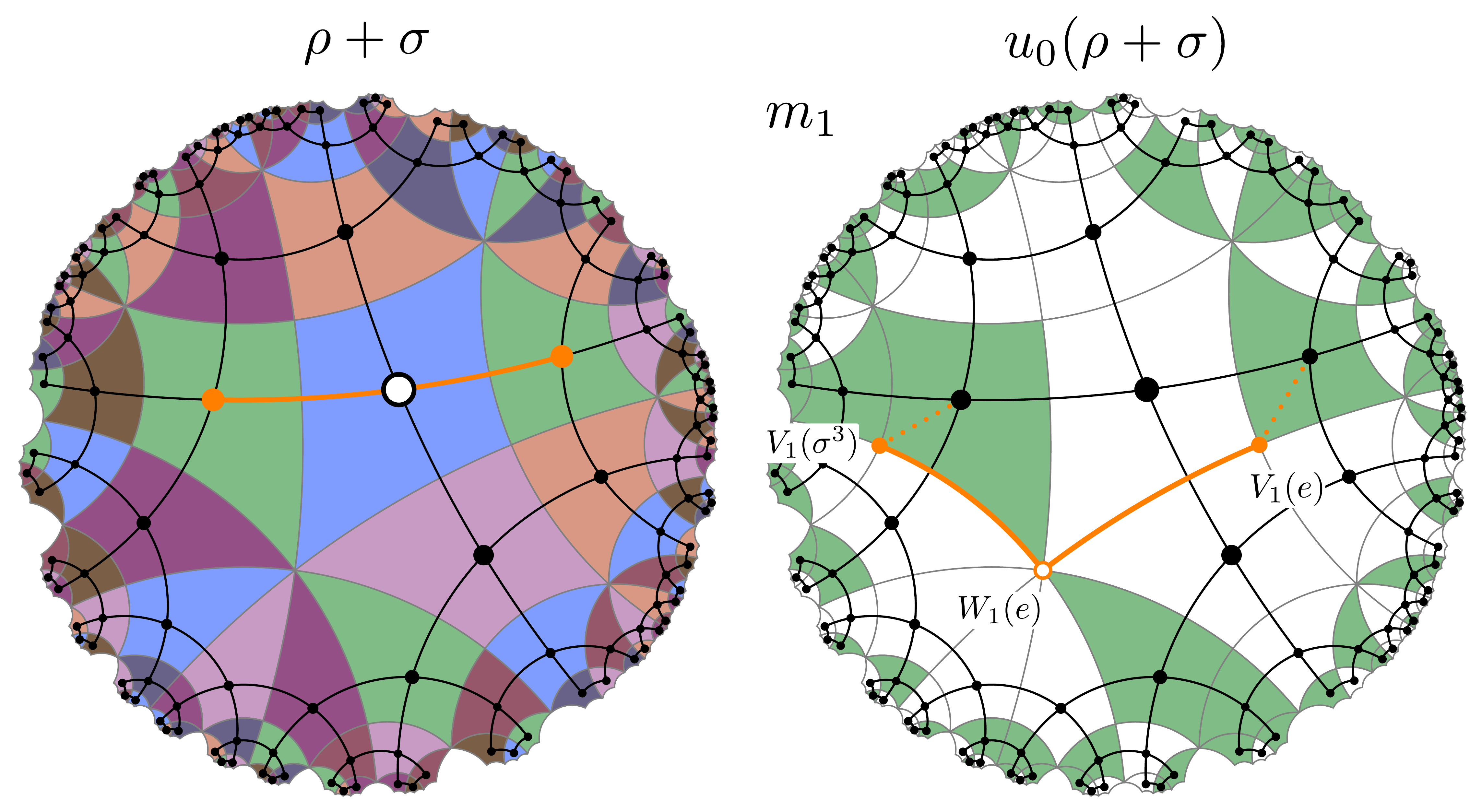}
    \caption{Illustration of the mapping from~$\rho+\sigma$ on the code~$F_\bullet$ to copy~$1$ of the homological code. Dotted lines show the group element associated with an element~$V_1(g)$.}
    \label{fig:gen1}
\end{figure}

Let
\begin{equation}
\begin{split}
    b_1&=\rho+\sigma,\\
    b_2&=\sigma +(\rho\sigma)^3,\\
    b_3&=1+\rho\sigma+(\rho\sigma)^2+\sigma^3
\end{split}
\end{equation}
such that
\begin{equation}
    d_1=\begin{bmatrix}
        b_1 & b_2 & b_3
    \end{bmatrix}
\end{equation}
and let~$d_1(f_j)=b_j$.
We have
\begin{equation}
    u_0(b_1)=V_1(\rho)+V_1(\sigma)=V_1(e)+V_1(\sigma)
\end{equation}
i.e., the image is a pair of~$\rho$-vertices in the tiling. It follows that, where~$\partial_1$ is the boundary map of the tiling, there exists some~$c_1\in C_1^{(1)}$ (in the first copy of~$C_1$) satisfying
\begin{equation}
    \partial_1 c_1 = V_1(e)+V_1(\sigma).
\end{equation}
One such example is given by
\begin{equation}
    c_1:=h(f_1)=\{V_1(e),W_1(e)\}+\{W_1(e),V_1(\sigma)\}
\end{equation}
for some~$h:F_1 \to C_1$ to be determined where we let~$W_j(g)$ denote the~$\rho\sigma$-vertex on copy~$j$ associated with face~$g$. An illustration of this is given in \Cref{fig:gen1}.

\begin{figure}
    \centering
    \includegraphics[width=\linewidth]{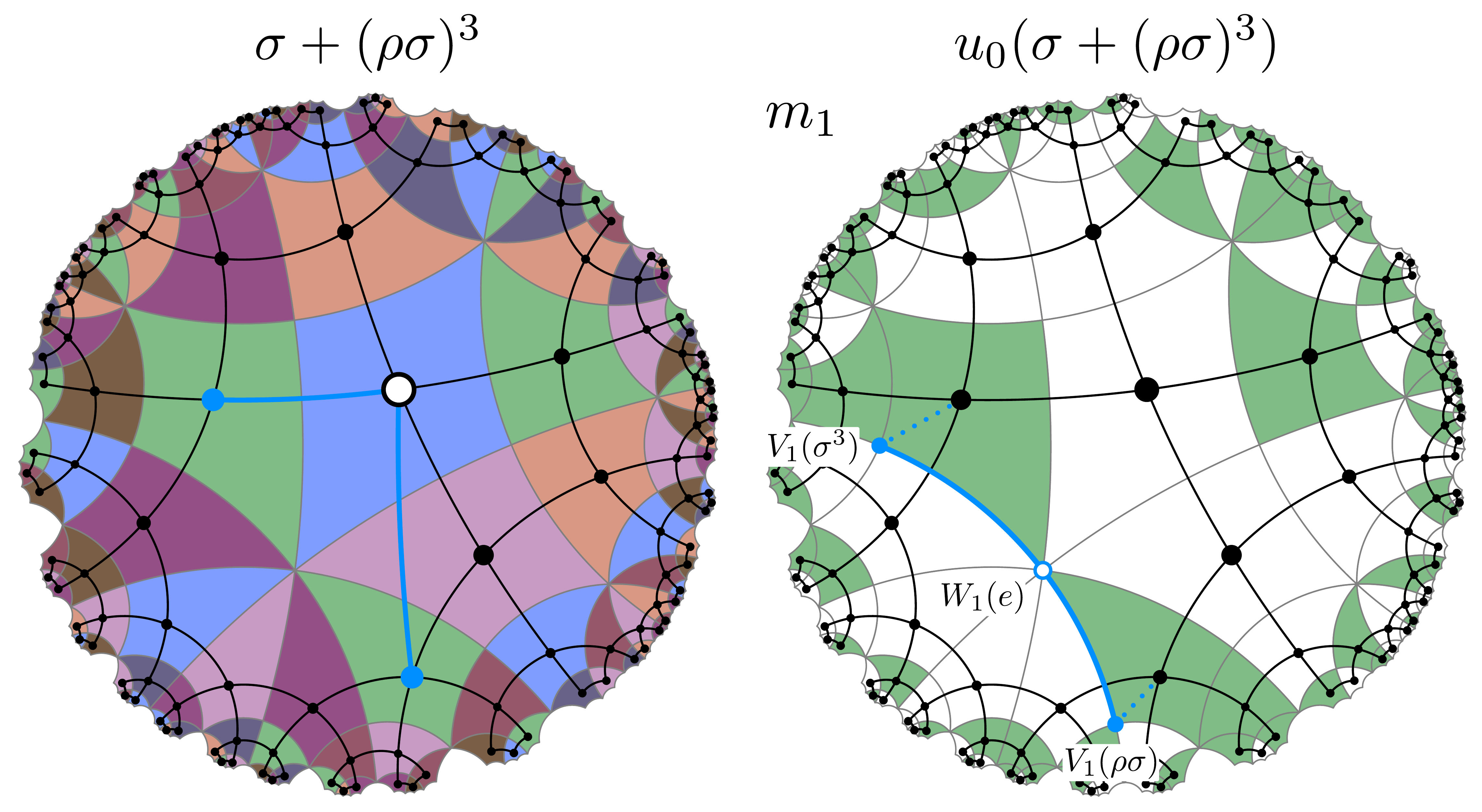}
    \caption{Illustration of the mapping from~$\sigma+(\rho\sigma)^3$ on the code~$F_\bullet$ to copy~$1$ of the homological code. Dotted lines show the group element associated with an element~$V_1(g)$.}
    \label{fig:gen2}
\end{figure}

Similarly, we have
\begin{equation}
    u_0(b_2)=V_1(\sigma)+V_1((\rho\sigma)^3)
\end{equation}
which satisfies
\begin{equation}
    \partial_1 (c_2)=V_1(\sigma)+V_1((\rho\sigma)^3)
\end{equation}
for
\begin{equation}
\begin{split}
    c_2:=h(f_2)=\{V_1(\sigma),W_1(e)\}+\{W_1(e),V_1((\rho\sigma)^3)\}
\end{split}
\end{equation}
where we used that~$V_1(\rho\sigma)=V_1(\sigma)$ and~$W_1((\rho\sigma)^k)=V_1(e)$, as given in \Cref{fig:gen2}.

\begin{figure}
    \centering
    \includegraphics[width=\linewidth]{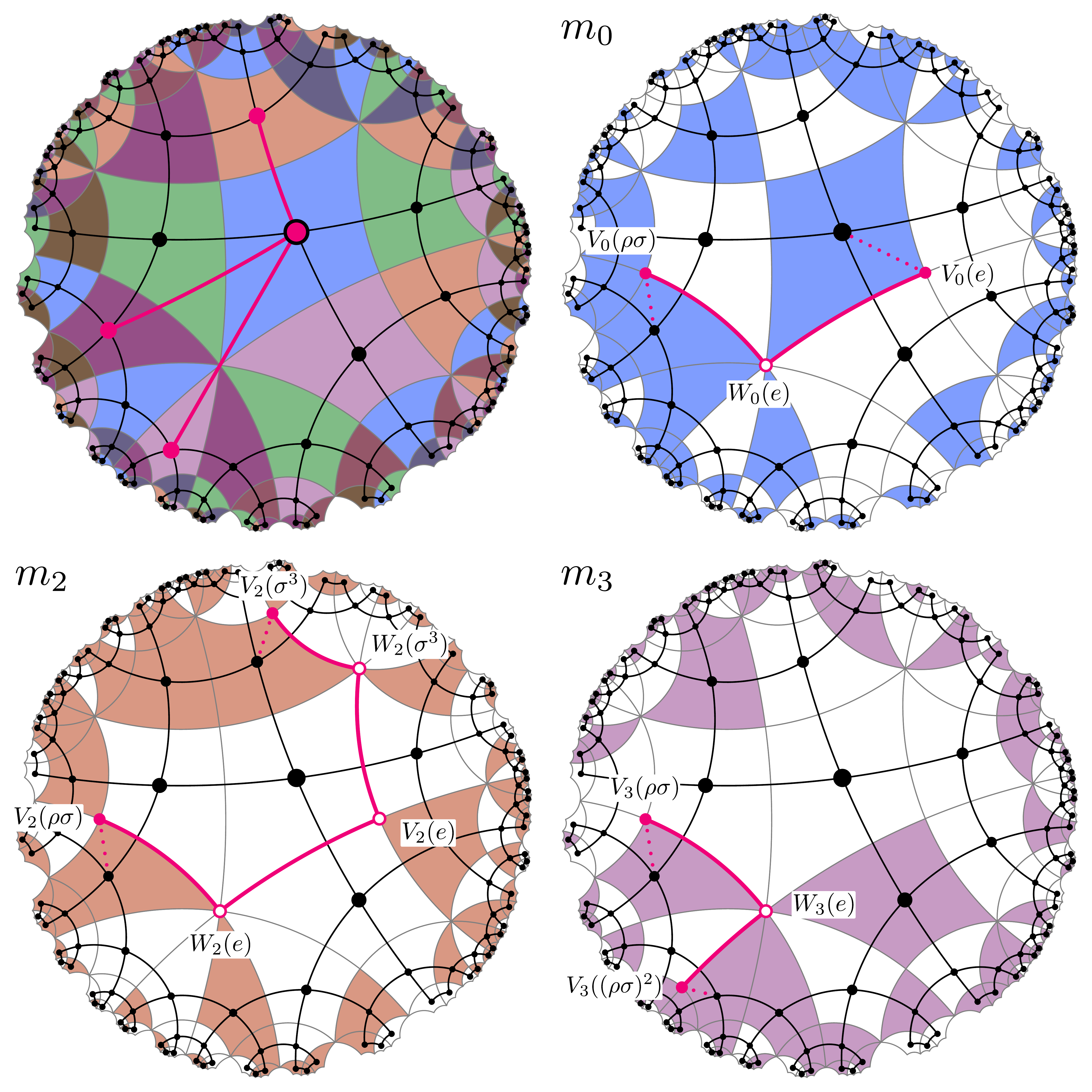}
    \caption{Illustration of the mapping from~$1+\rho\sigma+(\rho\sigma)^2+\sigma^3$ on the code~$F_\bullet$ to copies~$0,2$ and~$3$ of the homological code. Dotted lines show the group element associated with an element~$V_i(g)$.}
    \label{fig:gen3}
\end{figure}

Finally, we have
\begin{equation}
\begin{split}
    u(b_3)&=V_0(e)+V_0(\rho\sigma)+V_2(\rho\sigma)+V_3(\rho\sigma)+V_3((\rho\sigma)^2)+V_2(\sigma^3)\\
    &=V_0(e)+V_0(\rho\sigma)+V_2(\rho\sigma)+V_2(\sigma^3)+V_3(\rho\sigma)+V_3((\rho\sigma)^2)
\end{split}
\end{equation}
which is again realised by the boundaries of strings under
\begin{equation}
    \partial_1(c_3)=u_0(b_3)
\end{equation}
for
\begin{equation}
    c_3:=h(f_3)
\end{equation}
as in \Cref{fig:gen3}.

Hence, we have seen that every generator of~$d_1$ in our input code corresponds to a pair of points corresponding to the image of a chain of edges under~$\partial_1$ with different coefficients (which we can think of as belonging to distinct copies of the homological code after coarse-graining). Having established
\begin{equation}
        \partial_1(h(f_j))=u_0(d_1(bf_j))
\end{equation}
and can extend~$h$ to the whole module via
\begin{equation}
    h(f_1r_1+f_2r_2+f_3r_3)=h(f_1)r_1+h(f_2)r_2+h(f_3)r_3
\end{equation}
for any~$r_1,r_2,r_3\in R$, giving
\begin{equation}
    \partial_1\circ h=u_0 \circ d_1
\end{equation}
on all of~$F_1$. As mentioned previously, under the addition of ancillas this~$h$ can be extended to
\begin{equation}
    u_1:F_1 \oplus C_0^{\oplus 4} \to C_1^{\oplus 4} \oplus F_0
\end{equation}
via
\begin{equation}
    u_1(f,0)=(h(f),d_1(f))
\end{equation}
giving
\begin{equation}
\begin{split}
    (\partial_1 \oplus \id)(u_1(f,0))&=(\partial_1(h(f)),d_1(f))\\
    &=(u(d_1(f)),d_1(f))\\
    &=\begin{bmatrix}
        u_0 &1+u_0\circ v\\
        1 & v_0
    \end{bmatrix}\begin{bmatrix}
        d_1(f)\\
        0
    \end{bmatrix}\\
    &=\Phi_0(d_1(f),0)
\end{split}
\end{equation}
for any~$v_0: C_0^{\oplus 4} \to F_0$.

\begin{figure}
    \centering
    \includegraphics[width=\linewidth]{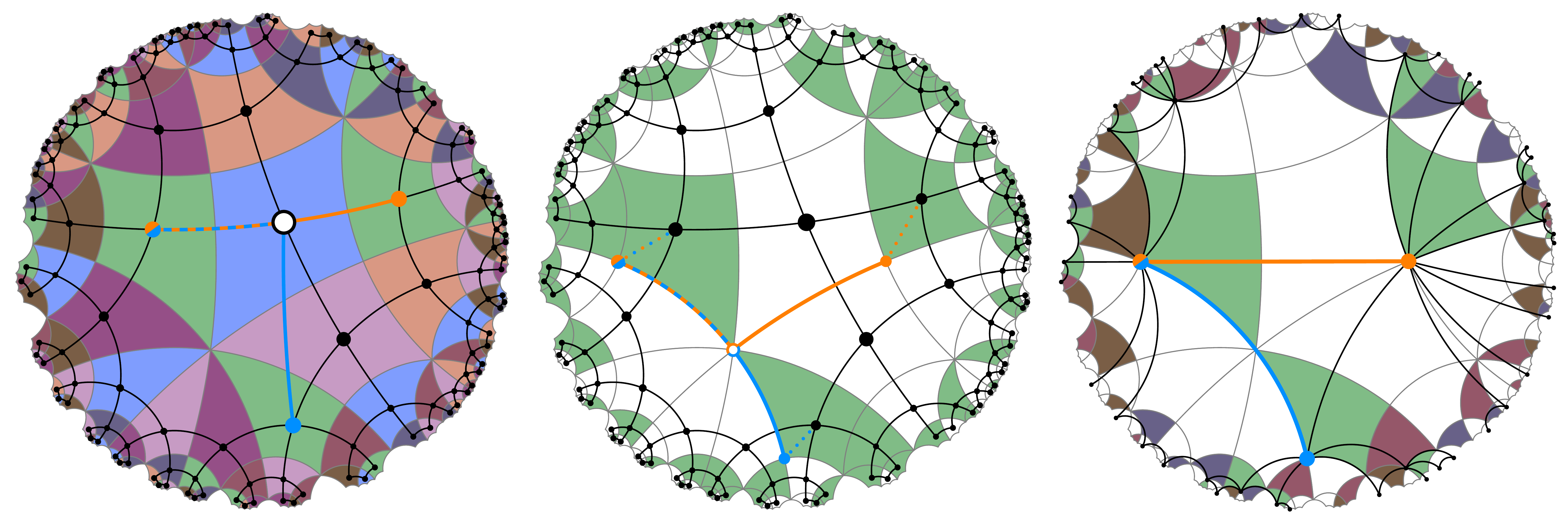}
    \caption{Illustration of coarse-graining w.r.t.~$m_1$. On the left the generators~$b_1$ and~$b_2$ are shown in orange and blue respectively w.r.t.\ the white vertex, labelled by the group element~$e$. In the middle, the pairs of pointlike excitations are displayed on the lattice with example of operators in~$C_1$ realising them in the image of~$\partial_1$ displayed. Elements of~$F_0$ representing a charge with an~$m_1$ component are shaded green. On the right, a new coarse-grained lattice is superimposed, obtained as a Cayley graph of the coarse-grained symmetry group~$H_1$. Elements of~$F_0$ representing a charge with an~$m_1$ component are shaded according to their total contributions from~$m_j$ with elements equal to~$m_1$ shaded green. The pairs of pointlike excitations are identified by generators of~$H_1$ in the chosen presentation.}
    \label{fig:hyperbolic_coarse}
\end{figure}

While the full coarse-graining required is too large to demonstrate pictorially, we can illustrate the transport of the charge~$m_1$, effectively simulating coarse-graining on a subspace of~$M$, by taking
\begin{equation}
    H_1:=\operatorname{Stab}_G(m_1)=\{g\in G:m_1R(g)=m_1\}.
\end{equation}
While elements of~$H_1$ may mix other subspaces of~$M$, they will fix every vector in~$\mathbb{F}_2m_1$. In \Cref{fig:hyperbolic_coarse} we illustrate the effect of coarse-graining on the images of~$d_1$ on~$m_1$ under~$u_0$. We can clearly see that the pairs of point-like excitations we considered are associated with elements~$g\in G$ within the span of~$m_1$ (i.e., are representatives of `pure'~$m_1$ charges). In particular, pairs of excitations we associated with weight~$\geq 2$ stringlike operators on the~$\rho,\rho\sigma$ sublattice are now related by a single generator in the chosen presentation of~$H_1$. We already had by construction that
\begin{equation}
    f_1\in \im d_1 \implies [f_1]g =0 \implies [\rho g]=[\sigma g]
\end{equation}
for all~$g\in G$, however, we now also have that
\begin{equation}
    [g]h=[g], \quad \forall g\in G\textnormal{ such that }[g]=m_1,\quad \forall h\in H_1.
\end{equation}

Under restricting the action to~$H_1$ we have demonstrated that any operator in~$F_1$ producing pairs of excitations representing the charge~$m_1$ can be mapped into string-like operators on a single copy of the homological code on the tiling which, under the same reduced symmetry group which preserves the charge~$m_1$ (i.e., the group defining the transport of~$m_1$), correspond to a trivial `toric code' generator of the form
\begin{equation}
    1+h
\end{equation}
for some~$h\in H_1$.

\section{Future work}
In this work, we have generalised the classification of translation-invariant codes in \cite{li} beyond Euclidean space to more general manifolds, using Poincar\'e duality to demonstrate where equivariant CSS codes defined on a manifold belong to the same topological phase as copies of homological codes on that manifold. In particular, this holds where the code is defined on a length-$D$ resolution with a dual complex exact at degrees~$<D$.

Recent work by He et al. \cite{he} and Wickenden et al. \cite{wickenden} extend the classification of \cite{li} in Euclidean space to more general code regimes. Their approaches, combined with the non-commutative tools developed here, may allow a similar classification beyond Euclidean space. We leave this to future work.

We also considered 2D equivariant codes with exactness only at the degree of physical operators, analogously to Haah in \cite{haah}. While we were able to classify CSS codes of this type, and to obtain a weaker equivalence for non-CSS stabiliser codes, we identified a clear obstruction to fully recovering Haah's original result for non-CSS codes beyond Euclidean space using the methods developed. Despite this, we found substantial evidence that these codes are homological in nature, being subject to the same parameter constraints as homological codes, and being equivalent to copies of homological codes where there are multiple copies. Extending the classification in complete generality remains open.

Despite belonging to the same topological phase, and being subject to the same asymptotic parameter constraints as homological codes, translation-invariant Euclidean codes beyond the toric codes can still exhibit excellent parameters at finite sizes. Along with the intrinsic benefits of equivariant codes following from symmetry, these codes can be extremely competitive within certain regimes. This begs the question, can equivariant hyperbolic codes fill a similar niche? While we give a procedure for constructing such codes, and an instance of a family with competitive check weight and design rate, it is unclear whether comparable improvements to homological codes exist in finite instances. In particular, while the example given in \Cref{sec:hyp2} can define families with growing distance, we have found the parameters are not competitive at currently feasible sizes (i.e., below~$\sim\!10,000$ qubits). The search described by the procedure in \Cref{a:construction} is essentially unstructured, so exhausting candidates with low check weights appears prohibitively expensive without an additional insight. Beyond this, the check weight of such codes is naturally higher than that of homological codes, so the~$O(\log(n))$ distance scaling makes verifying or even bounding distance of candidates extremely expensive in the regime where distance exceeds the check weight. Could a more structured search using better methods discover families of equivariant hyperbolic surface codes with competitive parameter scaling?

\section{Acknowledgements}
AE acknowledges support from UK EPSRC (EP/S023607/1). 
NPB acknowledges support through the Microsoft Quantum Pioneers Program.
This work was done in part while both authors visited the Centro de Ciencias de Benasque Pedro Pascual and the Simons Institute for the Theory of Computing, supported by NSF QLCI Award OMA-2016245.

During the preparation of this manuscript, He et al.~\cite{he} and Wickenden et al.~\cite{wickenden} independently extended the classification of Li and Williamson~\cite{li} to broader classes of CSS codes while retaining the assumption of Euclidean translation symmetry while our work pursues a complementary generalisation to non-Abelian symmetry groups.
The main difficulty in doing so is establishing the finiteness of the charge module, which we derive from our exactness assumptions using Poincar\'e duality. 
In the language of Wickenden et al., this amounts in our setting to establishing full mobility of the $X$-sector, a hypothesis of their decomposition into higher-form toric codes~\cite[Theorem~6.5]{wickenden}. 
Once finiteness is established, our construction of a constant-depth Clifford circuit proceeds via the same chain isomorphism and shear decomposition (\Cref{lem:iso,thm:circuit}) independently obtained in~\cite[Appendix~C]{he}.

The authors used OpenAI ChatGPT Sol/Astra 6.X to assist with the preparation of figures, to discuss proof strategies, to identify examples for case studies and relevant literature, and to provide feedback on the manuscript. In particular, models derived and proved the depth of the circuits used in \Cref{sec:doubled_equiv}, recognised that finite-dimensionality followed from the naturality of the isomorphism between~$R$-module homomorphisms and invariant tensors in \Cref{thm:main}, and connected the claim of \Cref{thm:k-theory} to a known case of the Farrell-Jones conjecture. The manuscript was written entirely by the authors, who take full responsibility for its content.

\printbibliography

\appendix
\section{\texorpdfstring{Choosing an injective stabiliser map in~$\mathbb{R}^2$}{Choosing an injective stabiliser map in R^2}}\label{a:haah}
For our purposes, it is sufficient to observe that the sequence
\begin{equation}
    0\to \ker \epsilon \xrightarrow{\iota} P \xrightarrow{\epsilon} E \to M \to 0
\end{equation}
is exact for~$\iota$ the inclusion map. We can show that~$\ker\epsilon$ must be free as follows. There exists some~$u=x^ay^b$ such that~$\epsilon_+:=u\epsilon\in S:=\mathbb{F}_q[x,y]$. This gives us an exact sequence
\begin{equation}
    0 \to \ker_S \epsilon_+ \to P_+ \to E_+ \to M_+ \to 0
\end{equation}
of~$S$-modules. Hilbert's syzygy theorem~\cite[Corollary 15.11]{syzygy} tells us that there is a length~$D$ free resolution of any~$\mathbb{F}_p[x_1,\ldots,x_D]$-module, so~$\ker \epsilon_+$ is projective using \Cref{lem:schanuel}. Then, as before with~$G$,~$\ker \epsilon_+$ must be finitely generated, as a submodule of Noetherian~$P_+$. Quillen--Suslin~\cite{quillen,suslin} tells us that a finitely-generated projective module over~$S$ is free, so 
\begin{equation}
    \ker_S \epsilon_+\cong S^t
\end{equation}
for some~$t$. Furthermore, since multiplication by~$u$ is invertible,
\begin{equation}
    \ker_R\epsilon = \ker_R \epsilon_+
\end{equation}
but
\begin{equation}
    \ker_R \epsilon_+=\ker _S \epsilon_+ \otimes_S R \cong S^t \otimes_S R \cong R^t
\end{equation}
and~$\ker_R \epsilon$ is a finite-rank free~$R$-module, so we can simply take~$G:= \ker_R \epsilon$. We already had~$\ker_R \epsilon=\im_R \sigma$ by assumption, so
\begin{equation}
    \im \iota = \im \sigma
\end{equation}
as required.

\section{\texorpdfstring{Proof of \Cref{prop:manifold}}{Proof of Proposition 4}}\label{a:manifold}
    We have~$\Gamma\in \operatorname{PD}_D$ by~\cite[Section~3]{davis}. Take~$S=\mathbb{Z}[\Gamma]$ and~$R=k[\Gamma]$. We have by \Cref{def:poincaré} that there exists a finite-length resolution
    \begin{equation}
        F_\bullet \to \mathbb{Z} \to 0
    \end{equation}
    with~$F_i$ finitely generated projective~$S$-modules. By the definition of a Poincaré duality group we have that
    \begin{equation}
        H^i(F^\bullet)=H^i(\Gamma;S)\cong\begin{cases}
            \mathbb{Z},&i=D,\\
            0,&i\neq D.
        \end{cases}
    \end{equation}
    and,
    \begin{equation}
        H_i(F_\bullet)=H_i(\Gamma;S)\cong\begin{cases}
            \mathbb{Z},&i=0,\\
            0,&i\neq 0.
        \end{cases}
    \end{equation}
    Clearly these groups are free over~$\mathbb{Z}$ and since~$F_\bullet,F^\bullet$ are both projective over~$S$ they are both free over~$\mathbb{Z}$. So, by the universal coefficient theorem,
    \begin{equation}
        H^i(\Gamma; R) = H^i(F^\bullet\otimes_{\mathbb{Z}} \mathbb{F}_p) \cong H^i(F^\bullet)\otimes_{\mathbb{Z}} \mathbb{F}_p \cong \begin{cases}
            \mathbb{F}_p,&i=D,\\
            0,&i\neq D.
        \end{cases}
    \end{equation}
    and similarly,~$H_i(F_\bullet\otimes_{\mathbb{Z}} \mathbb{F}_p) \cong H_i(F_\bullet)\otimes_{\mathbb{Z}} \mathbb{F}_p$ guarantees that
    \begin{equation}
        F_\bullet \otimes_{\mathbb{Z}} \mathbb{F}_p \to \mathbb{F}_p\to 0
    \end{equation}
    is an exact resolution, giving a finite-length projective resolution of~$\mathbb{F}_p$ over~$R$. It follows that~$\Gamma\in \operatorname{PD}_D^{p}$.

\section{\texorpdfstring{Proof of \Cref{lem:free_reso_tensor}}{Proof of Lemma 4}}\label{a:lem:free_reso_tensor}
    We first suppose~$N$ is a right~$R$-module and that we view the product as a right~$R$-module. For a right~$R$-module~$C_i$ give~$C_i \otimes_{\mathbb{F}_p} N$ the diagonal action~$(c\otimes n)g=cg\otimes n\cdot g$. Taking the tensor product of the sequence~$C_\bullet \to \mathbb{F}_p$ over~$\mathbb{F}_p$ preserves exactness and the associated augmentation~$c\otimes n\to \varepsilon(c)n$ is~$R$-linear.
    We can see freeness is preserved as follows. Consider~$R\otimes_{\mathbb{F}_p} N$. Then the map
    \begin{equation}
        g \otimes n \mapsto g\otimes n\cdot g
    \end{equation}
    extended~$\mathbb{F}_p$-linearly is an~$R$-linear isomorphism from~$R\otimes_{\mathbb{F}_p} N$ with action on~$R$ to~$R\otimes_{\mathbb{F}_p} N$ with diagonal action having inverse
    \begin{equation}
        g \otimes n \mapsto g \otimes n\cdot g^{-1}.
    \end{equation}
    The action on only~$R$ is free, with one copy of~$R$ for each of the~$k$-basis elements of~$N$. Since the map above is an~$R$-linear isomorphism it follows that the tensor product with the full diagonal action is free also. Furthermore, for a free~$C_\bullet$, every~$C_i$ is a direct sum of copies of~$R$ and therefore~$C_i\otimes_{\mathbb{F}_p} N$ is free with the diagonal action.

    Where~$C_i$ is projective, it is a direct summand of a free~$R$-module. Since tensoring over~$\mathbb{F}_p$ with the diagonal action preserves direct sums,~$C_i \otimes_{\mathbb{F}_p} N$ is therefore also a direct summand of a free~$R$-module and hence is also projective.

    Finally, suppose that~$N$ is a left~$R$-module. Then we define~$n\cdot g=g^{-1}n$. Similarly, where we want the~$C_i \otimes_{\mathbb{F}_p} N$ to be left~$R$-modules we define~$g\cdot(c\otimes n)=cg^{-1}\otimes n\cdot g^{-1}$.
\section{\texorpdfstring{Proof of \Cref{thm:main}}{Proof of Theorem 1}}\label{a:thm:main}
    We first consider the case~$D=0$ before motivating the rest of the proof. By \Cref{prop:poincaré} we have
    \begin{equation}
        H^0(\Gamma; R)\cong \mathbb{F}_p,
    \end{equation}
    so~$H^0(\Gamma; R)$ contains a nonzero element.
    Conversely, we have that
    \begin{equation}
        H^0(\Gamma; V)\cong V^\Gamma
    \end{equation}
    for any~$R$-module~$V$. To see how, note that~$H^0(\Gamma;V)$ consists of~$R$-linear maps~$\varphi:C_0 \to V$ which factor through~$\mathbb{F}_p\cong C_0/\im d_1$ for~$C_\bullet$ any projective resolution of~$\mathbb{F}_p$ the trivial~$R$-module. Hence,~$H^0(\Gamma;V)\cong \Hom_R(\mathbb{F}_p,V)$. But~$\mathbb{F}_p$ is trivial as an~$R$-module and any~$R$-linear map~$\varphi$ on~$\mathbb{F}_p$ is defined by~$\varphi(1)$. For any such~$\varphi$ we have
    \begin{equation}
        \varphi(1)\cdot g = \varphi(1\cdot g)=\varphi(1)
    \end{equation}
    and therefore~$\varphi(1)\in V^\Gamma$. Conversely, each~$v\in V^\Gamma$ defines an~$R$-linear map~$\varphi:\mathbb{F}_p \to V$ by~$a\mapsto av$.
    Where~$\Gamma$ is the symmetry group of a manifold~$X$ this has a geometric intuition, being that~$H^0(\Gamma;V)$ consists of a consistent,~$\Gamma$-equivariant, assignment of values in~$V$ to vertices of a cellulation of~$X$ lifted to the universal cover~$\widetilde{X}$. It follows that each vertex must receive the same coefficient (consistent) and that coefficient must be fixed under~$\Gamma$ (equivariant).
    
    It follows that
    \begin{equation}
        H^0(\Gamma;R)\cong R^\Gamma
    \end{equation}
    and there exists a nonzero element of~$R$ whose support is invariant under translation by~$\Gamma$. This element has finite support, being an element of~$R$, and must contain all of~$\Gamma$, since every group acts transitively on itself. It follows that~$\Gamma$ is finite. Then, consider the exact sequence
    \begin{equation}
        0 \to F_0 \to M \to 0
    \end{equation}
    giving~$M\cong F_0$. Since~$F_0$ is finitely generated projective we have
    \begin{equation}
         F_0 \oplus P\cong R^{a}
    \end{equation}
    for some~$a$ and some projective~$R$-module~$P$. Then, since~$\Gamma$ is a~$\mathbb{F}_p$-basis of~$R$ we have that
    \begin{equation}
        \dim_{\mathbb{F}_p} M \leq \dim_{\mathbb{F}_p} R^a=a|\Gamma| <\infty.
    \end{equation}

    Now, assume~$D\geq 1$. To motivate the strategy we first sketch the proof for~$\Gamma=\pi_1(X)$ for a closed, connected, aspherical manifold~$X$ using standard Poincar\'e duality. The extension to~$\Gamma\in \operatorname{PD}_D^{p}$ is almost identical. All statements in the sketch should be taken up to isomorphism, and we omit an orientation module for clarity.
    
    Consider the identity operator on~$M$,~$\operatorname{id}_M\in \Hom_R(M,M)$. Since~$M=F_0/\im d_1$, any such homomorphism is equivalent to a homomorphism in~$\Hom_R(F_0,M)$ which annihilates the image of~$d_1$, i.e., a member of~$H^0(\Hom_R(F_\bullet,M))\cong H^0(F^\bullet \otimes_R M)$. In particular, consider the map which associates elements of~$F_0$ to the class they represent in~$M$,
    \begin{equation}
        \varepsilon:F_0 \to M.
    \end{equation}
    This map descends to~$\id_M$ under action on representatives of~$M$. Hence,~$\id_M$ corresponds to a cocycle of vertices in~$F^0$ with coefficient in~$M$ given by the associated class under the map~$v_i \mapsto [v_i]$. Equivalently,~$\id_M$ corresponds to cycle of faces in some~$P_\bullet$ resolving~$N:=F^D/\im d_D^\dagger$ with~$P_i=F^{D-i}$, with coefficients in~$M$ given by the equivalent map, i.e.,
    \begin{equation}
        \id_M \in H_D(P_\bullet \otimes_R M).
    \end{equation}
    By the uniqueness of projective resolutions this means~$\id_M$ corresponds to a cycle of faces in the cellular resolution~$C_\bullet$ associated with the universal cover~$\widetilde{X}$, with coefficients in~$N\otimes_{\mathbb{F}_p} M$, i.e.,
    \begin{equation}
        \id_M \in H_D(C_\bullet \otimes_R N \otimes_{\mathbb{F}_p} M)=H_D(X;N \otimes_{\mathbb{F}_p} M).
    \end{equation}
    By Poincar\'e duality this means
    \begin{equation}
        \id_M \in H^0(X; N \otimes_{\mathbb{F}_p} M)
    \end{equation}
    up to orientation, which we omit for brevity. Crucially, the zeroth cohomology of a manifold is the group of globally consistent vertex labellings. Hence,~$\id_M$ corresponds to a globally consistent vertex labelling with coefficients in~$N\otimes_{\mathbb{F}_p} M$. Since~$X$ is connected this corresponds to assigning every vertex the same coefficient in~$N\otimes_{\mathbb{F}_p} M$ which is fixed by~$\Gamma$.
    Hence,~$\id_M$ corresponds to an element of~$(N \otimes_{\mathbb{F}_p} M)^\Gamma$, which is a finite sum of elements spanning~$N\otimes_{\mathbb{F}_p} W$ for a submodule~$W\subseteq M$, Using that the naturality of the isomorphism we can show that the quotient map~$M \to M/W$ vanishes. Therefore~$W=M$ and~$M$ has finite dimension.
    
    We now proceed with the proof. Define
    \begin{equation}
        N:=F^D/\im d_D^\dagger
    \end{equation}
    such that
    \begin{equation}
        F^\bullet \to N \to 0
    \end{equation}
    is exact everywhere. Introducing the grading
    \begin{equation}
        P_i=F^{D-i}
    \end{equation}
    and
    \begin{equation}
        \delta_i=d_{D-i+1}^\dagger
    \end{equation}
    we have that
    \begin{equation}
        P_\bullet = 0\to P_D \xrightarrow{\delta_D} P_{D-1}\xrightarrow{\delta_{D-1}} \cdots \xrightarrow{\delta_{2}} P_1 \xrightarrow{\delta_1} P_0
    \end{equation}
    is a projective resolution of~$N$, a left~$R$-module.
    
    We construct the isomorphism~$\Hom_R(M,V)\cong H_D(V \otimes_R P_\bullet)$ explicitly for an arbitrary right~$R$-module~$V$ such that we may later demonstrate naturality on~$V$. We take~$V \otimes_R P_\bullet$ to obtain
    \begin{equation}
        0\to V\otimes_R F^0 \to V\otimes_R F^1\to \cdots \to V\otimes_R F^D
    \end{equation}
    with homology
    \begin{equation}
        H_i(V\otimes_R P_\bullet).
    \end{equation}
    Specifically, we have
    \begin{equation}
        H_D(V\otimes_R P_\bullet)=\ker\left(V\otimes_R F^0 \to V\otimes_R F^1 \right).
    \end{equation}
    Then we have
    \begin{equation}
        V\otimes_R F^i\cong \Hom_R(F_i,V).
    \end{equation}
    by the following.

    \begin{lemma}[\textbf{Proposition 1.8.3(c)~\cite{brown}}]\label{lem:hom}
        Let~$R$ be a ring. If~$F$ is a finitely generated projective right~$R$-module then for any right~$R$-module~$V$,
        \begin{equation}
            V \otimes_R \Hom_R(F,R) \cong \Hom_R(F,V),\quad v\otimes \varphi \mapsto [x \mapsto v\varphi(x)]
        \end{equation}
    \end{lemma}
    \begin{proof}
        The claim in~\cite{brown} is proven for the opposite actions. This claim follows immediately in the dual picture.
    \end{proof}
    
    Hence,
    \begin{equation}
        H_D(V\otimes_R P_\bullet)\cong\ker\left(\Hom_R(F_0,V) \to \Hom_R(F_1,V) \right).
    \end{equation}
    Under this identification the map in this kernel is
    \begin{equation}
        \Hom_R(F_0,V) \to \Hom_R(F_1,V),\quad A\mapsto A\circ d_1
    \end{equation}
    with
    \begin{equation}
        A\in \ker\left(\Hom_R(F_0,V) \to \Hom_R(F_1,V) \right)\implies A\circ d_1=0.
    \end{equation}
    It follows that every such~$A$ annihilates~$\im d_1$. Hence,~$A$ descends to a map
    \begin{equation}
        \overline{A}:F_0/\im d_1=M\to V.
    \end{equation}
    Conversely, every map~$f\in \Hom_R(M,V)$ gives such an~$A$ under composition with the quotient map~$F_0\to M$. Hence,
    \begin{equation}
        H_D(V\otimes_R P_\bullet)\cong \Hom_R(M,V).
    \end{equation}
    
    By \Cref{def:poincaré} there exists a resolution of~${\mathbb{F}_p}$ by finitely generated projective~$R$-modules
    \begin{equation}
        C_\bullet:= 0 \to C_D \to \cdots \to C_0.
    \end{equation}
    Where~$\Gamma$ is the fundamental group of a manifold we may take this to be the sequence associated with the lift of some cellulation of~$X$ to~$\widetilde{X}$ with~$D^\prime =D$ where
    \begin{equation}
        C_i:=C_i(\widetilde{X};\mathbb{F}_p)
    \end{equation}
    denotes the space of~$i$-cells and~$\partial_i$ is the~$\mathbb{F}_p$ cellular boundary map~$\partial_i:C_i\to C_{i-1}$. In this case, the augmentation map
    \begin{equation}
        \varepsilon:C_0\to \mathbb{F}_p
    \end{equation}
    is the vertex parity map taking vertices to~$1$.
    
    Consider the tensor product
    \begin{equation}
        C_\bullet \otimes_{\mathbb{F}_p} N
    \end{equation}
    and define left~$\Gamma$-action
    \begin{equation}
        g\cdot(c\otimes n)=cg^{-1}\otimes gn.
    \end{equation}
    This product itself is a projective resolution of the left~$R$-module~$N$ by \Cref{lem:free_reso_tensor}.
    
    Then by \Cref{lem:res} there exist chain maps~$f:P_\bullet \to (C_\bullet \otimes_{\mathbb{F}_p} N)$ and~$f^\prime:(C_\bullet \otimes_{\mathbb{F}_p} N)\to P_\bullet$ which are unique up to homotopy. Then, letting~$\pi:F^D\to N$ and~$\varepsilon_N:C_0 \otimes_{\mathbb{F}_p} N\to N$ be the augmentation maps of these resolutions, we have
    \begin{equation}
        \varepsilon_N f_0 = \textnormal{id}_N \pi = \pi
    \end{equation}
    and
    \begin{equation}
        \pi f^\prime_0 = \textnormal{id}_N\varepsilon_N=\varepsilon_N,
    \end{equation}
    so, we also have
    \begin{equation}
        \varepsilon_N f_0  f^\prime_0 = \pi f^\prime_0 = \varepsilon_N
    \end{equation}
    and
    \begin{equation}
        \pi f^\prime_0 f_0 = \varepsilon_N f_0 = \pi,
    \end{equation}
    and, by exactness everywhere else of both resolutions and the uniqueness of chain maps up to homotopy,
    \begin{equation}
        f^\prime f  \simeq \textnormal{id}_{P_\bullet}
    \end{equation}
    and
    \begin{equation}
         f f^\prime \simeq \textnormal{id}_{C_\bullet\otimes_{\mathbb{F}_p} N}
    \end{equation}
    and~$P_\bullet$ is chain homotopy equivalent to~$C_\bullet\otimes_{\mathbb{F}_p} N$. Furthermore, since tensoring preserves chain homotopies, for any right~$R$-module~$V$ we have that
    \begin{equation}
        V \otimes_R P_\bullet   \simeq V \otimes_R(C_\bullet\otimes_{\mathbb{F}_p} N),
    \end{equation}
    which induces an isomorphism
    \begin{equation}
        H_i(V \otimes_R P_\bullet) \cong H_i(V \otimes_R(C_\bullet\otimes_{\mathbb{F}_p} N))
    \end{equation}
    by the chain map~$\id_V\otimes f$.
    
    Then, there exist isomorphisms
    \begin{equation}
        \Phi_i: V \otimes_R(C_i\otimes_{\mathbb{F}_p} N) \cong C_i\otimes_{R} (N\otimes_{\mathbb{F}_p} V)
    \end{equation}
    given by
    \begin{equation}
        \Phi_i(v\otimes (c\otimes n))=c\otimes (n\otimes v)
    \end{equation}
    where~$(N\otimes_{\mathbb{F}_p} V)$ is a left~$R$-module with~$\Gamma$-action
    \begin{equation}
        g\cdot (n\otimes_{\mathbb{F}_p} v)=gn\otimes vg^{-1}.
    \end{equation}
    To see how, note that for~$g\in \Gamma$ we have
    \begin{equation}
        vg\otimes (c\otimes n)=v\otimes (cg^{-1}\otimes gn),
    \end{equation}
    and we also have
    \begin{equation}
        \Phi_i(vg\otimes (c\otimes n))=c\otimes (n\otimes vg)
    \end{equation}
    and
    \begin{equation}
        \Phi_i(v\otimes (cg^{-1}\otimes gn))=cg^{-1}\otimes (gn\otimes v)=c\otimes g^{-1}(gn\otimes v)=c\otimes (n\otimes vg),
    \end{equation}
    and in the other direction, for~$g\in \Gamma$ we have
    \begin{equation}
        cg\otimes (n\otimes v)=c\otimes (gn\otimes vg^{-1})
    \end{equation}
    which agrees under
    \begin{equation}
        \Phi_i^{-1}(cg\otimes (n\otimes v))=v\otimes (cg\otimes n)
    \end{equation}
    and
    \begin{equation}
        \Phi_i^{-1}(c\otimes (gn\otimes vg^{-1}))=vg^{-1}\otimes (c\otimes gn)=v\otimes g^{-1}(c\otimes gn)=v\otimes (cg\otimes n).
    \end{equation}
    Hence,
    \begin{equation}
        H_D(V \otimes_R(C_\bullet\otimes_{\mathbb{F}_p} N))\cong H_D(C_\bullet \otimes_{R} (N\otimes_{\mathbb{F}_p} V))=H_D(\Gamma;N\otimes_{\mathbb{F}_p} V).
    \end{equation}

    Then, we have an isomorphism
    \begin{equation}
        H_D(\Gamma;N\otimes_{\mathbb{F}_p} V) \cong (\mathcal{O}^\lor \otimes_{\mathbb{F}_p} N\otimes_{\mathbb{F}_p} V)^\Gamma
    \end{equation}
    natural on~$N\otimes_{\mathbb{F}_p} V$ where
    \begin{equation}
        \mathcal{O}^\lor := \Hom_{\mathbb{F}_p}(\mathcal{O},\mathbb{F}_p)
    \end{equation}
    is a left~$R$-module for~$\mathcal{O}$ the (right) orientation module associated with~$R$, by the following.

    \begin{lemma}\label{lem:Poincaré}
        Let~$\Gamma\in \operatorname{PD}_D^{p}$ for~$\mathbb{F}_p$ a field with right orientation module~$\mathcal{O}$. For every left~$\mathbb{F}_p[\Gamma]$-module~$W$ there is a natural isomorphism
        \begin{equation}
            H_D(\Gamma;W)\cong (\mathcal{O}^\lor \otimes_{\mathbb{F}_p} W)^\Gamma
        \end{equation}
        with the tensor product having diagonal left action.
    \end{lemma}
    \begin{proof}
        By definition of Poincaré duality groups we have
        \begin{equation}
            H^i(\Gamma; U)\cong H_{D-i}(\Gamma; \mathcal{O}\otimes_{\mathbb{F}_p} U)
        \end{equation}
        for any left coefficient module~$U$. Taking~$U=\mathcal{O}^\lor \otimes_{\mathbb{F}_p} W$ we find
        \begin{equation}
            H^i(\Gamma; \mathcal{O}^\lor \otimes_{\mathbb{F}_p} W)\cong H_{D-i}(\Gamma; \mathcal{O}\otimes_{\mathbb{F}_p} \mathcal{O}^\lor \otimes_{\mathbb{F}_p} W).
        \end{equation}
        We have an isomorphism~$\mathcal{O} \otimes_k \mathcal{O}^\lor \cong \mathbb{F}_p$ given by evaluation
        \begin{equation}
            o \otimes \varphi \mapsto \varphi(o)
        \end{equation}
        which induces an isomorphism
        \begin{equation}
            \mathcal{O}\otimes_{\mathbb{F}_p} \mathcal{O}^\lor \otimes_{\mathbb{F}_p} W \cong W
        \end{equation}
        since evaluation respects the group action, i.e.,
        \begin{equation}
            g(o \otimes \varphi \otimes w)= og^{-1} \otimes g\varphi \otimes gw \mapsto \varphi(og^{-1}\cdot g)gw=g\cdot \varphi(o)w.
        \end{equation}
        Hence, we obtain an isomorphism
        \begin{equation}
            H_D(\Gamma; W)\cong H_D(\Gamma; \mathcal{O}\otimes_{\mathbb{F}_p} \mathcal{O}^\lor \otimes_{\mathbb{F}_p} W) \cong H^0(\Gamma; \mathcal{O}^\lor \otimes_{\mathbb{F}_p} W) \cong (\mathcal{O}^\lor \otimes_{\mathbb{F}_p} W)^\Gamma
        \end{equation}
        where we used the natural isomorphism
        \begin{equation}
            H^0(\Gamma;U)\cong U^\Gamma
        \end{equation}
        proven for the~$D=0$ case above.
        
        Indeed, the full isomorphism is natural. To see how, note that the isomorphism induced by Poincaré duality is natural on coefficients by the naturality of the cap product. Furthermore, the isomorphism~$\mathcal{O}\otimes_{\mathbb{F}_p} \mathcal{O}^\lor \otimes_{\mathbb{F}_p} W \cong W$ is natural by
        \begin{equation}
            o \otimes \varphi \otimes f(w)=\varphi(o)f(w)=f(\varphi(o)w)
        \end{equation}
        for any~$\mathbb{F}_p[\Gamma]$-linear map~$f$.
    \end{proof}
    
    Hence, we have shown that there exists an isomorphism
    \begin{equation}
        \Hom_R(M,V)\cong H_D(V\otimes_R P_\bullet)\cong  H_D(C_\bullet \otimes_{R} (N\otimes_{\mathbb{F}_p} V))\cong (\mathcal{O}^\lor \otimes_{\mathbb{F}_p} N\otimes_{\mathbb{F}_p} V)^\Gamma.
    \end{equation}
    for any right~$R$-module~$V$. Hence, we take
    \begin{equation}
        \Phi_V: \Hom_R(M,V) \cong (\mathcal{O}^\lor \otimes_{\mathbb{F}_p}N\otimes_{\mathbb{F}_p} V)^\Gamma.
    \end{equation}

    We now show that~$\Phi_V$ is natural in~$V$, i.e., for any~$R$-linear map between right~$R$-modules~$h:V\to V^\prime$ we have
    \begin{equation}
        \Phi_{V^\prime}\circ h = \widetilde{h} \circ \Phi_{V}
    \end{equation}
    where~$\widetilde{h}$ is the induced map on the coefficients in~$V$.

    First, consider the isomorphism
    \begin{equation}
        \Hom_R(M,V)\cong H_D(V\otimes_R P_\bullet).
    \end{equation}
    Take the map
    \begin{equation}
        \begin{split}
            V\otimes_R F^i&\cong \Hom_R(F_i,V)\\
            v\otimes \varphi &\mapsto (x\mapsto v\varphi(x)).
        \end{split}
    \end{equation}
    and compose the function in the image with~$h$ to obtain
    \begin{equation}
        x\mapsto h(v\varphi(x))=x\mapsto h(v)\varphi(x)
    \end{equation}
    since~$h$ is~$R$-linear and~$\varphi(x)\in R$. Furthermore, this is exactly the function corresponding to
    \begin{equation}
        h(v)\otimes \varphi
    \end{equation}
    so the map commutes with~$h$. The kernel condition is also preserved; if~$A\circ d_1=0$ then
    \begin{equation}
        (h\circ A)\circ d_1=h\circ(A\circ d_1)=0
    \end{equation}
    so
    \begin{equation}
        \Hom_R(M,V)\cong H_D(V\otimes_R P_\bullet)
    \end{equation}
    commutes with~$h$.

    Then we consider the map
    \begin{equation}
        H_D(V\otimes_R P_\bullet)\cong H_D(C_\bullet \otimes_{R} (N \otimes_{k} V))
    \end{equation}
    induced by
    \begin{equation}
        \Phi_V\circ (\id_V\otimes\,f):V\otimes_R P_\bullet\to C_\bullet \otimes_{R} (N \otimes_{k} V).
    \end{equation}
    We have
    \begin{equation}
        (h\otimes \id_{C_\bullet}\otimes \id_N)\circ (\id_V\otimes\,f)=(\id_{V^\prime}\otimes\,f) \circ (h\otimes \id_{P_\bullet})
    \end{equation}
    as
    \begin{equation}
        \begin{split}
            (h\otimes (\id_{C_\bullet}\otimes \id_N))\circ (\id_V\otimes\,f)(v\otimes p)&=(h\otimes (\id_{C_\bullet}\otimes \id_N))(v\otimes f(p))\\
            &=h(v)\otimes f(p)\\
            &=(\id_{V^\prime}\otimes\,f)(h(v)\otimes p)\\
            &=(\id_{V^\prime}\otimes\,f) \circ (h\otimes \id_{P_\bullet})(v\otimes p)
        \end{split}
    \end{equation}
    and
    \begin{equation}
        (\id_{C_\bullet}\otimes \,(\id_N\otimes\, h))\circ \Phi_V=\Phi_{V^\prime}\circ (h\otimes (\id_{C_\bullet}\otimes \id_N))
    \end{equation}
    as
    \begin{equation}
        \begin{split}
            (\id_{C_\bullet}\otimes \,(\id_N\otimes\, h))\circ \Phi_V(v\otimes (c\otimes n))&=(\id_{C_\bullet}\otimes \,(\id_N\otimes\, h))(c\otimes(n\otimes v))\\
            &=c\otimes (n\otimes h(v))\\
            &=\Phi_{V^\prime}(h(v)\otimes (c\otimes n))\\
            &=\Phi_{V^\prime}\circ (h\otimes \id_{C_\bullet}\otimes \id_N)(v\otimes (c\otimes n)).
        \end{split}
    \end{equation}
    Hence, we find
    \begin{equation}
        \begin{split}
            (\id_{C_\bullet}\otimes \,(\id_N\otimes\, h))\circ \Phi_V\circ (\id_V\otimes\,f)&=\Phi_{V^\prime}\circ (h\otimes (\id_{C_\bullet}\otimes \id_N))\circ (\id_V\otimes\,f)\\
            &=\Phi_{V^\prime}\circ(\id_{V^\prime}\otimes\,f) \circ (h\otimes \id_{P_\bullet})
        \end{split}
    \end{equation}
    and~$h$ commutes with the map inducing
    \begin{equation}
        H_D(V\otimes_R P_\bullet)\cong H_D(C_\bullet \otimes_{R} (N\otimes_{\mathbb{F}_p} V))
    \end{equation}
    as required.

    Finally, the map
    \begin{equation}
        H_D(C_\bullet \otimes_{R} (N\otimes_{\mathbb{F}_p} V))\cong (\mathcal{O}^\lor \otimes_{\mathbb{F}_p} N\otimes_{\mathbb{F}_p} V)^\Gamma
    \end{equation}
    is natural on~$N\otimes_{\mathbb{F}_p} V$ by \Cref{lem:Poincaré} and therefore natural on~$V$ as required. We take~$U=\mathcal{O}^\lor \otimes_{\mathbb{F}_p} N$ with left action given by
    \begin{equation}
        g(\varphi \otimes n)=gu
    \end{equation}
    extending to a left action on~$U\otimes_{\mathbb{F}_p} M$ given by
    \begin{equation}
        g\cdot(u \otimes m)=gu\otimes mg^{-1}.
    \end{equation}

    Since~$M$ is a right~$R$-module, we consider~$\Phi_M(\id_M)\in (U\otimes_{\mathbb{F}_p} M)^\Gamma$. By definition,~$\Phi_M(\id_M)$ may be written as a finite sum
    \begin{equation}
        \Phi_M(\id_M)=\sum_{j=1}^s u_j\otimes m_j
    \end{equation}
    with the~$u_j$ linearly independent. Let
    \begin{equation}
        W:=\Span_{\mathbb{F}_p}\{m_1,\ldots, m_s\}.
    \end{equation}
    Clearly,
    \begin{equation}
        \dim_{\mathbb{F}_p}W\leq s.
    \end{equation}
    We will show that~$W$ is~$\Gamma$-invariant. For any
    \begin{equation}
        \sum_{j=1}^s u_j\otimes m_j\in (U\otimes_{\mathbb{F}_p} M)^\Gamma
    \end{equation}
    we have that
    \begin{equation}
        g\cdot \left( \sum_{j=1}^s u_j\otimes m_j \right) = \sum_{j=1}^s gu_j\otimes m_jg^{-1}  =  \sum_{j=1}^s u_j\otimes m_j 
    \end{equation}
    for~$g\in \Gamma$. Then, passing through the quotient~$q:M\to M/W$ of~$\mathbb{F}_p$-vector spaces we have that
    \begin{equation}
        (\id_U\otimes\, q)\left(\sum_{j=1}^s u_j\otimes m_j\right)=\sum_{j=1}^s u_j\otimes q(m_j)=0,
    \end{equation}
    hence,
    \begin{equation}
        (\id_U\otimes\, q)\left(\sum_{j=1}^s gu_j\otimes m_jg^{-1}\right)=\sum_{j=1}^s gu_j\otimes q(m_jg^{-1})=0.
    \end{equation}
    Since the~$u_j$ are independent and~$g$ acts invertibly on~$U$ we must have that~$m_jg^{-1}\in W$ for each~$g\in \Gamma$. So
    \begin{equation}
        m_j\in W \implies m_jg\in W
    \end{equation}
    and~$W$ is a right~$R$-submodule of~$M$. Consequently,~$q:M \to M/W$ is~$R$-linear so, by the naturality of~$\Phi_V$ in~$V$, we have
    \begin{equation}
    \begin{split}
        \Phi_{M/W}(q)&=\Phi_{M/W}(q \circ \id_M)\\
        &=(\id_U \otimes q)(\Phi_M(\id_M))\\
        &=(\id_U \otimes q)\left(\sum_{j=1}^s u_j \otimes m_j\right)\\
        &=0.
    \end{split}
    \end{equation}
    Since~$\Phi_{M/W}$ is an isomorphism, it follows that~$q=0$, giving~$M=W$ and
    \begin{equation}
        \dim_{\mathbb{F}_p} M= \dim_{\mathbb{F}_p} W \leq s < \infty,
    \end{equation}
    as required.

\section{\texorpdfstring{Proof of \Cref{thm:circuit}}{Proof of Theorem 7}}\label{a:thm:circuit}
    Let~$1\leq i < D$. At degree~$i$ the stabilised map~$\Phi_i$ is obtained by applying \Cref{lem:iso} to two finite-rank free~$R_0$-modules~$A,B$ with~$R_0$-linear maps
    \begin{equation}
        u:A\to B,\quad v:B\to A.
    \end{equation}
    The stabilised degree~$i$ modules are~$A\oplus B$ and~$B\oplus A$ and their isomorphism is given by
    \begin{equation}
        \Phi_i(x,y)=(ux+(\id_B - uv)y,x-vy),
    \end{equation}
    which crucially factors as
    \begin{equation}
        \Phi_i=\begin{bmatrix}
            0 & \id_B\\
            \id_A&0
        \end{bmatrix}\begin{bmatrix}\id_A & 0 \\ u & \id_B\end{bmatrix}\begin{bmatrix}\id_A & -v \\ 0 & \id_B\end{bmatrix}=\tau UV.
    \end{equation}
    We demonstrate that both~$U$ and~$V$ may be implemented by a constant depth Clifford circuit. The swap~$\tau$ simply reorders qudits on the output. As a result, we supress it in the calculation below and simply take~$\Phi_i=UV$
    
    We choose right~$R_0$-bases
    \begin{equation}
        A=\bigoplus_{r=1}^{n_A} a_r R_0,\quad B=\bigoplus_{s=1}^{n_B} b_sR_0.
    \end{equation}
    Since~$v:B\to A$ is~$R_0$-linear we may write
    \begin{equation}
        v(b_s)=\sum_{r=1}^{n_A} a_rv_{rs}
    \end{equation}
    where each entry has the form
    \begin{equation}
        v_{rs}=\sum_{h\in H_{rs}} c_{rsh}h,\quad c_{rsh}\in \mathbb{F}_p
    \end{equation}
    for finite~$H_{rs}\subseteq \Gamma_0$. For an individual term~$h\in H_{rs}$ its contribution to~$V$ acts by
    \begin{equation}
        b_sg\mapsto b_sg-c_{rsh}a_rhg
    \end{equation}
    while leaving~$A$ basis vectors unchanged.

    For the generalised~$CX^\lambda$ gate with control~$c$ and target~$t$ given by
    \begin{equation}
        CX_{c\to t}^\lambda \ket{x,y}=\ket{x,y+\lambda x},\quad \lambda\in \mathbb{F}_p
    \end{equation}
    we have
    \begin{equation}
        \begin{split}
            CX_{c\to t}^{\lambda}Z_c(CX_{c\to t}^{\lambda})^\dagger &= Z_c,\\
            CX_{c\to t}^{\lambda}Z_t(CX_{c\to t}^{\lambda})^\dagger &= Z_c^{-\lambda}Z_t,
        \end{split}
    \end{equation}
    so the transformation
    \begin{equation}
        b_sg\mapsto b_sg-c_{rsh}a_rhg
    \end{equation}
    on~$Z$ operator labels is implemented by
    \begin{equation}
        CX_{a_rhg\to b_sg}^{c_{rsh}}.
    \end{equation}
    For fixed~$r,s,h$ we may apply this gate in parallel for every~$g\in \Gamma_0$. For each pair~$(r,s)$ the whole sum~$v_{rs}$ may be implemented by composing shears corresponding to individual summands by the relation
    \begin{equation}
        \begin{bmatrix}I_A & g\\ 0 & I_B\end{bmatrix}\begin{bmatrix}I_A & h\\ 0 & I_B\end{bmatrix}=\begin{bmatrix}I_A & g+h\\ 0 & I_B\end{bmatrix}.
    \end{equation}
    Repeating this over all matrix entries we implement the complete shear~$V$ in depth at most
    \begin{equation}
        \sum_{r=1}^{n_A}\sum_{s=1}^{n_B} |H_{rs}|<\infty.
    \end{equation}
    
    The argument for~$U$ is identical with the roles of~$A$ and~$B$ exchanged and negating the gate exponent. Hence, the action of~$\Phi_i$ on~$Z$ operator labels is implemented by a constant depth Clifford circuit, call it~$\mathcal{U}$.

    Each~$CX$ also acts on~$X$ operator labels by
    \begin{equation}
        \begin{split}
            X_c\mapsto X_cX_t^{\lambda},\quad X_t\mapsto X_t,
        \end{split}
    \end{equation}
    i.e., by the inverse adjoint action of~$Z$. Hence,~$X$ operator labels transform by~$(\Phi_i^{-1})^\dagger$, the inverse adjoint of the map on~$Z$-labels.

    Hence, the action of~$\mathcal{U}$ on operator labels is described by the symplectic Pauli operator matrix
    \begin{equation}
        T_i^\prime=\begin{bmatrix}\Phi_i & 0 \\
        0 & (\Phi_i^{-1})^\dagger\end{bmatrix}
    \end{equation}
    which yields the promised~$T_i$ under inversion of the relabelling scheme implemented above.

    Finally, the Clifford circuit implementing this isomorphism will be local since each entry of~$u$ and~$v$ will contain only finitely many group elements and both matrices have finite size. For fixed~$r,s,h$ the gate endpoints~$(a_rhg,b_sg)$ are translates of~$(a_rh,b_s)$ under the action of~$\Gamma_0$. The circuit uses finitely many such endpoint pairs up to translation, so their maximum distance bounds the interaction range of any gate.

\section{\texorpdfstring{Proof of \Cref{lem:finite}}{Proof of Lemma 6}}\label{a:finite}
    To establish Hamiltonian equivalence it is sufficient to show that~$T^{[i]}$ preserves the symplectic inner product (i.e., is a symplectic chain isomorphism on the quotient chains), and that it maps~$\mathcal{S}_A^{[i]}$ to~$\mathcal{S}_B^{[i]}$ up to the addition of product-state ancillas.
    
    Let
    \begin{equation}
        \pi_i:R \to R_i
    \end{equation}
    denote the quotient ring homomorphism, obtained by linearising the quotient group homomorphism over~$\mathbb{F}_p$. Since~$T$ is an~$R$-linear map between finite-rank free~$R$-modules,~$T^{[i]}$ is an~$R_i$-linear map between finite-rank free~$R_i$-modules. Hence, we have that
    \begin{equation}
        T^{[i]}=\pi_i(T)
    \end{equation}
    under abuse of notation corresponding to elementwise application of~$\pi_i$. Then, since involution is~$\mathbb{F}_p$-linearisation of inversion, we have that
    \begin{equation}
        \pi_i(g^{-1}) = \pi_i(g)^{-1} \implies \pi_i(\overline{r})=\overline{\pi_i(r)}
    \end{equation}
    for~$g\in \Gamma$ and~$r\in R$. Hence,
    \begin{equation}
        (T^{[i]})^\dagger = (T^\dagger)^{[i]}.
    \end{equation}
    We can verify that~$T^{[i]}$ preserves the symplectic inner product since
    \begin{equation}
        (T^{[i]})^\dagger\lambda_{B}^{[i]}T^{[i]}=(T^\dagger\lambda_{B} T)^{[i]}=\lambda_{A}^{[i]}.
    \end{equation}
    
    We now verify that~$T{[i]}$ maps from~$\widehat{\mathcal{S}}_A^{[i]}$ to~$\widehat{\mathcal{S}}_B^{[i]}$, i.e., 
    \begin{equation}
        T^{[i]}(\im \widehat{\sigma}_A^{[i]})=\im \widehat{\sigma}_B^{[i]}.
    \end{equation}
    Let~$\widehat{\sigma}_A$ and~$\widehat{\sigma}_B$ denote the stabiliser maps after adding~$a$ and~$b$ orbits of ancilla qudits respectively, i.e.,
    \begin{equation}
        \widehat{\sigma}_A=\sigma_A \oplus \iota_A,\quad \widehat{\sigma}_B=\sigma_B \oplus \iota_B
    \end{equation}
    for~$\iota_A:R^a \to R^{2a}$ and~$\iota_B:R^b \to R^{2b}$ the stabiliser generator maps of the product-state ancillas.
    Since~$\pi_i$ is surjective we have
    \begin{equation}
        \im \widehat{\sigma}_A^{[i]}=\pi_i(\im \widehat{\sigma}_A)
    \end{equation}
    so
    \begin{equation}
        T^{[i]}(\im \widehat{\sigma}_A^{[i]})=\pi_i(T(\im \widehat{\sigma}_A))=\pi_i(\im \widehat{\sigma}_B)=\im \widehat{\sigma}_B^{[i]}
    \end{equation}
    as required. Finally, product-state ancillas map to product-state ancillas under quotients since~$\iota_A$ and~$\iota_B$ are matrices over~$\mathbb{F}_p$.

    We can also see that the quotient codes will also be strongly Hamiltonian equivalent. To see how, recall that
    \begin{equation}
        T=\begin{bmatrix}
            \Phi &0\\
            0&(\Phi^{-1})^\dagger
        \end{bmatrix}
    \end{equation}
    where
    \begin{equation}
        \Phi=\begin{bmatrix}
            I_C & 0\\
            u & I_D
        \end{bmatrix}\begin{bmatrix}
            I_C & -v\\
            0 & I_D
        \end{bmatrix}=:UV
    \end{equation}
    for~$R$-linear maps~$u:C \to D$ and~$v:D \to C$ and~$C,D$ finite-rank free~$R_i$-modules. We can easily see that
    \begin{equation}
        U^{[i]}=\begin{bmatrix}
            I_{C^{[i]}} & 0\\
            u^{[i]} & 1_{D^{[i]}}
        \end{bmatrix},\quad V^{[i]}=\begin{bmatrix}
            I_{C^{[i]}} & -v^{[i]}\\
            0 & 1_{D^{[i]}}
        \end{bmatrix}
    \end{equation}
    since
    \begin{equation}
        \begin{split}
            U^{[i]}((c,d)\otimes r)&=U(c,d) \otimes r\\
            &=(c,d+u(c))\otimes r\\
            &=(c\otimes r,d\otimes r +u(c)\otimes r)\\
            &=(c\otimes r,d\otimes r+u^{[i]}(c\otimes r))\\
            &=\begin{bmatrix}
                I_{C^{[i]}} & 0\\
                u^{[i]} & I_{D^{[i]}}
            \end{bmatrix}(c\otimes r,d\otimes r)\\
            &=\begin{bmatrix}
                I_{C^{[i]}} & 0\\
                u^{[i]} & I_{D^{[i]}}
            \end{bmatrix}((c,d)\otimes r)
        \end{split}
    \end{equation}
    and analogously for~$V$. Hence, we have seen that~$T^{[i]}$ satisfies the assumptions of \Cref{thm:circuit} and hence can be implemented using a constant-depth local Clifford circuit.

\section{\texorpdfstring{Proof of \Cref{prop:qubit_circuit}}{Proof of Proposition 12}}\label{a:qubit_circuit}
Consider a mapping of the form
\begin{equation}
    (u,u)\leftrightarrow (u\mid 0),\quad (Av,v+Av)\leftrightarrow (0\mid \lambda v)
\end{equation}
where we seek a map~$A:P\to P$ linear over $R_0=\mathbb{F}_2[\Gamma_0]$ for some finite-index subgroup~$\Gamma_0\leq \Gamma$ to be determined below, with adjoints taken over~$R_0$. The commutation relation between a pair of operators becoming~$Z$ and~$X$ operators under such a mapping is given by
\begin{equation}
    \begin{split}
        \omega((u,u),(Av,v+Av))&=\omega(u,Av)+\omega(u,v+Av)\\
        &=\omega(u,v)+2\omega(u,Av)\\
        &=\omega(u,v)
    \end{split}
\end{equation}
and therefore any choice of~$A$ will preserve commutation of~$Z$ and~$X$ operators.
Clearly~$Z$ operators will commute amongst themselves, since
\begin{equation}
    \omega((u,u),(v,v))=\omega(u,v)+\omega(u,v)=0
\end{equation}
over~$\mathbb{F}_2$. For~$X$ operators~$(Au,u+Au)$ and~$(Av,v+Av)$ we have
\begin{equation}
    \begin{split}
        \omega((Au,u+Au),(Av,v+Av))&=\omega(Au,Av)+\omega(u+Au,v+Av)\\
        &=2\omega(Au,Av)+\omega(u,v)+\omega(u,Av)+\omega(Au,v)\\
        &=\omega(u,v)+\omega(u,Av)+\omega(Au,v)\\
        &=\tau(u^\dagger \lambda v)+\tau(u^\dagger \lambda Av)+\tau(u^\dagger A^\dagger \lambda v)
    \end{split}
\end{equation}
where here,~$\tau:\mathbb{F}_2[\Gamma] \to \mathbb{F}_2$ extracts the~$\mathbb{F}_2$ coefficient of~$e\in \Gamma$. By~$\mathbb{F}_2$-linearity this reduces to
\begin{equation}
    \tau(u^\dagger \lambda v+u^\dagger \lambda Av+u^\dagger A^\dagger \lambda v)=\tau(u^\dagger(\lambda+\lambda A+A^\dagger \lambda)v)
\end{equation}
which is zero where
\begin{equation}
    \lambda A+A^\dagger \lambda = \lambda.
\end{equation}
Finally, we want to guarantee the mapping establishes a bijection between stabiliser modules. The mapping takes
\begin{equation}
    (u\mid \lambda v)\mapsto (u+Av,u+v+Av)
\end{equation}
where~$(u \mid \lambda v)\in \mathcal{D}(S)$ if and only if~$u,v\in S$. Suppose~$AS \subseteq S$. Then, for~$u,v\in S$ we have that~$u+Av,u+v+Av\in S$ by linearity. Conversely, for any~$(a,b)\in S \oplus S$ we need~$(u \mid \lambda v)\in \mathcal{D}(S)$ where~$u=a+A(a+b)$ and~$v=a+b$. Since~$a,b\in S$ and~$AS\subseteq S$ we find~$u,v\in S$, again by linearity.

For convenience we will construct a circuit implementing this in the direction~$(u \mid \lambda v)\mapsto (u+Av,u+v+Av)$. Hence, the conditions~$AS \subseteq S$ and~$\lambda A+A^\dagger \lambda = \lambda$ are sufficient. Write~$B=\lambda A$ so that the conditions become~$BS\subseteq \lambda S$ and~$B+B^\dagger = \lambda$. Let~$\iota:S \to P$ denote the inclusion of the stabiliser module. Then the code is defined by the sequence
\begin{equation}
    F_\bullet:=S \xrightarrow{\iota} P \xrightarrow{\iota^\dagger \lambda} \Hom_R(S,R)
\end{equation}
and, by the topological order assumption, we have~$\ker \iota^\dagger =\lambda S$ where we used that~$\lambda$ is invertible. Hence, the condition~$BS \subseteq \lambda S$ becomes~$\iota^\dagger B\iota=0$.
Crucially,~$S$, and therefore also~$\Hom_R(S,R)$, are finitely generated projective by comparison of
\begin{equation}
    0 \to S \xrightarrow{\iota} P \xrightarrow{\epsilon} E \to \coker \epsilon \to 0
\end{equation}
to
\begin{equation}
    0 \to C_2\otimes_{\mathbb{F}_2} \coker \epsilon \to C_1\otimes_{\mathbb{F}_2} \coker \epsilon \to C_0\otimes_{\mathbb{F}_2} \coker \epsilon \to \coker \epsilon \to 0,
\end{equation}
the tensor product of a cellular chain complex lifted from~$X$ by~$\Gamma$, via \Cref{lem:schanuel}. Hence, 
\begin{equation}
    0 \to F_\bullet \to \coker \iota^\dagger \lambda \to 0
\end{equation}
is a projective resolution of~$\coker \iota^\dagger$, and may easily be verified to have dual sequence exact everywhere except possibly~$F^D$.  Hence,
\begin{equation}
    M:=\coker \iota^\dagger
\end{equation}
is a finite-dimensional~$\mathbb{F}_2$-vector space by \Cref{thm:main} and, under suitable coarse-graining~$R_0$, we have
\begin{equation}
    M\big|_{R_0}\cong \mathbb{F}_2^m
\end{equation}
for~$m=\dim_{\mathbb{F}_2} M$. We fix this coarse-graining for what follows.

Recall that we require
\begin{equation}
    B+B^\dagger = \lambda,\quad \iota^\dagger B\iota =0.
\end{equation}
The first condition is satisfied by taking
\begin{equation}
    B_0=\begin{bmatrix}
        0 & I\\
        0 &0
    \end{bmatrix},
\end{equation}
and adding any Hermitian matrix~$H$ preserves this condition. So, we take~$B=B_0 + H$ and look for a Hermitian matrix~$H$ satisfying
\begin{equation}
    \iota^\dagger H\iota = \iota^\dagger B_0\iota.
\end{equation}
In particular, the RHS is already Hermitian, since~$\iota^\dagger (B_0 +B_0^\dagger)\iota = \iota^\dagger \lambda \iota =0$. We will show it may be expressed as a sum of terms of the form~$(\iota^\dagger v)(\iota^\dagger v)^\dagger$.

Since~$\Hom_R(S,R)$ is finitely generated projective, choose
\begin{equation}
    \Hom_R(S,R)\xrightarrow{\jmath} R_0^r \xrightarrow{\pi} \Hom_R(S,R),\quad \pi\jmath = \id,
\end{equation}
and let~$\varepsilon:\Hom_R(S,R) \to M$ give the associated augmentation map. Since~$\Gamma_0$ acts trivially on~$M$, the map~$\varepsilon\pi$ factors through the augmentation map associated with resolutions of~$\mathbb{F}_2$,
\begin{equation}
    \alpha:R_0 \to \mathbb{F}_2,\quad \sum_{g\in \Gamma_0}a_g g\mapsto \sum_{g\in \Gamma_0}a_g.
\end{equation}
I.e., for any~$[z]\in M$ and~$a\in R_0$ we have
\begin{equation}
    [za]=\left[z\sum_{g\in \Gamma_0} a_gg\right]=\sum_{g\in \Gamma_0} a_g\left[zg\right]=\sum_{g\in \Gamma_0} a_g[z]=[z\alpha(a)].
\end{equation}
So, letting~$e_1,\ldots,e_r$ denote the standard basis of~$R_0^r$ we have
\begin{equation}
    \begin{split}
        \varepsilon\pi(a_1,\ldots,a_r)&=\varepsilon\pi\left(\sum_{i=1}^re_ia_i\right)\\
        &=\sum_{i=1}^r\varepsilon\pi(e_i)a_i\\
        &=\sum_{i=1}^r\varepsilon\pi(e_i)\alpha(a_i),
    \end{split}
\end{equation}
where in the last equality we used that~$\Gamma_0$ acts trivially on~$\varepsilon\pi(e_i)\in M$ and, therefore, the image of a vector depends only on the augmentation image of its coordinates. Since~$\varepsilon\pi$ is surjective, it follows that
\begin{equation}
    \{\varepsilon\pi(e_1),\ldots,\varepsilon\pi(e_r)\}
\end{equation}
spans~$M$ over~$\mathbb{F}_2$. Hence, reordering basis elements as necessary, we can view
\begin{equation}
    \{\varepsilon\pi(e_1),\ldots,\varepsilon\pi(e_m)\}
\end{equation}
as a basis of~$M$. Hence, for each~$i>m$ there exists~$c_{ji}\in \mathbb{F}_2$ such that
\begin{equation}
    \varepsilon\pi(e_i)=\sum_{j=1}^m c_{ji}\varepsilon\pi(e_j).
\end{equation}
So, replacing each~$e_i$ for~$i>m$ by
\begin{equation}
    e_i^\prime =e_i + \sum_{j=1}^mc_{ji}e_j
\end{equation}
preserves the basis of~$R_0^r$ while ensuring that~$\varepsilon\pi(e_i^\prime)=0.$
With respect to this basis we therefore have
\begin{equation}
    \varepsilon\pi(a_1,\ldots,a_r)=(\alpha(a_1),\ldots,\alpha(a_m)).
\end{equation}
Writing~$I_0=\ker \alpha$ for the augmentation ideal of~$R_0$ we obtain
\begin{equation}
    K:=\ker(\varepsilon \pi)=I_0^m \oplus R^{r-m}_0.
\end{equation}
and therefore~$K$ is closed under projection onto individual coordinates. This means that we can decompose vectors in~$K$ into their individual components while remaining in~$K$.
Consider the Hermitian matrix
\begin{equation}
    C:=\jmath \iota^\dagger B_0\iota\jmath^\dagger \in \operatorname{Mat}_{r\times r}(R_0).
\end{equation}
Writing
\begin{equation}
    \jmath\iota^\dagger = \begin{bmatrix}
        S & T
    \end{bmatrix}
\end{equation}
we have
\begin{equation}
    C=\begin{bmatrix}
        S & T
    \end{bmatrix}\begin{bmatrix}
        0 & 1\\
        0 & 0
    \end{bmatrix}\begin{bmatrix}
        S^\dagger \\
        T^\dagger
    \end{bmatrix}=ST^\dagger = \sum_\ell s_\ell t_\ell^\dagger
\end{equation}
where~$s_\ell$ and~$t_\ell$ denote columns of~$S$ and~$T$ respectively. Since
\begin{equation}
    \varepsilon\pi\jmath\iota^\dagger=\varepsilon\iota^\dagger=0
\end{equation}
we have that~$s_\ell,t_\ell\in K$ for every~$\ell$. We show there exist~$w_1,\ldots,w_N\in K$ such that
\begin{equation}
    C=\sum_{i=1}^N w_iw_i^\dagger.
\end{equation}
Let~$p_i:R_0^r \to R_0^r$ denote projection onto the~$i$-th coordinate. Since~$C$ is Hermitian we have
\begin{equation}
    C=\sum_{i=1}^r p_iCp_i^\dagger + \sum_{i<j}\left(p_iCp_j^\dagger + p_jCp_i^\dagger\right).
\end{equation}
For~$i<j$ we have
\begin{equation}
    p_iCp_j^\dagger + p_jCp_i^\dagger=p_iCp_j^\dagger + (p_iCp_j^\dagger)^\dagger=\sum_\ell ((p_is_\ell)(p_jt_\ell)^\dagger + (p_jt_\ell)(p_is_\ell)^\dagger),
\end{equation}
but for any~$s,t\in K$ we have
\begin{equation}
    st^\dagger + ts^\dagger =(s+t)(s+t)^\dagger +ss^\dagger +tt^\dagger.
\end{equation}
Since~$K$ is closed under projection to single coordinates and addition we have~$p_is_\ell,\,p_jt_\ell,\, p_is_\ell+p_jt_\ell\in K$ and the result follows for the off-diagonal terms.
For the diagonal terms we have
\begin{equation}
    p_iCp_i^\dagger =e_iC_{ii}e_i^\dagger.
\end{equation}
Since~$C$ is Hermitian,~$C_{ii}=\overline{C_{ii}}$, and since~$\Gamma_0$ is torsion-free, the inverse of every non-identity element of~$\Gamma_0$ appearing in~$C_{ii}$ must also appear. Hence, there exists some finite~$\Gamma_i\subseteq \Gamma_0$ such that
\begin{equation}
    C_{ii}=\alpha(C_{ii})1+\sum_{g\in \Gamma_i}(g+g^{-1}).
\end{equation}
Since we are over~$\mathbb{F}_2$ we have
\begin{equation}
    (1+g)\overline{(1+g)}=(1+g)(1+g^{-1})=1+g+g^{-1}+1=g+g^{-1}
\end{equation}
hence
\begin{equation}
    p_iCp_i^\dagger = \alpha(C_{ii})e_ie_i^\dagger +\sum_{g\in \Gamma_i} (e_i(1+g))(e_i(1+g))^{\dagger}.
\end{equation}
Then, since~$1+g\in I_0$ for every~$g\in \Gamma_0$ we have
\begin{equation}
    e_i(1+g)\in K
\end{equation}
for every~$i$, and since~$\varepsilon\pi C=0$, every column of~$C$ belongs to~$K$. In particular, for~$i\leq m$ we have~$C_{ii}\in I_0$, since by construction we have
\begin{equation}
    0=\varepsilon\pi Ce_j=\sum_{i=1}^r\varepsilon\pi(e_i)C_{ij}=\sum_{i=1}^r\varepsilon\pi(e_i)\alpha(C_{ij})
\end{equation}
and the~$\varepsilon\pi(e_i)$ are linearly independent for all~$i\leq m$ and~$\varepsilon\pi(e_i)=0$ for~$i>m$, so
\begin{equation}
    \alpha(C_{ii})=0
\end{equation}
for all~$i\leq m$, and by construction we have~$e_i\in K$ for~$i>m$. Hence, the result also follows for diagonal terms, and we have that
\begin{equation}
    \jmath\iota^\dagger B_0\iota\jmath^\dagger = \sum_{i=1}^N w_iw_i^\dagger
\end{equation}
for~$w_i\in K$.
The number of terms in this decomposition may easily be verified to be bounded by
\begin{equation}
    N \leq 3q_0\binom{r}{2}+\sum_{i=1}^r(1+|\Gamma_i|)<\infty
\end{equation}
where~$q_0$ is the number of qubit orbits after coarse-graining, since each off-diagonal pair contributes at most~$3q_0$ terms, and each diagonal entry contributes at most~$1+|\Gamma_i|$ terms for~$\Gamma_i$ a finite subset of~$\Gamma_0$.
Since~$\pi\jmath=\id$ we obtain
\begin{equation}
    \iota^\dagger B_0\iota =\pi\jmath\iota^\dagger B_0 \iota\jmath^\dagger \pi^\dagger =\sum_{i=1}^N (\pi w_i)(\pi w_i)^\dagger
\end{equation}
but, by construction, we have that
\begin{equation}
    w_i\in K =\ker(\varepsilon\pi)\implies \pi w_i\in \ker \varepsilon=\im \iota^\dagger
\end{equation}
and fore each~$i$ there exists some~$v_i\in P$ such that
\begin{equation}
    \pi w_i=\iota^\dagger v_i.
\end{equation}
It follows that
\begin{equation}
    \iota^\dagger B_0\iota = \sum_{i=1}^N(\iota^\dagger v_i)(\iota^\dagger v_i)^\dagger=\iota^\dagger\left(\sum_{i=1}^Nv_iv_i^\dagger\right)\iota.
\end{equation}
Hence, taking
\begin{equation}
    H=\sum_{i=1}^N v_iv_i^\dagger,
\end{equation}
we obtain a Hermitian matrix satisfying
\begin{equation}
    \iota^\dagger H\iota = \iota^\dagger B_0\iota
\end{equation}
as required. Taking~$B=B_0+H$ and~$A=
\lambda B$ we therefore find
\begin{equation}
    \lambda A+A^\dagger\lambda =\lambda,\quad AS\subseteq S
\end{equation}
and the mapping
\begin{equation}
    (u \mid \lambda v)\mapsto (u+Av,u+v+Av)
\end{equation}
preserves commutation and establishes a bijection between~$\mathcal{D}(S)$ and~$S\oplus S$ as required.

Finally, this map may be implemented by the following circuit. Writing~$A_0=\lambda B_0$ we can decompose the mapping via
\begin{equation}
    \begin{split}
        (u \mid \lambda v) &\mapsto (u+\lambda Hv\mid \lambda v)\\
        &\mapsto (u+\lambda Hv+A_0v,u+\lambda Hv+v+A_0v)\\
        &=(u+Av,u+v+Av).
    \end{split}
\end{equation}
Consider the second mapping. Taking~$u=(u_z\mid u_x)$ and~$v=(v_z\mid v_x)$ we require
\begin{equation}
    (u_z,u_x\mid v_x,v_z) \mapsto ((u_z\mid u_x+v_x),(u_z+v_z\mid u_x))
\end{equation}
where we note that~$\lambda(z,x)=(x,z)$ over~$\mathbb{F}_2$. Applying transversal Hadamards on the second copy followed by transversal~$CX_{2 \to 1}$ gates we obtain
\begin{equation}
    (u_z,u_x\mid v_x,v_z) \mapsto  (u_z,v_z\mid v_x,u_x)\mapsto (u_z,u_z+v_z\mid u_x+v_x,u_x)
\end{equation}
which decouples into
\begin{equation}
    ((u_z\mid u_x+v_x),(u_z+v_z\mid u_x))
\end{equation}
as required. For the first mapping, we need to implement
\begin{equation}
    \begin{bmatrix}
        1 &\lambda H\lambda\\0 & 1
    \end{bmatrix}:P\oplus P \to P\oplus P.
\end{equation}
Take~$H_{\lambda}=\lambda H \lambda$ for brevity. By construction, we have that
\begin{equation}
    H_\lambda = \sum_{i=1}^N (\lambda v_i)(\lambda v_i)^\dagger.
\end{equation}
Since
\begin{equation}
    \begin{bmatrix}
        I & A\\
        0 & I
    \end{bmatrix}\begin{bmatrix}
        I & B\\
        0 & I
    \end{bmatrix}=\begin{bmatrix}
        I & A+B\\
        0 & I
    \end{bmatrix}
\end{equation}\
in general it is sufficient to implement a transformation of the form
\begin{equation}
    \begin{bmatrix}
        1 & ww^\dagger\\
        0 & 1
    \end{bmatrix}
\end{equation}
for arbitrary~$w\in P$. Consider the Clifford operator
\begin{equation}
    U_w = \frac{1}{\sqrt{2}}(I-iZ(w)).
\end{equation}
Clearly this commutes with every~$Z$ operator and, up to phase, we have
\begin{equation}
    U_wX(x)U_w^\dagger = \begin{cases}
        X(x) & \textnormal{if }X(x)\textnormal{ and }Z(w)\textnormal{ commute}\\
        Z(w)X(x) & \textnormal{otherwise}.
    \end{cases}
\end{equation}
Hence, recalling that~$\tau:R_0\to \mathbb{F}_2$ extracts the coefficient of the identity,~$U_w$ implements
\begin{equation}
    (z\mid x)\mapsto (z+w\tau(w^\dagger x)\mid x).
\end{equation}
Hence, applying~$U_{wg}$ for every~$g\in \Gamma_0$ we obtain
\begin{equation}
    \begin{split}
        (z\mid x)&\mapsto \left(\left.z+\sum_{g\in \Gamma_0} wg\tau((wg)^\dagger x)\right|x\right)\\
        &=\left(\left.z+w\sum_{g\in \Gamma_0} g\tau(g^{-1}w^\dagger x)\right|x\right)\\
        &=(z+ww^\dagger x \mid x),
    \end{split}
\end{equation}
where we use that~$\tau(g^{-1}a)$ extracts the coefficient of~$g$ in~$a$ for~$a\in R_0$.

Since~$w$ is finitely supported, each~$U_{wg}$ may be implemented in constant depth as follows. Fix some~$j\in \operatorname{supp}(wg)$ and take
\begin{equation}
    V=\prod_{i\in \operatorname{supp}(wg)/\{j\}} CX_{i\to j}
\end{equation}
where here the subscript denotes control and target within a single layer. Then, since
\begin{equation}
    CX_{i\to j}Z_j CX^\dagger_{i\to j}=Z_iZ_j
\end{equation}
we have
\begin{equation}
    V^\dagger Z_jV=Z(wg).
\end{equation}
Hence,
\begin{equation}
    U_{wg}=V^\dagger \frac{I-iZ_j}{\sqrt{2}}V
\end{equation}
where
\begin{equation}
    \frac{I-iZ_j}{\sqrt{2}}
\end{equation}
is a single-qubit phase gate up to global phase. Hence,~$U_{wg}$ may be implemented by a Clifford circuit of depth at most
\begin{equation}
    2(\wt(w)-1)+1=2\wt(w)-1.
\end{equation}
Furthermore, since~$\Gamma_0$ acts freely on qubits, each qubit belongs to the support of at most~$\wt(w)$ translates of~$w$, and each~$U_{wg}$ shares support with at most~$\wt(w)^2$ others. Since all such operators commute, we can therefore implement each such operator with a constant depth circuit by the existence of a bounded vertex colouring of the graph encoding the support of such operators, since it will have bounded degree.

Finally, we repeat this for each nonzero~$w=\lambda v_i$, of which there are finitely many, since
\begin{equation}
    H_\lambda =\sum_{i=1}^N(\lambda v_i)(\lambda v_i)^\dagger.
\end{equation}
Since~$N$ is finite and each~$v_i$ is finitely supported, the resulting Clifford circuit has constant depth and bounded interaction range.

Hence, the symplectic double of such a binary code may be decomposed into two copies of that code, up to phase, by a constant-depth local Clifford circuit. Discrepancies in phase can be rectified by a single layer of single-qubit Paulis by \Cref{lem:phase}, and the result follows.

\section{Constructing hyperbolic topological CSS codes via Hamiltonian equivalence}\label{a:construction}
We illustrate how topological hyperbolic CSS codes such as the example used in \Cref{sec:hyp2} may be constructed.
The approach is essentially to disentangle ancillas from a homological code with coefficients in some charge module~$M$ in a manner which preserves equivariance. Formally, the approach can be understood as an example of algebraic discrete Morse theory, in which we select pairs of generators~$x\in C_i$ and~$y\in C_{i-1}$ such that the coefficient of~$y$ in~$d_i(x)$ is invertible and cancel them. Operationally, this amounts to choosing a charge module of appropriate degree, constructing a homological code with coefficients in that module, and performing row operations on the differential matrices.

We wish to construct an exact sequence
\begin{equation}
    0 \to F_2 \xrightarrow{d_2} F_1 \xrightarrow{d_1} F_0 \to M \to 0
\end{equation}
for~$F_i$ some finite-rank free~$R$-modules and~$M$ a finite-dimensional~$R$-module for some~$R=\mathbb{F}_2[\Gamma]$ for~$\Gamma=\pi_1(X)$ for~$X$ a closed, connected, hyperbolic surface, with a dual sequence which is also exact. Effectively, we require
\begin{equation}
    \begin{split}
        \ker d_2 &= 0,\\
        \ker d_1 &= \im d_2,\\
        M&=F_0/\im d_1
    \end{split}
\end{equation}
and then to show the same for the dual case.

While constructing such a code may seem daunting in principle, we are able to significantly simplify the search using what we have learned above. We describe a procedure by which we may obtain such a sequence by first considering a cellular chain complex with the required~$R$-action, taking the tensor product with some suitable~$M$, and then removing contractible components to obtain a chain complex with the desired ranks. Effectively, we are reversing the procedure by which we demonstrate Hamiltonian equivalence.

Take
\begin{equation}
    G=\langle \rho,\sigma \mid \rho^8=\sigma^8=(\rho\sigma)^2=e\rangle,
\end{equation}
the symmetry group of the tiling of~$\mathbb{H}^2$ by regular octagons and let~$R=\mathbb{F}_2[G]$. We may guarantee that any codes we find will have rate~$1/2$ by taking
\begin{equation}
    F_2\cong F_0 \cong R,\quad F_1\cong R^4
\end{equation}
such that the sum of the ranks of both stabiliser matrices is at most half the number of physical qubits. Suppose such a resolution exists.

Notably, while~$G$ acts by isometries on~$\mathbb{H}^2$, it is not the fundamental group of any closed, connected, aspherical manifold. Rather, the quotient~$\mathbb{H}^2/G$ is an orbifold, since~$G$ is not torsion free. To obtain a finite index subgroup which is such a fundamental group, we need to eliminate the torsion. Considering the map
\begin{equation}
    \phi : G \to C_8=\langle z \mid z^8=e\rangle
\end{equation}
given by~$\phi(\rho)=z$ and~$\phi(\sigma)=z^3$ we see that
\begin{equation}
    \Gamma = \ker \phi
\end{equation}
is torsion free, since all elements of~$G$ with torsion have torsion under~$\phi$. Furthermore, since~$|C_8|=8$ we have that
\begin{equation}
    [G:\Gamma]=8.
\end{equation}
Then, the Euler characteristic of the orbifold~$X^\prime$ cellulated by the regular octagon with internal angle~$\pi/4$, obtained via~$G$, is given by
\begin{equation}
    \chi_{\textnormal{orb}}(\mathcal{O})=\sum_{\textnormal{cell orbits }\sigma}\frac{(-1)^{\dim \sigma}}{|G_\sigma|}
\end{equation}
where~$|G_\sigma|$ denotes the order of the stabiliser of~$\sigma$. The orbifold~$X^\prime$ has a face orbit stabilised by~$\rho$, a vertex orbit stabilised by~$\sigma$, and an edge orbit stabilised by~$\rho\sigma$ giving
\begin{equation}
    \chi_{\textnormal{orb}}(X^\prime)=\frac{1}{8}-\frac{1}{2}+\frac{1}{8}=-\frac{1}{4}.
\end{equation}
Then, since~$\mathbb{H}^2/\Gamma$ is an~$8$-fold orbifold cover of~$\mathbb{H}^2/G$ we have that
\begin{equation}
    \chi(\mathbb{H}^2/\Gamma)= [G:\Gamma]\chi_{\textnormal{orb}}(X^\prime)= -2
\end{equation}
and since a cellulated manifold of genus~$g$ has Euler characteristic
\begin{equation}
    \chi(X)=2-2g
\end{equation}
it follows that~$\Gamma$ is the fundamental group of the hyperbolic surface of genus~$2$.

We let~$S=\mathbb{F}_2[\Gamma]$. We have that
\begin{equation}
    R \cong S^{[G:\Gamma]}=S^{8}
\end{equation}
as free right~$S$-modules. Hence, there is an isomorphic free resolution
\begin{equation}
    0\to S^8 \to S^{32} \to S^8 \to M^\prime \to 0
\end{equation}
of~$M^\prime$ by
\begin{equation}
    P_\bullet = 0 \to S^8 \to S^{32} \to S^8
\end{equation}
where~$M^\prime = M\big|_S$.

Having set the ranks of the CSS terms as modules over a torsion free manifold group, we can determine the dimension of~$M^\prime$ as follows.
We consider the canonical cellulation of the closed genus~$2$ surface by the regular octagon with internal angles~$\pi/4$, with associated exact sequence
\begin{equation}
    0\to S \to S^4 \to S \to \mathbb{F}_2 \to 0,
\end{equation}
a resolution of~$\mathbb{F}_2$ by
\begin{equation}
    C_\bullet = 0 \to S \to S^4 \to S.
\end{equation}
We now take the tensor product with~$M'$ over~$\mathbb{F}_2$, equipped with the diagonal~$\Gamma$-action, obtaining the resolution
\begin{equation}
    0 \to S\otimes_{\mathbb{F}_2}M^\prime \to S\otimes_{\mathbb{F}_2}M^{\prime4} \to S\otimes_{\mathbb{F}_2}M^\prime \to M^\prime \to 0.
\end{equation}
Crucially, by \Cref{thm:main}, we may take
\begin{equation}
    m:=\dim_{\mathbb{F}_2} M^\prime < \infty
\end{equation}
giving
\begin{equation}
    S\otimes_{\mathbb{F}_2}M^\prime \cong S^m,
\end{equation}
obtaining an isomorphic free resolution
\begin{equation}
    0 \to S^m \to S^{4m} \to S^m \to M^\prime \to 0.
\end{equation}
Hence, by \Cref{lem:schanuel} it follows that
\begin{equation}
    S^8\oplus S^{4m} \oplus S^8 \cong S^m \oplus S^{32} \oplus S^m 
\end{equation}
giving
\begin{equation}
    -16 = 2m-4m \implies m=8.
\end{equation}
Essentially, we are using the fact that the sequence~$P_\bullet$ corresponds to a cover of~$C_\bullet$ with Euler characteristic corresponding to the degree of the cover.

Hence, we have shown that, assuming the existence of an exact sequence
\begin{equation}
    0 \to R \to R^4 \to R \to M \to 0,
\end{equation}
satisfying the dual exactness assumptions of \Cref{thm:main} we must have that~$\dim_{\mathbb{F}_2} M^\prime = \dim_{\mathbb{F}_2} M=8$. Using this, we now show how to construct such a sequence. We return to the full symmetry group~$G$ and seek a cellular complex from which we can construct a free resolution of~$M$ by removing contractible complexes. To do this, we triangulate the~$\{8,8\}$ tiling w.r.t.\ a vertex at the centre of each face and each edge, as in \Cref{sec:hyp1}. In particular, this triangulation has symmetry group
\begin{equation}
    G^- = \langle a,b,c \mid a^2=b^2=c^2=(ab)^8=(bc)^8=(ac)^2=e \rangle.
\end{equation}
Note that~$G$ is the orientation preserving subgroup of this symmetry group with~$\rho = ab$ and~$\sigma = bc$. Since~$G\lhd G^-$ it follows that~$G$ preserves this triangulation. Furthermore, since~$\mathbb{H}^2$ is contractible, the cell complex induced by this cellulation has an exact chain complex via the cellular boundary maps, given by
\begin{equation}
    0\to C_2 \to C_1 \to C_0 \to \mathbb{F}_2 \to 0.
\end{equation}
Now, none of the faces or edges of this cellulation are fixed by generators of~$G$. The faces split into two orbits (corresponding to the two chiralities of triangle) and the edges split into three orbits, corresponding to the three different sides of the triangles. Hence, under tensoring with~$M$ over~$\mathbb{F}_2$ we obtain
\begin{equation}
    C_2 \otimes_{\mathbb{F}_2} M \cong R^{16},\quad C_1 \otimes_{\mathbb{F}_2} M \cong R^{24}.
\end{equation}
Vertices are fixed by certain elements of~$G$;~$\langle \rho \rangle,\langle \sigma \rangle$ and~$\langle \rho\sigma \rangle$ are stabilisers of orbits of vertices associated with faces, vertices and edges of~$\{8,8\}$ respectively, so we have
\begin{equation}
    C_0\cong \mathbb{F}_2[G/\langle \rho \rangle] \oplus \mathbb{F}_2[G/\langle \sigma \rangle] \oplus \mathbb{F}_2[G/\langle \rho\sigma \rangle].
\end{equation}
While the vertex module does not decompose into free~$R$-modules under the full action of~$\Gamma$, the three orbits of vertices do decompose into free modules w.r.t.\ the action of~$\Gamma$ up to their stabilisers, giving
\begin{equation}
    C_0 \otimes_{\mathbb{F}_2} M \cong \left(\mathbb{F}_2[G/\langle \rho \rangle] \otimes_{\mathbb{F}_2} M\right) \oplus \left(\mathbb{F}_2[G/\langle \sigma \rangle] \otimes_{\mathbb{F}_2} M\right) \oplus \left(\mathbb{F}_2[G/\langle \rho\sigma \rangle] \otimes_{\mathbb{F}_2} M\right).
\end{equation}
Since
\begin{equation}
    \mathbb{F}_2[G/K] \otimes_{\mathbb{F}_2} M \cong R \otimes_{\mathbb{F}_2[K]} M\big|_{K}
\end{equation}
for~$K\leq G$, to guarantee~$C_0\otimes_{\mathbb{F}_2} M$ is finite-rank free it is sufficient to choose~$M$ such that the restriction to each of these stabilisers is free. Then, we have
\begin{equation}
    R \otimes_{\mathbb{F}_2[K]} M\big|_{K} \cong R \otimes_{\mathbb{F}_2[K]} \mathbb{F}_2[K]^r \cong R^r
\end{equation}
where~$r=m/|K|$.
It follows that
\begin{equation}
    C_0 \otimes_{\mathbb{F}_2} M\cong R \oplus R \oplus R^4
\end{equation}
giving
\begin{equation}
    C_0 \otimes_{\mathbb{F}_2} M \cong R^6.
\end{equation}

Hence, we have obtained a resolution of~$M$
\begin{equation}
    0\to R^{16}\to R^{24}\to R^6 \to M \to 0
\end{equation}
and furthermore, the sequence resolving~$M$ will have dual sequence exact everywhere except possibly at degree~$D$. To see how, note that the dual sequence will be the dual cellular chain complex with coefficients in~$M^\lor=\Hom_{\mathbb{F}_2}(M,\mathbb{F}_2)$. Then, since the primal chain complex is exact and taking tensor products preserves exactness the conclusion follows by Poincar\'e duality.
Then, to obtain an exact sequence
\begin{equation}
    0\to R\to R^{4}\to R \to M \to 0
\end{equation}
we need only remove five sequences
\begin{equation}
    0 \to R \to R \to 0
\end{equation}
from degrees~$1$ and~$0$ of the resolution, and then 15 sequences
\begin{equation}
    0 \to R \to R \to 0
\end{equation}
from degrees~$2$ and~$1$ of the resolution.

In order to do this, we attempt a procedure analogous to Gaussian elimination. Under row operations on the matrices denoting boundary maps we attempt to isolate invertible elements of~$R$ as pivots and then split the corresponding contractible two term complex from the chain complex of the triangulation. Supposing we are able to repeat this procedure the required number of times at the appropriate degrees we will eventually obtain an exact sequence
\begin{equation}
    0 \to R \to R^4 \to R \to M \to 0
\end{equation}
as desired.

Hence, we have obtained a method for constructing the desired code as follows. First, choose some representations of~$\rho$ and~$\sigma$ acting on an~$8$ dimensional~$M$ such that~$M$ is free over~$\mathbb{F}_2[\langle \rho \rangle],\mathbb{F}_2[\langle \sigma \rangle]$ and~$\mathbb{F}_2[\langle \rho\sigma \rangle]$. Then, use this choice of~$M$ to construct the sequence
\begin{equation}
    0\to R^{16}\to R^{24}\to R^6 \to M \to 0
\end{equation}
using the cellulation of~$\mathbb{H}^2$ described above. Finally, we perform row operations on the boundary matrices to isolate invertible entries as pivots and remove the corresponding contractible sequences.
Having obtained the desired infinite code, one may take a tower of finite quotients with growing injectivity radius to obtain an equivariant code family with growing distance.

We stress that this is not an existence proof, and furthermore, that the process of exposing invertible elements as pivots can drastically increase the check weights of the obtained code.
\end{document}